%% file: 00_main.tex
\pdfoutput=1
\documentclass[11pt,a4paper,reqno]{amsart}
\input{00_preamble}

\title[Parameter estimation for multi-species diffusions]{Parameter estimation for\\ multi-species interacting diffusions}
\author{Louis Sharrock$^{1}$}
\author{Nikolas Kantas$^{2}$}
\author{Grigorios A. Pavliotis$^{2}$}
\date{}

\makeatletter
\g@addto@macro\@setauthors{%
  \par\vspace{0.3em}
  \begin{center}
  \normalfont\footnotesize
  $^{1}$Department of Statistical Science, University College London \\
  $^{2}$Department of Mathematics, Imperial College London
  \end{center}
}
\makeatother

\begin{document}

\input{00_abstract}

\vspace{-5mm}
\maketitle
\vspace{-5mm}

\input{01_introduction}

\input{02_model}
\input{03_approximations}
\input{04_convergence}
\input{05_identifiability}
\input{06_numerics}
\input{07_discussion}
\input{acknowledgements}

\begingroup
\small
\bibliographystyle{plainnatnodoi}
\bibliography{references}
\endgroup

\clearpage
\label{page:appendices-start}

\appendix
\input{11_appendix}

\end{document}

%% file: 00_preamble.tex
\usepackage[foot]{amsaddr}
\usepackage[a4paper,hmargin=30mm,vmargin=30mm]{geometry}
\usepackage[T1]{fontenc}
\usepackage{lmodern,microtype,amssymb,bm,mathtools,mathrsfs}
\numberwithin{equation}{section}
\usepackage{graphicx,booktabs,tabularx,longtable,enumitem}
\usepackage{placeins,float}
\usepackage{xurl}
\usepackage[numbers,sort,square]{natbib}
\usepackage{xcolor}
\definecolor{linkblue}{HTML}{2457A7}
\usepackage{etoolbox}

\usepackage[
    colorlinks=true,
    linkcolor=linkblue,
    citecolor=linkblue,
    urlcolor=linkblue
]{hyperref}
\usepackage{aliascnt}
\usepackage[nameinlink,noabbrev]{cleveref}

\usepackage{tikz}
\usetikzlibrary{arrows.meta,fit}
\definecolor{figblue}{HTML}{2A78D6}
\definecolor{figink}{HTML}{2B2B29}
\definecolor{figgrey}{HTML}{6E6D69}

\makeatletter
\patchcmd{\@setauthors}
  {\@topsep30\p@}
  {\@topsep24\p@}
  {}{}
\makeatother

\newtheorem{theorem}{Theorem}[section]
\newaliascnt{proposition}{theorem}
\newtheorem{proposition}[proposition]{Proposition}
\aliascntresetthe{proposition}
\crefname{proposition}{proposition}{propositions}
\Crefname{proposition}{Proposition}{Propositions}
\newaliascnt{lemma}{theorem}
\newtheorem{lemma}[lemma]{Lemma}
\aliascntresetthe{lemma}
\crefname{lemma}{lemma}{lemmas}
\Crefname{lemma}{Lemma}{Lemmas}
\newaliascnt{corollary}{theorem}
\newtheorem{corollary}[corollary]{Corollary}
\aliascntresetthe{corollary}
\crefname{corollary}{corollary}{corollaries}
\Crefname{corollary}{Corollary}{Corollaries}
\theoremstyle{definition}
\newaliascnt{assumption}{theorem}
\newtheorem{assumption}[assumption]{Assumption}
\aliascntresetthe{assumption}
\crefname{assumption}{assumption}{assumptions}
\Crefname{assumption}{Assumption}{Assumptions}
\newaliascnt{definition}{theorem}

\aliascntresetthe{definition}
\crefname{definition}{definition}{definitions}
\Crefname{definition}{Definition}{Definitions}
\theoremstyle{remark}
\newaliascnt{remark}{theorem}
\newtheorem{remark}[remark]{Remark}
\aliascntresetthe{remark}
\crefname{remark}{remark}{remarks}
\Crefname{remark}{Remark}{Remarks}

\newcommand{\dd}{\mathrm d}
\newcommand{\E}{\mathbb E}
\newcommand{\R}{\mathbb R}
\newcommand{\N}{\mathbb N}
\newcommand{\cJ}{\mathcal J}

\newcommand{\cO}{\mathcal O}
\newcommand{\Law}{\operatorname{Law}}
\newcommand{\diag}{\operatorname{diag}}

\newcommand{\Lip}{\operatorname{Lip}}

\newcommand{\Var}{\operatorname{Var}}
\newcommand{\Cov}{\operatorname{Cov}}

\newcommand{\dist}{\operatorname{dist}}

%% file: 00_abstract.tex
\begin{abstract}
We study online parameter estimation for multi-species systems of interacting diffusions based on continuous observation of a small number of particles. 
We start by formulating this problem as recursive minimisation of a suitably chosen mean-field objective, which is minimised at the true parameter.
We then target this objective using a continuous-time stochastic-gradient scheme, which combines the observed trajectories with two independently driven systems of virtual particles.
For finite populations, this estimator targets a finite-population analogue of the mean-field objective and generally does not converge to the true parameter.
Nonetheless, by obtaining novel uniform-in-time propagation-of-chaos results for the virtual particle systems and their first two parameter derivatives, we show that the distance between the finite-population minimiser and the true parameter can be systematically controlled. 
We then prove almost sure convergence to the set of constrained stationary points of the finite-population objective and, under additional assumptions, asymptotic normality of the time-averaged estimate, with a covariance which can be consistently estimated using trajectories.
Finally, we study which parameters can be identified from observations of only certain species.
Our methodology is illustrated in several numerical examples, including a firing-rate model of excitatory and inhibitory neurons and a predator--prey swarm.
\end{abstract}

%% file: 01_introduction.tex
\section{Introduction}
\label{sec:introduction}

Interacting particle systems provide a natural framework for modelling the dynamics of large populations of interacting individuals.
They arise in neuroscience \citep{touboul2012noise,baladron2012mean}, collective motion \citep{cucker2008flocking}, crowd dynamics \citep{helbing1995social}, chemotaxis \citep{huang2021microscopic}, ecology \citep{chen2014minimal}, epidemics \citep{kaj1995weak}, opinion formation \citep{garnier2017consensus}, and the analysis of wide neural networks \citep{rotskoff2018parameters}.
When the number of particles is large, the interactions between particles can be approximated by an average over the population, leading to processes of McKean--Vlasov type \citep{mckean1966class,sznitman1991topics}.
Such approximations are justified by a phenomenon known as the \emph{propagation of chaos}: as the number of particles grows, any fixed number of them become asymptotically independent, each following the law of the limiting mean-field process \citep[e.g.,][]{mckean1966class,sznitman1991topics,chaintron2022propagationI}.

A now substantial literature studies the \emph{inverse problem} of recovering the interactions, or other model parameters, from observations of one or more particles.
Likelihood-based approaches go back to the seminal work of \cite{kasonga1990maximum}, with more recent treatments including \cite{sharrock2021parameter,dellamaestra2023lan,amorino2023parameter}.
Other approaches avoid direct likelihood calculations entirely, relying instead on eigenfunction-based martingale estimating functions \citep{pavliotis2022eigenfunction} or moment identities \citep{pavliotis2024method}.
Meanwhile, semiparametric \citep{pavliotis2026fourier} and nonparametric \citep{dellamaestra2022nonparametric,lu2019nonparametric,lu2022learning,comte2023nonparametric} methods allow the interaction kernel itself to be estimated from particle trajectories.
There is also growing interest in settings with limited observations \citep{genoncatalot2024parametric,genoncatalot2024inference,jasra2025parameter}.

A related line of work develops \emph{online} estimators, which recursively update the parameters during the observation period, rather than fitting them only after all of the data have been collected.
Most notably, \emph{stochastic gradient descent in continuous time} \citep{sirignano2017stochastic,sirignano2020stochastic} performs recursive estimation of the parameters of a fully observed diffusion process; subsequent extensions also cover partially observed diffusions and two-timescale problems \citep{surace2019online,sharrock2023two,sharrock2022joint,sharrock2022twotimescale}.
For interacting diffusions, \cite{sharrock2023online} study continuous-time stochastic-gradient estimation when all particles are observed, while \citep{sharrock2026efficient,sharrock2026recursive} consider estimation using a small number of observed trajectories.
The closest work to ours is \cite{sharrock2026recursive}, who propose an approach based on \emph{virtual particles}, simulated alongside the parameter estimate to approximate quantities that cannot be recovered directly from a single observed trajectory.

In many applications, a \emph{single} population of interchangeable particles may be an inadequate description: neurons may play excitatory or inhibitory roles, species in an ecosystem can exert opposing influences, and social interactions may depend on group membership.
This motivates \emph{multi-species} systems \citep[e.g.,][]{touboul2012noise,lu2021learning,daus2022random}, in which each species has its own dynamics and may interact differently, and not necessarily reciprocally, with each of the others.
Well-posedness, propagation of chaos, and stationary measures of multi-species mean-field processes have all been studied \citep{duong2020coupled,duong2025multi,chen2019rigorous}.
Inference for such systems has also attracted recent interest.
Existing approaches include learning interaction kernels from multiple realisations of the system \citep{lu2021learning}, using Gaussian processes \citep{feng2025data}, or from steady-state snapshots \citep{hao2026learning}, as well as jointly learning interaction kernels, latent interaction types, and network structure \citep{lang2026learning}.
Related work considers inference for systems with graphon-weighted interactions \citep{bayraktar2025non,amorino2026parameter}.
Most recently, \cite{nash2026likelihood} study likelihood-based inference for multi-species interacting particle systems under continuous observation of all particles over a fixed time interval.
These works do not, however, consider online estimation, or estimation from a small number of particles, possibly all from a single species.

In this paper, we close this gap.
We begin by formulating online parameter estimation as the recursive minimisation of a suitably chosen \emph{mean-field objective}, the asymptotic mean squared discrepancy between the model drift and the true drift of the observed species, which is minimised at the true parameter.
To minimise this objective, we propose a continuous-time stochastic-gradient estimator that combines one or more observed trajectories with two independently driven systems of simulated, or \emph{virtual}, particles.
For finite populations, this estimator targets a finite-population analogue of the mean-field objective, and therefore generally does not converge to the true parameter.

Our first theoretical contribution is to quantify explicitly the effects of finite population sizes, both physical and virtual.
In particular, we establish novel uniform-in-time propagation-of-chaos results for the virtual systems and their first two parameter derivatives, extending existing results \citep[e.g.,][]{malrieu2001logarithmic,durmus2020elementary,bayraktar2022stationarity} to parameter sensitivities.
Unlike in \cite{sharrock2026recursive}, where such approximation properties are assumed directly, we derive them from explicit conditions on the model.
Our bounds allow us to control the discrepancy between the finite-population and mean-field objectives and their first two derivatives, as well as the distance between the finite-population minimiser and the true parameter.
We then study the behaviour of the online estimator as $\smash{t\to\infty}$.
When the coefficients are smooth and grow at most linearly, we prove that the estimates approach, almost surely, the set of \emph{constrained stationary points} of the finite-population objective.
When the limit is a deterministic point in the interior of the parameter set at which the objective has a positive-definite Hessian, we also show that the time-averaged estimate satisfies a central limit theorem.
Further, we show how to obtain consistent estimates of the asymptotic covariance.

We next study \emph{identifiability}, that is, which parameters can be recovered from observations of certain species.
For multi-species linear models, we show that our objective function identifies exactly two quantities per observed species, namely its restoring rate and its mean.
For a cycle of species with Kuramoto-type interactions, we show that, under nondegeneracy conditions, the information matrix is positive definite exactly when no two neighbouring species are both unobserved; positive definiteness implies local identifiability of all the couplings.
Finally, we give a nonlinear example in which a parameter affecting only an unobserved species can be identified from a single observed species.
Numerical experiments in five models, including a linear model, a firing-rate model of excitatory and inhibitory neurons \citep{touboul2012noise}, and a predator--prey swarm inspired by \cite{chen2014minimal}, confirm our theoretical results and illustrate the practical application of our methodology.

%% file: 02_model.tex
\section{Model, objective, and online estimator}
\label{sec:model}

\subsection{Notation}
We make use of the following notation.
All processes are defined on a filtered probability space $\smash{(\Omega,\mathcal F,(\mathcal F_t)_{t\ge0},\mathbb P)}$ with a complete, right-continuous filtration.
Initial variables are $\smash{\mathcal F_0}$-measurable, the driving noises are Brownian motions with respect to this filtration, and stochastic integrals are interpreted in the It\^o sense.
We write $\smash{|\cdot|}$ and $\smash{\langle\cdot,\cdot\rangle}$ for the Euclidean norm and inner product, $\smash{\|\cdot\|}$ for the induced matrix operator norm, and $\smash{\|\cdot\|_{\mathrm F}}$ for the Frobenius norm.
For a random vector or tensor $V$, we write $\smash{\|V\|_{L^q}}=\smash{(\E\|V\|^q)^{1/q}}$, using the corresponding Euclidean or tensor norm.
We use $\smash{\E}$ for expectation, and $\smash{D_\theta,D_x,D_y}$ for partial derivatives; $\smash{\nabla}$ and $\smash{\nabla^2}$ denote the parameter gradient and Hessian of a scalar function.
Bold symbols denote tuples indexed by species.
We use $\smash{\rho}$ for particle laws and $\smash{\mu}$ for empirical measures.
Bars and tildes distinguish mean-field and virtual quantities from those of the data-generating process.

\subsection{The observation model}
\label{sec:observation-model}

We consider a population of particles divided into $S$ species, indexed by $\smash{a,b}\in\smash{\{1,\ldots,S\}}$.
The $a$th species contains $\smash{N_a}$ particles, with states $\smash{X_t^{a,i}\in\R^{d_a}}$, $i=\smash{1,\ldots,N_a}$.
We write $\smash{\boldsymbol N}=\smash{(N_1,\ldots,N_S)}$ for the species sizes.
The dynamics are assumed to depend on an unknown parameter $\smash{\theta\in\Theta\subset\R^p}$, whose true value is denoted $\smash{\theta_*}$.
Throughout, we operate in the well-specified regime, so that the particles of the data-generating, or \emph{physical}, system evolve according to
\begin{equation}
\dd X_t^{a,i}=b_a(\theta_*,X_t^{a,i},\boldsymbol\mu_t^{\boldsymbol N})\dd t+\sigma_a\dd B_t^{a,i},
\label{eq:model}
\end{equation}
where $\smash{B^{a,i}}$ are independent standard Brownian motions in $\smash{\R^{d_a}}$, the matrices $\smash{\sigma_a}$ are known, square, and nonsingular, and $\smash{\boldsymbol\mu_t^{\boldsymbol N}}=\smash{(\mu_t^{a,N_a})_{a=1}^S}$ collects the empirical laws $\mu_t^{a,N_a}=\smash[b]{\frac1{N_a}\sum_{i=1}^{N_a}\delta_{X_t^{a,i}}}$ of the species.
We will later also write $\smash{A_a=\sigma_a\sigma_a^\top}$ and $\smash[t]{\|v\|_{A_a^{-1}}^2}=\smash[b]{v^\top A_a^{-1}v}$.
Given a parameter $\smash{\theta\in\Theta}$, a state $\smash{x\in\R^{d_a}}$, and a tuple $\smash{\boldsymbol\rho}=\smash{(\rho_1,\ldots,\rho_S)}$ of species laws, the drift is assumed to take the form
\begin{equation}
b_a(\theta,x,\boldsymbol\rho)=f_a(\theta,x)+\sum_{b=1}^S\int K_{ab}(\theta,x,y)\,\rho_b(\dd y),
\label{eq:drift}
\end{equation}
where $\smash{f_a(\theta,x)}\in\smash{\R^{d_a}}$ is the drift acting on each particle in the absence of interactions, and $\smash{K_{ab}(\theta,x,y)}\in\smash{\R^{d_a}}$ is the effect of a \emph{source} particle of species $\smash{b}$ at $y$ on a \emph{receiving} particle of species $a$ at $x$.
Let $\smash{\cO\subseteq\{1,\ldots,S\}}$ denote the set of observed species.
For each $\smash{a\in\cO}$, we continuously observe the trajectories of $\smash{n_a}$ particles, where $1\le \smash{n_a}\le \smash{N_a}$, and assign them weights $\smash{w_{a,i}>0}$.
For example, $\smash{w_{a,i}=1/n_a}$ gives each observed species equal total weight.
We write $\smash{w_a}=\smash{\sum_{i=1}^{n_a}w_{a,i}}$ for the total weight of species $a$, and $\smash{\sum_{a,i}}$ for the sum over all observed pairs $\smash{(a,i)}$.
That is, $\smash{a\in\cO}$ and $\smash{1\le i\le n_a}$.
The estimator has access only to these trajectories.
For example, $\smash{\cO=\{1\}}$ means only particles of species~$1$ are observed.

\subsection{Assumptions}
\label{sec:assumptions}
We now introduce the assumptions on the coefficients that we use for the remainder.

\begin{assumption}
\label{ass:regularity}
The parameter set $\smash{\Theta\subset\R^p}$ is compact, and the coefficients are defined for $\smash{\theta}$ in an open set $\smash{U\supset\Theta\cup\{\theta_*\}}$.
Fix $\smash{\delta>0}$ such that $\smash{\Theta^\delta:=\{\theta+v:\theta\in\Theta,\ |v|\le\delta\}\subset U}$.
The functions $\smash{(\theta,x)\mapsto f_a(\theta,x)}$ and $\smash{(\theta,x,y)\mapsto K_{ab}(\theta,x,y)}$ are three times continuously differentiable.
In addition, uniformly over $\smash{\theta}\in\smash{\Theta^\delta\cup\{\theta_*\}}$, every parameter derivative of order $\smash{0\le j\le3}$ has at most linear growth.
That is, for some $\smash{C<\infty}$,
\begin{equation}
\|D_\theta^j f_a(\theta,x)\|\le C(1+|x|),
\qquad
 \|D_\theta^j K_{ab}(\theta,x,y)\|\le C(1+|x|+|y|).
\label{eq:primitive-parameter-bounds}
\end{equation}
Every mixed derivative of total order at most three containing at least one state derivative is uniformly bounded on the same parameter set and over all state arguments.
In particular, $\smash{f_a}$ is globally Lipschitz in $x$ and $\smash{K_{ab}}$ is globally Lipschitz in $\smash{(x,y)}$.
Thus, there exist fixed constants $\smash{L^x_{ab},L^y_{ab}}\ge0$, with $\smash{L^y_{ab}=0}$ whenever $\smash{D_yK_{ab}}$ vanishes identically, such that
\begin{equation}
\|D_xK_{ab}\|\le L^x_{ab},
\qquad
\|D_yK_{ab}\|\le L^y_{ab}.
\label{eq:primitive-kernel-bounds}
\end{equation}
\end{assumption}

\begin{assumption}
\label{ass:contraction}
Uniformly over $\smash{\theta}\in\smash{\Theta^\delta\cup\{\theta_*\}}$, the confinement contracts differences between states at rate $\smash{\alpha_a>0}$:
\begin{equation}
\langle x-x',f_a(\theta,x)-f_a(\theta,x')\rangle\le-\alpha_a|x-x'|^2.
\label{eq:primitive-f-dissipativity}
\end{equation}
Define the $\smash{S\times S}$ comparison matrix
$
H=\smash{\operatorname{diag}(\alpha_a-\sum_{b=1}^S L^x_{ab})-(L^y_{ab})_{a,b=1}^S.}
$
There exist positive species weights $\smash{\boldsymbol h}=\smash{(h_1,\ldots,h_S)^\top}$ and a rate $\smash{\kappa>0}$ such that, componentwise,
\begin{equation}
H\boldsymbol h\ge\kappa\boldsymbol h.
\label{eq:primitive-H-condition}
\end{equation}
\end{assumption}

\Cref{ass:regularity} allows interactions that are unbounded in the state, and parameter derivatives that grow linearly in the state.
This covers, for instance, parameter-dependent confinement rates, as in the linear models of \Cref{subsec:linear-growth-examples}.
It also retains the global spatial Lipschitz conditions used in classical propagation-of-chaos arguments \citep[e.g.,][]{sznitman1991topics}.

\Cref{ass:contraction} ensures that the confinement in each species is strong enough to dominate the interactions.
For species $a$, the confinement reduces differences between corresponding particles at rate at least $\smash{\alpha_a}$.
For an interaction from species $\smash{b}$ to species $a$, the constant $\smash{L^x_{ab}}$ bounds how strongly it responds to a change in the state of the receiving particle.
The constant $\smash{L^y_{ab}}$ gives the corresponding bound for a change in the state of the source particle.
The positive weights $\smash{h_a}$ specify the scale on which differences in each species are measured.
With this scaling, \eqref{eq:primitive-H-condition} requires that, for every species, the contraction due to the confinement exceeds the possible growth due to the interactions by at least $\smash{\kappa}$.

\subsection{The mean-field limit}
\label{sec:mean-field}

For large populations, the empirical species laws can be approximated by the laws of representative particles satisfying the multi-species McKean--Vlasov system
\begin{equation}
\dd\bar X_t^{a,\theta}
=b_a(\theta,\bar X_t^{a,\theta},\boldsymbol\rho_t^\theta)\dd t+\sigma_a\dd\bar B_t^a,
\label{eq:mean-field-model}
\end{equation}
where $\smash{(\bar B^a)_{a=1}^S}$ are independent standard $\smash{\R^{d_a}}$-valued Brownian motions, $\smash{\rho_t^{a,\theta}}=\smash{\Law(\bar X_t^{a,\theta})}$ is the law at time $t$ of a representative particle of species $a$, and $\smash{\boldsymbol\rho_t^\theta}=\smash{(\rho_t^{a,\theta})_{a=1}^S}$.
Under Lipschitz conditions on the coefficients, such as those in \Cref{ass:regularity}, and for initial states that are independent across species and have finite second moments, this equation is well posed \citep{duong2020coupled}.
Further, for independent initial states with fixed laws within each species, the empirical laws of the particle system converge to the mean-field law on finite time intervals as all of the population sizes grow \citep[e.g.,][]{graham2008chaoticity,baladron2012mean,chen2019rigorous,duong2020coupled}.
Under the contraction condition in \Cref{ass:contraction}, this convergence can in fact be shown to hold uniformly in time, extending existing uniform-in-time results for a single species of the type obtained in \citep{malrieu2001logarithmic,durmus2020elementary}; see \Cref{rem:empirical-laws}.
The same condition ensures that the McKean--Vlasov dynamics have a unique invariant tuple of laws $\smash{\boldsymbol\rho_\theta}=\smash{(\rho_{a,\theta})_{a=1}^S}$, to which the species laws converge as $\smash{t\to\infty}$; see \Cref{prop:primitive-augmented-ergodicity}.

\subsection{The mean-field objective}
\label{sec:objective}
Given a candidate parameter $\smash{\theta\in\Theta}$, we will measure the fit of the model to the observed species using the mean-field objective
\begin{equation}
\cJ(\theta)=\frac12\sum_{a\in\cO}w_a\int
\|\bar b_{a,\theta}(x)-\bar b_{a,\theta_*}(x)\|_{A_a^{-1}}^2\,\rho_{a,\theta_*}(\dd x),
\label{eq:limiting-contrast}
\end{equation}
where $\smash{\bar b_{a,\theta}(x)}=\smash{b_a(\theta,x,\boldsymbol\rho_\theta)}$ denotes the \emph{stationary drift} of the $a$th species.
This objective measures the squared discrepancy between the candidate and true stationary drifts, averaged over the true invariant laws of the observed species and measured in the norm defined by the inverse diffusion matrix $\smash{A_a^{-1}}$.
Under regularity assumptions, this objective agrees, up to a parameter-independent additive constant, with the negative asymptotic time-averaged weighted log-likelihood of the mean-field model \eqref{eq:mean-field-model}, with path weights $\smash{w_{a,i}}$.
This is a multi-species generalisation of the single-species result in \citep[Proposition~10]{sharrock2026efficient}; see also \citep[Proposition~2.5]{sharrock2026recursive}.

\subsection{Online parameter estimation}
\label{sec:method}
\label{sec:methods}

If its gradient were available, the objective $\smash{\cJ}$ could be minimised by following the gradient flow
\begin{equation}
\label{eq:gradient-flow}
\dot\theta_t=-\gamma_t\nabla\cJ(\theta_t),
\end{equation}
where the \emph{learning rate} $\smash{(\gamma_t)_{t\geq 0}}$ is a positive, nonincreasing function of time.
Under mild regularity conditions, the required gradient is given by
\begin{equation}
\nabla\cJ(\theta)=\sum_{a\in\cO}w_a\int
G_{a,\theta}(x)^\top A_a^{-1}
[\bar b_{a,\theta}(x)-\bar b_{a,\theta_*}(x)]\,\rho_{a,\theta_*}(\dd x),
\label{eq:objective-gradient}
\end{equation}
where $\smash{G_{a,\theta}(x)}=\smash{D_\theta\bar b_{a,\theta}(x)}\in\smash{\R^{d_a\times p}}$ denotes the total parameter derivative of the stationary drift.
In practice, this gradient cannot be evaluated for two reasons.
First, it involves the stationary drift $\smash{\bar b_{a,\theta_*}}$ and the invariant law $\smash{\rho_{a,\theta_*}}$ evaluated at the true parameter $\smash{\theta_*}$, which is of course unknown.
Second, it involves the candidate stationary drift $\smash{\bar b_{a,\theta}}$ and its derivative $\smash{G_{a,\theta}}$, which depend on the generally intractable invariant laws $\smash{\boldsymbol\rho_\theta}$.
Below we address these two issues in turn.

\subsubsection{The true stationary drift and invariant law}
The first difficulty can be addressed using the observed trajectories, as in \cite{sirignano2017stochastic,sharrock2023online}.
In particular, the observed increments encode information about the true stationary drift, while time averages along the trajectories yield consistent estimates of expectations under the true invariant law.
Consider, for now, an idealised setting in which each observed particle $\smash{X_t^{a,i}}$ is replaced by an independent copy $\smash{\bar X_t^{a,i}}$ of the stationary mean-field process \eqref{eq:mean-field-model} at the true parameter, so that $\smash{\Law(\bar X_t^{a,i})}=\smash{\rho_{a,\theta_*}}$ for all times.
Starting from \eqref{eq:objective-gradient}, we then have, formally,
\begin{align}
\nabla\cJ(\theta)\,\dd t
&=\sum_{a,i}w_{a,i}\,\E\Bigl[G_{a,\theta}(\bar X_t^{a,i})^\top A_a^{-1}\bigl[\bar b_{a,\theta}(\bar X_t^{a,i})-\bar b_{a,\theta_*}(\bar X_t^{a,i})\bigr]\Bigr]\dd t \label{eq:ideal-mean-gradient-deriv-2} \\[-2mm]
&=\sum_{a,i}w_{a,i}\,\E\Bigl[G_{a,\theta}(\bar X_t^{a,i})^\top A_a^{-1}\bigl[\bar b_{a,\theta}(\bar X_t^{a,i})\,\dd t- \dd\bar X_t^{a,i}\bigr]\Bigr],
\label{eq:ideal-mean-gradient}
\end{align}
where \eqref{eq:ideal-mean-gradient-deriv-2} holds since $\smash[t]{\Law(\bar X_t^{a,i})}=\smash[t]{\rho_{a,\theta_*}}$ and $\smash{w_a}=\smash{\sum_{i=1}^{n_a}w_{a,i}}$, and \eqref{eq:ideal-mean-gradient} follows by substituting $\smash{\bar b_{a,\theta_*}(\bar X_t^{a,i})\dd t}=\smash[b]{\dd\bar X_t^{a,i}-\sigma_a\dd\bar B_t^{a,i}}$ from \eqref{eq:mean-field-model} and using the fact that the resulting Brownian term has mean zero.
The final expression above no longer involves the unknown true drift, which enters only through the observed increments.
We may therefore replace $\smash{\nabla\cJ(\theta_t)\,\dd t}$ in \eqref{eq:gradient-flow} by the sum in this expression, without the expectation.
Substituting into \eqref{eq:gradient-flow}, we obtain a continuous-time stochastic gradient descent algorithm \citep{sirignano2017stochastic,sirignano2020stochastic} defined by
\begin{equation}
\dd\theta_t=\gamma_t\sum_{a,i}w_{a,i}\,G_{a,\theta_t}(\bar X_t^{a,i})^\top A_a^{-1}\bigl[\dd\bar X_t^{a,i}-\bar b_{a,\theta_t}(\bar X_t^{a,i})\,\dd t\bigr].
\label{eq:ideal-update}
\end{equation}

\subsubsection{The candidate stationary drift and its derivative}
\label{sec:virtual-implementation}

The second difficulty can be addressed by using virtual particles.
In particular, the virtual states and their associated sensitivities provide consistent estimates of the remaining two unknown terms.
For each species $b\in\smash{\{1,\ldots,S\}}$, let $\smash{\bar X^b}$ denote a stationary mean-field particle at the parameter $\smash{\theta}$.
In addition, let $\smash{\bar Z^b}=\smash{D_\theta\bar X^b}\in\smash{\R^{d_b\times p}}$ denote its \emph{sensitivity}, also referred to as the \emph{tangent process} \citep{assaraf2018computation,wang2022forward,sharrock2026recursive}.
This describes how the particle's state responds to a change in the parameter, with the driving Brownian motion held fixed; see \Cref{prop:stationary-derivatives}.
Using the definitions of the drift in \eqref{eq:drift} and the stationary drift after \eqref{eq:limiting-contrast}, and differentiating under the expectation, we can then write the remaining unknown terms as
\begin{align}
\bar b_{a,\theta}(x)&=f_a(\theta,x)+\sum_{b=1}^S\E\bigl[K_{ab}(\theta,x,\bar X^b)\bigr],
\label{eq:stationary-drift}\\[-3mm]
G_{a,\theta}(x)&=D_\theta f_a(\theta,x)+\sum_{b=1}^S\E\bigl[D_\theta K_{ab}(\theta,x,\bar X^b)+D_yK_{ab}(\theta,x,\bar X^b)\,\bar Z^b\bigr].
\label{eq:stationary-drift-derivative}
\end{align}
In general, the laws of $\smash{\bar X^b}$ and $\smash{\bar Z^b}$ are intractable, so neither expectation can be computed directly.
Following \cite{sharrock2026recursive}, we can approximate them using a collection of \emph{virtual} particles, evolved alongside the current parameter estimate.
We will use two virtual particle systems, indexed by $\smash{r=1,2}$.
Each of these contains $\smash{M_a}$ particles of species $a$, and we collect the population sizes in the vector $\smash{\boldsymbol M}=\smash{(M_1,\ldots,M_S)}$.
The particles in virtual system $r$ evolve according to
\begin{equation}
\dd \widetilde X_t^{a,j,r}=b_a(\theta_t,\widetilde X_t^{a,j,r},\widetilde{\boldsymbol\mu}_t^{\boldsymbol M,r})\dd t+\sigma_a\dd \widetilde B_t^{a,j,r},
\label{eq:virtual-banks}
\vspace{2mm}
\end{equation}
where $\smash{\widetilde\mu_t^{a,M_a,r}}=\smash{M_a^{-1}\sum_{j=1}^{M_a}\delta_{\widetilde X_t^{a,j,r}}}$ and $\smash{\widetilde{\boldsymbol\mu}_t^{\boldsymbol M,r}}=\smash{(\widetilde\mu_t^{a,M_a,r})_{a=1}^S}$ are the empirical laws of virtual system $r$, and the $\smash{\widetilde B^{a,j,r}}$ are standard Brownian motions in $\smash{\R^{d_a}}$.
All driving Brownian motions in the virtual systems and the physical system are mutually independent.

For the first virtual system, we also evolve the algorithmic sensitivity $\smash{Z_t^{a,j}}\in\smash{\R^{d_a\times p}}$ of each virtual particle.
For a fixed parameter, its $\smash{\ell}$th column describes the response of $\smash{\widetilde X_t^{a,j,1}}$ to the $\smash{\ell}$th coordinate $\smash{\theta_\ell}$ of the parameter.
Formally differentiating the fixed-parameter version of \eqref{eq:virtual-banks} with respect to $\smash{\theta}$, with the Brownian paths held fixed, gives
\begin{align}
\dot Z_t^{a,j}
={}&D_\theta f_a+D_xf_aZ_t^{a,j}+\sum_{b=1}^{S}\frac{1}{M_b}\sum_{k=1}^{M_b}
\left[D_\theta K_{ab}+D_xK_{ab}\,Z_t^{a,j}+D_yK_{ab}\,Z_t^{b,k}\right],
\label{eq:virtual-tangents}
\end{align}
where the derivatives of $\smash{f_a}$ and $\smash{K_{ab}}$ are evaluated, respectively, at $\smash{(\theta_t,\widetilde X_t^{a,j,1})}$ and $\smash{(\theta_t,\widetilde X_t^{a,j,1},\widetilde X_t^{b,k,1})}$.
We initialise the sensitivities at $\smash{Z_0^{a,j}=0}$, although more general initial values are permitted; see \Cref{ass:initial}.
The three kernel terms account for the direct parameter dependence and the changes in the receiving and source particles, respectively.
Replacing the expectations in \eqref{eq:stationary-drift} and \eqref{eq:stationary-drift-derivative} by averages over the virtual particles, and $\smash{\bar Z^b}$ by $\smash{Z_t^{b,k}}$, we obtain
\begin{align}
\hspace{-4mm} \widehat b_{a,t}^{(r)}(x)
\!&=\!f_a(\theta_t,x)+\sum_{b=1}^S\frac{1}{M_b}\sum_{k=1}^{M_b}K_{ab}(\theta_t,x,\widetilde X_t^{b,k,r}),
\label{eq:virtual-drift}\\[-1mm]
\hspace{-4mm}  \widehat G_{a,t}^{(1)}(x)
\!&=\!D_\theta f_a(\theta_t,x)\!+\!\sum_{b=1}^S\frac{1}{M_b}\sum_{k=1}^{M_b}
\left[D_\theta K_{ab}(\theta_t,x,\widetilde X_t^{b,k,1})\!+\!D_yK_{ab}(\theta_t,x,\widetilde X_t^{b,k,1})Z_t^{b,k}\right],
\label{eq:virtual-drift-sensitivity}
\end{align}
where the drift approximation may use either virtual system, while the derivative approximation uses the first.
For a fixed parameter $\smash{\theta}$, these quantities approximate $\smash{\bar b_{a,\theta}(x)}$ and $\smash{G_{a,\theta}(x)}$ when the virtual populations are large and the simulation has run for long enough.
We make this precise in \Cref{sec:primitive}.

\subsubsection{The online estimator}
\label{sec:online-estimator}

Substituting \eqref{eq:virtual-drift} and \eqref{eq:virtual-drift-sensitivity} into \eqref{eq:ideal-update}, and replacing the idealised particles in \eqref{eq:ideal-update} by particles observed from the interacting particle system, we finally arrive at an implementable online estimator given by
\begin{equation}
\dd\theta_t
=\gamma_t\sum_{a,i}w_{a,i}
\widehat G_{a,t}^{(1)}(X_t^{a,i})^\top A_a^{-1}
\bigl[\dd X_t^{a,i}
-\widehat b_{a,t}^{(2)}(X_t^{a,i})\,\dd t\bigr]
-\dd K_t =: \gamma_t\dd S_t - \dd K_t,
\label{eq:main-algorithm}
\end{equation}
where $\smash{S_t}=\smash{\sum_{a,i}w_{a,i}\int_0^t\widehat G_{a,s}^{(1)}(X_s^{a,i})^\top A_a^{-1}[\dd X_s^{a,i}-\widehat b_{a,s}^{(2)}(X_s^{a,i})\,\dd s]}$ is the \emph{score}, and $\smash{K_t}$ is a \emph{reflection}, which acts only when $\smash{\theta_t}$ is on the boundary of $\smash{\Theta}$, pushing it back into $\smash{\Theta}$; see \Cref{sec:adaptive-theory}.
In practice, it can be implemented by projecting each discretised update onto $\smash{\Theta}$; see \Cref{app:numerics-details}.

\subsection{The finite-population objective}
\label{sec:surrogate}
The estimator above was derived as an approximation to the gradient flow of the mean-field objective $\smash{\cJ}$.
For finite populations, however, the mean update direction in \eqref{eq:main-algorithm} at a fixed parameter need not equal $\smash{-\nabla\cJ}$, even at stationarity.
Nonetheless, it is possible to identify a finite-population objective $\smash{\cJ_{\boldsymbol N,\boldsymbol M}}$ whose negative gradient \emph{does} give this mean update direction.
This is given by
\begin{equation}
\cJ_{\boldsymbol N,\boldsymbol M}(\theta)
=\frac12\sum_{a\in\cO}w_a\E_{\rho_{\boldsymbol N,\theta_*}}
\Big[\big\|\bar b_{a,\theta}^{\boldsymbol M}(X^{a,1})-b_a(\theta_*,X^{a,1},\boldsymbol\mu^{\boldsymbol N})\big\|_{A_a^{-1}}^2\Big],
\label{eq:surrogate}
\end{equation}
where $\smash{\rho_{\boldsymbol N,\theta_*}}$ denotes the invariant law of the physical system, and $\smash{\bar b_{a,\theta}^{\boldsymbol M}}$ denotes the stationary drift for a virtual system, viz.
\begin{equation}
\bar b_{a,\theta}^{\boldsymbol M}(x)
=\E_{\rho_{\boldsymbol M,\theta}}\bigl[b_a(\theta,x,\widetilde{\boldsymbol\mu}^{\boldsymbol M})\bigr]
=f_a(\theta,x)+\sum_{b=1}^S\E_{\rho_{\boldsymbol M,\theta}}\bigl[K_{ab}(\theta,x,\widetilde X^{b,1})\bigr],
\label{eq:finite-virtual-drift}
\end{equation}
with $\smash{\rho_{\boldsymbol M,\theta}}$ the invariant law of a virtual system at $\smash{\theta}$.
Thus, $\smash{\cJ_{\boldsymbol N,\boldsymbol M}}$ measures the squared difference between the drift predicted by a virtual system and the actual drift of an observed particle, averaged over the invariant law of the physical system.
The following result shows that the negative gradient of $\smash{\cJ_{\boldsymbol N,\boldsymbol M}}$ does indeed give the mean update direction of our online parameter estimator.
\begin{proposition}
\label{prop:surrogate}
Suppose \Cref{ass:regularity,ass:contraction} hold.
Let $\smash{\theta_t=\theta\in\Theta}$ be fixed, and initialise the physical system and the two virtual systems, including the sensitivities of the first, independently from their invariant laws.
Then, for all $\smash{t\ge0}$, it holds that
\begin{equation}
\E[S_t]=-t\,\nabla\cJ_{\boldsymbol N,\boldsymbol M}(\theta).
\label{eq:mean-score}
\end{equation}
\end{proposition}
\noindent Interestingly, this result requires the use of two virtual systems.
Indeed, if a single virtual system were used to compute both $\smash{\widehat G_{a,t}^{(1)}}$ and $\smash{\widehat b_{a,t}^{(1)}}$, then the objective would contain an additional variance term arising from the predicted drift; see \Cref{prop:onebank}.

%% file: 03_approximations.tex
\section{Particle approximation and finite-population bias}
\label{sec:primitive}
In general, the finite-population objective $\smash{\cJ_{\boldsymbol N,\boldsymbol M}}$ need not coincide with the mean-field objective $\smash{\cJ}$, nor need their respective minimisers.
We now show, however, that the differences between these objectives, and between their first two derivatives, can be controlled quite explicitly in terms of the population sizes.
The gradient bound will later allow us to control the distance between the minimiser of $\smash{\cJ_{\boldsymbol N,\boldsymbol M}}$ and the true parameter, while the Hessian bound will allow us to transfer positive curvature from the mean-field objective to the finite-population objective.
Throughout this section, we fix the parameter $\smash{\theta}$ and suppress the index $r$ of the virtual system.

\subsection{Uniform-in-time approximation}
\label{sec:first-sensitivities}
\label{sec:second-sensitivities}
We first show that each virtual particle and its first and second sensitivities remain close to their mean-field counterparts for all time.
To do so, we couple each virtual particle $\smash{\widetilde X^{a,i}}$ with a mean-field particle $\smash{\bar X^{a,i}}$ that starts from the same initial state and is driven by the same Brownian motion.
To be precise, for $a\in\smash{\{1,\ldots,S\}}$ and $i\in\smash{\{1,\ldots,M_a\}}$, consider the coupled dynamics
\begin{align}
\dd\widetilde X_t^{a,i}
&=b_a(\theta,\widetilde X_t^{a,i},\widetilde{\boldsymbol\mu}_t^{\boldsymbol M})\,\dd t
+\sigma_a\,\dd\widetilde B_t^{a,i},
\label{eq:primitive-virtual-system}\\
\dd\bar X_t^{a,i}
&=b_a(\theta,\bar X_t^{a,i},\boldsymbol\rho_t)\,\dd t
+\sigma_a\,\dd\widetilde B_t^{a,i},
\label{eq:primitive-coupled-mean-field}
\end{align}
where $\smash{\bar X_0^{a,i}=\widetilde X_0^{a,i}}$, $\smash{\boldsymbol\rho_t}=\smash{(\rho_t^b)_{b=1}^S}$, and $\smash{\rho_t^b}=\smash{\Law(\bar X_t^{b,j})}$.
The driving Brownian motions $\smash{\widetilde B^{a,i}}$ are mutually independent.
We assume that the initial states have moments of every order, uniformly over the population sizes, and that they are independent of $\smash{\theta}$, i.i.d.\ within each species, and independent across species.
Thus, within each species, the $\smash{\bar X^{a,i}}$ are independent copies of the corresponding mean-field process \eqref{eq:mean-field-model}.

We write $\smash{Z^{a,i}}=\smash{D_\theta\widetilde X^{a,i}}$ and $\smash{U^{a,i}}=\smash{D_\theta^2\widetilde X^{a,i}}$ for the first and second sensitivities of the virtual particles, and $\smash{\bar Z^{a,i}}$ and $\smash{\bar U^{a,i}}$ for those of the mean-field particles, all initialised at zero.
Their dynamics are obtained by differentiating \eqref{eq:primitive-virtual-system} and \eqref{eq:primitive-coupled-mean-field} once and twice with respect to $\smash{\theta}$.
We then have the following result.

\begin{theorem}
\label{thm:primitive-state-tangent-poc}
\label{thm:second-poc}
Suppose \Cref{ass:regularity,ass:contraction} hold, with the initial conditions just described.
For every $\smash{q\ge2}$, there exists $\smash{C_q<\infty}$, independent of the virtual population sizes, such that, for $V=\smash{\widetilde X,Z,U}$ and the corresponding mean-field quantities $\smash{\bar V}$, we have
\begin{align}
\sup_{\theta\in\Theta,\,t\ge0}\max_a\frac1{M_a}\sum_{i=1}^{M_a}
\E\bigl[\|V_t^{a,i}\|^q+\|\bar V_t^{a,i}\|^q\bigr] &\le C_q,
\label{eq:primitive-tangent-uniform-bound} \\
\sup_{\theta\in\Theta,\,t\ge0} \max_{a}\Big(\frac1{M_a}\sum_{i=1}^{M_a}\E\|V_t^{a,i}-\bar V_t^{a,i}\|^q\Big)^{1/q}&\le C_q \sum_{b\in\mathcal B}M_b^{-1/2},
\label{eq:primitive-state-tangent-poc}
\end{align}
where $\smash{\mathcal B\subseteq\{1,\ldots,S\}}$ is the set of \emph{source species}, namely those species $\smash{b}$ for which, for some $a$, the derivative $\smash{D_yK_{ab}}$ does not vanish identically on $\smash{\Theta^\delta\cup\{\theta_*\}}$.
\end{theorem}
Notably, only source species contribute to the bound in \eqref{eq:primitive-state-tangent-poc}.
In particular, the bound does not deteriorate when a species with only a small number of particles is not a source.
Meanwhile, in the case that $\smash{\mathcal B=\varnothing}$, the particles evolve independently, and the coupled virtual and mean-field quantities coincide.

\subsection{Stationary laws and their derivatives}
\label{sec:stationary}

We next show that the virtual and mean-field systems converge to their invariant laws, and that the bounds of \Cref{thm:primitive-state-tangent-poc} continue to hold at stationarity.

\begin{proposition}
\label{prop:primitive-augmented-ergodicity}
Suppose \Cref{ass:regularity,ass:contraction} hold.
The virtual states and their first two sensitivities $\smash[b]{(\widetilde X,Z,U)}$ have a unique joint invariant law $\smash[t]{\rho_{\boldsymbol M,\theta}^{\mathrm{aug}}}$ with moments of every order.
The mean-field states and their first two sensitivities $\smash[b]{(\bar X,\bar Z,\bar U)}$ have a unique invariant tuple $\smash{\boldsymbol\rho_\theta^{\mathrm{aug}}}$ among tuples with moments of every order.
From initial laws with moments of every order, both systems converge exponentially to their respective invariant laws in the normalised $\smash{L^q}$ coupling distance, for every finite $\smash{q\ge2}$.
\end{proposition}
\noindent Combining \Cref{thm:primitive-state-tangent-poc} and \Cref{prop:primitive-augmented-ergodicity}, we obtain the following approximation bound at stationarity.

\begin{corollary}
\label{cor:stationary-poc}
Suppose \Cref{ass:regularity,ass:contraction} hold.
For each $\smash{\theta\in\Theta}$, there exists a coupling of the stationary virtual particles and the independent stationary mean-field particles, together with their first two sensitivities.
Moreover, for every $\smash{q\ge2}$, there exists $\smash{C_q<\infty}$, independent of the virtual population sizes, such that, for $V=\smash{\widetilde X,Z,U}$ and the corresponding mean-field quantities $\smash{\bar V}$, it holds that
\begin{equation}
\sup_{\theta\in\Theta}\max_a
\Big(\frac1{M_a}\sum_{i=1}^{M_a}
\E\|V_{\mathrm{stat}}^{a,i}-\bar V_{\mathrm{stat}}^{a,i}\|^q\Big)^{1/q}
\le C_q\sum_{b\in\mathcal B}M_b^{-1/2}.
\label{eq:stationary-poc}
\end{equation}
\end{corollary}
\noindent Finally, we show that derivatives of stationary expectations can be computed through the sensitivities, as in \eqref{eq:stationary-drift-derivative}.
\begin{proposition}
\label{prop:stationary-derivatives}
Suppose \Cref{ass:regularity,ass:contraction} hold.
The stationary virtual and mean-field states can be constructed so that they are twice continuously differentiable in $\smash{\theta}$ as $\smash{L^q}$ random variables, for every finite $\smash{q\ge2}$, with
\begin{alignat}{2}
D_\theta\widetilde X_{\mathrm{stat}}^{a,i}
&=Z_{\mathrm{stat}}^{a,i}, \qquad
&&
D_\theta^2\widetilde X_{\mathrm{stat}}^{a,i}
=U_{\mathrm{stat}}^{a,i},\\
D_\theta\bar X_{\mathrm{stat}}^a
&=\bar Z_{\mathrm{stat}}^a, \qquad
&&
D_\theta^2\bar X_{\mathrm{stat}}^a
=\bar U_{\mathrm{stat}}^a.
\end{alignat}
In particular, for any continuously differentiable function $\smash{\psi_\theta(y)}$ whose derivatives in $\smash{\theta}$ and $y$ grow at most polynomially, uniformly on a parameter neighbourhood, we have
\begin{equation}
D_\theta\E\bigl[\psi_\theta(\bar X^b_{\mathrm{stat}})\bigr]
=\E\bigl[D_\theta\psi_\theta(\bar X^b_{\mathrm{stat}})
+D_y\psi_\theta(\bar X^b_{\mathrm{stat}})\,\bar Z^b_{\mathrm{stat}}\bigr].
\end{equation}
The analogous identity holds for functions of the stationary virtual particles, with the mean-field states and sensitivities replaced by their virtual counterparts.
\end{proposition}

\subsection{Approximation of the objective and its derivatives}
\label{sec:objective-approximation}
We now use the stationary approximation bounds to control the differences between the finite-population and mean-field objectives, as well as their first two derivatives.

\begin{corollary}
\label{cor:second-gradient-hessian}
Suppose \Cref{ass:regularity,ass:contraction} hold.
Set $\smash{r_0=r_1=1}$ and $\smash{r_2=1/2}$.
If \Cref{ass:regularity} holds through order four, take $\smash{r_2=1}$ as well.
Then there are constants $\smash{C_0,C_1,C_2}<\smash{\infty}$, independent of the physical and virtual population sizes, such that, for $\smash{j=0,1,2}$ and every species $a$,
\begin{align}
\sup_{\theta\in\Theta,\,x\in\R^{d_a}}\bigl\|D_\theta^j\bigl(\bar b_{a,\theta}^{\boldsymbol M}-\bar b_{a,\theta}\bigr)(x)\bigr\|
&\le C_j\sum_{b\in\mathcal B}M_b^{-r_j},
\label{eq:beta-C2-rate}\\
\sup_{\theta\in\Theta}\bigl\|D_\theta^j\cJ_{\boldsymbol N,\boldsymbol M}(\theta)-D_\theta^j\cJ(\theta)\bigr\|
&\le C_j\Bigl(\sum_{b\in\mathcal B}N_b^{-r_j}+\sum_{b\in\mathcal B}M_b^{-r_j}\Bigr).
\label{eq:contrast-C2-rate}
\end{align}
At $\smash{\theta=\theta_*\in\Theta}$, the objective Hessian bound \eqref{eq:contrast-C2-rate} holds with $\smash{r_2=1}$ under \Cref{ass:regularity} as stated.
\end{corollary}
This result substantially strengthens the results of \cite[Propositions~4.7 and~4.9]{sharrock2026recursive}, where convergence of the gradients is established in the single-species setting, without explicit rates in the population sizes, and under the assumption that the stationary one-particle marginal of the virtual system and its parameter derivative converge to their mean-field limits.
By contrast, \Cref{cor:second-gradient-hessian} applies to several interacting species, provides explicit rates for the objective and its first two derivatives, and derives the requisite convergence of the stationary laws from primitive conditions on the model coefficients.
These improvements are not merely technical: the Hessian bound allows positive curvature of $\smash{\cJ}$ to be transferred to $\smash{\cJ_{\boldsymbol N,\boldsymbol M}}$, while the gradient bound yields, under suitable conditions, a quantitative bound on the distance between the finite-population target and the true parameter; see \Cref{cor:curvature-transfer}.
Such quantitative guarantees were previously unavailable even in the single-species case.

\subsection{A unique minimum close to the true parameter}
\label{sec:unique-minimum}

We now use \Cref{cor:second-gradient-hessian} to transfer positive curvature from the mean-field objective to the finite-population objective, and to bound the distance between their minimisers.

\begin{corollary}
\label{cor:curvature-transfer}
Suppose \Cref{ass:regularity,ass:contraction} hold, $\smash{\Theta}$ is convex, $\smash{\theta_*\in\operatorname{int}\Theta}$, and $\smash{D_\theta^2\cJ\succeq mI}$ on $\smash{\Theta}$ for some $\smash{m>0}$.
Write $\smash{\varepsilon_j}=\smash{C_j(\sum_{b\in\mathcal B}N_b^{-r_j}+\sum_{b\in\mathcal B}M_b^{-r_j})}$, with $\smash{C_j}$ and $\smash{r_j}$ as in \Cref{cor:second-gradient-hessian}.
If $\smash{\varepsilon_2<m/2}$, then $\smash{D_\theta^2\cJ_{\boldsymbol N,\boldsymbol M}}\succeq\smash{(m/2)I}$ on $\smash{\Theta}$, and $\smash{\cJ_{\boldsymbol N,\boldsymbol M}}$ has a unique minimiser $\smash{\theta_\circ}$ on $\smash{\Theta}$.
If, in addition, $\smash{\varepsilon_1}<\smash{m\operatorname{dist}(\theta_*,\partial\Theta)}$, then $\smash{\theta_\circ\in\operatorname{int}\Theta}$ and
\begin{equation}
|\theta_\circ-\theta_*|\le\frac{\varepsilon_1}{m}.
\label{eq:interior-bias-bound}
\end{equation}
In fact, \eqref{eq:interior-bias-bound} holds for every constrained stationary point $\smash{\theta_\circ}$ without either smallness condition.
\end{corollary}
In contrast to the single-species analysis of \cite{sharrock2026recursive}, this result provides a general quantitative bound on the distance between the finite-population target and the true parameter.
The dependence on the physical population size can be sharp.
Indeed, in the linear models of \Cref{subsec:linear-growth-examples}, the bias is entirely independent of the virtual population sizes and can be of order $\smash{N^{-1}}$.

%% file: 04_convergence.tex
\section{Convergence and asymptotic normality of the estimator}
\label{sec:adaptive-theory}

The results thus far concern the particle systems at a fixed parameter.
We now analyse the online estimator itself, in which the parameter and the virtual particles evolve together.
We first show that the estimate converges to the set of constrained stationary points of $\smash{\cJ_{\boldsymbol N,\boldsymbol M}}$ on $\smash{\Theta}$.
This analysis extends that of \cite{wang2022forward,wang2024continuous} to interacting particle systems with constrained parameter updates.
We then establish a central limit theorem for its time average around an interior limit, and show how the asymptotic covariance can be estimated from the observations and virtual particles.

\subsection{Assumptions}
\label{sec:adaptive-setting}

In addition to \Cref{ass:regularity,ass:contraction}, we now require further smoothness of the confinement and kernels.

\begin{assumption}
\label{ass:smooth}
For a given integer $\smash{k\ge3}$, the functions $\smash{f_a}$ and $\smash{K_{ab}}$ are $\smash{C^k}$, and the growth and boundedness conditions of \Cref{ass:regularity} hold through total order $\smash{k}$.
\end{assumption}

We will assume, for the remainder, that \Cref{ass:regularity,ass:contraction,ass:smooth} hold with $\smash{k=4}$.
This choice ensures that the Poisson solution associated with the score has two derivatives with polynomial growth; see \Cref{app:adaptive-poisson}.
We also assume that $\smash{\Theta}$ is convex with nonempty interior, and that all population sizes are fixed.
Finally, we impose the following conditions on the initialisation and learning rate.

\begin{assumption}
\label{ass:initial}
The initial estimate satisfies $\smash{\theta_0\in\Theta}$; the initial physical and virtual states have finite moments of every order.
The initial virtual sensitivities also have finite moments of every order.
\end{assumption}

\begin{assumption}
\label{ass:learning-rate}
The learning rate is given by $\smash{\gamma_t}=\smash{c(t_0+t)^{-\eta}}$, where $\smash{c,t_0>0}$ and $\smash{1/2}<\smash{\eta}\le1$.
\end{assumption}

\Cref{ass:initial} is a fairly standard assumption, appearing in previous analyses of online estimators for interacting particle systems \citep{sharrock2023online,sharrock2026efficient}.
The condition on the initial sensitivities is satisfied, for example, by taking $\smash{Z_0^{a,j}=0}$.
Under this assumption, we later establish uniform-in-time moment bounds on the states and sensitivities, even when the parameter varies over time; see \Cref{prop:adaptive-moments}.
This significantly strengthens the analysis of \cite{sharrock2026recursive}, where such bounds are imposed directly.

\Cref{ass:learning-rate} ensures that $\smash{\int_0^\infty\gamma_t\,\dd t}=\smash{\infty}$ and $\smash{\int_0^\infty\gamma_t^2\,\dd t}<\smash{\infty}$, and is a standard assumption used to analyse continuous-time stochastic gradient descent \citep{sirignano2017stochastic,sharrock2023online,sharrock2026recursive}.
While more general choices are possible, we restrict ourselves to this family to obtain explicit rates in \eqref{eq:adaptive-stationarity-bound}.
Our central limit theorem additionally requires $\smash{\eta<1}$, as is typical for averaged estimates \citep{ruppert1988efficient,polyak1992acceleration}.

\subsection{The estimator as a stochastic approximation}
\label{sec:adaptive-notation}
To analyse the estimator, we collect the states of all physical particles, the states of both virtual systems, and the sensitivities of the first virtual system into a single vector $\smash{\mathsf Z_t\in\R^{d_{\mathrm{aug}}}}$.
Letting $\smash{\mathsf B_t}$ collect all of the driving Brownian motions, we then have
\begin{equation}
\dd\mathsf Z_t=F_{\theta_t}(\mathsf Z_t)\,\dd t+\Sigma\,\dd\mathsf B_t,
\label{eq:adaptive-fast-system}
\end{equation}
where $\smash{F_\theta}$ collects the drifts of the physical system at $\smash{\theta_*}$ and of the virtual systems and sensitivities at $\smash{\theta}$, and $\smash{\Sigma}$ is a constant matrix whose rows corresponding to the sensitivities are zero.
For a fixed parameter $\smash{\theta}$, write $\smash{\mathsf Z_t^{\theta,z}}$ for the solution started from $z$.
By \Cref{prop:primitive-augmented-ergodicity}, this process has a unique invariant law $\smash{\Pi_\theta}$ and converges exponentially to it.
To be specific, this law is the marginal of
$\smash{\rho_{\boldsymbol N,\theta_*}
\otimes \rho_{\boldsymbol M,\theta}^{\mathrm{aug}}
\otimes \rho_{\boldsymbol M,\theta}}$
obtained by omitting the second sensitivities of the first virtual system.

We can now express the dynamics of the score $\smash{S_t}$ in terms of the joint state $\smash{\mathsf Z_t}$.
Substituting the dynamics of the observed particles in \eqref{eq:model} into the definition of $\smash{S_t}$ yields
\begin{equation}
\dd S_t=-\mathsf H_{\theta_t}(\mathsf Z_t)\,\dd t+\mathsf D_{\theta_t}(\mathsf Z_t)\,\dd\mathsf B_t,
\label{eq:adaptive-score-sde}
\end{equation}
where the block of columns of $\smash{\mathsf D_\theta(z)}$ corresponding to each observed Brownian motion $\smash{B^{a,i}}$ is $\smash{w_{a,i}\widehat G_{a,\theta}^{(1)}(x^{a,i})^{\top}A_a^{-1}\sigma_a}$, with all other columns zero, and
\begin{equation}
\mathsf H_\theta(z)
=\sum_{a,i}w_{a,i}\widehat G_{a,\theta}^{(1)}(x^{a,i})^{\top}A_a^{-1}
\bigl[\widehat b_{a,\theta}^{(2)}(x^{a,i})-b_a(\theta_*,x^{a,i},\boldsymbol\mu^{\boldsymbol N})\bigr].
\label{eq:adaptive-score-drift}
\end{equation}
Here $\smash{\widehat b_{a,\theta}^{(2)}}$ and $\smash[t]{\widehat G_{a,\theta}^{(1)}}$ denote \eqref{eq:virtual-drift} and \eqref{eq:virtual-drift-sensitivity} evaluated at $\smash{\theta}$ and $z$, while $\smash[b]{x^{a,i}}$ and $\smash{\boldsymbol\mu^{\boldsymbol N}}$ denote the observed positions and physical empirical laws in $z$.
In terms of these coefficients, the online estimator \eqref{eq:main-algorithm} can be written as
\begin{equation}
\dd\theta_t=-\gamma_t\mathsf H_{\theta_t}(\mathsf Z_t)\,\dd t
+\gamma_t\mathsf D_{\theta_t}(\mathsf Z_t)\,\dd\mathsf B_t-\dd K_t,
\label{eq:adaptive-reflected-estimator}
\end{equation}
where $\smash{\theta_t\in\Theta}$ for all $\smash{t\ge0}$ and $K$ is a continuous, adapted process with $\smash{K_0=0}$ and finite variation on bounded intervals.
Moreover, writing $\smash{|K|_t}$ for its total variation on $\smash{[0,t]}$, we require that $\smash{\dd K_t}=\smash{n_t\,\dd|K|_t}$, where
\begin{equation}
\label{eq:normal-cone}
n_t\in N_\Theta(\theta_t):=\{v\in\R^p:\langle v,q-\theta_t\rangle\le0\text{ for every }q\in\Theta\},
\qquad |n_t|=1,
\end{equation}
for $\smash{\dd|K|}$-almost every $t$.
Since $\smash{N_\Theta(\theta)}=\smash{\{0\}}$ in the interior of $\smash{\Theta}$, the reflection acts only on its boundary.
This formulation allows boxes and other parameter sets without a smooth boundary.

\subsection{Convergence}
In order to study the long-time behaviour of the estimator, we now introduce the stationary mean of $\smash{\mathsf H_\theta}$.
By \Cref{prop:surrogate}, this satisfies
\[
h(\theta):=\Pi_\theta\mathsf H_\theta=\int\mathsf H_\theta(z)\,\Pi_\theta(\dd z)
=\nabla\cJ_{\boldsymbol N,\boldsymbol M}(\theta).
\]
Since the estimate is constrained to $\smash{\Theta}$, we cannot in general expect it to converge to a zero of $\smash{h}$.
Instead, we seek convergence to the set of \emph{constrained stationary points}.
These are the points in $\smash{\Theta}$ at which no feasible direction decreases $\smash{\cJ_{\boldsymbol N,\boldsymbol M}}$ to first order, viz.
\begin{equation}
\mathcal S_\Theta=\{\vartheta\in\Theta:\langle h(\vartheta),q-\vartheta\rangle\ge0\text{ for every }q\in\Theta\}
=\{\vartheta\in\Theta:-h(\vartheta)\in N_\Theta(\vartheta)\}.
\label{eq:adaptive-stationary-set}
\end{equation}
In the interior of $\smash{\Theta}$, this reduces to the standard condition $\smash{h(\vartheta)=0}$.
To quantify how far a point is from being stationary, we define the \emph{projected gradient mapping}
\begin{equation}
\mathcal G_\lambda(\theta)=\lambda^{-1}\bigl[\theta-\operatorname{proj}_\Theta\{\theta-\lambda h(\theta)\}\bigr],
\label{eq:adaptive-projected-gradient}
\end{equation}
where $\smash{\lambda>0}$, $\smash{\lambda\sup_\Theta\|Dh\|}<1$, and $\smash{\operatorname{proj}_\Theta}$ denotes Euclidean projection onto $\smash{\Theta}$.
By construction, $\smash{\mathcal G_\lambda(\theta)=0}$ if and only if $\smash{\theta\in\mathcal S_\Theta}$.
The following result establishes convergence to the constrained stationary set $\smash{\mathcal S_\Theta}$, and provides a quantitative bound on the approach to stationarity.

\begin{theorem}
\label{thm:adaptive-nonconvex}
Suppose \Cref{ass:regularity,ass:contraction,ass:smooth} hold with $\smash{k=4}$, and \Cref{ass:initial,ass:learning-rate} hold.
Then \eqref{eq:adaptive-fast-system} and \eqref{eq:adaptive-reflected-estimator} have a unique global solution.
Almost surely, $\smash{\cJ_{\boldsymbol N,\boldsymbol M}(\theta_t)}$ converges, $\smash{\operatorname{dist}(\theta_t,\mathcal S_\Theta)}\to0$, and the set of limit points of $\smash{\theta_t}$ is connected.
In particular, if $\smash{\mathcal S_\Theta}$ consists of isolated points, then $\smash{\theta_t}$ converges almost surely to a random point of $\smash{\mathcal S_\Theta}$.
Moreover, if $\smash{h}$ vanishes on $\smash{\mathcal S_\Theta}$, as is the case when $\smash{\mathcal S_\Theta\subset\operatorname{int}\Theta}$, then $\smash{|h(\theta_t)|\to0}$ almost surely.
Finally, for each $\smash{\lambda}$ as in \eqref{eq:adaptive-projected-gradient}, there exists $\smash{C<\infty}$ such that, for all $\smash{T>0}$,
\begin{equation}
\frac{\int_0^T\gamma_t\E|\mathcal G_\lambda(\theta_t)|^2\,\dd t}{\int_0^T\gamma_t\,\dd t}
\le\frac{C}{\int_0^T\gamma_t\,\dd t}.
\label{eq:adaptive-stationarity-bound}
\end{equation}
\end{theorem}
This result is a continuous-time analogue of classical convergence results for projected stochastic approximation with state-dependent noise \citep[e.g.,][]{kushner2003stochastic}.
It also quantifies the approach to stationarity: 
the learning-rate-weighted average of $\smash{\E|\mathcal G_\lambda(\theta_t)|^2}$ decays at a rate of $\smash{O(T^{\eta-1})}$ if $\smash{\eta<1}$, and $\smash{O(1/\log T)}$ if $\smash{\eta=1}$, with a constant that may depend on the population sizes.

The previous result concerned convergence to stationary points of the finite-population objective.
Nonetheless, combining \Cref{thm:adaptive-nonconvex} and \Cref{cor:second-gradient-hessian}, we obtain the following convergence guarantee for the mean-field objective.
\begin{corollary}
\label{cor:adaptive-meanfield-stationarity}
Suppose the assumptions of \Cref{thm:adaptive-nonconvex} hold and $\smash{|h(\theta_t)|\to0}$ almost surely, as is the case when $\smash{\mathcal S_\Theta\subset\operatorname{int}\Theta}$.
Then, almost surely, with $\smash{C_1}$ as in \Cref{cor:second-gradient-hessian}, 
\begin{equation}
\limsup_{t\to\infty}|\nabla\cJ(\theta_t)|
\le C_1\sum_{b\in\mathcal B}(N_b^{-1}+M_b^{-1}).
\label{eq:adaptive-meanfield-stationarity}
\end{equation}
\end{corollary}
Thus, when $\smash{|h(\theta_t)|\to0}$ almost surely, the gradient of the mean-field objective along the estimates vanishes in the limit of long time followed by large populations of all source species.

\subsection{Asymptotic normality}
\label{sec:adaptive-clt}
To describe the fluctuations of the estimator, we require it to converge almost surely to a deterministic point $\smash{\theta_\circ\in\operatorname{int}\Theta}$ at which the Hessian of $\smash{\cJ_{\boldsymbol N,\boldsymbol M}}$ is positive definite.
A sufficient condition is that $\smash{\cJ_{\boldsymbol N,\boldsymbol M}}$ is strongly convex on $\smash{\Theta}$ with an interior minimiser; that is, for some $\smash{m>0}$,
\begin{equation}
\langle \theta-\vartheta,h(\theta)-h(\vartheta)\rangle
\ge m|\theta-\vartheta|^2
\quad(\theta,\vartheta\in\Theta),
\qquad h(\theta_\circ)=0,
\quad\theta_\circ\in\operatorname{int}\Theta.
\label{eq:adaptive-identification}
\end{equation}
By \Cref{cor:curvature-transfer}, this holds whenever $\smash{\theta_*\in\operatorname{int}\Theta}$, the mean-field objective is strongly convex on $\smash{\Theta}$, and the population sizes are sufficiently large.
We later verify it directly for several examples in \Cref{sec:examples}.
More generally, by \Cref{thm:adaptive-nonconvex}, $\smash{\mathcal S_\Theta=\{\theta_\circ\}}$ suffices for almost sure convergence to $\smash{\theta_\circ}$.

The asymptotic covariance of the estimator depends not only on the Brownian noise driving the observed particles, but also on the temporally correlated fluctuations of the physical and virtual particle systems.
To account for these fluctuations, we use a Poisson equation to express the accumulated deviations of the score drift from its stationary mean as a martingale, plus a remainder term. 
To this end, let $\smash{\mathscr L_\theta}$ denote the generator of \eqref{eq:adaptive-fast-system} at a fixed parameter $\smash{\theta}$.
The function
\begin{equation}
u_\theta(z)=-\int_0^\infty\bigl(\E\bigl[\mathsf H_\theta(\mathsf Z_t^{\theta,z})\bigr]-h(\theta)\bigr)\,\dd t
\label{eq:adaptive-poisson}
\end{equation}
solves the \emph{Poisson equation} $\smash{\mathscr L_\theta u_\theta}=\smash{\mathsf H_\theta-h(\theta)}$, and has polynomially growing derivatives of the required orders; see \Cref{lem:adaptive-poisson-regularity}.
Applying It\^o's formula to $\smash{u_\theta(\mathsf Z_t)}$, we can now write the score at a fixed parameter as
\begin{equation}
S_t
=\underbrace{-t\,h(\theta)}_{\text{deterministic drift}}
+\underbrace{\int_0^tV_\theta(\mathsf Z_s)\,\dd\mathsf B_s}_{\text{martingale}}
-\underbrace{\bigl[u_\theta(\mathsf Z_t)-u_\theta(\mathsf Z_0)\bigr]}_{\text{remainder}},
\label{eq:adaptive-effective-noise}
\end{equation}
where $\smash{V_\theta(z)}=\smash{\mathsf D_\theta(z)+D_zu_\theta(z)\Sigma}$.
Thus, up to a remainder whose moments remain bounded in time, the score is the sum of a deterministic drift and a martingale.
Its long-run covariance per unit time at $\smash{\theta_\circ}$ is therefore
\[
\Gamma_\circ=\int V_{\theta_\circ}(z)V_{\theta_\circ}(z)^\top\,\Pi_{\theta_\circ}(\dd z).
\]
The following result establishes asymptotic normality of the time-averaged estimator and characterises its asymptotic covariance in terms of $\smash{\Gamma_\circ}$ and the Hessian of the finite-population objective.

\begin{theorem}
\label{thm:primitive-adaptive-clt}
Suppose \Cref{ass:regularity,ass:contraction,ass:smooth} hold with $\smash{k=4}$, and \Cref{ass:initial,ass:learning-rate} hold with $\smash{1/2}<\smash{\eta}<1$.
Suppose also that
\begin{equation}
\theta_t\longrightarrow\theta_\circ\qquad\text{almost surely},
\label{eq:adaptive-consistency}
\end{equation}
for a deterministic $\smash{\theta_\circ\in\operatorname{int}\Theta}$ at which the Hessian $\smash{A_\circ}=\smash{Dh(\theta_\circ)}$ of $\smash{\cJ_{\boldsymbol N,\boldsymbol M}}$ is positive definite.
Then the reflection ceases after an almost surely finite time, and the time average $\smash{\bar\theta_T}=\smash{T^{-1}\int_0^T\theta_t\,\dd t}$ satisfies
\begin{equation}
\sqrt T(\bar\theta_T-\theta_\circ)\Longrightarrow\mathcal N\bigl(0,A_\circ^{-1}\Gamma_\circ A_\circ^{-1}\bigr).
\label{eq:adaptive-clt}
\end{equation}
For deterministic $\smash{0\le s_T<T}$ with $\smash{s_T/T}\to a\in\smash{(0,1)}$, the same limit holds for the tail average $\smash{\bar\theta_{s_T,T}}=\smash{(T-s_T)^{-1}\int_{s_T}^T\theta_t\,\dd t}$, with normalisation $\smash{\sqrt{T-s_T}}$.
In particular, under \eqref{eq:adaptive-identification}, both \eqref{eq:adaptive-consistency} and \eqref{eq:adaptive-clt} hold.
\end{theorem}

The asymptotic covariance takes a familiar form, combining the Hessian of the finite-population objective with the long-run covariance of the score.
As in \cite{polyak1992acceleration}, for a given limit $\smash{\theta_\circ}$, it does not depend on the learning rate.

In practice, the parameters may have very different scales, in which case it can be useful to precondition the update by a fixed symmetric positive-definite matrix.
With a modification of the reflection, this leaves \Cref{thm:adaptive-nonconvex,thm:primitive-adaptive-clt} unchanged; see \Cref{app:adaptive-preconditioning}.

\subsection{Uncertainty estimation}
\label{sec:covariance-estimation}
To use \Cref{thm:primitive-adaptive-clt} for inference, we require estimates of $\smash{\Gamma_\circ}$ and $\smash{A_\circ}$.
We now show how these can be constructed from the same observed and simulated quantities as the parameter update, without access to the unobserved physical particles or a numerical solution of the Poisson equation.

We first estimate the long-run covariance of the score.
After running the estimator up to time $T$, fix the parameter at $\smash{\vartheta\in\Theta}$, such as the averaged estimate $\smash{\bar\theta_T}$, and continue to observe the physical system and simulate both virtual systems for a further \emph{calibration period}.
Divide this period into $Q$ blocks of length $\smash{\tau>0}$, giving a total length of $\smash{L=Q\tau}$.
Measuring time from the start of calibration, write $\smash{S_t}$ for the score accumulated at the fixed parameter $\smash{\vartheta}$, with $\smash{S_0=0}$.
Let $\smash{\Delta S_k}=\smash{S_{k\tau}-S_{(k-1)\tau}}$ denote the score increment over the $\smash{k}$th block, and $\smash{\overline{\Delta S}}=\smash{Q^{-1}\sum_{k=1}^Q\Delta S_k}$ the average increment.
We can then estimate the long-run covariance of the score using the empirically centred block increments:
\begin{equation}
\widehat\Gamma_{Q,\tau}
=\frac1{Q\tau}\sum_{k=1}^Q
(\Delta S_k-\overline{\Delta S})(\Delta S_k-\overline{\Delta S})^\top.
\label{eq:calibration-batch-covariance}
\end{equation}
This is a continuous-time analogue of the estimators of \cite{flegal2010batch,vats2019multivariate}.
As in those studies, we require both the block length $\smash{\tau}$ and the number of blocks $Q$ to grow, the former to capture the temporal dependence of the score and the latter to reduce sampling variability.

We next estimate the Hessian of $\smash{\cJ_{\boldsymbol N,\boldsymbol M}}$ using the same calibration period.
To do so, we use the expression in \eqref{eq:objective-derivative-products}, replacing the predicted drift and its derivatives by their virtual approximations, and the unknown physical drift times $\smash{\dd t}$ by the observed increments.
The resulting estimator $\smash{\widehat A_L}$ is symmetric by construction and requires second sensitivities in the first virtual system and first sensitivities in the second; see \eqref{eq:calibration-hessian} in \Cref{app:calibration-construction} for the explicit construction.

Finally, to combine these two estimates, let $\smash{\widehat A_L^+}$ and $\smash[t]{\widehat\Gamma_{Q,\tau}^+}$ be obtained by flooring the eigenvalues of $\smash{\widehat A_L}$ and $\smash{\widehat\Gamma_{Q,\tau}}$ at $\smash{\varepsilon_L>0}$, where $\smash{\varepsilon_L\to0}$ as $\smash{L\to\infty}$.
Our estimator of the asymptotic covariance is then
\[
\widehat\Sigma_T=(\widehat A_L^+)^{-1}\widehat\Gamma_{Q,\tau}^+(\widehat A_L^+)^{-1}.
\]
The following result establishes consistency of the calibration estimators and asymptotic validity of the resulting confidence regions.

\begin{theorem}
\label{thm:feasible-covariance}
Suppose the assumptions of \Cref{thm:primitive-adaptive-clt} hold.
Let the calibration parameter $\smash{\vartheta_T\in\Theta}$ and the initial calibration state be $\smash{\mathcal F_T}$-measurable, with $\smash{\vartheta_T\to\theta_\circ}$ in probability.
Suppose that the initial states and sensitivities have moments of every order bounded uniformly in $T$, and that the second sensitivities are initialised as symmetric bilinear maps.
If $Q=\smash{Q(T)}\to\smash{\infty}$ and $\smash{\tau}=\smash{\tau(T)}\to\smash{\infty}$, then
\[
\widehat\Gamma_{Q,\tau}\longrightarrow\Gamma_\circ,
\qquad
\widehat A_L\longrightarrow A_\circ
\qquad\text{in probability}.
\]
Moreover, $\smash{\widehat\Sigma_T}\to \smash{A_\circ^{-1}\Gamma_\circ A_\circ^{-1}}$ in probability even if $\smash{\Gamma_\circ}$ is singular.
If, in addition, $\smash{\Gamma_\circ}$ is positive definite, then
\begin{equation}
T(\bar\theta_T-\theta_\circ)^\top\widehat\Sigma_T^{-1}(\bar\theta_T-\theta_\circ)
\Longrightarrow\chi_p^2,
\label{eq:calibration-wald}
\end{equation}
where $\smash{\widehat\Sigma_T}$ is the covariance estimate computed over the calibration period and $\smash{\chi_p^2}$ denotes the chi-squared distribution with $p$ degrees of freedom.
For the tail average in \Cref{thm:primitive-adaptive-clt}, replace $\smash{\bar\theta_T}$ by $\smash{\bar\theta_{s_T,T}}$ and the prefactor $T$ by $\smash{T-s_T}$ in \eqref{eq:calibration-wald}.
\end{theorem}

Comparing the statistic in \eqref{eq:calibration-wald} with a $\smash{\chi_p^2}$ quantile thus gives an asymptotic confidence region for the finite-population target $\smash{\theta_\circ}$.
We note that this region does not account for the displacement $\smash{\theta_\circ-\theta_*}$; however, under the assumptions of \Cref{cor:curvature-transfer}, this is at most of order $\smash{\sum_{b\in\mathcal B}(N_b^{-1}+M_b^{-1})}$.
Finally, under the conditions of \Cref{prop:calibration-rates}, consistency of the calibration estimators only requires that $\smash{Q(T),\tau(T)}\to\smash{\infty}$.
We may therefore choose $\smash{L(T)}=\smash{Q(T)\tau(T)}=\smash{o(T)}$, so that the additional cost of uncertainty estimation is asymptotically negligible.

%% file: 05_identifiability.tex
\section{Identifiability}
\label{sec:examples}
We now turn to the question of \emph{identifiability}.
We say that $\smash{\theta_*}$ is \emph{identifiable} through $\smash{\cJ}$ on a set of parameters if it is the only zero of $\smash{\cJ}$ there, and \emph{locally identifiable} if this holds on some neighbourhood of $\smash{\theta_*}$.
For nonparametric interaction kernels, identifiability from trajectories of finite systems and from solutions of the mean-field equation is characterised by \cite{li2021identifiability,lang2023identifiability}.
In our case the interactions are parametric, but only some of the species are observed.
We are therefore particularly interested in which parameters affect the observed species, and how strongly.

\subsection{Identifiability from the observed species}
\label{subsec:identification}
\label{subsec:one-species-general}
Our first result formalises the fact that the objective $\smash{\cJ}$ identifies $\smash{\theta_*}$ only through the stationary drifts of the observed species.
\begin{proposition}
\label{prop:zeros}
Suppose \Cref{ass:regularity,ass:contraction} hold, and let $\smash{\theta\in\Theta^\delta}$.
Then $\smash{\cJ(\theta)=0}$ if and only if, for every $\smash{a\in\cO}$, $\smash{\bar b_{a,\theta}=\bar b_{a,\theta_*}}$ holds $\smash{\rho_{a,\theta_*}}$-almost everywhere.
In that case, $\smash{\rho_{a,\theta}=\rho_{a,\theta_*}}$ for every $\smash{a\in\cO}$.
\end{proposition}
To study local identifiability, we consider the Hessian of $\smash{\cJ}$ at $\smash{\theta_*}$, which we refer to as the \emph{information matrix} of the observed species.
Since the drift residual vanishes at $\smash{\theta_*}$, this is given by
\begin{equation}
\mathcal I_{\cO}
=D_\theta^2\cJ(\theta_*)
=\sum_{a\in\cO}w_a\int G_{a,\theta_*}(x)^\top A_a^{-1}G_{a,\theta_*}(x)\,\rho_{a,\theta_*}(\dd x).
\label{eq:one-species-information}
\end{equation}
For a direction $\smash{v\in\R^p}$, the quadratic form $\smash{v^\top\mathcal I_{\cO}v}$ measures the weighted mean squared first-order change in the observed stationary drifts.
Thus, $\smash{\mathcal I_{\cO}}$ is singular if and only if there exists a nonzero direction $v$ such that $\smash{G_{a,\theta_*}(x)v}=0$ for every $\smash{a\in\cO}$ and $\smash{\rho_{a,\theta_*}}$-almost every $x$.
In view of the likelihood interpretation of $\smash{\cJ}$ in \Cref{sec:objective}, $\smash{\mathcal I_{\cO}}$ is the information matrix of the weighted mean-field log-likelihood contrast, and coincides with the ordinary joint Fisher information per unit time when every observed path has unit weight.
The following result relates positive definiteness of the information matrix to local identifiability and the convergence guarantees established above.
\begin{proposition}
\label{prop:one-species-local-identification}
Suppose \Cref{ass:regularity,ass:contraction} hold with $\smash{\Theta}$ replaced by a compact neighbourhood $\smash{\mathcal N}$ of $\smash{\theta_*}$, and that $\smash{\mathcal I_{\cO}}$ is positive definite.
Then there exists a convex neighbourhood $\smash{\mathcal N_0\subset\mathcal N}$ of $\smash{\theta_*}$ on which $\smash{\cJ}$ is strongly convex, so that $\smash{\theta_*}$ is locally identifiable.
Moreover, for every compact convex $\smash{\Theta\subset\mathcal N_0}$ with $\smash{\theta_*\in\operatorname{int}\Theta}$, the conclusions of \Cref{cor:curvature-transfer} hold for sufficiently large physical and virtual populations.
For such $\smash{\Theta}$ and population sizes, \Cref{thm:primitive-adaptive-clt} applies under its remaining assumptions.
\end{proposition}
It is worth noting that positive definiteness of $\smash{\mathcal I_{\cO}}$ is sufficient but not necessary for local identifiability.
In particular, $\smash{\theta_*}$ may be an isolated minimiser of $\smash{\cJ}$ even when its Hessian is singular.

\subsection{How information reaches the observed species}
\label{subsec:observation-content}
We now ask which parameters can change the stationary drifts of the observed species.
We say that a coordinate $\smash{\theta_\ell}$ \emph{acts on} species $c$ if $\smash{D_{\theta_\ell}f_c}$ or $\smash{D_{\theta_\ell}K_{cb}}$, for some $\smash{b}$, does not vanish identically.
Similarly, we say that species $\smash{b}$ \emph{influences} species $a$, written $\smash{b\to a}$, if $\smash{D_yK_{ab}}$ does not vanish identically.
In both definitions, we consider $\smash{\theta}\in\smash{\Theta^\delta\cup\{\theta_*\}}$.

\begin{figure}[t]
\centering
\begin{tikzpicture}[
  >={Stealth[length=2.2mm]},
  sp/.style={circle,draw=figink,line width=0.6pt,minimum size=7.5mm,inner sep=0pt,font=\small},
  obs/.style={sp,fill=figblue!22},
  par/.style={rectangle,rounded corners=1pt,draw=figgrey,line width=0.5pt,fill=white,font=\small,inner sep=2.5pt,minimum height=5.5mm},
  edge/.style={->,line width=0.6pt,draw=figink},
  acts/.style={line width=0.6pt,draw=figgrey,dash pattern=on 1.5pt off 1.5pt},
  dist/.style={font=\footnotesize,text=figgrey},
]
\node[sp]  (s4) at (0,0)   {$4$};
\node[sp]  (s3) at (1.7,0) {$3$};
\node[obs] (s1) at (3.9,0) {$1$};
\node[obs] (s2) at (5.6,0) {$2$};
\node[sp]  (s5) at (7.3,0) {$5$};
\node[sp]  (s6) at (9.0,0) {$6$};
\node[circle,draw=figink,dashed,line width=0.5pt,minimum size=10.2mm] (ring) at (s1) {};
\draw[edge] (s4) to[bend left=22] (s3);
\draw[edge] (s3) to[bend left=22] (s4);
\draw[edge] (s3) -- (ring);
\draw[edge] (s1) to[bend left=22] (s2);
\draw[edge] (s2) to[bend left=22] (s1);
\draw[edge] (s2) -- (s5);
\draw[edge] (s5) -- (s6);
\node[dist] at (0,-1.0)   {$2$};
\node[dist] at (1.7,-1.0) {$1$};
\node[dist] at (3.9,-1.0) {$0$};
\node[dist] at (5.6,-1.0) {$0$};
\node[dist] at (7.3,-1.0) {$\infty$};
\node[dist] at (9.0,-1.0) {$\infty$};
\node[dist,anchor=east,overlay] at (-0.55,-1.0) {distance to $\cO$};
\node[draw=figink,dashed,rounded corners=3mm,line width=0.5pt,fit=(s4)(s3),inner xsep=2.5mm,inner ysep=2.6mm,
      label={[font=\small]above:$\mathcal R$}] {};
\node[draw=figblue,rounded corners=3mm,line width=0.6pt,fit=(ring)(s2),inner xsep=1.6mm,inner ysep=1.2mm,
      label={[font=\small,text=figblue]above:$\cO$}] {};
\node[font=\small] (dR) at (2.8,-0.62) {$\partial\mathcal R$};
\draw[line width=0.4pt,draw=figink] (dR.east) -- (ring.south west);
\node[par] (p1) at (0,1.75)    {$\theta_1$};
\node[par] (p2) at (2.8,1.75)  {$\theta_2$};
\node[par] (p3) at (9.0,1.75)  {$\theta_3$};
\draw[acts] (p1) -- (s4);
\draw[acts] (p2) -- (s3);
\draw[acts] (p2) -- (ring);
\draw[acts] (p3) -- (s6);
\end{tikzpicture}
\caption{An influence graph with six species, of which species $1$ and $2$ are observed.
The numbers below the species indicate their distances to the observed species, and dotted lines indicate where parameters act.
The parameter $\smash{\theta_3}$ cannot be identified, since it acts only on species $6$, from which no directed path leads to an observed species; see \Cref{prop:observation-content}.
The effects of $\smash{\theta_1}$ and $\smash{\theta_2}$ reach the observed species only through species $1$, creating a potential bottleneck for their identification; see \Cref{thm:bottleneck}.
The first-order effect of $\smash{\theta_1}$ on the observed drifts is limited by its distance from the observed species; see \Cref{thm:information-decay}.
}
\label{fig:influence-graph}
\end{figure}
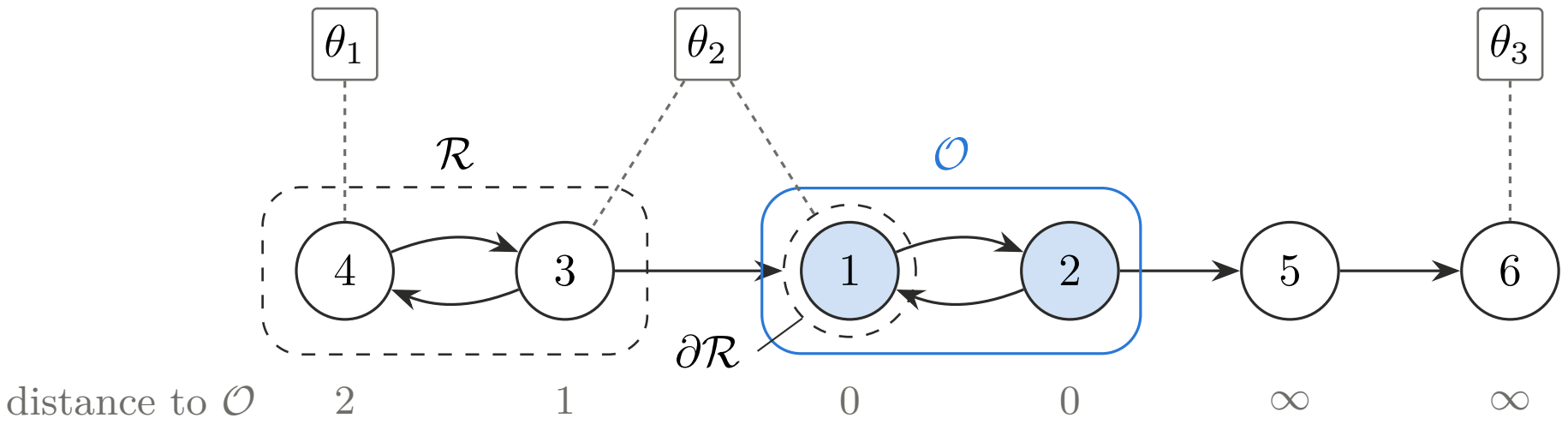

This influence relation defines a directed graph $\smash{\mathcal G}$ on the species $\smash{1,\ldots,S}$, in which the vertices with outgoing edges are the source species of \Cref{thm:primitive-state-tangent-poc}.
The effect of a parameter starts at the species on which it acts, and can then pass along directed paths in $\smash{\mathcal G}$.
We write $\smash{\dist_{\mathcal G}(c,a)}$ for the \emph{directed distance} from $c$ to $a$, namely the number of edges in a shortest directed path from $c$ to $a$, with $\smash{\dist_{\mathcal G}(a,a)}=0$ and $\smash{\dist_{\mathcal G}(c,a)}=\smash{\infty}$ if there is no such path.
An example is shown in \Cref{fig:influence-graph}.

We now show that parameters whose effects cannot reach the observed species along $\smash{\mathcal G}$ cannot be identified through either objective, regardless of the population sizes.

\begin{proposition}
\label{prop:observation-content}
Suppose \Cref{ass:regularity,ass:contraction} hold, that $\smash{\Theta}$ is convex, and that a coordinate $\smash{\theta_\ell}$ acts only on species with no directed path to $\smash{\cO}$ in $\smash{\mathcal G}$.
Then, on $\smash{\Theta^\delta}$, for every $\smash{a\in\cO}$ and all virtual population sizes $\smash{\boldsymbol M}$, $\smash{\bar b_{a,\theta}}$ and $\smash{\bar b_{a,\theta}^{\boldsymbol M}}$ do not depend on $\smash{\theta_\ell}$.
Hence neither $\smash{\cJ}$ nor $\smash{\cJ_{\boldsymbol N,\boldsymbol M}}$ depends on $\smash{\theta_\ell}$.
\end{proposition}

To describe how the remaining parameters affect the observed stationary drifts, we split the derivative of the stationary drift in \eqref{eq:stationary-drift-derivative}, evaluated at $\smash{\theta_*}$ in a direction $\smash{v\in\R^p}$, into \emph{direct} and \emph{indirect} parts:
\begin{align}
G_{a,\theta_*}(x)v
&=g_a(x;v)+\sum_{b=1}^S\E\bigl[D_yK_{ab}(\theta_*,x,\bar X^b)\,\bar Z^bv\bigr],
\label{eq:direct-indirect} \\
g_a(x;v)
&=D_\theta f_a(\theta_*,x)v+\sum_{b=1}^S\E\bigl[D_\theta K_{ab}(\theta_*,x,\bar X^b)v\bigr],
\label{eq:direct-part}
\end{align}
where $\smash{\bar X^b}$ is a stationary mean-field particle of species $\smash{b}$ at $\smash{\theta_*}$, and $\smash{\bar Z^b}$ is its sensitivity.
The direct part $\smash{g_a}$ describes the change in the drift when the stationary laws are held fixed, while the indirect part accounts for their response.
Let $\smash{T_{ab}}$ be the linear operator defined by
\[
(T_{ab}\eta)(x)=\int D_yK_{ab}(\theta_*,x,y)\,\eta(y)\,\rho_{b,\theta_*}(\dd y),
\qquad
\eta\in L^2(\rho_{b,\theta_*};\R^{d_b}).
\]
Then, conditioning on $\smash{\bar X^b}$, we see that the contribution from species $\smash{b}$ to the indirect part of \eqref{eq:direct-indirect} lies in the range of $\smash{T_{ab}}$.
We denote this range by $\smash{\mathcal W_{ab}}$, and refer to it as the \emph{channel} from species $\smash{b}$ to species $a$.
The channels limit how much information can pass from the unobserved species to the observed ones.
To elucidate this, consider a set $\smash{\mathcal R}$ of unobserved species such that every edge leaving $\smash{\mathcal R}$ ends at an observed species, and let $\smash{\partial\mathcal R\subseteq\cO}$ denote the set of species at which these edges end.
Further, let $\smash{\mathcal P_{\mathcal R}}$ be the set of indices $\smash{\ell}$ such that $\smash{\theta_\ell}$ acts only on species in $\smash{\mathcal R\cup\partial\mathcal R}$.
For $\smash{a\in\partial\mathcal R}$, define
\[
\mathcal V_a=\operatorname{span}\{g_a(\cdot\,;e_\ell):\ell\in\mathcal P_{\mathcal R}\}
+\sum_{b\in\mathcal R}\mathcal W_{ab}.
\]
The following result shows how the dimensions of these spaces restrict the rank of the information matrix.

\begin{theorem}
\label{thm:bottleneck}
Suppose \Cref{ass:regularity,ass:contraction} hold, let $\smash{\mathcal R}$, $\smash{\partial\mathcal R}$, $\smash{\mathcal P_{\mathcal R}}$, and $\smash{\mathcal V_a}$ be as above, and suppose that $\smash{\mathcal V_a}$ is finite-dimensional for every $\smash{a\in\partial\mathcal R}$.
Then
\begin{equation}
\dim\ker\mathcal I_{\cO}\ge|\mathcal P_{\mathcal R}|-\sum_{a\in\partial\mathcal R}\dim\mathcal V_a.
\label{eq:bottleneck}
\end{equation}
Thus, in particular, the information matrix $\smash{\mathcal I_{\cO}}$ is singular if the right-hand side is positive.
\end{theorem}

Even when $\smash{\mathcal I_{\cO}}$ is nonsingular, parameters acting far from the observed species may be \emph{weakly identified}, in the sense that $\smash{\cJ}$ has small curvature in their direction.
To quantify this, let
\[
\beta_a=\alpha_a-\sum_bL^x_{ab},
\qquad
q=\max_a\sum_b\frac{L^y_{ab}h_b}{\beta_ah_a},
\]
where $\smash{\boldsymbol h}=\smash{(h_1,\dots,h_S)^{\top}}$ is defined in \Cref{ass:contraction}, and $\smash{L^y_{ab}=0}$ whenever $\smash{b}$ does not influence $a$.
Due to \Cref{ass:contraction}, we have $\smash{\beta_a>0}$ and $q\le\smash{1-\kappa/\max_a\beta_a}<1$.
To quantify how the effect of a parameter depends on its distance from the observed species, for $\smash{v\in\R^p}$, define
\[
d_{\cO}(v)=\min\{\dist_{\mathcal G}(c,a):a\in\cO,\ \|g_c(\cdot\,;v)\|_{L^2(\rho_{c,\theta_*})}>0\}.
\]
This is the minimum directed distance from a species whose drift changes directly to first order in direction $v$ to an observed species.
We set $\smash{\min\varnothing=\infty}$, with the conventions $\smash{q^\infty=0}$ and $\smash{0^0=1}$.
The following result gives an upper bound on the curvature of $\smash{\cJ}$ in direction $v$ that decays geometrically with this distance.
\begin{theorem}
\label{thm:information-decay}
Suppose \Cref{ass:regularity,ass:contraction} hold, and let $q$ and $\smash{d_{\cO}}$ be as above.
Then, for every $\smash{v\in\R^p}$,
\begin{equation}
\!\!v^\top\mathcal I_{\cO}v\le C_{\boldsymbol h}\,q^{2d_{\cO}(v)}\Bigl(\sum_{c=1}^S\|g_c(\cdot\,;v)\|_{L^2(\rho_{c,\theta_*})}\Bigr)^2,~~ C_{\boldsymbol h}=\frac{\sum_{a\in\cO}w_a\|A_a^{-1}\|}{(1-q)^2}\Bigl(\frac{\max_a(\beta_ah_a)}{\min_a(\beta_ah_a)}\Bigr)^2\!.
\label{eq:information-decay}
\end{equation}
\end{theorem}

\subsection{Examples}
We now illustrate the preceding results in three classes of multi-species models.
\subsubsection{Linear models}
\label{subsec:linear-growth-examples}
In the simplest multi-species model, each particle is confined linearly, and is attracted to, or repelled by, the empirical means of the species to which it responds.
In particular, for species $a=\smash{1,\ldots,S}$ in $\smash{\R}$, let
\begin{equation}
\dd X_t^{a,i}=\Bigl[-\alpha_a\bigl(X_t^{a,i}-m_a\bigr)+\sum_{b=1}^S\theta_{ab}\Bigl(\frac1{N_b}\sum_{j=1}^{N_b}X_t^{b,j}-X_t^{a,i}\Bigr)\Bigr]\dd t+\sigma_a\,\dd B_t^{a,i},
\label{eq:linear-model}
\end{equation}
where the centres $\smash{m_a\in\R}$ and noise levels $\smash{\sigma_a>0}$ are known, and the unknown parameter $\smash{\theta}$ collects the confinement rates $\smash{\alpha_a}$ and couplings $\smash{\theta_{ab}}$.
We first verify the assumptions of our theoretical results.
Since $\smash{f_a(\theta,x)}=\smash{-\alpha_a(x-m_a)}$ and $\smash{K_{ab}(\theta,x,y)}=\smash{\theta_{ab}(y-x)}$, \Cref{ass:regularity,ass:smooth} hold for every $\smash{k}$ on any bounded parameter neighbourhood.
At a fixed parameter, the kernel bounds are given by $\smash{L^x_{ab}}=\smash{L^y_{ab}}=\smash{|\theta_{ab}|}$, and a sufficient contraction condition is, for some weights $\smash{h_a>0}$ and $\smash{\kappa>0}$,
\begin{equation}
\Bigl(\alpha_a-\sum_b|\theta_{ab}|\Bigr)h_a-\sum_b|\theta_{ab}|\,h_b\ge\kappa h_a,
\qquad a=1,\ldots,S.
\label{eq:linear-contraction}
\end{equation}
With equal weights, this reduces to $\smash{\alpha_a}\ge\smash{\kappa+2\sum_b|\theta_{ab}|}$.
At a given parameter, condition \eqref{eq:linear-contraction} implies \Cref{ass:contraction} on a sufficiently small neighbourhood, possibly with a smaller contraction rate.
To verify this assumption on an entire parameter neighbourhood $\smash{\mathcal U}$, it suffices to replace $\smash{\alpha_a}$ and $\smash{|\theta_{ab}|}$ in \eqref{eq:linear-contraction} by $\smash{\inf_{\theta\in\mathcal U}\alpha_a}$ and $\smash{\sup_{\theta\in\mathcal U}|\theta_{ab}|}$, respectively.

We now turn to the question of identifiability.
In this case, the stationary drifts are determined by two quantities per species: the total restoring rate $\smash{s_a(\theta)}=\smash{\alpha_a+\sum_b\theta_{ab}}$ and the stationary mean $\smash{\mu_a(\theta)}$.
Under \eqref{eq:linear-contraction}, the vector $\smash{\mu(\theta)}=\smash{(\mu_a(\theta))_{a=1}^S}$ is the unique solution of the linear system
\begin{equation}
\alpha_a\bigl(\mu_a-m_a\bigr)=\sum_b\theta_{ab}\bigl(\mu_b-\mu_a\bigr),
\qquad a=1,\ldots,S.
\label{eq:linear-means}
\end{equation}
The following result expresses the stationary drifts, the objective $\smash{\cJ}$, and the information matrix $\smash{\mathcal I_{\cO}}$ in terms of these quantities.

\begin{proposition}
\label{prop:linear-models}
Suppose that \eqref{eq:linear-contraction} holds uniformly on a bounded neighbourhood of $\smash{\Theta\cup\{\theta_*\}}$.
Then, for every parameter in this neighbourhood, every species $a$, and all virtual population sizes $\smash{\boldsymbol M}$,
\begin{equation}
\bar b_{a,\theta}^{\boldsymbol M}(x)=\bar b_{a,\theta}(x)=-s_a(\theta)\bigl(x-\mu_a(\theta)\bigr).
\label{eq:linear-stationary-drift}
\end{equation}
In particular, $\smash{\cJ_{\boldsymbol N,\boldsymbol M}}$ does not depend on $\smash{\boldsymbol M}$.
Moreover, writing $\smash{s_a^*=s_a(\theta_*)}$ and $\smash{\mu_a^*}=\smash{\mu_a(\theta_*)}$, we have
\begin{equation}
\cJ(\theta)=\frac12\sum_{a\in\cO}w_a\biggl[\frac{(s_a(\theta)-s_a^*)^2}{2s_a^*}+\frac{s_a(\theta)^2\bigl(\mu_a(\theta)-\mu_a^*\bigr)^2}{\sigma_a^2}\biggr],
\label{eq:linear-objective}
\end{equation}
and, for every $\smash{v\in\R^p}$,
\begin{equation}
v^\top\mathcal I_{\cO}v=\sum_{a\in\cO}w_a\biggl[\frac{\bigl(D_\theta s_a(\theta_*)v\bigr)^2}{2s_a^*}+\frac{(s_a^*)^2\bigl(D_\theta\mu_a(\theta_*)v\bigr)^2}{\sigma_a^2}\biggr].
\label{eq:linear-information}
\end{equation}
\end{proposition}

By \eqref{eq:linear-stationary-drift}, the virtual approximation introduces no bias in linear models.
By \eqref{eq:linear-objective}, the objective vanishes exactly when the restoring rates and means of the observed species agree with their true values.
By \eqref{eq:linear-information}, $\smash{\mathcal I_{\cO}}$ is positive definite exactly when the derivative of $\smash{\theta\mapsto(s_a(\theta),\mu_a(\theta))_{a\in\cO}}$ at $\smash{\theta_*}$ is injective.
We now characterise exactly when $\smash{\mathcal I_{\cO}}$ is positive definite.
Let $\smash{L(\theta)}$ denote the matrix of the linear system \eqref{eq:linear-means}, with $\smash{L_{aa}}=\smash{\alpha_a+\sum_{b\ne a}\theta_{ab}}$ and $\smash{L_{ab}=-\theta_{ab}}$ for $\smash{a\ne b}$.
For each species $c$, let $\smash{\mathcal P_c}$ be the set of unknown parameters among $\smash{\alpha_c,\theta_{c1},\ldots,\theta_{cS}}$.
For each $\smash{e\in\mathcal P_c}$, define
\[
\Delta_e=
\begin{cases}
\mu_c^*-m_c,& e=\alpha_c,\\
\mu_c^*-\mu_b^*,& e=\theta_{cb}.
\end{cases}
\]
These are the derivatives with respect to $e$ of the difference between the two sides of the $c$th equation in \eqref{eq:linear-means}, with the means held fixed at $\smash{\mu^*}$.
Finally, let $\smash{\mathcal F}$ consist of the unobserved species $c$ with $\smash{|\mathcal P_c|=1}$ and the observed species $c$ with $\smash{|\mathcal P_c|=2}$.
The following result gives necessary and sufficient conditions for local identifiability in this model.

\begin{theorem}
\label{thm:linear-identification}
Suppose \eqref{eq:linear-contraction} holds uniformly on an open neighbourhood $\smash{\mathcal N}$ of $\smash{\theta_*}$.
Then the following are equivalent: (i) $\smash{\mathcal I_{\cO}}$ is positive definite; (ii) $\smash{\theta_*}$ is the only zero of $\smash{\cJ}$ in $\smash{\mathcal N}$; and (iii) the following two conditions hold:
\begin{enumerate}[label=(\alph*)]
\item every unobserved species has at most one unknown parameter $e$, with $\smash{\Delta_e\ne0}$, and every observed species has at most two, with $\smash{\Delta_e\ne\Delta_{e'}}$ if it has two, $e$ and $\smash{e'}$;
\item the submatrix of $\smash{L(\theta_*)}$ formed by the rows of the species outside $\smash{\mathcal F}$ and the columns of the unobserved species has full column rank.
\end{enumerate}
If these conditions fail, the zeros of $\smash{\cJ}$ in $\smash{\mathcal N}$ contain a smooth curve through $\smash{\theta_*}$, so $\smash{\theta_*}$ is not locally identifiable.
\end{theorem}
Condition (a) considers each species separately: the $c$th equation in \eqref{eq:linear-means} provides one constraint on the parameters of species $c$, while observing species $c$ provides a further constraint through its restoring rate.
Condition (b) considers the system as a whole: once the observed restoring rates are known, the equations in \eqref{eq:linear-means} corresponding to species outside $\smash{\mathcal F}$ must determine the unobserved means from the observed ones.
In contrast to general nonlinear models, positive definiteness of $\smash{\mathcal I_{\cO}}$ is thus necessary and sufficient for local identifiability, and also implies identifiability throughout $\smash{\mathcal N}$.

These conditions can be expressed in terms of the influence graph and the choice of unknown parameters.
We say that $\smash{\mathcal F}$ can be \emph{linked} into $\smash{\cO}$ if $\smash{\mathcal G}$ contains $\smash{|\mathcal F|}$ vertex-disjoint directed paths, one starting at each species in $\smash{\mathcal F}$ and ending in $\smash{\cO}$; a path may consist of a single observed species.
We call the unknown parameters \emph{admissible} if no unobserved species has more than one unknown parameter or an unknown self-coupling, no observed species has more than two, and every species with an unknown confinement rate is influenced by another species or is observed with a known self-coupling.
These requirements exclude precisely the choices for which condition (a) fails at every coefficient value.

\begin{corollary}
\label{cor:linear-generic}
Suppose \eqref{eq:linear-contraction} holds uniformly on an open neighbourhood of $\smash{\theta_*}$.
If $\smash{\mathcal F}$ cannot be linked into $\smash{\cO}$, then $\smash{\theta_*}$ is not locally identifiable.
Conversely, if $\smash{\mathcal F}$ can be linked into $\smash{\cO}$ and the unknown parameters are admissible, then $\smash{\theta_*}$ is locally identifiable for Lebesgue-almost every choice of confinement rates, centres, and couplings on the edges of $\smash{\mathcal G}$ satisfying \eqref{eq:linear-contraction}, with all other couplings equal to zero.
\end{corollary}

Thus, each species in $\smash{\mathcal F}$ needs its own path to the observed species.
This is analogous to structural identifiability in linear compartmental models \citep{bellman1970structural}, and to the role of disjoint paths in the generic rank of structured linear systems and Gaussian graphical models \citep{vanderwoude1991graph,sullivant2010trek}.
The proofs, together with a more detailed treatment of the one- and two-species cases, are given in \Cref{app:linear-growth-examples-proof}.

\subsubsection{A cycle of Kuramoto-type species}
\label{subsec:kuramoto-cycle}
We next consider $\smash{S\ge2}$ species in $\smash{\R}$ arranged in a directed cycle, in which each species responds only to the previous one, through an interaction of Kuramoto type \citep{kuramoto1984chemical}:
\begin{equation}
\dd X_t^{a,i}=\Bigl[-\alpha_a\bigl(X_t^{a,i}-m_a\bigr)+\frac{\theta_a}{N_{a-1}}\sum_{j=1}^{N_{a-1}}\sin\bigl(X_t^{a-1,j}-X_t^{a,i}\bigr)\Bigr]\dd t+\sigma_a\,\dd B_t^{a,i},
\label{eq:kuramoto-cycle}
\end{equation}
where species indices are interpreted modulo $S$, the constants $\smash{\alpha_a,\sigma_a>0}$ and $\smash{m_a\in\R}$ are known, and the couplings $\smash{\theta}=\smash{(\theta_1,\ldots,\theta_S)}$ are unknown.
Under the contraction condition $\smash{\alpha_a>2|\theta_a|}$ on a neighbourhood of $\smash{\theta_*}$, the information matrix $\smash{\mathcal I_{\cO}}$ is positive definite if and only if no two neighbouring species are both unobserved and two additional nondegeneracy conditions hold; see \Cref{prop:kuramoto-identification}.
In particular, at least $\smash{\lceil S/2\rceil}$ species must be observed for $\smash{\mathcal I_{\cO}}$ to be positive definite.
This example illustrates how the arrangement of the observed species, rather than just their number, can determine whether the information matrix is singular.

\subsubsection{Recovering a parameter in an unobserved species}
\label{subsec:one-species-example}
Finally, we give an identifiable nonlinear model in which one of the unknown parameters appears only in the dynamics of an unobserved species.
We observe a single particle $\smash{X=X^{1,1}}$ of species one, with unit weight, which interacts with $N$ unobserved particles $\smash{X^{2,1},\ldots,X^{2,N}}$ of species two:
\begin{align}
\dd X_t&=\Bigl[-2X_t+u_*\sin X_t+\frac{\cos X_t}{N}\sum_{j=1}^N\tanh X_t^{2,j}\Bigr]\dd t+\dd B_t^{1,1},
\label{eq:one-species-model}\\
\dd X_t^{2,j}&=(-X_t^{2,j}+v_*)\dd t+\tfrac12\dd B_t^{2,j},
\end{align}
where, as elsewhere, all Brownian motions are independent. 
The true parameter is $\smash{\theta_*}=\smash{(u_*,v_*)}=\smash{(0.2,-0.15)}$, while the candidate is $\smash{\theta}=\smash{(u,v)}\in\smash{\Theta}=\smash{[-0.3,0.3]^2}$.
The stationary law of species two at parameter $v$ is $\smash{\mathcal N(v,1/8)}$.
Writing $\smash{q(v)}=\smash{\E\tanh(v+\xi)}$ for $\smash{\xi\sim\mathcal N(0,1/8)}$, the stationary drift and its parameter derivative can be computed as
\begin{equation}
\bar b_{1,\theta}(x)=-2x+u\sin x+q(v)\cos x,
\qquad
G_{1,\theta}(x)=\bigl(\sin x,\ q'(v)\cos x\bigr).
\label{eq:one-species-drift-sensitivity}
\end{equation}
Since $\smash{q'(v)}=\smash{\E\operatorname{sech}^2(v+\xi)}>0$, the two parameters change linearly independent functions of the observed position, and so can be distinguished through the observed stationary drift.
The derivative with respect to $v$ arises entirely from the hidden stationary law: holding this law fixed would give a zero update in this direction.
The following result establishes explicit curvature and bias bounds for the finite-population objective, together with the applicability of our asymptotic normality results.

\begin{proposition}
\label{prop:one-species-example}
For \eqref{eq:one-species-model} with $\smash{N\ge128}$ hidden particles, and for all virtual population sizes $\smash{\boldsymbol M}$, the finite-population objective satisfies $\smash{\nabla^2\cJ_{\boldsymbol N,\boldsymbol M}}\succeq\smash{0.1I}$ throughout $\smash{\Theta}$.
Its unique minimiser $\smash{\theta_\circ}$ lies in $\smash{\operatorname{int}(\Theta)}$, is independent of $\smash{\boldsymbol M}$, and satisfies $\smash{|\theta_\circ-\theta_*|<1/N}$.
The conclusions of \Cref{thm:primitive-adaptive-clt} apply under its initialisation and learning-rate conditions.
Moreover, $\smash{\Gamma_\circ}$ is positive definite, so \Cref{thm:feasible-covariance} applies under its calibration conditions.
\end{proposition}

%% file: 06_numerics.tex
\begingroup
\setlength{\textfloatsep}{10pt plus 2pt minus 2pt}
\section{Numerical experiments}
\label{sec:numerics}
We now illustrate our theoretical results numerically, and apply our estimator to several models of practical interest, including a firing-rate model and a predator--prey swarm.
Full implementation details and parameter values are given in \Cref{app:numerics-details}.

\subsection{Implementation}
\label{sec:numerics-setup}
Throughout, we use the learning rate $\smash{\gamma_t}=\smash{c(10+t)^{-0.65}}$, with $\smash{c=0.5}$, unless otherwise specified.
We observe $\smash{n_a}$ paths in each observed species, with weights $\smash{w_{a,i}=1/n_a}$.
We omit the subscript $a$ for counts common to all species.
We report the root-mean-square error (RMSE) of the averaged estimate relative to $\smash{\theta_*}$, computed per coordinate over $R$ independent repetitions, where $R$ is given in each figure or table caption.
We simulate the physical and virtual systems by Euler--Maruyama, and now write $\smash{\theta_\circ}$ for the finite-population target of the discretised systems.
We compare our estimator to the \emph{full-information} estimator, a multi-species analogue of the estimator in \cite{sharrock2023online}, which uses all physical particle positions in place of virtual particles.

\subsection{A linear model}
\label{sec:numerics-explicit}

\begin{figure}[b]
\centering
\includegraphics[width=\linewidth]{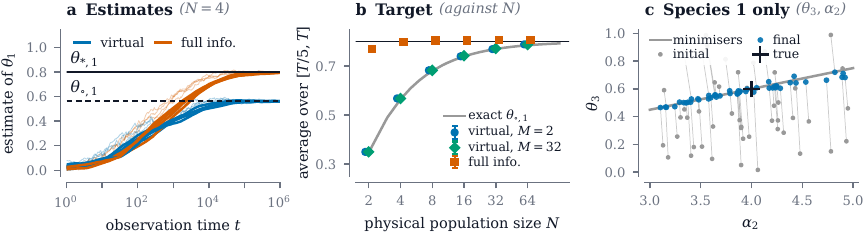}
\caption{The linear model \eqref{eq:linear-two-species} ($\smash{R=4}$ in (a), $\smash{R=48}$ in (b)--(c)).
(a) Online (thin) and averaged (thick) estimates of $\smash{\theta_1}$ in four repetitions with both species observed, $\smash{N=4}$, and $\smash{T=10^6}$, for our estimator ($\smash{M=8}$) and the full-information estimator.
The solid and dashed lines are $\smash{\theta_{*,1}}$ and $\smash{\theta_{\circ,1}}$.
(b) Averages over $\smash{[T/5,T]}$ of the estimates of $\smash{\theta_1}$, with $\smash{95\%}$ Monte Carlo intervals, against the exact target $\smash{\theta_{\circ,1}}$.
At $\smash{N=2}$, the full-information estimates have not yet converged.
(c) Initial values and final averaged estimates of $\smash{(\theta_3,\alpha_2)}$ with only species one observed, with the segment of minimisers $\smash{\theta_3}=\smash{0.15\,\alpha_2}$.}
\label{fig:numerics-linear}
\end{figure}

We first consider the two-species linear model defined in \eqref{eq:linear-two-species}, namely \eqref{eq:linear-model} with $\smash{\theta_1=\theta_{11}}$, $\smash{\theta_2=\theta_{12}}$, $\smash{\theta_3=\theta_{21}}$, and $\smash{\theta_{22}=0}$, with unknown parameter $\smash{\theta}=\smash{(\theta_1,\theta_2,\theta_3,\alpha_2)}$.
In this case, the finite-population target is independent of the virtual population sizes (\Cref{prop:linear-models}) and can be computed exactly; see \Cref{app:numerics-details}.

With both species observed, we set $\smash{n_1}=\smash{n_2}=2$, $\smash{N_1}=\smash{N_2}=N\in\smash{\{2,4,8,\ldots,64\}}$, and $\smash{T=10^5}$, except in \Cref{fig:numerics-linear}(a).
For $\smash{N=4}$, the estimates of $\smash{\theta_1}$ approach the finite-population target $\smash{\theta_{\circ,1}\approx0.56}$, while the full-information estimates approach $\smash{\theta_{*,1}=0.8}$ (\Cref{fig:numerics-linear}(a)).
The bias $\smash{|\theta_{\circ,1}-\theta_{*,1}|}$ decays as $\smash{N^{-1}}$, and the estimates of $\smash{\theta_1}$, $\smash{\theta_2}$, and $\smash{\theta_3}$, averaged over repetitions, agree with their exact targets to within $0.004$ for every $N$ (\Cref{fig:numerics-linear}(b)).
The results for $\smash{M=2}$ and $\smash{M=32}$ are indistinguishable, consistent with \Cref{prop:linear-models}.

With only species one observed and $\smash{(\theta_3,\alpha_2)}$ unknown, we use random initial values, $\smash{N=M=32}$, $\smash{n_1=4}$, and $\smash{T=32000}$.
In this setting, condition~(a) of \Cref{thm:linear-identification} fails, and the minimisers of $\smash{\cJ_{\boldsymbol N,\boldsymbol M}}$ form the line segment $\smash{\theta_3}=\smash{0.15\,\alpha_2}$ in $\smash{\Theta}$; see \Cref{app:linear-growth-examples-proof} for full details.
Consistent with this result, the estimated ratio $\smash{\theta_3/\alpha_2}$ is within $0.013$ of $0.15$ in every repetition, but the estimates converge towards different points on the segment (\Cref{fig:numerics-linear}(c)).
In particular, the estimate of $\smash{\alpha_2}$ remains close to its initial value, with the initial--final correlation given by $0.998$.

\subsection{A parameter of an unobserved species}
\label{sec:numerics-hidden}

\begin{figure}[t]
\centering
\includegraphics[width=\linewidth]{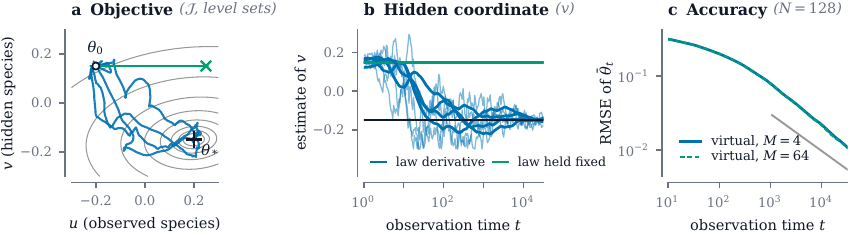}
\caption{The hidden-species model \eqref{eq:one-species-model}: one observed particle, $\smash{N=128}$ hidden particles, $\smash{T=32000}$, $\smash{R=128}$.
(a) Level sets of $\smash{\cJ}$ and averaged estimates in four repetitions ($\smash{M=4}$) from $\smash{\theta_0}=\smash{(-0.2,0.15)}$, with and without the law derivative; the cross marks the minimiser on $\smash{v=0.15}$.
(b) Corresponding online (thin) and averaged (thick) estimates of $v$.
(c) RMSE of the averaged estimates with $\smash{M\in\{4,64\}}$.
The grey line has slope $\smash{-1/2}$.}
\label{fig:numerics-hidden}
\end{figure}

In the hidden-species model defined in \eqref{eq:one-species-model}, $v$ acts only on the unobserved species, with $\smash{N=N_2}$ and $\smash{M=M_2}$.
We now test the role of the law derivative by omitting $\smash{D_yK_{ab}\,Z_t^{b,k}}$ in \eqref{eq:virtual-drift-sensitivity}, holding the laws fixed when differentiating.
For the setting in \Cref{fig:numerics-hidden}, the finite-population objective is strongly convex on $\smash{\Theta}$ (\Cref{prop:one-species-example}) and the discretised target $\smash{\theta_\circ\approx(0.2007,-0.1499)}$ lies within $0.001$ of $\smash{\theta_*}$.
Both averaged coordinates approach this target (\Cref{fig:numerics-hidden}(a)--(b)).
Without the law derivative, $v$ remains at its initial value $0.15$, and $u$ approaches the minimiser of $\smash{\cJ}$ on this line, approximately $0.25$, rather than $0.2$.
With the law derivative, the RMSE decays approximately as $\smash{T^{-1/2}}$ and reaches $0.011$ at $\smash{T=32000}$ for both $\smash{M=4}$ and $\smash{M=64}$ (\Cref{fig:numerics-hidden}(c)).

\subsection{A cycle of three species}
\label{sec:numerics-accuracy}

We next consider the cycle \eqref{eq:kuramoto-cycle} of Kuramoto-type interactions \citep{barreto2008synchronization}, with $\smash{S=3}$ equally sized species.
In this case, each coupling can affect all three invariant laws, so the objective's Hessian need not be diagonal.
The coefficient assumptions in \Cref{ass:regularity,ass:contraction,ass:smooth} all hold for the selected parameter values in \Cref{tab:numerics-parameters}; see \Cref{app:numerics-models} for full details.

\subsubsection{Accuracy}
We first consider the accuracy of the estimator.
With one observed path per species, the RMSE decays approximately as $\smash{T^{-1/2}}$, with a fitted slope of $-0.51$ for $\smash{T\ge500}$ (\Cref{fig:numerics-cycle}(a)).
This is consistent with \Cref{thm:primitive-adaptive-clt}.
The RMSEs of our estimator and the full-information estimator at $\smash{T=10^4}$ are $0.0076$ and $0.0077$, respectively.
Finally, increasing the number $n$ of observed paths per species reduces the RMSE approximately as $\smash{n^{-1/2}}$, with a fitted slope of $-0.50$ (\Cref{fig:numerics-cycle}(b)).

\begin{figure}[t]
\centering
\includegraphics[width=\linewidth]{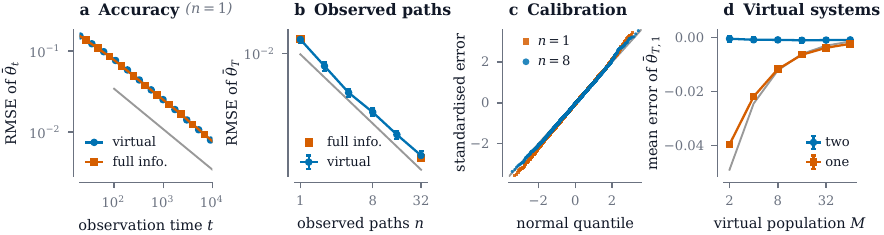}
\caption{The cycle of three species, with all species observed.
(a) RMSE of the averaged estimate with two virtual systems and with full information ($\smash{n=1}$, $\smash{N=M=32}$, $\smash{T=10^4}$, $\smash{R=1600}$).
The grey line has slope $\smash{-1/2}$.
(b) RMSE against the number of observed paths per species ($\smash{M=32}$, $\smash{T=4000}$, $\smash{R=192}$), with $\smash{95\%}$ Monte Carlo intervals and full-information benchmarks for $\smash{n=1}$ and $\smash{n=N=32}$.
The grey line has slope $\smash{-1/2}$.
(c) Normal quantile--quantile plot of the standardised errors $\smash{(\bar\theta_{T,\ell}-\theta_{*,\ell})/\widehat s_\ell}$, pooled over coordinates, where $\smash{\widehat s_\ell}$ is the calibrated standard error obtained as in \Cref{sec:covariance-estimation}, for $\smash{n=1}$ and $\smash{n=8}$.
(d) Mean error in the first coordinate with one or two virtual systems ($\smash{n=8}$, $\smash{N=32}$, $\smash{T=5000}$, $\smash{R=128}$), with $\smash{95\%}$ Monte Carlo intervals.
The grey line is a least-squares fit proportional to $\smash{M^{-1}}$ for $\smash{M\ge8}$.}
\label{fig:numerics-cycle}
\end{figure}

\subsubsection{Uncertainty quantification}
We next fix the parameter at $\smash{\bar\theta_T}$ and calibrate for $\smash{L=2500}$ using the procedure in \Cref{sec:covariance-estimation}.
The calibrated standard errors agree with the empirical standard deviations to within $\smash{5\%}$ (\Cref{tab:numerics-coverage}), whilst the standardised errors are close to Gaussian (\Cref{fig:numerics-cycle}(c)).
Note that \Cref{thm:feasible-covariance} concerns the continuous-time finite-population target, so coverage of $\smash{\theta_*}$ also reflects finite-population, discretisation, and finite-horizon biases.

For $\smash{n=1}$, averaging over $\smash{[0,T]}$ gives joint coverage of $\smash{92.6\%}$, and our estimator and the full-information estimator have empirical biases of $-0.003$ and $-0.004$ in $\smash{\theta_3}$, respectively.
This suggests that the bias is largely due to the initial transient, rather than a finite-population effect.
Supporting this interpretation, the Newton approximation $\smash{\bar\theta_T-\widehat A_L^{-1}\widehat h_L}$ to the discretised finite-population target lies within $0.0005$ of $\smash{\theta_*}$ in every coordinate, where $\smash{\widehat h_L}=\smash{-S_L/L}$ is computed during calibration and all quantities are averaged over repetitions.
Averaging over $\smash{[T/5,T]}$ removes most of the bias, giving joint coverage of $\smash{95.3\%}$.
With $\smash{n=8}$, biases are small relative to the standard deviations, coverages range from $\smash{94.0\%}$ to $\smash{95.3\%}$, and standard errors agree to within $\smash{3\%}$ (\Cref{tab:numerics-coverage}).

\begin{table}[b]
\centering
\small
\caption{Uncertainty quantification in the cyclic model ($N=M=32$, $\smash{T=10^4}$, $\smash{R=1600}$).
Left: calibrated standard errors, root-mean-square over repetitions, with empirical standard deviations in parentheses, both multiplied by $\smash{10^3}$.
Right: coverage (\%) of $\smash{\theta_*}$ by nominal $\smash{95\%}$ intervals and the joint ellipsoid.
The Monte Carlo standard error at nominal coverage is $0.545$ percentage points.}
\label{tab:numerics-coverage}
\begin{tabular}{@{}cc ccc cccc@{}}
\toprule
& & \multicolumn{3}{c}{standard error $(\times 10^{-3})$} & \multicolumn{4}{c}{coverage} \\
\cmidrule(lr){3-5}\cmidrule(l){6-9}
$n$ & window & $\theta_1$ & $\theta_2$ & $\theta_3$ & $\theta_1$ & $\theta_2$ & $\theta_3$ & joint \\
\midrule
$1$ & $[0,T]$ & 9.53\,(9.71) & 5.64\,(5.59) & 6.04\,(5.77) & 94.0 & 94.6 & 92.7 & 92.6 \\
$1$ & $[T/5,T]$ & 10.64\,(10.83) & 6.30\,(6.17) & 6.74\,(6.57) & 94.1 & 96.1 & 95.6 & 95.3 \\
$8$ & $[0,T]$ & 3.37\,(3.36) & 2.00\,(2.04) & 2.14\,(2.16) & 95.2 & 94.6 & 94.3 & 94.9 \\
$8$ & $[T/5,T]$ & 3.76\,(3.69) & 2.23\,(2.28) & 2.39\,(2.40) & 95.3 & 94.0 & 94.7 & 95.1 \\
\bottomrule
\end{tabular}
\end{table}

\subsubsection{One or two virtual systems}
Using one system for both the predicted drift and its derivative adds a variance term, at most of order $\smash{M^{-1}}$, to the objective; see \Cref{prop:onebank}.
The same bound holds for its first two derivatives by \eqref{eq:one-bank-variance-bound}.
For $M\in\smash{\{2,4,8,\ldots,64\}}$, we compare the two estimators in \Cref{fig:numerics-cycle}(d).
With one system, the mean error in the first coordinate is $-0.040$ at $\smash{M=2}$ and approximately halves as $M$ doubles; with two, its magnitude is at most $0.0011$ for every $M$.
Two systems of size $\smash{M=2}$ are thus as accurate as one of size $\smash{M=32}$ (RMSEs $0.0043$ and $0.0045$), with an eighth of the virtual particles.

\subsection{Additional applications}
\label{sec:numerics-applications}

Finally, we apply the estimator to a firing-rate model satisfying our coefficient assumptions and a predator--prey swarm outside their scope.

\subsubsection{A firing-rate model}
\label{sec:numerics-neural}
We first consider a stochastic firing-rate model of an excitatory and an inhibitory population of neurons, of the type studied by \cite{touboul2012noise}:
\begin{equation}
\begin{aligned}
\dd V_t^{E,i}&=\bigl[-\lambda_E(V_t^{E,i}-0.5)+J_{EE}\,\bar s_t^E-g_{EI}\,\bar s_t^I\bigr]\dd t+0.5\,\dd B_t^{E,i},\\
\dd V_t^{I,j}&=\bigl[-\lambda_I(V_t^{I,j}+0.5)+g_{IE}\,\bar s_t^E-J_{II}\,\bar s_t^I\bigr]\dd t+0.5\,\dd B_t^{I,j},
\end{aligned}
\label{eq:numerics-neural}
\end{equation}
where $\smash{\bar s_t^a}=\smash{N_a^{-1}\sum_is(V_t^{a,i})}$ is the mean firing rate of population $\smash{a\in\{E,I\}}$, with $\smash{s(v)}=\smash{(1+e^{-v})^{-1}}$.
The self-couplings $\smash{J_{EE}}$ and $\smash{J_{II}}$ are known, and we estimate the cross-couplings and leak rates $\smash{\theta}=\smash{(g_{EI},g_{IE},\lambda_E,\lambda_I)}$.
The coefficient assumptions in \Cref{ass:regularity,ass:contraction,ass:smooth} hold for the parameter values in \Cref{tab:numerics-parameters}; see \Cref{app:numerics-models} for details.

\begin{figure}[t]
\centering
\includegraphics[width=\linewidth]{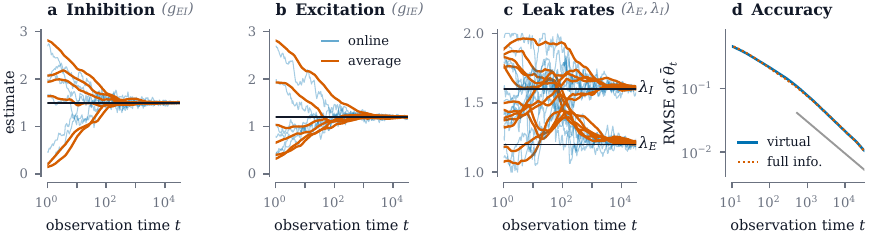}
\caption{The firing-rate model \eqref{eq:numerics-neural}, with one neuron of each population observed ($\smash{\boldsymbol N}=\smash{(256,64)}$, $\smash{\boldsymbol M}=\smash{(32,16)}$, $\smash{T=32000}$, $\smash{R=96}$).
(a)--(c) Online and averaged estimates of the coupling strengths and leak rates in six repetitions with random initial values.
(d) RMSE of the averaged estimates with two virtual systems and with full information; the grey line has slope $\smash{-1/2}$.}
\label{fig:numerics-neural}
\end{figure}

In this case, all runs approach the true values (\Cref{fig:numerics-neural}(a)--(c)), with coordinate RMSEs of $\smash{(0.005,0.009,0.012,0.014)}$ at $\smash{T=32000}$.
The overall RMSE is $0.011$, the same as for the full-information estimator, even though only two of the $320$ neurons are observed (\Cref{fig:numerics-neural}(d)).
The RMSE decays slightly faster than $\smash{T^{-1/2}}$ for $\smash{T\ge500}$.
Tail averaging over $\smash{[T/5,T]}$ reduces the RMSE for $\smash{\lambda_I}$ from $0.014$ to $0.012$, suggesting that the initial transient contributes to the estimation error.

\subsubsection{A predator--prey swarm}
\label{sec:numerics-predprey}

We next consider a regularised version of the predator--swarm model of \cite{chen2014minimal}, with long-range prey attraction, short-range repulsion, flight, and pursuit.
Replacing the Newtonian kernel by the bounded smooth kernel $\smash{\phi_\epsilon(r)}=\smash{\epsilon\,r/(\epsilon^2+|r|^2)}$, $\smash{r\in\R^2}$, $\smash{\epsilon>0}$, gives the dynamics of $\smash{N_1=64}$ prey and $\smash{N_2=32}$ predators:
\begin{equation}
\begin{aligned}
\dd X_t^{1,i}&=\big[-X_t^{1,i}+\tfrac1{N_1}\textstyle\sum_{k=1}^{N_1}\bigl\{\theta_1\phi_1(X_t^{1,k}-X_t^{1,i})-\theta_2\phi_{\epsilon_{\mathrm r}}(X_t^{1,k}-X_t^{1,i})\bigr\} \\
&\hspace{3.6cm}-\tfrac{\theta_3}{N_2}\textstyle\sum_{l=1}^{N_2}\phi_{\epsilon_{\mathrm f}}(X_t^{2,l}-X_t^{1,i})\big]\dd t+\sigma\,\dd B_t^{1,i}, \\
\dd X_t^{2,l}&=\big[-\tfrac14(X_t^{2,l}-m_2)+\frac{\theta_4}{N_1}\textstyle\sum_{k=1}^{N_1}\phi_1(X_t^{1,k}-X_t^{2,l})\big]\dd t+\sigma\,\dd B_t^{2,l},
\end{aligned}
\label{eq:numerics-predprey}
\end{equation}
where $\smash{\theta_1,\ldots,\theta_4}$ are the respective strengths of attraction, repulsion, flight, and pursuit, and $\smash{\epsilon_{\mathrm r},\epsilon_{\mathrm f}}$ are the repulsion and flight length scales.
Prey are confined around the origin, while predators are weakly attracted to a den at $\smash{m_2}$.
This model lies outside our theory, as it does not satisfy \Cref{ass:contraction}.

We observe, or \emph{tag}, four prey, two predators, or both.
With only prey tagged, pursuit affects the observed paths indirectly through the unobserved predators.
In both cases with prey tagged, the estimated information matrix at $\smash{\theta_*}$ is positive definite, with smallest eigenvalue $0.010$ and corresponding eigenvector concentrated on attraction and repulsion.
Tagging predators raises the second-smallest eigenvalue from $0.023$ to $0.99$; the corresponding eigenvector in the prey-only case is concentrated mainly on pursuit.
These differences motivate preconditioning by a regularised inverse of $\smash{\mathcal I_{\cO}}$ estimated at a pilot parameter; see \Cref{app:numerics-details}.

\begin{figure}[t]
\centering
\includegraphics[width=\linewidth]{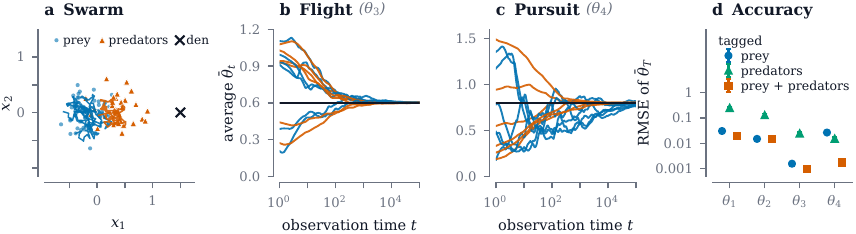}
\caption{The predator--prey swarm \eqref{eq:numerics-predprey} ($\smash{\boldsymbol N}=\smash{(64,32)}$, $\smash{\boldsymbol M}=\smash{(32,32)}$, $\smash{T=10^5}$, $\smash{R=48}$).
(a) Particle positions and recent paths of four tagged prey and two tagged predators; the cross marks the den.
(b)--(c) Averaged estimates of flight and pursuit, respectively, in six repetitions with random initial values.
Both panels show estimates with only prey tagged (blue) and with both species tagged (orange).
Horizontal lines mark the true values.
(d) RMSEs of the final averaged estimates, with $\smash{95\%}$ Monte Carlo intervals.}
\label{fig:numerics-predprey}
\end{figure}

With both species tagged, all runs approach the true parameter $\smash{\theta_*}$, with coordinate RMSEs of $\smash{(0.020,0.015,0.0010,0.0017)}$ (\Cref{fig:numerics-predprey}).
These are relatively close to the standard deviations $\smash{(0.012,0.010,0.0012,0.0017)}$ predicted by a heuristic normal approximation with covariance $\smash{T^{-1}\mathcal I_{\cO}^{-1}\Gamma_{\mathrm{ind}}\mathcal I_{\cO}^{-1}}$, where $\smash{\mathcal I_a}$ denotes species $a$'s contribution to \eqref{eq:one-species-information} with $\smash{w_a=1}$, $\smash{\mathcal I_{\cO}}=\smash{\sum_{a\in\cO}\mathcal I_a}$, and $\smash{\Gamma_{\mathrm{ind}}}=\smash{\sum_{a\in\cO}\mathcal I_a/n_a}$.
Note that this approximation treats the tagged paths as independent, and thus neglects particle system fluctuations.

With only prey tagged, attraction and pursuit are estimated slowly along a ridge where stronger pursuit is compensated by stronger attraction.
With learning-rate constant $\smash{c=1.2}$, the RMSEs at $\smash{T=10^5}$ are $\smash{(0.030,0.015,0.0016,0.026)}$; see \Cref{app:numerics-details}.
The RMSEs for attraction, flight, and pursuit exceed their predicted standard deviations of $0.013$, $0.0012$, and $0.010$, respectively, with attraction and pursuit both underestimated by about $0.02$.
Tagging two predators reduces the pursuit RMSE by more than an order of magnitude.

With only predators tagged, attraction and repulsion affect the observed paths only through changes in the prey configuration.
In particular, since $\smash{\phi_\epsilon}$ is odd, prey--prey interactions do not contribute directly to the drift of the prey centre of mass.
The two smallest eigenvalues of the estimated information matrix are below $\smash{10^{-7}}$ and about $\smash{6\times10^{-4}}$, with eigenvectors concentrated on attraction and repulsion.
The estimates of these parameters remain spread over $\smash{\Theta}$, with RMSEs of $0.24$ and $0.13$, while flight and pursuit have RMSEs of $0.024$ and $0.015$.

Overall, the species provide complementary information: prey paths are most informative about attraction, repulsion, and flight, and predator paths about pursuit (\Cref{fig:numerics-predprey}(d)).
\endgroup

%% file: 07_discussion.tex
\section{Discussion}
\label{sec:discussion}
We have introduced an online estimator for the parameters of multi-species interacting particle systems, which uses the trajectories of a small number of observed particles together with simulations of virtual particles.
Under our assumptions, the estimate approaches the set of constrained stationary points of the finite-population objective, whose minimiser approaches the true parameter for sufficiently large populations.
When the estimate converges to a deterministic interior point at which this objective has a positive-definite Hessian, the time-averaged estimate is asymptotically normal, with a covariance that can be estimated consistently.
Our numerical results illustrate the effectiveness of the proposed estimator, including in a predator--prey model outside the scope of our theory.

Our analysis assumes a well-specified model, known species labels and diffusion matrices, and continuous observations.
Moreover, our long-time results are established for fixed population sizes.
Analysing the joint limit in which the observation time and population sizes grow together would require population-uniform fluctuation estimates and control of the finite-population bias on the scale of these fluctuations.
Discrete-time observations, common noise, unknown species labels, mean-field dynamics with several stable invariant states, and nonparametric interaction kernels are all interesting directions for future work.

%% file: acknowledgements.tex
\section*{Acknowledgements}
G.A.P. is partially supported by an ERC-EPSRC Frontier Research Guarantee through Grant No.~EP/X038645, and by ERC Advanced Grant No.~247031.

%% file: 11_appendix.tex
\begingroup

\crefalias{section}{appendix}
\crefalias{subsection}{subappendix}
\crefalias{subsubsection}{subsubappendix}

\setlength{\abovedisplayskip}{2.05pt plus 2pt minus 0.75pt}
\setlength{\belowdisplayskip}{2.05pt plus 2pt minus 0.75pt}
\setlength{\belowdisplayshortskip}{2pt plus 1.5pt minus 0.5pt}
\setlength{\jot}{2pt}

\input{11a_particle_proofs}

\input{11b_objective_proofs}
\input{11c_adaptive_proofs}
\input{11d_covariance_proofs}
\input{11e_identification_proofs}

\input{11f_numerics_details}

\endgroup

%% file: 11a_particle_proofs.tex
\section{Proofs of the particle approximation results}
\label{app:approximation-proofs}
We first prove the particle approximation results of \Cref{sec:first-sensitivities,sec:stationary}.
We assume throughout that \Cref{ass:regularity,ass:contraction} hold.
Unless stated otherwise, the bounds hold uniformly on $\smash{\mathcal K=\Theta^{\delta/2}}$, so short parameter segments remain in $\smash{\Theta^\delta}$.
At fixed parameters, the comparison estimates and the construction and uniqueness of invariant laws hold throughout $\smash{\Theta^\delta}$, since these arguments use only pointwise bounds.
The state estimates, including the empirical comparison, also hold at $\smash{\theta_*}$.
Constants may depend on the coefficient bounds, dimensions, $\smash{\boldsymbol h,\kappa}$, moment order and initial moment bounds, independently of population sizes.

\subsection{Normalised comparisons and moment bounds}
\label{app:approximation-constants}
For $q\ge1$ and a collection of random vectors or tensors $V=\smash{(V^{a,i})_{a,i}}$ indexed by species and particle number, we use Euclidean norms and write
\begin{equation}
|V^a|_{q,M}=\Big(M_a^{-1}\sum_i\E\|V^{a,i}\|^q\Big)^{1/q},
\qquad |V|_{q,h,M}=\max_a\frac{|V^a|_{q,M}}{h_a}.
\label{eq:primitive-normalized-norms}
\end{equation}
For the mean-field system, we work with a single representative particle of each species and write
\begin{equation}
|\bar V^a|_q=(\E\|\bar V^a\|^q)^{1/q},
\qquad |\bar V|_{q,h}=\max_a\frac{|\bar V^a|_q}{h_a}.
\label{eq:primitive-mean-field-norms}
\end{equation}
Write $(X_t)_{t\geq 0}$ for the virtual configuration in \eqref{eq:primitive-virtual-system}, $\smash{\mathcal F_\theta^M}$ for its drift, and $D$ for joint differentiation with respect to $\smash{(\theta,X)}$.
Let $\smash{(\theta_t)_{t\ge0}}$ be a progressively measurable process taking values in $\smash{\Theta^\delta}$.
The first and second sensitivities $\smash{(Z_t)_{t\geq 0}}$ and $\smash{(U_t)_{t\geq 0}}$ satisfy, for almost every $t\ge0$,
\begin{align}
\dot Z_t&=D_X\mathcal F_\theta^M Z_t+D_\theta\mathcal F_\theta^M,
\label{eq:primitive-tangent-system}\\
\dot U_t[v,w]&=D_X\mathcal F_\theta^M U_t[v,w]
+D^2\mathcal F_\theta^M[(v,Z_tv),(w,Z_tw)],
\label{eq:second-tangent-equation}
\end{align}
where $\smash{v,w\in\R^p}$ and the coefficients are evaluated at $\smash{(\theta_t,X_t)}$.
For the mean-field dynamics in \eqref{eq:primitive-coupled-mean-field} at a fixed $\smash{\theta}$, we replace each empirical average over species $\smash{b}$ by an expectation over an independent copy of $\smash{(\bar X_t^b,\bar Z_t^b,\bar U_t^b)}$, holding the receiving particle and its sensitivities fixed.

We first use the comparison matrix $H$ to bound the effect of initial conditions and forcing on each species.
Below, and in the remainder, we write $\smash{\beta_a}=\smash{\alpha_a-\sum_bL^x_{ab}}\ge\smash{\kappa}$, where the inequality follows from \Cref{ass:contraction}.

\begin{lemma}
\label{lem:primitive-comparison}
Let $q\ge1$ and suppose that the processes $\smash{(V_t^{a,i})_{t\geq 0}}$ have locally absolutely continuous paths and locally bounded $L^q$ norms, and satisfy
\begin{equation}
\dot V_t^{a,i}
=A_t^{a,i}V_t^{a,i}
+\sum_b\frac1{M_b}\sum_{j=1}^{M_b}B_t^{ab,ij}V_t^{b,j}+F_t^{a,i},
\label{particle:eq-linear-comparison-system}
\end{equation}
where $\smash{A_t^{a,i}}\in\smash{\R^{d_a\times d_a}}$ and $\smash{B_t^{ab,ij}}\in\smash{\R^{d_a\times d_b}}$ are possibly random matrix-valued coefficients, and $\smash{F_t^{a,i}}$ is a forcing term taking values in the same space as $\smash{V_t^{a,i}}$.
Suppose that the $\smash[b]{A_t^{a,i}}$ are uniformly bounded, that $\smash{t\mapsto |F_t^a|_{q,M}}$ is locally integrable, and that
\begin{equation}
\label{particle:eq-a-b-conditions}
\langle u,A_t^{a,i}u\rangle\le-\beta_a|u|^2
\quad\text{for all }u\in\R^{d_a},
\qquad
\|B_t^{ab,ij}\|\le L^y_{ab}.
\end{equation}
For tensor-valued processes, $\smash{A_t^{a,i}}$ and $\smash{B_t^{ab,ij}}$ act on the state index.
With the notation of \eqref{eq:primitive-normalized-norms}, write $\smash{v_a(t)}=\smash{|V_t^a|_{q,M}}$ and $\smash{g_a(t)}=\smash{|F_t^a|_{q,M}}$.
We then have, componentwise,
\begin{equation}
\boldsymbol v'(t)\le-H\boldsymbol v(t)+\boldsymbol g(t)\quad\text{a.e.},
\qquad
\boldsymbol v(t)\le e^{-Ht}\boldsymbol v(0)+\int_0^te^{-H(t-s)}\boldsymbol g(s)\,\dd s.
\label{particle:eq-linear-comparison}
\end{equation}
Moreover, for $\smash{z\in\R^S}$ and $t\ge0$, it holds that
\begin{equation}
\|e^{-Ht}z\|_h\le e^{-\kappa t}\|z\|_h,
\qquad
H^{-1}=\int_0^\infty e^{-Hs}\,\dd s\ge0,
\qquad
\|z\|_h=\max_a\frac{|z_a|}{h_a}.
\label{eq:primitive-semigroup}
\end{equation}
The same bounds hold for the mean-field equations, with $\smash{v_a(t)}=\smash{|\bar V_t^a|_q}$ and $\smash{g_a(t)}=\smash{|\bar F_t^a|_q}$ as in \eqref{eq:primitive-mean-field-norms}.
\end{lemma}

\begin{proof}
The dissipativity bound on $\smash{A_t^{a,i}}$ in \eqref{particle:eq-a-b-conditions} implies that solutions of $\smash{\dot u_t=A_t^{a,i}u_t}$ satisfy $\smash{|u_t|}\le \smash{e^{-\beta_a(t-s)}|u_s|}$ for $\smash{t\ge s}$.
We apply the variation of constants formula to \eqref{particle:eq-linear-comparison-system} and use the bound on $\smash[b]{B_t^{ab,ij}}$ in \eqref{particle:eq-a-b-conditions}.
Minkowski's inequality, first for the $L^q$ norm and then for the average over particles, gives
\begin{equation}
v_a(t)\le e^{-\beta_a(t-s)}v_a(s)+\int_s^te^{-\beta_a(t-u)}
\Big(\sum_bL^y_{ab}v_b(u)+g_a(u)\Big)\,\dd u.
\label{particle:eq-species-comparison}
\end{equation}
The bounds on the coefficients and forcing imply that $\smash{t\mapsto|\dot V_t^a|_{q,M}}$ is locally integrable, so $v_a$ is locally absolutely continuous.
Taking the right-hand difference quotient at $s$ in \eqref{particle:eq-species-comparison} gives the first inequality in \eqref{particle:eq-linear-comparison} for almost every $s$, including when $\smash{q=1}$.

Since the off-diagonal entries of $-H$ are nonnegative, $\smash{e^{-Ht}}$ is entrywise nonnegative for $t\ge0$.
Thus, by the first inequality in \eqref{particle:eq-linear-comparison}, for almost every $\smash{s\in[0,t]}$,
\[
\frac{\dd}{\dd s}\big(e^{-H(t-s)}\boldsymbol v(s)\big)
=e^{-H(t-s)}\big(H\boldsymbol v(s)+\boldsymbol v'(s)\big)
\le e^{-H(t-s)}\boldsymbol g(s).
\]
Integrating over $\smash{[0,t]}$ gives the second inequality in \eqref{particle:eq-linear-comparison}.
Similarly, using now \eqref{eq:primitive-H-condition}, we have that
\[
\frac{\dd}{\dd t}\big(e^{\kappa t}e^{-Ht}\boldsymbol h\big)
=e^{\kappa t}e^{-Ht}(\kappa\boldsymbol h-H\boldsymbol h)\le0.
\]
It follows that $0\le \smash{e^{-Ht}\boldsymbol h}\le \smash{e^{-\kappa t}\boldsymbol h}$.
Since $\smash{|z_a|}\le \smash{h_a\|z\|_h}$ for every $a$, this gives the norm bound in \eqref{eq:primitive-semigroup}.
Integrating $\smash{\frac{\dd}{\dd t}e^{-Ht}}=\smash{-He^{-Ht}}$ over $\smash{[0,\infty)}$ then gives the formula for $\smash{H^{-1}}$ in \eqref{eq:primitive-semigroup}.
For the mean-field equations, the same argument applies with conditional Jensen's inequality for the expectation over each source particle.
\end{proof}

We now use \Cref{lem:primitive-comparison} to bound the moments of the states and their first two sensitivities uniformly in time.
In particular, combining \eqref{particle:eq-linear-comparison} and \eqref{eq:primitive-semigroup} in the norm \eqref{eq:primitive-normalized-norms} gives
\begin{equation}
|V_t|_{q,h,M}\le e^{-\kappa t}|V_0|_{q,h,M}
+\int_0^te^{-\kappa(t-s)}|F_s|_{q,h,M}\,\dd s.
\label{particle:eq-weighted-comparison}
\end{equation}
Since $\smash{\int_0^te^{-\kappa(t-s)}\,\dd s}\le\smash{1/\kappa}$, a uniform-in-time bound on $\smash{|F_t|_{q,h,M}}$ thus yields a uniform-in-time bound on $\smash{|V_t|_{q,h,M}}$.
We use this observation to establish the following result.

\begin{proposition}
\label{prop:primitive-moments}
Suppose that, for every $q\ge2$, the initial states and sensitivities $X_0,Z_0,U_0$ are bounded in the norm $\smash{|\cdot|_{q,h,M}}$ defined in \eqref{eq:primitive-normalized-norms}, uniformly in the population sizes.
Then, for any progressively measurable parameter process $\smash{(\theta_t)_{t\ge0}}$ taking values in $\smash{\Theta^\delta}$, the particle system \eqref{eq:primitive-virtual-system} with parameter $\smash{\theta_t}$ and the sensitivity equations \eqref{eq:primitive-tangent-system}--\eqref{eq:second-tangent-equation} have a unique global solution.
Moreover, for every $q\ge2$, there exists $\smash{C_q<\infty}$, independent of the parameter process and population sizes, such that
\begin{equation}
\sup_{t\ge0}\Big(|X_t|_{q,h,M}+|Z_t|_{q,h,M}+|U_t|_{q,h,M}\Big)\le C_q.
\label{particle:eq-all-moments}
\end{equation}
The same conclusions hold for the mean-field system \eqref{eq:primitive-coupled-mean-field} at a fixed parameter $\smash{\theta}$, uniformly over $\smash{\theta\in\Theta^\delta}$.
\end{proposition}

\begin{proof}
We establish existence and uniqueness successively for $X_t$, $Z_t$ and $U_t$.
For the states, consider the integral map $\smash{(\mathcal T X)_t}=\smash{X_0+\int_0^t\mathcal F_{\theta_s}^M(X_s)\,\dd s +\sigma\widetilde B_t}$, where $\smash{\sigma\widetilde B_t}=\smash{(\sigma_a\widetilde B_t^{a,i})_{a,i}}$.
By the bounds on the state derivatives in \Cref{ass:regularity} and Minkowski's inequality, for any two adapted $L^q$-continuous processes $X$ and $\smash{X'}$ with the same initial condition,
\begin{equation}
\sup_{0\le s\le t}|(\mathcal T X)_s-(\mathcal T X')_s|_{q,h,M}
\le C\int_0^t|X_s-X'_s|_{q,h,M}\,\dd s
\le Ct\sup_{0\le s\le t}|X_s-X'_s|_{q,h,M}.
\label{particle:eq-integral-map-bound}
\end{equation}
Thus, for sufficiently small $t$, the map $\mathcal T$ is a contraction, and iterating over successive time intervals gives a unique global solution with moments of every order bounded on finite time intervals.

Given $X_t$, the dynamics for the first sensitivity in \eqref{eq:primitive-tangent-system} are linear in $Z_t$, with uniformly bounded coefficient $\smash{D_X\mathcal F_{\theta_t}^M(X_t)}$ and a forcing term of at most linear growth in $X_t$.
Similarly, given $X_t$ and $Z_t$, the dynamics for the second sensitivity in \eqref{eq:second-tangent-equation} are linear in $U_t$, with the same coefficient and a forcing term of at most linear growth in $X_t$ and quadratic growth in $Z_t$.
The corresponding integral maps therefore satisfy the Lipschitz bound \eqref{particle:eq-integral-map-bound}, and applying the argument above first to $Z_t$ and then to $U_t$ gives existence, uniqueness and finite moments of every order on bounded time intervals.
For the mean-field system at a fixed parameter, the argument is identical, using conditional Jensen's inequality to bound the expectations over the source particles.

To obtain bounds uniform in time, we couple each particle $\smash{X_t^{a,i}}$ with an Ornstein--Uhlenbeck process driven by the same Brownian motion, $\smash{\dd Y_t^{a,i}=-Y_t^{a,i}\,\dd t+\sigma_a\,\dd\widetilde B_t^{a,i}},\allowbreak\; \smash{Y_0^{a,i}=0}$.
The noise cancels in $X_t-Y_t$.
Writing $\smash{V_t}=\smash{X_t-Y_t}$ and applying the mean-value formula, we obtain, for almost every $t\ge0$,
\begin{align}
\dot V_t
&=\mathcal F_{\theta_t}^M(X_t)-\mathcal F_{\theta_t}^M(Y_t)
+\mathcal F_{\theta_t}^M(Y_t)+Y_t\notag \\
&=\Bigl[\int_0^1D_X\mathcal F_{\theta_t}^M(Y_t+sV_t)\,\dd s\Bigr]V_t
+\mathcal F_{\theta_t}^M(Y_t)+Y_t.
\label{particle:eq-state-linearisation}
\end{align}
This is precisely of the form \eqref{particle:eq-linear-comparison-system}, with $\smash{F_t}=\smash{\mathcal F_{\theta_t}^M(Y_t)+Y_t}$ and coefficients $\smash{A_t^{a,i}}$ and $\smash{B_t^{ab,ij}}$ obtained by integrating the derivatives of the drift with respect to the receiving and source states, respectively, along the segment from $Y_t$ to $X_t$.
By \eqref{eq:primitive-f-dissipativity} and \eqref{eq:primitive-kernel-bounds}, these coefficients satisfy \eqref{particle:eq-a-b-conditions}, including for self-interactions.
Since the drift has at most linear growth by \eqref{eq:primitive-parameter-bounds} and the Ornstein--Uhlenbeck processes $\smash{Y^{a,i}}$ have uniformly bounded moments of every order, \eqref{particle:eq-weighted-comparison} and the triangle inequality give
\begin{equation}
|X_t|_{q,h,M}\le e^{-\kappa t}|X_0|_{q,h,M}+C_q.
\label{particle:eq-state-moment-bound}
\end{equation}
This establishes the bound in \eqref{particle:eq-all-moments} for the states.

We now consider the first and second sensitivities \eqref{eq:primitive-tangent-system} and \eqref{eq:second-tangent-equation}.
The linear terms in \eqref{eq:primitive-tangent-system} and \eqref{eq:second-tangent-equation} satisfy the same bounds \eqref{particle:eq-a-b-conditions}.
Meanwhile, by \Cref{ass:regularity}, the norms $\smash{|\cdot|_{q,h,M}}$ of the forcing terms in the equations for $Z_t$ and $U_t$ are bounded, respectively, by
\[
C(1+|X_t|_{q,h,M}),\qquad
C(1+|X_t|_{q,h,M}+|Z_t|_{2q,h,M}^2).
\]
The first bound follows directly from the linear growth of the parameter derivatives in \eqref{eq:primitive-parameter-bounds}.
To obtain the second, we expand the second derivative in \eqref{eq:second-tangent-equation} and use $\smash{2xy}\le \smash{x^2+y^2}$ to bound products of first sensitivities before averaging over the source particles.
Using \eqref{particle:eq-state-moment-bound} and applying \eqref{particle:eq-weighted-comparison} first to $Z_t$ with moment order $2q$ and then to $U_t$ with moment order $q$ gives \eqref{particle:eq-all-moments}.
For the mean-field system, the same argument applies, replacing each empirical average over species $\smash{b}$ by an expectation over an independent copy of $\smash{(\bar X_t^b,\bar Y_t^b,\bar Z_t^b,\bar U_t^b)}$, where $\smash{\bar Y_t^b}$ is the corresponding Ornstein--Uhlenbeck process.
\end{proof}

\subsection{State and sensitivity approximation}
\label{app:state-approximation-proof}

We next bound the error incurred when replacing expectations over the mean-field particles in \eqref{eq:primitive-coupled-mean-field} by empirical averages.
The following result also allows for the possibility that the receiving particle is itself included in the empirical average.

\begin{lemma}
\label{lem:primitive-empirical}
Let $q\ge2$ and suppose that, conditionally on $W$, the random variables $V_1,\ldots,V_m$ are independent with common law $\smash{\Law(V\mid W)}$.
Let $\smash{\Phi}$ be a vector- or tensor-valued function such that $b=\smash{\|\Phi(W,V)\|_{L^q}}<\smash{\infty}$.
Then there exists $\smash{C_q<\infty}$, independent of $m$, such that
\begin{equation}
\Big\|\frac1m\sum_{j=1}^m\Phi(W,V_j)-\E[\Phi(W,V)\mid W]\Big\|_{L^q}
\le \frac{C_qb}{\sqrt m}.
\label{particle:eq-empirical-bound}
\end{equation}
Suppose, in addition, that $V$ and $W$ are independent, take values in the same space and satisfy $\smash{\|\Phi(W,W)\|_{L^q}}<\smash{\infty}$.
If we replace $V_1$ by $W$ in the empirical average, we have
\begin{equation}
\Big\|\frac1m\big(\Phi(W,W)+\sum_{j=2}^m\Phi(W,V_j)\big)-\E[\Phi(W,V)\mid W]\Big\|_{L^q}
\le \frac{C_qb}{\sqrt m}+\frac{\|\Phi(W,W)\|_{L^q}}{m}.
\label{particle:eq-self-bound}
\end{equation}
\end{lemma}

\begin{proof}
Let $\smash{\xi_j}=\smash{\Phi(W,V_j)-\E[\Phi(W,V)\mid W]}$, so that $\smash{\|\xi_j\|_{L^q}\le2b}$ by Jensen's inequality.
Conditionally on $W$, the $\smash{\xi_j}$ are independent and centred.
Applying the conditional Marcinkiewicz--Zygmund inequality \citep{chow1997probability} to each coordinate and taking expectations gives
\[
\Big\|\sum_{j=1}^m\xi_j\Big\|_{L^q}
\le C_q\Big\|\sum_{j=1}^m\|\xi_j\|^2\Big\|_{L^{q/2}}^{1/2}
\le C_q\Big(\sum_{j=1}^m\|\xi_j\|_{L^q}^2\Big)^{1/2}
\le C_q\sqrt m\,b,
\]
where we have used Minkowski's inequality with $\smash{q/2\ge1}$ in the second step.
Dividing by $m$ gives \eqref{particle:eq-empirical-bound}.
Replacing $V_1$ by $W$ changes the empirical average in \eqref{particle:eq-empirical-bound} by $\smash{m^{-1}(\Phi(W,W)-\Phi(W,V_1))}$.
Thus \eqref{particle:eq-self-bound} follows from the triangle inequality and $\smash{b/m}\le \smash{b/\sqrt m}$.
\end{proof}

We now show how differences in the initial conditions and the empirical errors in \Cref{lem:primitive-empirical} affect the states and their first two sensitivities.

\begin{lemma}
\label{lem:primitive-augmented-comparison}
Consider, at fixed $\smash{\theta}$, two systems driven by the same Brownian motions, with states and sensitivities $\smash{(X_t,Z_t,U_t)}$ and $\smash{(X'_t,Z'_t,U'_t)}$.
If both systems are finite with the same population sizes, or both are mean-field systems, set $\smash{d=0}$.
If the first system is finite and the second consists of independent copies of the mean-field particles and their sensitivities for each species, as in \eqref{eq:primitive-virtual-system}--\eqref{eq:primitive-coupled-mean-field}, set $d=\smash[b]{\sum_{b\in\mathcal B}M_b^{-1/2}}$, where $\mathcal B$ is the set of source species defined in \Cref{thm:primitive-state-tangent-poc}.
Let $\smash{\Delta V_t}=\smash{V_t-V'_t}$ for $V=\smash{X,Z,U}$.
Define, for $q\ge1$,
\begin{equation}
R_q(t)=|\Delta X_t|_{q,h,M},\qquad
D_q(t)=|\Delta Z_t|_{q,h,M},\qquad
E_q(t)=|\Delta U_t|_{q,h,M},
\label{particle:eq-error-norms}
\end{equation}
where we use the norm $\smash{|\cdot|_{q,h}}$ in \eqref{eq:primitive-mean-field-norms} when comparing two mean-field systems.
Suppose the states and sensitivities of both systems satisfy the moment bounds in \eqref{particle:eq-all-moments}.
Then, for every $q\ge2$, there exists $\smash{C_q<\infty}$, independent of the population sizes, such that, for all $t\ge0$,
\begin{align}
R_q(t)&\le e^{-\kappa t}R_q(0)+C_qd,
\label{particle:eq-coupled-state}\\
D_q(t)&\le e^{-\kappa t}\big[D_q(0)+C_qtR_{2q}(0)\big]+C_qd,
\label{particle:eq-coupled-first}\\
E_q(t)&\le e^{-\kappa t}\big[E_q(0)+C_qt\{R_{2q}(0)+D_{2q}(0)\}+C_qt^2R_{4q}(0)\big]+C_qd.
\label{particle:eq-coupled-second}
\end{align}
\end{lemma}

\begin{proof}
For a receiving particle $\smash{(a,i)}$ and a source particle $\smash{(b,j)}$, define $\smash{\chi_t=(X_t^{a,i},X_t^{b,j})},\allowbreak\; \smash{P_t=(Z_t^{a,i},Z_t^{b,j})},\allowbreak\; \smash{Q_t=(U_t^{a,i},U_t^{b,j})}$.
We use primes for the second system and $\smash{\Delta}$ for differences, as in the statement.
Before averaging over species $\smash{b}$, the interaction term in the drift is $\smash{K_{ab}(\theta,\chi_t)}$, as in \eqref{eq:drift}.
By \eqref{eq:primitive-tangent-system} and \eqref{eq:second-tangent-equation}, the corresponding terms in the sensitivity equations are
\begin{align}
\Phi_t^{(1)}&=D_\theta K_{ab}+D_\chi K_{ab}\,P_t,\notag\\
\Phi_t^{(2)}[v,w]&=D_{(\theta,\chi)}^2K_{ab}[(v,P_tv),(w,P_tw)]+D_\chi K_{ab}\,Q_t[v,w],
\label{particle:eq-second-summand}
\end{align}
where $\smash{v,w\in\R^p}$, $\smash{D_\chi}$ denotes differentiation in both state variables, and the derivatives are evaluated at $\smash{(\theta,\chi_t)}$.

To compare the finite and mean-field systems, we add and subtract the empirical averages of the interaction terms evaluated at the mean-field particles and their sensitivities.
For example, the difference between the contributions of species $\smash{b}$ to the drifts in the particle system \eqref{eq:primitive-virtual-system} and the mean-field system \eqref{eq:primitive-coupled-mean-field} can be written as
\begin{equation}
\begin{aligned}
&\frac1{M_b}\sum_{j=1}^{M_b}
\big[K_{ab}(\theta,X_t^{a,i},X_t^{b,j})
-K_{ab}(\theta,\bar X_t^{a,i},\bar X_t^{b,j})\big]\\[-2mm]
&\quad+\Big[\frac1{M_b}\sum_{j=1}^{M_b}
K_{ab}(\theta,\bar X_t^{a,i},\bar X_t^{b,j})
-\int K_{ab}(\theta,\bar X_t^{a,i},y)\,\rho_t^b(\dd y)\Big].
\end{aligned}
\label{particle:eq-interaction-decomposition}
\end{equation}
The first term accounts for the differences between the coupled particles, while the second is the error incurred by replacing the expectation over the mean-field source particle by an empirical average.
The same decomposition applies to the sensitivity terms in \eqref{particle:eq-second-summand}.

We first bound the errors in the empirical averages.
To do so, we can apply \Cref{lem:primitive-empirical} with $W=\smash{(\bar X_t^{a,i},\bar Z_t^{a,i},\bar U_t^{a,i})}$.
For $\smash{b\ne a}$, the $\smash[b]{(\bar X_t^{b,j},\bar Z_t^{b,j},\bar U_t^{b,j})}$, $j=\smash{1,\ldots,M_b}$, are i.i.d.\ and independent of $W$, so the bound in \eqref{particle:eq-empirical-bound} applies.
For $\smash{b=a}$, the term with $\smash{j=i}$ involves the receiving particle itself, so the bound in \eqref{particle:eq-self-bound} applies after relabelling.
By \Cref{ass:regularity} and the moment bounds in \eqref{particle:eq-all-moments}, all three summands have uniformly bounded $L^q$ norms, including for self-interactions.
Thus, for each species $\smash{b}$, the error in each empirical average is at most $\smash{C_qM_b^{-1/2}}$ in $L^q$.
For $\smash{b\notin\mathcal B}$, these errors vanish since $K_{ab}$ is independent of the source state on a neighbourhood of $\mathcal K$.
Summing over $\smash{b}$ gives a bound of $\smash{C_qd}$.

The two remaining cases are straightforward.
When comparing two finite systems with the same population sizes, we simply compare the corresponding summands in the two empirical averages.
When comparing two mean-field systems, we take each source expectation over an independent copy of the coupled source particles and their sensitivities.
In both cases, there is no empirical approximation error, allowing us to set $\smash{d=0}$ for the corresponding statements in \Cref{lem:primitive-augmented-comparison}.

We can now establish the required bounds, beginning with the one for the states in \eqref{particle:eq-coupled-state}.
First, since the two systems are driven by the same Brownian motions, the noise cancels in $\smash{\Delta X_t}$.
Applying the mean-value formula as in \eqref{particle:eq-state-linearisation} gives an equation of the form \eqref{particle:eq-linear-comparison-system} for $\smash{\Delta X_t}$, with the error in the empirical averages as the forcing term.
The desired bound thus follows from \eqref{particle:eq-weighted-comparison}, since $\smash{\int_0^te^{-\kappa(t-s)}\,\dd s}\le\smash{1/\kappa}$.

We now turn to the bounds on the sensitivities in \eqref{particle:eq-coupled-first} and \eqref{particle:eq-coupled-second}.
To do so, we first vary the states in \eqref{particle:eq-second-summand} from $\smash{\chi'_t}$ to $\chi_t$, holding $\smash{P'_t}$ and $\smash{Q'_t}$ fixed.
By \Cref{ass:regularity}, all derivatives of $K_{ab}$ through order three involving at least one state variable are bounded.
Applying the mean-value formula and then varying the sensitivities from $\smash{(P'_t,Q'_t)}$ to $\smash{(P_t,Q_t)}$ gives
\begin{align}
\|\Delta\Phi_t^{(1)}-D_\chi K_{ab}\,\Delta P_t\|
&\le C|\Delta\chi_t|(1\!+\!\|P'_t\|),
\label{particle:eq-first-error}\\
\|\Delta\Phi_t^{(2)}-D_\chi K_{ab}\,\Delta Q_t\|
&\le C|\Delta\chi_t|(1\!+\!\|P'_t\|^2+\|Q'_t\|) + C\|\Delta P_t\|(1\!+\!\|P_t\|+\|P'_t\|),
\label{particle:eq-second-error}
\end{align}
where the derivatives are evaluated at $\smash{(\theta,\chi_t)}$, and the last term in \eqref{particle:eq-second-error} follows by varying the two arguments of the bilinear map $\smash[t]{D_{(\theta,\chi)}^2K_{ab}}$ one at a time.
The same bounds hold for the confinement $\smash{f_a}$, with the source variables omitted.

After averaging over the source particles, the norms $\smash{|\cdot|_{q,h,M}}$ of the remainders in \eqref{particle:eq-first-error} and \eqref{particle:eq-second-error} are bounded by $\smash{C_qR_{2q}(t)}$ and $\smash{C_q(R_{2q}(t)+D_{2q}(t))}$, respectively.
In particular, these bounds follow from Jensen's inequality for the average over $j$, the moment bounds in \Cref{prop:primitive-moments} and H\"older's inequality over both the probability space and the particle indices.
For example, for the product term $\smash{|\Delta\chi_t|\|P'_t\|^2}$ in \eqref{particle:eq-second-error}, we have that
\[
\begin{aligned}
\textstyle \big(\frac1{M_aM_b}\sum_{i,j}\E\big[|\Delta\chi_t|^q\|P'_t\|^{2q}\big]\big)^{\frac{1}{q}}
&\le \textstyle  \big(\frac1{M_aM_b}\sum_{i,j}\E|\Delta\chi_t|^{2q}\big)^{\frac{1}{2q}}
\big(\frac1{M_aM_b}\sum_{i,j}\E\|P'_t\|^{4q}\big)^{\frac{1}{2q}}\\
&\le C_q R_{2q}(t).
\end{aligned}
\]
This explains the need for moments of order $4q$ of the first sensitivities.
Meanwhile, the linear terms in the equations for $\smash{\Delta Z_t}$ and $\smash{\Delta U_t}$ satisfy \eqref{particle:eq-a-b-conditions}, as in the equation for $\smash{\Delta X_t}$.
Thus, including the errors in the empirical averages, \eqref{particle:eq-weighted-comparison} gives
\begin{align}
D_q(t)&\le e^{-\kappa t}D_q(0)+C_q\int_0^te^{-\kappa(t-s)}R_{2q}(s)\,\dd s+C_qd,
\label{particle:eq-first-integral-bound}\\
E_q(t)&\le e^{-\kappa t}E_q(0)+C_q\int_0^te^{-\kappa(t-s)}\big(R_{2q}(s)+D_{2q}(s)\big)\,\dd s+C_qd.
\label{particle:eq-second-integral-bound}
\end{align}
Substituting \eqref{particle:eq-coupled-state} into \eqref{particle:eq-first-integral-bound} gives \eqref{particle:eq-coupled-first}.
Substituting \eqref{particle:eq-coupled-state} and \eqref{particle:eq-coupled-first} into \eqref{particle:eq-second-integral-bound} gives \eqref{particle:eq-coupled-second}, using
\[
\int_0^te^{-\kappa(t-s)}s^je^{-\kappa s}\,\dd s
=\frac{t^{j+1}}{j+1}e^{-\kappa t},\qquad j=0,1.\qedhere
\]
\end{proof}

Finally, by combining \Cref{prop:primitive-moments} and \Cref{lem:primitive-augmented-comparison}, we can establish the uniform-in-time approximation results given in \Cref{sec:first-sensitivities}.

\begin{proof}[Proof of \Cref{thm:primitive-state-tangent-poc}]
First, the moment bound in \eqref{eq:primitive-tangent-uniform-bound} follows directly from \eqref{particle:eq-all-moments} and its mean-field counterpart.
For \eqref{eq:primitive-state-tangent-poc}, the coupled particles start from the same initial states, with all sensitivities initialised at zero.
Thus $\smash[t]{R_q(0)}=\smash{D_q(0)}=\smash{E_q(0)}=0$ for every $q\ge2$, and applying \Cref{lem:primitive-augmented-comparison} with $\smash{d=\smash[b]{\sum_{b\in\mathcal B}M_b^{-1/2}}}$ gives the result.
Both bounds hold uniformly on $\mathcal K$.

It remains to identify the sensitivities with the parameter derivatives of the states.
For the finite system, we first remove the additive noise so that we can apply standard results on the differentiability of solutions of ODEs with respect to parameters.
In particular, subtracting $\smash{\sigma\widetilde B_t}$ from $X_t$ in \eqref{eq:primitive-virtual-system} gives an ODE for each realisation of the Brownian motions.
Since $\sigma$ is independent of $\smash{\theta}$, the parameter derivatives of $\smash{X_t-\sigma\widetilde B_t}$ coincide with those of $X_t$.

Differentiating once and twice with respect to $\smash{\theta}$ thus gives \eqref{eq:primitive-tangent-system} and \eqref{eq:second-tangent-equation} with $\smash{\theta_t\equiv\theta}$ and $\smash{Z_0}=\smash{U_0}=0$, since the initial states are independent of $\smash{\theta}$.
The states and their derivatives are continuous in $\smash{\theta}$ almost surely, and the higher moment bounds in \eqref{particle:eq-all-moments} give continuity in $L^q$ by uniform integrability.
Writing the parameter explicitly, for $\smash{v,w\in\R^p}$ with $\smash{[\theta,\theta+v]\subset\mathcal K}$, we have that
\begin{equation}
\begin{aligned}
X_t^{\theta+v}-X_t^\theta
=\int_0^1 Z_t^{\theta+sv}v\,\dd s,  \qquad 
(Z_t^{\theta+v}-Z_t^\theta)w =\int_0^1 U_t^{\theta+sv}[v,w]\,\dd s.
\end{aligned}
\label{eq:primitive-parameter-identities}
\end{equation}
By the $L^q$ continuity of $\smash{Z_t^\theta}$ and $\smash{U_t^\theta}$, the identities in \eqref{eq:primitive-parameter-identities} give $\smash{D_\theta X_t^\theta=Z_t^\theta}$ and $\smash{D_\theta^2 X_t^\theta}=\smash{U_t^\theta}$ in $L^q$.

To establish the corresponding derivative identities for the mean-field system, we let $\smash{M_a\to\infty}$ for every species $a$, keeping the initial distribution of each species fixed.
To compare systems of different sizes, construct them on a common probability space, using the same initial state and Brownian motion for each particle $\smash{(a,i)}$ whenever it is present in the system.
Since the mean-field laws are independent of the population sizes, the mean-field particle $\smash{\bar X_t^{a,i}}$ and its sensitivities are then the same for all population sizes with $\smash{M_a\ge i}$.
By exchangeability of the coupled pairs within each species, the average in \eqref{eq:primitive-state-tangent-poc} equals the corresponding moment for any one particle.
Hence $\smash{X_t^{a,i},Z_t^{a,i},U_t^{a,i}}$ converge in $L^q$ to $\smash{\bar X_t^{a,i},\bar Z_t^{a,i},\bar U_t^{a,i}}$, respectively, uniformly in $\smash{\theta\in\mathcal K}$.
This uniform convergence preserves continuity in $\smash{\theta}$ and allows us to pass to the limit in \eqref{eq:primitive-parameter-identities}, giving the required derivatives.
\end{proof}

\begin{remark}
\label{rem:empirical-laws}
By using the same coupling at $\smash{\theta_*}$, we obtain the convergence of the empirical laws stated in \Cref{sec:mean-field}.
In this case, $\smash{X_t^{a,i}}$ denotes a physical particle and $\smash{\bar X_t^{a,i}}$ its coupled mean-field counterpart.
We now assume that the initial states are independent, with a fixed law of finite second moment within each species.
For any bounded Lipschitz function $\smash{\varphi:\R^{d_a}}\to\R$, we add and subtract the empirical average of $\varphi$ over the independent mean-field particles to obtain
\begin{align*}
\|\mu_t^{a,N_a}(\varphi)\!-\!\rho_t^{a,\theta_*}(\varphi)\|_{L^2}
&\!\le\! \Big\|\frac1{N_a}\sum_{i=1}^{N_a}
\big(\varphi(X_t^{a,i})\!-\!\varphi(\bar X_t^{a,i})\big)\Big\|_{L^2}\!\!\!+\!\!\Big\|\frac1{N_a}\sum_{i=1}^{N_a}\varphi(\bar X_t^{a,i})
\!-\!\E[\varphi(\bar X_t^{a,1})]\Big\|_{L^2}\\
&\le C\Lip(\varphi)\sum_{b\in\mathcal B}N_b^{-1/2}
+\|\varphi\|_\infty N_a^{-1/2},
\end{align*}
uniformly in $t\geq 0$.
The first term follows from the proof of the bound for the states in \Cref{lem:primitive-augmented-comparison}, with $\smash{\boldsymbol N}$ in place of $\smash{\boldsymbol M}$ and $\smash{q=2}$.
In particular, for the states alone, the moment and empirical bounds used in this argument require only second moments, since the drift and interaction kernels have at most linear growth.
Meanwhile, the second term follows from independence of the $N_a$ mean-field particles of species $a$ and remains present even when $\smash{a\notin\mathcal B}$.
\end{remark}

\subsection{Stationary approximation and parameter differentiation}
\label{app:stationary-approximation-proof}

We now establish the existence and uniqueness of the invariant laws of the virtual and mean-field systems, together with exponential convergence to these laws.

\begin{proof}[Proof of \Cref{prop:primitive-augmented-ergodicity}]
We begin by constructing stationary versions of the virtual and mean-field systems.
Let $\smash{(\widetilde B_t^{a,i})_{t\in\R}}$ be independent two-sided Brownian motions, one for each particle $\smash{(a,i)}$.
We initialise the coupled virtual and mean-field systems \eqref{eq:primitive-virtual-system}--\eqref{eq:primitive-coupled-mean-field} at time $-T$ with all states and sensitivities equal to zero, using the same Brownian motions for every $\smash{T>0}$.
For $V=\smash{X,Z,U}$, write $\smash{V_t^T}$ and $\smash{\bar V_t^T}$ for the resulting virtual and mean-field quantities at time $\smash{t\ge-T}$.

For $\smash{T'>T}$, the system started at $\smash{-T'}$ has moments of every order at time $-T$, bounded independently of $T$ and $\smash{T'}$ according to the bound \eqref{particle:eq-all-moments} in \Cref{prop:primitive-moments}.
Thus, comparing the two virtual systems over $\smash{[-T,0]}$ using \eqref{particle:eq-coupled-state}--\eqref{particle:eq-coupled-second} from \Cref{lem:primitive-augmented-comparison} with $\smash{d=0}$ gives, for every $q\ge2$,
\begin{equation}
\sup_{\theta\in\mathcal K}|V_0^{T'}-V_0^T|_{q,h,M}
\le C_q(1+T)^2e^{-\kappa T},
\label{eq:second-pullback-bound}
\end{equation}
with the same bound for the mean-field systems in the norm $\smash{|\cdot|_{q,h}}$ of \eqref{eq:primitive-mean-field-norms}.
It follows from \eqref{eq:second-pullback-bound} that $\smash{V_0^T}$ and $\smash{\bar V_0^T}$ converge in $L^q$ as $\smash{T\to\infty}$, uniformly in $\smash{\theta\in\mathcal K}$, to limits $\smash{V_{0,\mathrm{stat}}}$ and $\smash[b]{\bar V_{0,\mathrm{stat}}}$ with moments of every order.

To see that the limiting laws are invariant, initialise both systems at time zero with these limits, which depend only on the Brownian motions up to time zero.
For each $t\ge0$, applying \Cref{lem:primitive-augmented-comparison} on $\smash{[0,t]}$ with $\smash{d=0}$ gives $\smash{V_t^T}\to \smash{V_{t,\mathrm{stat}}}$ in $L^q$ as $\smash{T\to\infty}$.
Meanwhile, by stationarity of the Brownian increments, we have
$
\Law(X_t^T,Z_t^T,U_t^T)=\Law(X_0^{T+t},Z_0^{T+t},U_0^{T+t}).
$
Letting $\smash{T\to\infty}$ and using the $L^q$ convergence established above on the left-hand side and \eqref{eq:second-pullback-bound} on the right-hand side, we obtain
$
\Law(X_{t,\mathrm{stat}},Z_{t,\mathrm{stat}},U_{t,\mathrm{stat}})
=\Law(X_{0,\mathrm{stat}},Z_{0,\mathrm{stat}},U_{0,\mathrm{stat}}).
$
This establishes invariance of the joint law of the virtual states and sensitivities.

The same argument applied jointly to the virtual and mean-field systems shows that their coupling is stationary.
Each mean-field particle and its sensitivities depend only on its own Brownian path, so the mean-field particles remain independent in the limit.
Using independent Brownian motions for the physical system and the two virtual systems gives the product invariant law described in \Cref{sec:adaptive-notation}.

We next establish exponential convergence to stationarity.
To do so, we couple each system with a copy initialised from its invariant law and driven by the same Brownian motions.
Applying \eqref{particle:eq-coupled-state}--\eqref{particle:eq-coupled-second} from \Cref{lem:primitive-augmented-comparison} with $\smash{d=0}$ gives, for every $q\ge2$, $\smash{0<\lambda<\kappa}$ and $V=\smash{X,Z,U}$,
\begin{equation}
|V_t-V_{t,\mathrm{stat}}|_{q,h,M}
\le C_q(1+t)^2e^{-\kappa t}
\le C_{q,\lambda}e^{-\lambda t},
\qquad t\ge0,
\label{eq:primitive-stationary-convergence}
\end{equation}
with the analogous bound for the mean-field system in the norm $\smash{|\cdot|_{q,h}}$.
By \Cref{prop:primitive-moments}, the constants are independent of the population sizes provided the initial states and sensitivities satisfy the uniform moment bounds therein.

It remains to establish uniqueness of the invariant laws.
For the finite system, \eqref{eq:primitive-stationary-convergence} implies convergence in law to the same limit from every deterministic initial condition.
Integrating against any invariant initial law and applying bounded convergence to bounded continuous test functions proves uniqueness.
For the mean-field system, if we start from any invariant tuple with moments of every order, \eqref{eq:primitive-stationary-convergence} and stationarity imply that this tuple coincides with the one constructed above.
\end{proof}

We now use the construction in the proof of \Cref{prop:primitive-augmented-ergodicity} to extend the uniform-in-time approximation bound of \Cref{thm:primitive-state-tangent-poc} to stationarity.

\begin{proof}[Proof of \Cref{cor:stationary-poc}]
Consider the coupled virtual and mean-field systems initialised at time $-T$ as in the proof of \Cref{prop:primitive-augmented-ergodicity}.
Since the corresponding particles start from the same initial states, with all sensitivities initialised at zero, \eqref{eq:primitive-state-tangent-poc} in \Cref{thm:primitive-state-tangent-poc} gives, for every $q\ge2$ and $V=\smash{X,Z,U}$,
\[
\sup_{\theta\in\Theta}|V_0^T-\bar V_0^T|_{q,h,M}
\le C_q\sum_{b\in\mathcal B}M_b^{-1/2},
\]
where $\smash{C_q}$ is independent of $T$ and the population sizes.
By \eqref{eq:second-pullback-bound}, cf. the proof of \Cref{prop:primitive-augmented-ergodicity}, and its mean-field counterpart, $\smash{V_0^T}$ and $\smash{\bar V_0^T}$ converge in $L^q$ to their stationary counterparts as $\smash{T\to\infty}$, uniformly in $\smash{\theta\in\Theta}$.
Passing to the limit gives \eqref{eq:stationary-poc}.
The same argument for the states at $\smash{\theta_*}$ gives the corresponding bound for the physical particles.
\end{proof}

Finally, we establish differentiability of the stationary states with respect to the parameter and justify differentiation under the expectation.

\begin{proof}[Proof of \Cref{prop:stationary-derivatives}]
Since the states and sensitivities all start from zero at time $-T$, the two integral identities in \eqref{eq:primitive-parameter-identities}, cf. the proof of \Cref{thm:primitive-state-tangent-poc}, hold at time zero.
By \eqref{eq:second-pullback-bound} and its mean-field counterpart, the states and sensitivities converge in $L^q$ uniformly on $\mathcal K$ as $\smash{T\to\infty}$.
Passing to the limit in \eqref{eq:primitive-parameter-identities} and its mean-field counterpart shows that the stationary virtual and mean-field states are twice continuously differentiable in $\smash{\theta}$ as $L^q$ random variables, with derivatives equal to their first and second sensitivities.

To justify differentiation under the expectation, write $\smash{X_{\mathrm{stat}}^\theta}$ for either stationary state at time zero, with sensitivities $\smash[t]{Z_{\mathrm{stat}}^\theta}$ and $\smash[t]{U_{\mathrm{stat}}^\theta}$.
For $\smash{\psi}$ as defined in \Cref{prop:stationary-derivatives}, let $\smash{x_s}=\smash{X_{\mathrm{stat}}^\theta+s\Delta X}$, where $\smash{\Delta X}=\smash[b]{X_{\mathrm{stat}}^{\theta+v}-X_{\mathrm{stat}}^\theta}$.
By the mean-value formula, we have that
\begin{equation}
\psi_{\theta+v}(X_{\mathrm{stat}}^{\theta+v})-\psi_\theta(X_{\mathrm{stat}}^\theta)
=\int_0^1\big[D_\theta\psi_{\theta+sv}(x_s)v+D_x\psi_{\theta+sv}(x_s)\Delta X\big]\,\dd s.
\label{particle:eq-stationary-increment}
\end{equation}
By continuity, polynomial growth and the uniform moment bounds in \Cref{prop:primitive-augmented-ergodicity}, the two derivatives in the integrand converge in $\smash{L^2}$ to their values at $\smash{(\theta,X_{\mathrm{stat}}^\theta)}$ as $v\to0$, uniformly in $\smash{s\in[0,1]}$.
Since $\smash{\Delta X}=\smash{Z_{\mathrm{stat}}^\theta v+o_{L^2}(|v|)}$, taking expectations in \eqref{particle:eq-stationary-increment} and applying the Cauchy--Schwarz inequality gives the identity in \Cref{prop:stationary-derivatives}.

If $\smash{\psi}$ is twice continuously differentiable with derivatives of at most polynomial growth, we apply the same argument to the function $\smash{(\theta,x,z)\mapsto D_\theta\psi_\theta(x)v+D_x\psi_\theta(x)zv}$.
For $\smash{v,w\in\R^p}$, we obtain
\begin{equation}
D_\theta^2\E[\psi_\theta(X_{\mathrm{stat}}^\theta)][v,w]
=\E\big[D_{(\theta,x)}^2\psi_\theta[(v,Z_{\mathrm{stat}}^\theta v),(w,Z_{\mathrm{stat}}^\theta w)]
+D_x\psi_\theta\,U_{\mathrm{stat}}^\theta[v,w]\big],
\label{eq:stationary-second-derivative-identity}
\end{equation}
where the derivatives of $\smash{\psi}$ are evaluated at $\smash{(\theta,X_{\mathrm{stat}}^\theta)}$.
In particular, taking $\smash{\psi_\theta(y)}=\smash{K_{ab}(\theta,x,y)}$ for fixed $x$ in \eqref{eq:stationary-second-derivative-identity} and using \eqref{eq:stationary-drift} gives
\begin{equation}
\begin{aligned}
D_\theta^2\bar b_{a,\theta}(x)[v,w]
&=D_\theta^2f_a(\theta,x)[v,w]\\
&\quad+\sum_b\E\big[D_{(\theta,y)}^2K_{ab}[(v,\bar Z_{\mathrm{stat}}^bv),(w,\bar Z_{\mathrm{stat}}^bw)]
+D_yK_{ab}\,\bar U_{\mathrm{stat}}^b[v,w]\big],
\end{aligned}
\label{eq:second-beta-identity}
\end{equation}
where the kernel derivatives are evaluated at $\smash{(\theta,x,\bar X_{\mathrm{stat}}^b)}$.
Using \eqref{eq:finite-virtual-drift} gives the same expression for $\smash{\bar b_{a,\theta}^{\boldsymbol M}}$, with each stationary mean-field particle and its sensitivities replaced by their virtual counterparts.
\end{proof}

%% file: 11b_objective_proofs.tex
\section{Proofs for the finite-population objective}
\label{app:objective-proofs}
We now establish results relating to the finite-population objective $\smash{\cJ_{\boldsymbol N,\boldsymbol M}}$. 
We first prove the mean score identity in \Cref{prop:surrogate}, before bounding the differences between the finite-population and mean-field objectives and their first two derivatives, as in \Cref{cor:second-gradient-hessian}.
Throughout this appendix, the constants may depend on the total weights $w_a$, but are independent of the population sizes, the numbers of observed particles and the individual weights with these totals.

\subsection{The mean score}
\label{app:surrogate-proof}

We first give an alternative representation of the finite-population objective $\smash{\cJ_{\boldsymbol N,\boldsymbol M}}$.
For each observed particle $\smash{(a,i)}$ at stationarity, write
\begin{equation}
x=X^{a,i},\qquad c=b_a(\theta_*,x,\boldsymbol\mu^{\boldsymbol N}),\qquad
R=\bar b_{a,\theta}^{\boldsymbol M}(x)-c.
\label{eq:stationary-residual}
\end{equation}
By exchangeability within each species, we may then rewrite the finite-population objective in the form
\begin{equation}
\cJ_{\boldsymbol N,\boldsymbol M}(\theta)
=\frac12\sum_{a,i}w_{a,i}\E\|R\|_{A_a^{-1}}^2.
\label{eq:weighted-residual-objective}
\end{equation}
Since $\smash{\bar b_{a,\theta}^{\boldsymbol M}(x)}$ is a function of $x$ alone, we have $\smash{\E[R\mid x]}=\smash{\bar b_{a,\theta}^{\boldsymbol M}(x)-\E[c\mid x]}$.
Applying the conditional variance decomposition to $R$ given $x$ in \eqref{eq:weighted-residual-objective} thus gives \citep[cf.][Proposition~4.8]{sharrock2026recursive}
\begin{equation}
\cJ_{\boldsymbol N,\boldsymbol M}(\theta)
=\frac12\sum_{a,i}w_{a,i}\E\big\|\bar b_{a,\theta}^{\boldsymbol M}(x)-\E[c\mid x]\big\|_{A_a^{-1}}^2+\mathrm{constant},
\label{eq:surrogate-conditional}
\end{equation}
where the constant is $\smash{\tfrac12\sum_{a,i}w_{a,i}\E\|c-\E[c\mid x]\|_{A_a^{-1}}^2}$ and is independent of $\smash{\theta}$.
We now relate the gradient of $\smash{\cJ_{\boldsymbol N,\boldsymbol M}}$ to the mean score for two independent virtual systems.

\begin{proof}[Proof of \Cref{prop:surrogate}]
Let $\smash{R_r}=\smash{\widehat b_{a,\theta}^{(r)}(x)-c}$ for $\smash{r=1,2}$.
Since the two virtual systems are independent of one another and of the physical system, $R_1$ and $R_2$ are conditionally independent given $\smash{(x,c)}$.
Moreover, according to \eqref{eq:finite-virtual-drift}, their common conditional mean is equal to $R$.
Thus, by conditional independence and the tower property, we have that
$
\E[R^\top A_a^{-1}R]=\E[\E[R_1\mid x,c]^\top A_a^{-1}\E[R_2\mid x,c]]=\E[\E[R_1^\top A_a^{-1}R_2\mid x,c]]=\E[R_1^\top A_a^{-1}R_2].
$
Using the definition of the weighted norm and substituting the above expression into \eqref{eq:weighted-residual-objective}, we thus arrive at
\[
\cJ_{\boldsymbol N,\boldsymbol M}(\theta)
=\frac12\sum_{a,i}w_{a,i}\E\big[R_1^\top A_a^{-1}R_2\big].
\]
Using the stationary construction of \Cref{prop:stationary-derivatives} independently for each virtual system, we may differentiate under the expectation.
By \eqref{eq:virtual-drift-sensitivity}, we have that $\smash{D_\theta R_1}=\smash{\widehat G_{a,\theta}^{(1)}(x)}$.
Thus, since the two terms in the product rule agree by symmetry, we have that
\begin{equation}
\nabla\cJ_{\boldsymbol N,\boldsymbol M}(\theta)
=\sum_{a,i}w_{a,i}\E\big[(\widehat G_{a,\theta}^{(1)}(x))^\top A_a^{-1}R_2\big].
\label{eq:two-bank-gradient}
\end{equation}

Meanwhile, substituting the dynamics of the observed particles in \eqref{eq:model} into the score in \eqref{eq:main-algorithm} and taking expectations, we obtain
\begin{equation}
\label{eq:E-S-t}
\E[S_t]
=t\sum_{a,i}w_{a,i}\E\Bigl[
(\widehat G_{a,\theta}^{(1)}(x))^\top A_a^{-1}
\bigl(c-\widehat b_{a,\theta}^{(2)}(x)\bigr)\Bigr]
=-t\sum_{a,i}w_{a,i}\E\bigl[
(\widehat G_{a,\theta}^{(1)}(x))^\top A_a^{-1}R_2\bigr],
\end{equation}
since the drift has constant expectation by stationarity and the stochastic integral has mean zero by the moment bounds in \Cref{prop:primitive-augmented-ergodicity}.
Comparing \eqref{eq:two-bank-gradient} and \eqref{eq:E-S-t} immediately gives \eqref{eq:mean-score}.
\end{proof}

We now show that using only one virtual system introduces an additional variance term into the objective.

\begin{proposition}
\label{prop:onebank}
Under the assumptions of \Cref{prop:surrogate}, suppose that the first virtual system is used to compute both the predicted drift and its derivative.
Then \eqref{eq:mean-score} holds with $\smash{\cJ_{\boldsymbol N,\boldsymbol M}}$ replaced by
\begin{equation}
\check{\cJ}_{\boldsymbol N,\boldsymbol M}(\theta)
=\cJ_{\boldsymbol N,\boldsymbol M}(\theta)+\frac12\sum_{a,i}w_{a,i}
\E\big\|\widehat b_{a,\theta}^{(1)}(x)-\bar b_{a,\theta}^{\boldsymbol M}(x)\big\|_{A_a^{-1}}^2.
\label{eq:one-bank-objective}
\end{equation}
\end{proposition}

\begin{proof}
As in the proof of \Cref{prop:surrogate}, we have $\smash{\E[R_1\mid x,c]}=R$.
Since $R$ is a function of $\smash{(x,c)}$, the tower property gives
\[
\E\big[R^\top A_a^{-1}(R_1-R)\big]
=\E\big[R^\top A_a^{-1}\E[R_1-R\mid x,c]\big]=0.
\]
Thus, writing $\smash{R_1}=\smash{R+(R_1-R)}$ and expanding the squared norm, we obtain the decomposition $\smash[t]{\E\|R_1\|_{A_a^{-1}}^2} =\smash[t]{\E\|R\|_{A_a^{-1}}^2+\E\|R_1-R\|_{A_a^{-1}}^2}$.
Multiplying by $\smash{w_{a,i}/2}$, summing over the observed particles and using \eqref{eq:weighted-residual-objective}, we obtain
\begin{align*}
\frac12\sum_{a,i}w_{a,i}\E\|R_1\|_{A_a^{-1}}^2
=\cJ_{\boldsymbol N,\boldsymbol M}(\theta)
+\frac12\sum_{a,i}w_{a,i}\E\|R_1-R\|_{A_a^{-1}}^2=\check{\cJ}_{\boldsymbol N,\boldsymbol M}(\theta),
\end{align*}
where the second equality follows from \eqref{eq:one-bank-objective}, since $\smash{R_1-R}=\smash[t]{\widehat b_{a,\theta}^{(1)}(x)-\bar b_{a,\theta}^{\boldsymbol M}(x)}$.
Differentiating under the expectation as in the proof of \Cref{prop:surrogate} and using $\smash[b]{D_\theta R_1}=\smash{\widehat G_{a,\theta}^{(1)}(x)}$, we obtain
\begin{equation}
\label{eq:one-bank-gradient}
\nabla\check{\cJ}_{\boldsymbol N,\boldsymbol M}(\theta)
=\sum_{a,i}w_{a,i}\E\big[(\widehat G_{a,\theta}^{(1)}(x))^\top
A_a^{-1}R_1\big].
\end{equation}
This is precisely the expression in \eqref{eq:two-bank-gradient}, cf. the proof of \Cref{prop:surrogate}, but with $R_2$ replaced by $R_1$.
Meanwhile, using the first virtual system to compute both the predicted drift and its derivative, and proceeding as in the derivation of \eqref{eq:E-S-t}, we obtain
\begin{equation}
\label{eq:hat-S-t}
\E[S_t]
=t\sum_{a,i}w_{a,i}\E\Bigl[
(\widehat G_{a,\theta}^{(1)}(x))^\top A_a^{-1}
\bigl(c-\widehat b_{a,\theta}^{(1)}(x)\bigr)\Bigr]
=-t\sum_{a,i}w_{a,i}\E\bigl[
(\widehat G_{a,\theta}^{(1)}(x))^\top A_a^{-1}R_1\bigr].
\end{equation}
As before, comparing \eqref{eq:one-bank-gradient} and \eqref{eq:hat-S-t} yields the analogue of \eqref{eq:mean-score} with $\smash{\cJ_{\boldsymbol N,\boldsymbol M}}$ replaced by $\smash{\check{\cJ}_{\boldsymbol N,\boldsymbol M}}$.
\end{proof}

\subsection{A conditional estimate for a tagged particle}
\label{app:tagged-weak}
We now show that the stationary approximation bound for a single particle can be sharpened by averaging over the Brownian motions of all the other particles.
Recall that, by \Cref{cor:stationary-poc} and exchangeability within each species, the error in approximating a stationary mean-field particle by a virtual particle is of order at most $\smash{\delta_M}$ in $L^q$, where
\begin{equation}
\delta_M=\sum_{b\in\mathcal B}M_b^{-1/2},\qquad
\epsilon_M=\sum_{b\in\mathcal B}M_b^{-1},\qquad
\delta_M^2\le S\epsilon_M.
\label{eq:population-error-scales}
\end{equation}
We define $\smash{\delta_N}$ and $\epsilon_N$ analogously for the physical system.
We now show that the conditional mean of this error, given the Brownian path of the particle in question, is of order at most $\epsilon_M$ in $L^q$.
This sharper bound will allow us to compare expectations of smooth functions of the particles and their sensitivities in \Cref{app:objective-approximation-proof}.

For convenience, we now include the species label in the particle index $i$ and write $\smash{i\in a}$ if particle $i$ belongs to species $a$.
For each particle $i$, let $\smash{(\widetilde B_t^i)_{t\in\R}}$ denote the two-sided Brownian motion used in the stationary construction in the proof of \Cref{prop:primitive-augmented-ergodicity}.
We write $\smash{\mathcal F^i}=\smash{\sigma(\widetilde B_t^i:t\in\R)}$ for the $\sigma$-algebra generated by its entire path, and define
\begin{equation}
P_iY=\E[Y\mid\mathcal F^i],\qquad
P_{ij}Y=\E[Y\mid\mathcal F^i\vee\mathcal F^j],
\label{eq:tagged-conditioning}
\end{equation}
for any integrable random variable $Y$.
By this construction, the stationary mean-field particle indexed by $i$ and its sensitivities are $\smash{\mathcal F^i}$-measurable, whereas their virtual counterparts generally depend on the Brownian motions of the other particles as well.

\begin{lemma}
\label{lem:conditional-bias}
Suppose \Cref{ass:regularity,ass:contraction} hold.
For $\smash{r=0,1}$, let $\smash{Y_{i,t}}$ and $\smash{\bar Y_{i,t}}$ denote the stationary virtual and mean-field particles, together with their sensitivities up to order $r$, coupled as in the proof of \Cref{cor:stationary-poc}.
Write $\smash{F_{i,t}}$ and $\smash{\bar F_{i,t}}$ for their respective drifts.
Then, for every $q\ge2$, there exists $\smash{C_q<\infty}$, independent of the population sizes, such that
\begin{equation}
\sup_{\theta\in\Theta,\,t\ge0}\max_i
\Big(\|P_iY_{i,t}-\bar Y_{i,t}\|_{L^q}
+\|P_iF_{i,t}-\bar F_{i,t}\|_{L^q}\Big)
\le C_q\epsilon_M.
\label{eq:conditional-bias}
\end{equation}
The same bound holds for $\smash{r=2}$ if \Cref{ass:regularity} holds through order four.
For the physical system at $\smash{\theta_*}$, \eqref{eq:conditional-bias} holds with $\smash{r=0}$ and $\smash{\boldsymbol N}$ in place of $\smash{\boldsymbol M}$, omitting the supremum over $\smash{\theta}$ and defining $P_i$ using the physical Brownian motion of particle $i$.
\end{lemma}

\begin{proof}
We first adapt the comparison in \Cref{lem:primitive-augmented-comparison} to bound the differences between individual particles in two jointly stationary systems driven by the same Brownian motions.
We will use this comparison twice, first to bound the effect of replacing the Brownian motion of a single particle by an independent copy, and then to deduce \eqref{eq:conditional-bias} from the drift estimate \eqref{eq:conditional-drift-error} below.

Suppose that both systems have the same fixed parameter $\smash{\theta}$ and are either both finite, with the same population sizes, or both mean-field.
Write $\smash{Y_{i,t}}$ and $\smash{Y'_{i,t}}$ for the corresponding particles and their sensitivities up to order $r$, and $\smash{F_{i,t}}$ and $\smash{F'_{i,t}}$ for the respective drifts evaluated at these systems.
Suppose further that we add a forcing term $\smash{G_{i,t}}$ to the equations of the first system.
Since the two systems are driven by the same Brownian motions, we then have
\begin{equation}
\label{eq:y-diff}
\frac{\dd}{\dd t}(Y_{i,t}-Y'_{i,t})=F_{i,t}-F'_{i,t}+G_{i,t},
\qquad
\sup_{t\ge0}\max_i\|G_{i,t}\|_{L^q}\le C_qd,
\end{equation}
where the differential equation holds for almost every $t\ge0$ and we assume that the bound on the forcing term holds for some $\smash{d\ge0}$ and every $q\ge2$.
We also assume that the individual states and sensitivities of both systems have uniformly bounded moments of every order.

Let $\smash{\Delta V_{i,t}}=\smash{V_{i,t}-V'_{i,t}}$ denote the difference between the corresponding states or sensitivities of particle $i$.
We claim that, for $\smash{V=X}$ and each of the sensitivities included in the comparison,
\begin{equation}
\max_i\|\Delta V_{i,t}\|_{L^q}\le C_qd,\qquad t\ge0.
\label{eq:stationary-particle-comparison}
\end{equation}
We first consider the states themselves.
Let $\smash{v_a}=\smash{\max_{i\in a}\|\Delta X_{i,t}\|_{L^q}}$, which is independent of $t$ by joint stationarity.
In the proof of \Cref{lem:primitive-comparison}, we used the variation of constants formula to obtain \eqref{particle:eq-species-comparison}.
Applying the same argument here, but taking the maximum over particles within each species in place of the normalised $L^q$ norm, gives, for $\smash{t>0}$,
\[
v_a\le e^{-\beta_a t}v_a+
\frac{1-e^{-\beta_a t}}{\beta_a}
\Big(\sum_bL^y_{ab}v_b+C_qd\Big).
\]
Rearranging gives $\smash{\beta_av_a}\le\smash{\sum_bL^y_{ab}v_b+C_qd}$.
Now choose $a$ to maximise $\smash{v_a/h_a}$, so that $\smash{v_b}\le \smash{h_bv_a/h_a}$ for every $\smash{b}$.
By the contraction condition \eqref{eq:primitive-H-condition} in \Cref{ass:contraction}, we thus have
\[
\kappa v_a
\le\Big(\beta_a-\sum_bL^y_{ab}\frac{h_b}{h_a}\Big)v_a
\le C_qd.
\]
Since the weights $\smash{h_a}$ are fixed and strictly positive, this proves the bound in \eqref{eq:stationary-particle-comparison} for $\smash{V=X}$.

We now turn to the first and second sensitivities, using the bounds in \eqref{particle:eq-first-error} and \eqref{particle:eq-second-error} from the proof of \Cref{lem:primitive-augmented-comparison}.
For the first sensitivities, we apply H\"older's inequality to the right-hand side of \eqref{particle:eq-first-error}.
Using \eqref{eq:stationary-particle-comparison} for $\smash{V=X}$ with moment order $2q$ and the uniform moment bounds on the sensitivities gives an $L^q$ bound of $\smash{C_qd}$.
Repeating the comparison therefore gives \eqref{eq:stationary-particle-comparison} for $\smash{V=Z}$.
Similarly, using the bounds for the states and first sensitivities in \eqref{particle:eq-second-error} and repeating the comparison gives \eqref{eq:stationary-particle-comparison} for $\smash{V=U}$.
For two mean-field systems, the argument is identical, taking each source expectation over an independent copy of the coupled source particles and their sensitivities.

We now fix a particle $\smash{i\in a}$ and replace its Brownian motion by an independent copy, keeping all other Brownian motions unchanged.
Our aim is to use the general comparison just established in \eqref{eq:stationary-particle-comparison} to bound the effect of this replacement on each of the remaining particles $\smash{j\ne i}$.
To this end, let $\smash{(\widetilde B_t^{i,\prime})_{t\in\R}}$ be a two-sided Brownian motion independent of the original Brownian motions, and define
\[
\widetilde B_t^{j,(i)}=
\begin{cases}
\widetilde B_t^{i,\prime},&j=i,\\
\widetilde B_t^j,&j\ne i.
\end{cases}
\]
For each particle $j$, write $\smash{Y_{j,t}^{(i)}}$ for its stationary state and sensitivities constructed using these Brownian motions.
The key observation is that the resulting system is independent of the original Brownian path of particle $i$, whilst having the same law as the original system.
We will use this observation to bound $\smash{P_{ij}Y_{j,t}-P_jY_{j,t}}$ in terms of $\smash{Y_{j,t}-Y_{j,t}^{(i)}}$ for $\smash{j\ne i}$.

Consider now a particle $\smash{j\in b}$ with $\smash{j\ne i}$.
Let $\smash{\Phi_{ba}}$ collect the interaction kernel $K_{ba}$ and the corresponding sensitivity terms up to order $r$ in \eqref{particle:eq-second-summand}, cf. the proof of \Cref{lem:primitive-augmented-comparison}.
Since the Brownian motion of particle $j$ is unchanged, the noise cancels in the difference between the equations for $\smash{Y_{j,t}}$ and $\smash[b]{Y_{j,t}^{(i)}}$.
For the interaction with particle $i$, we separate the changes in the receiving and source particles by writing
\begin{align*}
\Phi_{ba}(Y_{j,t},Y_{i,t})-\Phi_{ba}(Y_{j,t}^{(i)},Y_{i,t}^{(i)})
&=\big[\Phi_{ba}(Y_{j,t},Y_{i,t})-\Phi_{ba}(Y_{j,t}^{(i)},Y_{i,t})\big]\\
&\quad+\big[\Phi_{ba}(Y_{j,t}^{(i)},Y_{i,t})-\Phi_{ba}(Y_{j,t}^{(i)},Y_{i,t}^{(i)})\big].
\end{align*}
The first term accounts for the change in the receiving particle and is controlled as in the derivation of \eqref{eq:stationary-particle-comparison}.
The second accounts for the change in the source particle $i$, whose Brownian motion has been replaced.
In \eqref{eq:y-diff} for $\smash{j\ne i}$, we therefore evaluate both drifts with particle $i$ fixed at $\smash{Y_{i,t}}$ and take the additional forcing term to be
$
G_{j,t}=\frac1{M_a}[\Phi_{ba}(Y_{j,t}^{(i)},Y_{i,t})-\Phi_{ba}(Y_{j,t}^{(i)},Y_{i,t}^{(i)})].
$

By \Cref{ass:regularity}, the moment bounds in \eqref{particle:eq-all-moments}, cf. \Cref{prop:primitive-moments}, and exchangeability within each species, both terms in brackets have uniformly bounded $L^q$ norms.
Moreover, if $\smash{a\notin\mathcal B}$, then $\smash{G_{j,t}=0}$ since $K_{ba}$ is independent of the source state.
Thus, $\smash{\sup_{t\ge0}\max_{j\ne i}\|G_{j,t}\|_{L^q}} \le\smash[t]{\frac{C_q}{M_a}\mathbf1_{\{a\in\mathcal B\}}}$.
Since omitting particle $i$ from the remaining source sums can only decrease their bounds, the argument leading to \eqref{eq:stationary-particle-comparison} applies to the particles $\smash{j\ne i}$ with $d=\smash{\mathbf1_{\{a\in\mathcal B\}}/M_a}$.
We therefore obtain
\begin{equation}
\max_{j\ne i}\|Y_{j,t}-Y_{j,t}^{(i)}\|_{L^q}
\le\frac{C_q}{M_a}\mathbf1_{\{a\in\mathcal B\}},
\label{eq:resampling-bound}
\end{equation}
where we take the maximum over an empty set to be zero, so that the bound also holds when $i$ is the only particle in the system.

We now use \eqref{eq:resampling-bound} to bound the effect of conditioning on the Brownian path of particle $i$.
With $P_i$ as defined in \eqref{eq:tagged-conditioning}, write
\begin{equation}
Y_{i,t}^o=P_iY_{i,t},\qquad e_{i,t}=Y_{i,t}-Y_{i,t}^o,\qquad P_ie_{i,t}=0.
\label{eq:conditional-particle}
\end{equation}
Each $\smash{Y_{i,t}^o}$ is a function of its own Brownian path, so the $\smash{Y_{i,t}^o}$ are independent across particles and, by exchangeability, identically distributed within each species.
Moreover, since $\smash{\bar Y_{i,t}}$ depends only on the Brownian path of particle $i$, we have $\smash{P_i\bar Y_{i,t}=\bar Y_{i,t}}$ and hence $\smash{e_{i,t}}=\smash{(Y_{i,t}-\bar Y_{i,t})-P_i(Y_{i,t}-\bar Y_{i,t})}$.
Thus, using the triangle inequality and conditional Jensen's inequality, we have the bound 
\begin{equation}
\begin{aligned}
\|e_{i,t}\|_{L^q}
&\le\|Y_{i,t}-\bar Y_{i,t}\|_{L^q}+\|P_i(Y_{i,t}-\bar Y_{i,t})\|_{L^q}
\le2\|Y_{i,t}-\bar Y_{i,t}\|_{L^q}\le C_q\delta_M,
\end{aligned}
\label{eq:centred-particle-bound}
\end{equation}
where the final inequality follows from the stationary approximation bound \eqref{eq:stationary-poc} in \Cref{cor:stationary-poc} and the exchangeability of the coupled particles within each species.
Since \eqref{eq:centred-particle-bound} holds for every particle, a further application of conditional Jensen's inequality gives $\smash{\|P_{ij}e_{j,t}\|_{L^q}}\le\smash{\|e_{j,t}\|_{L^q}}\le \smash{C_q\delta_M}$.
For $\smash{j\ne i}$, we can obtain a sharper bound on $\smash{P_{ij}e_{j,t}}$.
In this case, the pair consisting of $\smash{Y_{j,t}^{(i)}}$ and the Brownian path of particle $j$ is independent of the original Brownian path of particle $i$.
Thus, $\smash{P_{ij}Y_{j,t}^{(i)}}=\smash{P_jY_{j,t}^{(i)}}=\smash{P_jY_{j,t}}$, where the second equality follows since replacing the Brownian motion of particle $i$ by an independent copy leaves the joint law of particle $j$ and its Brownian motion unchanged.
It follows from the definition of $\smash{e_{j,t}}$ in \eqref{eq:conditional-particle}, conditional Jensen's inequality, and the bound in \eqref{eq:resampling-bound} that
\begin{equation}
\|P_{ij}e_{j,t}\|_{L^q}
=\|P_{ij}(Y_{j,t}-Y_{j,t}^{(i)})\|_{L^q}
\le\frac{C_q}{M_a}\mathbf1_{\{a\in\mathcal B\}}.
\label{eq:conditional-off-diagonal}
\end{equation}

We next compare $\smash{P_iF_{i,t}}$ with the mean-field drift $\smash{F_{i,t}^o}$ evaluated at the conditional means in \eqref{eq:conditional-particle}.
Let $\smash{\Psi_a}$ collect the confinement $\smash{f_a}$ and the corresponding terms up to order $r$ in the sensitivity equations \eqref{eq:primitive-tangent-system} and \eqref{eq:second-tangent-equation} in \Cref{app:approximation-constants}.
For $\smash{i\in a}$, the three drifts are given by
\begin{equation}
\begin{aligned}
F_{i,t}
&=\Psi_a(Y_{i,t})+\sum_b\frac1{M_b}\sum_{j\in b}
\Phi_{ab}(Y_{i,t},Y_{j,t}),\\
\bar F_{i,t}
&=\Psi_a(\bar Y_{i,t})+\sum_b\int
\Phi_{ab}(\bar Y_{i,t},y)\,\Law(\bar Y_{j,t})(\dd y),\\
F_{i,t}^o
&=\Psi_a(Y_{i,t}^o)+\sum_b\int
\Phi_{ab}(Y_{i,t}^o,y)\,\Law(Y_{j,t}^o)(\dd y),
\end{aligned}
\label{eq:tagged-drifts}
\end{equation}
where $j$ in each integral denotes any particle of species $\smash{b}$.
To bound $\smash{P_iF_{i,t}-F_{i,t}^o}$, we first expand $\smash{\Phi_{ab}}$ about $\smash{(Y_{i,t}^o,Y_{j,t}^o)}$.
Writing $D_1$ and $D_2$ for the derivatives in the receiving and source variables, respectively, and evaluating both at this pair, we obtain
\begin{equation}
\Phi_{ab}(Y_{i,t},Y_{j,t})-\Phi_{ab}(Y_{i,t}^o,Y_{j,t}^o)
=D_1\Phi_{ab}\,e_{i,t}+D_2\Phi_{ab}\,e_{j,t}+\mathcal R_{ij,t}.
\label{eq:tagged-interaction-expansion}
\end{equation}
By \Cref{ass:regularity} through order $r+2$, the second derivatives of $\smash{\Phi_{ab}}$ have at most polynomial growth.
Thus, by H\"older's inequality, the uniform moment bounds and \eqref{eq:centred-particle-bound}, we obtain
\begin{equation}
\|\mathcal R_{ij,t}\|_{L^q}
\le C_q\big(\|e_{i,t}\|_{L^{4q}}^2+\|e_{j,t}\|_{L^{4q}}^2\big)
\le C_q\delta_M^2.
\label{eq:tagged-remainder}
\end{equation}

For $\smash{j\ne i}$, we have
$
P_i\Phi_{ab}(Y_{i,t}^o,Y_{j,t}^o)
=\int\Phi_{ab}(Y_{i,t}^o,y)\,\Law(Y_{j,t}^o)(\dd y)
$
due to independence of the Brownian paths.
This is precisely the contribution of species $\smash{b}$ to $\smash{F_{i,t}^o}$ in \eqref{eq:tagged-drifts}.

For the term involving $\smash{e_{j,t}}$ in \eqref{eq:tagged-interaction-expansion}, we first condition on both Brownian paths.
Since $\smash{D_2\Phi_{ab}}$ is $\smash{\mathcal F^i\vee\mathcal F^j}$-measurable, the tower property, H\"older's inequality and \eqref{eq:conditional-off-diagonal} with moment order $2q$ give
\begin{equation}
\|P_i(D_2\Phi_{ab}\,e_{j,t})\|_{L^q}
=\|P_i(D_2\Phi_{ab}\,P_{ij}e_{j,t})\|_{L^q}
\le\frac{C_q}{M_a}\mathbf1_{\{a\in\mathcal B\}}.
\label{eq:tagged-source-term}
\end{equation}

For the term involving $\smash{e_{i,t}}$, we interchange the roles of particles $\smash{i\in a}$ and $\smash{j\in b}$ in \eqref{eq:conditional-off-diagonal}.
Since $\smash{P_{ji}=P_{ij}}$, this gives
\begin{equation}
\|P_{ij}e_{i,t}\|_{L^{2q}}
=\|P_{ij}Y_{i,t}-P_iY_{i,t}\|_{L^{2q}}
\le\frac{C_q}{M_b}\mathbf1_{\{b\in\mathcal B\}}.
\label{eq:tagged-centring}
\end{equation}
Using \eqref{eq:tagged-centring} in the same way, still conditioning on the path of particle $i$ in the outer expectation, we obtain
\begin{equation}
\|P_i(D_1\Phi_{ab}\,e_{i,t})\|_{L^q}
=\|P_i(D_1\Phi_{ab}\,P_{ij}e_{i,t})\|_{L^q}
\le\frac{C_q}{M_b}\mathbf1_{\{b\in\mathcal B\}}.
\label{eq:tagged-receiver-term}
\end{equation}

If $\smash{b=a\in\mathcal B}$, the omitted self-interaction and the corresponding independent source expectation have uniformly bounded $L^q$ norms and each enters the average with weight $\smash{1/M_a}$.
Their contribution is therefore bounded by $\smash{C_q/M_a}$.
For the confinement and the interactions independent of the source state, the only first-order term in the Taylor expansion is a function of $\smash{Y_{i,t}^o}$ multiplied by $\smash{e_{i,t}}$.
Its conditional expectation therefore vanishes by \eqref{eq:conditional-particle}, leaving only a remainder of order $\smash{\delta_M^2}$ in $L^q$ as in \eqref{eq:tagged-remainder}.

The bounds in \eqref{eq:tagged-source-term} and \eqref{eq:tagged-receiver-term} are both at most $\smash{C_q\epsilon_M}$ for each $\smash{j\ne i}$.
Averaging over the source particles, summing over species and using \eqref{eq:tagged-remainder} and the self-interaction bound, we obtain
\begin{equation}
\|P_iF_{i,t}-F_{i,t}^o\|_{L^q}
\le C_q\big(\epsilon_M+\delta_M^2\big)
\le C_q\epsilon_M,
\label{eq:conditional-drift-error}
\end{equation}
where the final inequality follows from the bound $\smash{\delta_M^2\le S\epsilon_M}$ in \eqref{eq:population-error-scales}, since the number of species $S$ is fixed.

It remains to compare $\smash{Y_{i,t}^o}$ with $\smash{\bar Y_{i,t}}$.
Taking conditional expectations given $\smash{\mathcal F^i}$ in the integral equation for $\smash{Y_{i,t}}$ gives, for $\smash{0\le s\le t}$,
\begin{equation}
Y_{i,t}^o-Y_{i,s}^o
=\int_s^t P_iF_{i,u}\,\dd u
+\big(\sigma_a(\widetilde B_t^i-\widetilde B_s^i),0,\ldots,0\big),
\label{eq:conditional-particle-dynamics}
\end{equation}
where the zero components correspond to the sensitivities included in $\smash{Y_{i,t}}$.
Indeed, the Brownian increment is $\smash{\mathcal F^i}$-measurable and the moment bounds justify interchanging conditional expectation and time integration.
This gives a continuous version of $\smash{Y_{i,t}^o}$ which, by independence of future increments, depends only on the Brownian increments up to time $t$.
The construction in the proof of \Cref{prop:primitive-augmented-ergodicity} is invariant under time shifts, so $\smash{Y_{i,t}^o}$ and $\smash{\bar Y_{i,t}}$ are jointly stationary.
Subtracting the equation for $\smash{\bar Y_{i,t}}$ from \eqref{eq:conditional-particle-dynamics} cancels the noise, so that for almost every $t\ge0$,
\[
\frac{\dd}{\dd t}(Y_{i,t}^o-\bar Y_{i,t})
=F_{i,t}^o-\bar F_{i,t}
+\big(P_iF_{i,t}-F_{i,t}^o\big).
\]
By \eqref{eq:tagged-drifts}, the first two terms are the drifts of the two mean-field systems, and \eqref{eq:conditional-drift-error} bounds the additional forcing term in parentheses.
Applying the comparison in \eqref{eq:stationary-particle-comparison} with $\smash{d=\epsilon_M}$ thus gives the first bound in \eqref{eq:conditional-bias}, namely
\begin{equation}
\max_i\|Y_{i,t}^o-\bar Y_{i,t}\|_{L^q}\le C_q\epsilon_M.
\label{eq:conditional-state-error}
\end{equation}

To compare $\smash{F_{i,t}^o}$ and $\smash{\bar F_{i,t}}$ in \eqref{eq:tagged-drifts}, we take each source expectation over an independent copy of the coupled pair $\smash{(Y_{j,t}^o,\bar Y_{j,t})}$.
Using the polynomial growth of the first derivatives, H\"older's inequality, and \eqref{eq:conditional-state-error} with moment order $2q$, we then have that
\[
\|F_{i,t}^o-\bar F_{i,t}\|_{L^q}
\le C_q\max_j\|Y_{j,t}^o-\bar Y_{j,t}\|_{L^{2q}}\le C_q\epsilon_M.
\]
Combining this with \eqref{eq:conditional-drift-error}, and using the triangle inequality, gives the drift bound in \eqref{eq:conditional-bias}.
For the physical system, the same argument applies to the states alone at $\smash{\theta_*}$, with $\smash{\boldsymbol N}$ in place of $\smash{\boldsymbol M}$.
\end{proof}

\subsection{Drift and objective derivatives}
\label{app:objective-approximation-proof}

We now use the conditional estimate in \Cref{lem:conditional-bias} to bound the differences between the finite-population and mean-field objectives and their first two derivatives.

\begin{proof}[Proof of \Cref{cor:second-gradient-hessian}]
Fix $\smash{a,b,\theta}$ and $x$.
Let $Y=\smash{(X,Z,U)}$ denote the source particle and its first two sensitivities, with unused components omitted as necessary.
For $\smash{j=0,1,2}$, let $\smash{\Phi_j(Y)}$ be the $j$th parameter derivative of $\smash{K_{ab}(\theta,x,X)}$, including the dependence of the source particle $X$ on $\smash{\theta}$.
The stationary drift and the first derivative are given by \eqref{eq:stationary-drift} and \eqref{eq:stationary-drift-derivative}, respectively, while the second derivative is given by \eqref{eq:second-beta-identity} in the proof of \Cref{prop:stationary-derivatives}.
Differentiating the kernel terms in these expressions with respect to $Y$ and using \Cref{ass:regularity}, we obtain
\begin{equation}
\|D_Y\Phi_j(Y)\|\le C(1+|Y|^2)
\label{eq:source-derivative-growth}
\end{equation}
uniformly in $x$, since each term in $\smash{D_Y\Phi_j}$ contains at least one state derivative of the kernel.
The same bound holds for $\smash{D_Y^2\Phi_j}$ when $\smash{r_j=1}$ in \Cref{cor:second-gradient-hessian}, since we then have coefficient bounds through order $j+2$.
If $\smash{b\notin\mathcal B}$, then $\smash{\Phi_j}$ is independent of $Y$.

We first bound the error in the drift predicted by a single stationary virtual system.
For each $\smash{i\in b}$, consider the stationary virtual and mean-field particles and their first two sensitivities, coupled as in the proof of \Cref{cor:stationary-poc}.
Since their joint law is stationary, we may evaluate all quantities at time zero and write $\smash{Y_i=(X_{i,0},Z_{i,0},U_{i,0})},\allowbreak\; \smash{\bar Y_i=(\bar X_{i,0},\bar Z_{i,0},\bar U_{i,0})}$.
To compare the stationary virtual particle drift in \eqref{eq:virtual-drift} and the stationary mean-field drift in \eqref{eq:stationary-drift}, we add and subtract the empirical average over the mean-field particles as in \eqref{particle:eq-interaction-decomposition}, cf. the proof of \Cref{lem:primitive-augmented-comparison}.
The contribution of species $\smash{b}$ to the error in the $j$th derivative is then
\begin{equation}
\frac1{M_b}\sum_{i\in b}\big[\Phi_j(Y_i)-\Phi_j(\bar Y_i)\big]
+\frac1{M_b}\sum_{i\in b}\big[\Phi_j(\bar Y_i)-\E\Phi_j(\bar Y_i)\big].
\label{eq:bank-error-decomposition}
\end{equation}
The first sum in \eqref{eq:bank-error-decomposition} accounts for the differences between the coupled particles and their sensitivities, while the second is the error in replacing the mean-field expectation by an empirical average.
For the first sum, we apply the mean-value formula and H\"older's inequality.
Using the derivative bound in \eqref{eq:source-derivative-growth} and the stationary approximation bound \eqref{eq:stationary-poc} in \Cref{cor:stationary-poc}, we obtain, for each $\smash{i\in b}$,
\begin{equation}
\label{eq:phi-j-1}
\|\Phi_j(Y_i)-\Phi_j(\bar Y_i)\|_{L^2}\le C\delta_M.
\end{equation}

For the second sum in \eqref{eq:bank-error-decomposition}, subtracting $\smash{\Phi_j(0)}$ from each summand before centring leaves the sum unchanged.
By \eqref{eq:source-derivative-growth}, $\smash{\Phi_j(\bar Y_i)-\Phi_j(0)}$ has bounded second moment uniformly in $x$.
Thus, applying the empirical bound \eqref{particle:eq-empirical-bound} in \Cref{lem:primitive-empirical} with $\smash{q=2}$ gives
\begin{equation}
\label{eq:phi-j-2}
\Big\|\frac1{M_b}\sum_{i\in b}
\big[\Phi_j(\bar Y_i)-\E\Phi_j(\bar Y_i)\big]\Big\|_{L^2}
\le CM_b^{-1/2}.
\end{equation}
If $\smash{b\notin\mathcal B}$, both sums in \eqref{eq:bank-error-decomposition} vanish since $\smash{\Phi_j}$ is independent of the source particle and its sensitivities.
Combining \eqref{eq:phi-j-1} and \eqref{eq:phi-j-2} and summing over the source species thus gives, for $\smash{j=0,1,2}$,
\begin{equation}
\sup_{\theta\in\Theta,\,x\in\R^{d_a}}\big\|D_\theta^j\big(\widehat b_{a,\theta}^{(1)}(x)-\bar b_{a,\theta}(x)\big)\big\|_{L^2}
\le C\delta_M.
\label{eq:random-drift-C2}
\end{equation}

We now pass from the drift predicted by a single virtual system to its stationary expectation $\smash{\bar b_{a,\theta}^{\boldsymbol M}}$ in \eqref{eq:finite-virtual-drift}.
By \Cref{prop:stationary-derivatives} and the second derivative identity \eqref{eq:stationary-second-derivative-identity} in its proof, we may differentiate under this expectation, giving 
\begin{equation}
    \E\big[D_\theta^j\widehat b_{a,\theta}^{(1)}(x)\big]=D_\theta^j\bar b_{a,\theta}^{\boldsymbol M}(x), \qquad j=0,1,2.
\end{equation}
Thus, when $\smash{r_j=1/2}$, the required bound in \eqref{eq:beta-C2-rate} follows from \eqref{eq:random-drift-C2} and Jensen's inequality.
When $\smash{r_j=1}$, we can improve the bound by taking expectations in \eqref{eq:bank-error-decomposition}.
The second sum has mean zero, so it suffices to expand each summand in the first sum about $\smash{\bar Y_i}$.
Since $\smash{\bar Y_i}$ is $\smash{\mathcal F^i}$-measurable, conditioning the linear term as in \eqref{eq:tagged-conditioning} gives
\[
\E[\Phi_j(Y_i)-\Phi_j(\bar Y_i)]
=\E[D_Y\Phi_j(\bar Y_i)(Y_i-\bar Y_i)]+O(\delta_M^2)
=\E[D_Y\Phi_j(\bar Y_i)(P_iY_i-\bar Y_i)]+O(\delta_M^2).
\]
The remainder bound follows from the estimate on $\smash{D_Y^2\Phi_j}$, H\"older's inequality and the bound \eqref{eq:stationary-poc} in \Cref{cor:stationary-poc} with $\smash{q=4}$.
For the linear term, we omit the sensitivities of order greater than $j$ from $Y_i$ and $\smash{\bar Y_i}$, since $\smash{\Phi_j}$ does not depend on them.
We then use the conditional estimate \eqref{eq:conditional-bias} in \Cref{lem:conditional-bias} with $\smash{r=j}$, together with \eqref{eq:source-derivative-growth}, to obtain
\[
\big\|\E[D_Y\Phi_j(\bar Y_i)(P_iY_i-\bar Y_i)]\big\|
\le\|D_Y\Phi_j(\bar Y_i)\|_{L^2}\|P_iY_i-\bar Y_i\|_{L^2}
\le C\epsilon_M.
\]
Since $\smash{\delta_M^2\le S\epsilon_M}$ according to \eqref{eq:population-error-scales}, summing over the source species gives the required bound in \eqref{eq:beta-C2-rate}.

It remains to establish the bound in \eqref{eq:contrast-C2-rate} for the objectives and their first two derivatives.
To do so, we compare the residual $R$ in \eqref{eq:stationary-residual} with its mean-field counterpart in \eqref{eq:limiting-contrast}.
For a physical particle $\smash{i\in a}$, we use the stationary coupling at $\smash{\theta_*}$ from the proof of \Cref{cor:stationary-poc}.
In this case, $\smash{\mathcal F^i}$ and $P_i$ refer to the Brownian path of the physical particle.
With $x,c$ and $R$ as in \eqref{eq:stationary-residual}, write
\[
\bar x=\bar X_{i,0},\qquad
\bar R=\bar b_{a,\theta}(\bar x)-\bar b_{a,\theta_*}(\bar x),\qquad
E_j=D_\theta^j(R-\bar R).
\]
We claim that the errors $\smash{E_j}$ and their conditional means $\smash{P_iE_j}$ satisfy the following bounds, uniformly in $\smash{\theta\in\Theta}$.
\begin{equation}
\|E_j\|_{L^2}\le C(\delta_M+\delta_N)\quad(j\le2),\qquad
\|P_iE_j\|_{L^2}\le C(\epsilon_M+\epsilon_N)\quad(r_j=1).
\label{eq:contrast-residual-comparison}
\end{equation}
To establish these bounds, we add and subtract $\smash{D_\theta^j\bar b_{a,\theta}(x)}$ to obtain the following decomposition of the error $\smash{E_j}$.
\begin{equation}
E_j=D_\theta^j\big(\bar b_{a,\theta}^{\boldsymbol M}-\bar b_{a,\theta}\big)(x)
+D_\theta^j\big[\bar b_{a,\theta}(x)-\bar b_{a,\theta}(\bar x)\big]
-\mathbf1_{\{j=0\}}\big[c-\bar b_{a,\theta_*}(\bar x)\big].
\label{eq:residual-error-decomposition}
\end{equation}
The first term in \eqref{eq:residual-error-decomposition} accounts for the error in the virtual approximation, which we have already bounded, uniformly in $x$, in \Cref{cor:second-gradient-hessian}. 

For the second term, the argument before \eqref{eq:source-derivative-growth}, now applied to the receiving state, gives a uniform bound on $\smash{D_xD_\theta^j\bar b_{a,\theta}}$ and, when $\smash{r_j=1}$, on $\smash{D_x^2D_\theta^j\bar b_{a,\theta}}$.
Thus, by the mean-value formula and the bound in \Cref{cor:stationary-poc}, applied to the physical particles, we obtain
\begin{equation}
\label{eq:second-term}
\|D_\theta^j[\bar b_{a,\theta}(x)-\bar b_{a,\theta}(\bar x)]\|_{L^2}
\le C\|x-\bar x\|_{L^2}\le C\delta_N.
\end{equation}
Meanwhile, when $\smash{r_j=1}$, we can obtain a sharper bound on the conditional mean of this difference by expanding about $\bar x$.
Since $\bar x$ is $\smash{\mathcal F^i}$-measurable, we may take the derivative in the linear term of the Taylor expansion outside the conditional expectation.
Thus, using conditional Jensen's inequality to bound the remainder, we obtain
\begin{equation}
\label{eq:second-term-sharp}
\|P_i D_\theta^j[\bar b_{a,\theta}(x)-\bar b_{a,\theta}(\bar x)]\|_{L^2}
\le C\big(\|P_ix-\bar x\|_{L^2}+\|x-\bar x\|_{L^4}^2\big)
\le C\epsilon_N,
\end{equation}
where the final inequality follows from the state estimate \eqref{eq:conditional-bias} in \Cref{lem:conditional-bias} with $\smash{r=0}$, the bound in \eqref{eq:stationary-poc} with $\smash{q=4}$, and \eqref{eq:population-error-scales}.

The last term in \eqref{eq:residual-error-decomposition} is the physical drift error and occurs only when $\smash{j=0}$.
For this term, we once more make use of the decomposition \eqref{particle:eq-interaction-decomposition} from the proof of \Cref{lem:primitive-augmented-comparison}, now with $\smash{\boldsymbol N}$ in place of $\smash{\boldsymbol M}$.
Using Lipschitz continuity and \Cref{cor:stationary-poc}, we can control the differences between the coupled particles, while the bounds \eqref{particle:eq-empirical-bound} and \eqref{particle:eq-self-bound} in \Cref{lem:primitive-empirical} control the error in the empirical average.
Combining these estimates gives $\smash{\|c-\bar b_{a,\theta_*}(\bar x)\|_{L^2}}\le \smash{C\delta_N}$.
Meanwhile, applying the conditional drift estimate \eqref{eq:conditional-bias} in \Cref{lem:conditional-bias} to the physical system with $\smash{r=0}$ gives $\smash{\|P_ic-\bar b_{a,\theta_*}(\bar x)\|_{L^2}}\le \smash{C\epsilon_N}$.
These bounds, together with \eqref{eq:second-term} and \eqref{eq:second-term-sharp}, respectively, establish the two bounds in \eqref{eq:contrast-residual-comparison}.

Finally, we differentiate the finite-population objective in \eqref{eq:weighted-residual-objective} under the expectation, using \Cref{prop:stationary-derivatives}, the growth bound \eqref{eq:primitive-parameter-bounds} in \Cref{ass:regularity} and the stationary moment bounds in \Cref{prop:primitive-augmented-ergodicity}.
Doing so, we obtain
\begin{align}
\label{eq:weighted-residual-objective-recall}
\nabla\cJ_{\boldsymbol N,\boldsymbol M}(\theta)
&=\sum_{a,i}w_{a,i}\E\big[(D_\theta R)^\top A_a^{-1}R\big],\\
\nabla^2\cJ_{\boldsymbol N,\boldsymbol M}(\theta)
&=\sum_{a,i}w_{a,i}\E\big[(D_\theta R)^\top A_a^{-1}D_\theta R+(D_\theta^2R)[A_a^{-1}R]\big],
\label{eq:objective-derivative-products}
\end{align}
where, for a bilinear map $\smash{B:\R^p\times\R^p}\to\smash{\R^{d_a}}$ and $\smash{z\in\R^{d_a}}$, we write $\smash{B[z]_{k\ell}}=\smash{\langle B[e_k,e_\ell],z\rangle}$, with $e_k$ the $\smash{k}$th coordinate vector in $\smash{\R^p}$.
The corresponding expressions for $\cJ$ are obtained by replacing $R$ and its derivatives by $\smash{\bar R}$ and its derivatives.

When we expand each product in \eqref{eq:weighted-residual-objective}, \eqref{eq:weighted-residual-objective-recall}, and \eqref{eq:objective-derivative-products} about their mean-field counterparts, the terms containing two errors are bounded by $\smash{C(\delta_M+\delta_N)^2}\le \smash{C'(\epsilon_M+\epsilon_N)}$ by the Cauchy--Schwarz inequality and \eqref{eq:contrast-residual-comparison}.
In terms containing only one error $\smash{E_j}$, the other factor is $\smash{\mathcal F^i}$-measurable, so we may replace $\smash{E_j}$ by $\smash{P_iE_j}$ inside the expectation.
For example, expanding the last term in \eqref{eq:objective-derivative-products}, we obtain
\begin{equation}
\begin{aligned}
&\E\big[(D_\theta^2R)[A_a^{-1}R]-(D_\theta^2\bar R)[A_a^{-1}\bar R]\big]\\
&\qquad=\E\big[(P_iE_2)[A_a^{-1}\bar R]+(D_\theta^2\bar R)[A_a^{-1}P_iE_0]+E_2[A_a^{-1}E_0]\big].
\end{aligned}
\label{eq:hessian-residual-expansion}
\end{equation}
For $\smash{r_j=1}$, we use the conditional bound in \eqref{eq:contrast-residual-comparison} and the uniform $\smash{L^2}$ bounds on $\smash{\bar R}$ and its first two derivatives from \Cref{ass:regularity} and \Cref{prop:primitive-augmented-ergodicity}.
Meanwhile, for $\smash{r_2=1/2}$, conditional Jensen's inequality gives 
\begin{equation}
\|P_iE_2\|_{L^2}\le\|E_2\|_{L^2}\le C(\delta_M+\delta_N).
\end{equation}
Applying these bounds to each product and summing with the fixed species weights gives the required bound in \eqref{eq:contrast-C2-rate}.
At $\smash{\theta=\theta_*\in\Theta}$, we have $\smash{\bar R=0}$, so the term involving $P_iE_2$ in \eqref{eq:hessian-residual-expansion} vanishes.
The only remaining occurrence of $E_2$ is in the product with $E_0$.
Thus the Hessian error at $\smash{\theta_*}$ is of order at most $\epsilon_M+\epsilon_N$ even under \Cref{ass:regularity} as stated.
\end{proof}

\begin{remark}
We can also bound the additional variance term in \eqref{eq:one-bank-objective} of \Cref{prop:onebank}, together with its first two derivatives.
Indeed, conditionally on the physical system, the centred prediction and its first two parameter derivatives have $\smash{L^2}$ norms bounded by $\smash{C\delta_M}$.
This follows from \eqref{eq:random-drift-C2} in the proof of \Cref{cor:second-gradient-hessian} by the triangle inequality and conditional Jensen's inequality.
Differentiating as in \eqref{eq:objective-derivative-products} and applying the Cauchy--Schwarz inequality and \eqref{eq:population-error-scales} thus gives
\begin{equation}
\max_{0\le j\le2}\sup_{\theta\in\Theta}
\|D_\theta^j(\check{\cJ}_{\boldsymbol N,\boldsymbol M}
-\cJ_{\boldsymbol N,\boldsymbol M})(\theta)\|
\le C\delta_M^2\le C'\epsilon_M.
\label{eq:one-bank-variance-bound}
\end{equation}
\end{remark}

\subsection{The finite-population minimiser}
\label{app:curvature-transfer-proof}

To conclude this section, we apply \Cref{cor:second-gradient-hessian} to establish uniqueness of the minimiser and to locate the constrained stationary points.

\begin{proof}[Proof of \Cref{cor:curvature-transfer}]
First, if $\smash{\varepsilon_2<m/2}$, the Hessian bound \eqref{eq:contrast-C2-rate} in \Cref{cor:second-gradient-hessian} with $\smash{j=2}$ gives $\smash{\nabla^2\cJ_{\boldsymbol N,\boldsymbol M}(\theta)\succeq(m-\varepsilon_2)I\succeq(m/2)I},\allowbreak\; \smash{\theta\in\Theta}$.
Compactness of $\smash{\Theta}$ and strong convexity therefore give a unique minimiser.
We next establish the bound in \eqref{eq:interior-bias-bound} for any constrained stationary point $\smash{\theta_\circ}$.
Writing $\smash{e=\theta_\circ-\theta_*}$ and taking $\smash{q=\theta_*}$ in the variational inequality in \eqref{eq:adaptive-stationary-set} gives $\smash{\langle\nabla\cJ_{\boldsymbol N,\boldsymbol M}(\theta_\circ),e\rangle}\le0$, even if $\smash{\theta_\circ\in\partial\Theta}$.
Using the expression for the gradient of the mean-field objective in \eqref{eq:objective-gradient}, we have $\smash{\nabla\cJ(\theta_*)}=0$.
Combining the preceding inequality with strong convexity of $\cJ$ and the gradient bound \eqref{eq:contrast-C2-rate} in \Cref{cor:second-gradient-hessian} with $\smash{j=1}$, we obtain
\[
m|e|^2\le\langle\nabla\cJ(\theta_\circ),e\rangle
\le\langle\nabla\cJ(\theta_\circ)-\nabla\cJ_{\boldsymbol N,\boldsymbol M}(\theta_\circ),e\rangle
\le\varepsilon_1|e|.
\]
This gives $\smash{|e|\le\varepsilon_1/m}$ without either smallness condition.
If $\smash{\varepsilon_1}<\smash{m\dist(\theta_*,\partial\Theta)}$, then $\smash{\theta_\circ}$ lies in the interior of $\smash{\Theta}$.
\end{proof}

%% file: 11c_adaptive_proofs.tex
\section{Proofs of convergence and asymptotic normality}
\label{app:adaptive-proof} 
We now prove the convergence and asymptotic normality results for the online estimator.
Throughout this appendix, the population sizes are fixed, $\smash{\Theta}$ is convex with nonempty interior, and \Cref{ass:regularity,ass:contraction} and \Cref{ass:smooth,ass:initial,ass:learning-rate} hold with $\smash{k=4}$ in \Cref{ass:smooth}.
The constants may depend on the population sizes.

\subsection{Moment bounds, solution derivatives, and the Poisson equation}
\label{app:adaptive-poisson}

We first establish the moment and differentiability bounds needed to solve the Poisson equation in \eqref{eq:adaptive-poisson}.
We give the bounds for any order $\smash{k}$ for which \Cref{ass:smooth} holds and specify the orders needed for estimation at the end of this subsection.
As in \Cref{app:approximation-proofs}, we work uniformly over $\smash{\theta}\in\smash{\mathcal K}=\smash{\Theta^{\delta/2}}$.
Throughout, $\smash{1\le q<\infty}$ and all orders of differentiation are nonnegative integers.

\subsubsection{State and sensitivity bounds}
Let $\smash{\mathsf X_t}$ collect the states of the physical system and the virtual systems, and write $B_\theta$ for their joint drift.
For a fixed parameter $\smash{\theta}$, write $\smash{\Psi_t^\theta(x)}$ for the solution of
\begin{equation}
\dd \mathsf X_t=B_\theta(\mathsf X_t)\,\dd t+\Sigma_0\,\dd \mathsf B_t,\qquad \mathsf X_0=x,
\label{eq:adaptive-base-state}
\end{equation}
where $\smash{\Sigma_0}$ is constant and may be singular.
By \Cref{ass:smooth}, the pure parameter derivatives of $B_\theta$ through order $\smash{k}$, including $B_\theta$ itself, grow at most linearly in the states, while all derivatives involving at least one state variable are bounded.
We write $\smash{\|x\|_*}=\smash[b]{\max_{a,i}\frac{|x^{a,i}|}{h_a}}$, where the maximum also runs over the different systems, and $\smash{\|\cdot\|_{*\to *}}$ for the operator norm induced by $\smash{\|\cdot\|_*}$.

We first bound the states over intervals of unit length and show that the effect of a change in the initial state decays exponentially.

\begin{lemma}
\label{lem:adaptive-state-moments}
Let $\smash{(\theta_t)_{t\ge0}}$ be a progressively measurable process taking values in $\mathcal K$ and let $\smash{\mathsf X_t}$ solve \eqref{eq:adaptive-base-state} with $\smash{\theta}$ replaced by $\smash{\theta_t}$.
Then there exists $\smash{C_q<\infty}$, independent of the parameter process, such that, for every $t\ge0$,
\begin{equation}
\big\|\sup_{t\le s\le t+1}|\mathsf X_s|\big\|_{L^q}\le C_q(1+e^{-\kappa t}|x|).
\label{eq:adaptive-state-moment-bounds}
\end{equation}
Moreover, the solution $\smash{J_{t,s}}$ of $\smash{\partial_t J_{t,s}}=\smash{D_xB_{\theta_t}(\mathsf X_t)J_{t,s}}$, with $\smash{J_{s,s}=I}$, satisfies
\begin{equation}
\|J_{t,s}\|_{*\to *}\le e^{-\kappa(t-s)},\qquad t\ge s.
\label{eq:adaptive-base-fundamental}
\end{equation}
\end{lemma}

\begin{proof}
We first consider the difference $\smash{v=x-x'}$ between two configurations.
Suppose that $\smash{v\ne0}$, and let $\smash{(a,i)}$ be any index attaining the maximum in $\smash{\|v\|_*}$, so that $\smash{|v^{a,i}|=h_a\|v\|_*},\allowbreak\; \smash{|v^{b,j}|\le h_b\|v\|_*}$ for all $\smash{b,j}$.
By the dissipativity and Lipschitz bounds in \eqref{eq:primitive-f-dissipativity} and \eqref{eq:primitive-kernel-bounds}, the directional derivative of $\smash[t]{|v^{a,i}|/h_a}$ in the direction $\smash{B_\theta(x)-B_\theta(x')}$ satisfies
\begin{align*}
\frac{\langle v^{a,i},B_\theta(x)^{a,i}-B_\theta(x')^{a,i}\rangle}{h_a|v^{a,i}|}
&\le-\Big(\alpha_a-\sum_bL^x_{ab}\Big)\frac{|v^{a,i}|}{h_a}
+\sum_bL^y_{ab}\frac{h_b}{h_a}\|v\|_*\\
&=\Big(-\beta_a+\sum_bL^y_{ab}\frac{h_b}{h_a}\Big)\|v\|_*
=-\frac{(H\boldsymbol h)_a}{h_a}\|v\|_*
\le-\kappa\|v\|_*,
\end{align*}
where the final inequality follows from \eqref{eq:primitive-H-condition} in \Cref{ass:contraction}.
Since the right directional derivative of a finite maximum is the maximum of the directional derivatives over the indices attaining it, we obtain
\begin{equation}
\limsup_{\varepsilon\downarrow0}
\frac{\|v+\varepsilon(B_\theta(x)-B_\theta(x'))\|_*-\|v\|_*}{\varepsilon}
\le-\kappa\|v\|_*.
\label{eq:adaptive-common-contraction}
\end{equation}
The same bound holds trivially when $\smash{v=0}$.
The same argument applies with $\smash{D_xB_\theta(x')v}$ in place of $\smash{B_\theta(x)-B_\theta(x')}$.
Thus, recalling that $\smash{\partial_t J_{t,s}}=\smash{D_xB_{\theta_t}(\mathsf X_t)J_{t,s}}$, we obtain, for every vector $v$ and almost every $\smash{t\ge s}$, $\smash{\frac{\dd}{\dd t}\|J_{t,s}v\|_*}\le\smash{-\kappa\|J_{t,s}v\|_*}$.
Since $\smash{J_{s,s}=I}$, applying Gronwall's inequality on $\smash{[s,t]}$ gives $\smash{\|J_{t,s}v\|_*}\le \smash{e^{-\kappa(t-s)}\|v\|_*}$, as required in \eqref{eq:adaptive-base-fundamental}.

It remains to prove \eqref{eq:adaptive-state-moment-bounds}.
To do so, we couple $\smash{\mathsf X_t}$ with a copy $\smash{\mathsf X_t^0}$ starting from zero, using the same parameter process and Brownian motions.
Since the noise cancels in the difference, we have $\smash{\frac{\dd}{\dd t}(\mathsf X_t-\mathsf X_t^0)} =\smash{B_{\theta_t}(\mathsf X_t)-B_{\theta_t}(\mathsf X_t^0)}$ for a.e. $t\geq 0$.
Thus, applying the contraction bound in \eqref{eq:adaptive-common-contraction} with $\smash{x=\mathsf X_t}$, $\smash{x'=\mathsf X_t^0}$ and $\smash{\theta=\theta_t}$, we obtain, for a.e. $t\ge0$,
\[
\frac{\dd}{\dd t}\|\mathsf X_t-\mathsf X_t^0\|_*
\le-\kappa\|\mathsf X_t-\mathsf X_t^0\|_*.
\]
Applying Gronwall's inequality on $\smash{[0,t]}$ and recalling that the two processes start from $\smash{\mathsf X_0=x}$ and $\smash{\mathsf X_0^0=0}$, respectively, then yields $\smash{\|\mathsf X_t-\mathsf X_t^0\|_*}\le \smash{e^{-\kappa t}\|x\|_*}$.
Meanwhile, by the moment bounds in \eqref{particle:eq-all-moments} of \Cref{prop:primitive-moments}, $\smash{\mathsf X_t^0}$ has moments of every order bounded uniformly in time.
Thus, by the triangle inequality and the equivalence of $\smash{\|\cdot\|_*}$ and the Euclidean norm,
\[
\|\mathsf X_t\|_{L^q}
\le\|\mathsf X_t-\mathsf X_t^0\|_{L^q}+\|\mathsf X_t^0\|_{L^q}
\le C_q(1+e^{-\kappa t}|x|).
\]
To extend this bound to the interval $\smash{[t,t+1]}$, we use the linear growth of $B_\theta$ in \eqref{eq:adaptive-base-state} and Gronwall's inequality to obtain
\[
\sup_{t\le s\le t+1}|\mathsf X_s|\le C\Big(1+|\mathsf X_t|+\sup_{t\le s\le t+1}|\mathsf B_s-\mathsf B_t|\Big).
\]
Taking $L^q$ norms and using the stationarity of the Brownian increments and Doob's maximal inequality gives \eqref{eq:adaptive-state-moment-bounds}.
\end{proof}

We now augment the particle system with the first and second sensitivities of the virtual particles, as required for estimation and calibration.
We write $\smash{\mathsf Z_t^{(r)}}$ for the resulting \emph{augmented process}, where $\smash{r\in\{0,1,2\}}$ denotes the highest order of sensitivity included in either virtual system, with $\smash{r=0}$ if we retain only the states.
For a fixed parameter $\smash{\theta}$, we write $\smash{\Phi_t^{\theta,r}(w)}$ for the solution of the augmented system at time $t$ with initial condition $w=\smash{(x,Z_0,U_0)}$, where $U_0$ is a symmetric bilinear map.
We omit any unused coordinates and set the corresponding initial sensitivities to zero.
The following result extends the bound over unit intervals to $\smash[b]{\mathsf Z_t^{(r)}}$.

\begin{proposition}
\label{prop:adaptive-moments}
Let $\smash{(\theta_t)_{t\ge0}}$ be as in \Cref{lem:adaptive-state-moments} and suppose that the initial states and sensitivities have moments of every order.
Then the augmented system has a unique global solution and
\begin{equation}
\sup_{n\in\N_0}\E\sup_{n\le t\le n+1}|\mathsf Z_t^{(r)}|^q<\infty
\label{eq:adaptive-uniform-moments}
\end{equation}
uniformly over the parameter processes.
For deterministic initial conditions, the bound grows at most polynomially in $\smash{|\mathsf Z_0^{(r)}|}$.
\end{proposition}

\begin{proof}
Existence and uniqueness of a global solution, together with the uniform-in-time moment bounds in \eqref{particle:eq-all-moments}, follow from \Cref{prop:primitive-moments}.
It remains to establish the corresponding bounds on the supremum over intervals of unit length.
To this end, for $\smash{n\in\N_0}$, write
\[
\mathsf X_n^*=\sup_{n\le t\le n+1}|\mathsf X_t|,\qquad
Z_n^*=\sup_{n\le t\le n+1}\|Z_t\|,\qquad
U_n^*=\sup_{n\le t\le n+1}\|U_t\|.
\]
For the states, the coupling in the proof of \Cref{lem:adaptive-state-moments} gives \eqref{eq:adaptive-state-moment-bounds} with $\smash{\|\mathsf X_0\|_{L^q}}$ in place of $\smash{|x|}$ for random initial conditions.
In particular, for every $q\ge1$, $\smash{\|\mathsf X_n^*\|_{L^q}\le C_q(1+e^{-\kappa n}\|\mathsf X_0\|_{L^q})},\allowbreak\; \smash{n\in\N_0}$.
For the sensitivities, we integrate \eqref{eq:primitive-tangent-system} and \eqref{eq:second-tangent-equation} over $\smash{[n,t]}$, for $t\in\smash{[n,n+1]}$.
Using the boundedness of the state derivatives of the drift and bounding the forcing terms as in the proof of \Cref{prop:primitive-moments}, we obtain
\begin{align*}
\|Z_t\|&\le\|Z_n\|+C\int_n^t(1+|\mathsf X_s|+\|Z_s\|)\,\dd s,\\
\|U_t\|&\le\|U_n\|+C\int_n^t(1+|\mathsf X_s|+\|Z_s\|^2+\|U_s\|)\,\dd s.
\end{align*}
Thus, applying Gronwall's inequality on $\smash{[n,n+1]}$ and taking the supremum over this interval gives
\begin{equation}
Z_n^*\le C(\|Z_n\|+1+\mathsf X_n^*),\qquad
U_n^*\le C(\|U_n\|+1+\mathsf X_n^*+(Z_n^*)^2).
\label{eq:adaptive-unit-sensitivity-bounds}
\end{equation}
Taking $\smash{L^{2q}}$ norms in the first inequality and using the moment bounds in \eqref{particle:eq-all-moments} together with the bound on $\smash{\mathsf X_n^*}$ above gives $\smash{\sup_{n\in\N_0}\|Z_n^*\|_{L^{2q}}}<\smash{\infty}$.
Since $\smash{\|(Z_n^*)^2\|_{L^q}}=\smash{\|Z_n^*\|_{L^{2q}}^2}$, taking $L^q$ norms in the second inequality similarly gives $\smash{\sup_{n\in\N_0}\|U_n^*\|_{L^q}}<\smash{\infty}$.
Combining these bounds gives \eqref{eq:adaptive-uniform-moments}, uniformly over the parameter processes.
Finally, since the bounds in the proof of \Cref{prop:primitive-moments} and in \eqref{eq:adaptive-unit-sensitivity-bounds} involve only sums and products of the initial moment bounds, the stated polynomial dependence follows.
\end{proof}

\subsubsection{Parameter and initial-state derivatives at a fixed parameter}

We next show that derivatives of the solution with respect to the parameter remain bounded in time, while those involving at least one derivative with respect to the initial state decay exponentially.

\begin{lemma}
\label{lem:adaptive-base-jets}
For each $t\ge0$, the map $\smash{(\theta,x)\mapsto\Psi_t^\theta(x)}$ is $\smash{k}$ times continuously differentiable in $L^q$.
For $1\le n=\smash{\ell+j}\le k$, there exists $\smash{C_q<\infty}$ such that
\begin{equation}
\|\partial_\theta^\ell D_x^j\Psi_t^\theta(x)\|_{L^q}
\le C_q(1+|x|)^\ell
\begin{cases}
1,&j=0,\\
(1+t)^{n-1}e^{-\kappa t},&j\ge1.
\end{cases}
\label{eq:adaptive-mixed-flow-jets}
\end{equation}
\end{lemma}

\begin{proof}
As in the proof of \Cref{thm:primitive-state-tangent-poc}, subtracting the additive noise from $\smash{\mathsf X_t=\Psi_t^\theta(x)}$ in \eqref{eq:adaptive-base-state} gives an ordinary differential equation whose solution is $\smash{C^k}$ in $\smash{(\theta,x)}$ for each realisation of the Brownian motions.
We first establish the bounds in \eqref{eq:adaptive-mixed-flow-jets} for these pathwise derivatives by induction on the total order of differentiation $\smash{n=\ell+j}$.
Let $I$ index $n$ unit directions, of which $\smash{\ell}$ are parameter directions and $j$ are initial-state directions.
For each nonempty subset $A\subseteq I$, write $\smash{\mathsf X_{A,t}}$ for the derivative of $\smash{\mathsf X_t}$ in the directions indexed by $A$.
Differentiating \eqref{eq:adaptive-base-state} in the directions indexed by $I$, we obtain
\[
\dot{\mathsf X}_{I,t}=D_xB_\theta(\mathsf X_t)\mathsf X_{I,t}+F_{I,t},
\]
where $\smash{F_{I,t}}$ collects the remaining terms arising from differentiation of the drift, involving only derivatives of $\smash{\mathsf X_t}$ of order strictly less than $n$.
Thus, by the variation of constants formula, with $\smash{J_{t,s}}$ as in \Cref{lem:adaptive-state-moments},
\begin{equation}
\mathsf X_{I,t}=J_{t,0}\mathsf X_{I,0}+\int_0^tJ_{t,s}F_{I,s}\,\dd s.
\label{eq:adaptive-derivative-variation}
\end{equation}

We first consider the case $\smash{n=1}$.
For an initial-state direction $v$, we have $\smash{\mathsf X_{I,0}=v}$ and $\smash{F_{I,t}=0}$, so that $\smash{\mathsf X_{I,t}=J_{t,0}v}$.
The required bound thus follows directly from \eqref{eq:adaptive-base-fundamental} in \Cref{lem:adaptive-state-moments}, and the equivalence of
$\smash{\|\cdot\|_*}$ and the Euclidean norm.
For a parameter direction $v$, we instead have $\smash{\mathsf X_{I,0}=0}$ and $\smash{F_{I,t}}=\smash{D_\theta B_\theta(\mathsf X_t)v}$.
By the linear growth of the parameter derivatives and the moment bound \eqref{eq:adaptive-state-moment-bounds} in \Cref{lem:adaptive-state-moments}, we have $\smash{\|F_{I,t}\|_{L^q}}\le \smash{C_q(1+|x|)}$.
Thus, applying Minkowski's inequality to \eqref{eq:adaptive-derivative-variation} and using \eqref{eq:adaptive-base-fundamental}, we obtain
\[
\|\mathsf X_{I,t}\|_{L^q}
\le C_q(1+|x|)\int_0^te^{-\kappa(t-s)}\,\dd s
\le C_q(1+|x|).
\]
This establishes \eqref{eq:adaptive-mixed-flow-jets} for $\smash{n=1}$.

Suppose now that $n\ge2$ and that \eqref{eq:adaptive-mixed-flow-jets} holds through order $n-1$ for every moment order.
Since $\smash{\mathsf X_0=x}$, we have $\smash{\mathsf X_{I,0}=0}$.
Meanwhile, by the higher-order chain rule,
\begin{equation}
F_{I,t}=\sum_{\pi:\,|\pi|\ge2}
D^{|\pi|}_{(\theta,x)}B_\theta(\mathsf X_t)[(e_A,\mathsf X_{A,t}):A\in\pi],
\label{eq:adaptive-partition-recursion}
\end{equation}
where $\smash[t]{D^{|\pi|}_{(\theta,x)}}$ denotes the joint derivative of order $\smash{|\pi|}$ with respect to the parameter and state, evaluated in the directions $\smash{(e_A,\mathsf X_{A,t})}$, one for each block $\smash{A\in\pi}$, and the sum is over partitions $\pi$ of $I$ into $\smash{|\pi|\ge2}$ nonempty blocks.
We take $e_A$ to be the corresponding parameter direction if $A$ consists of a single parameter index, and zero otherwise.
The partition consisting of the single block $I$ gives the linear term $\smash{D_xB_\theta(\mathsf X_t)\mathsf X_{I,t}}$, which we have already separated from the forcing term.

To bound $\smash{F_{I,t}}$, we directly expand the multilinear terms in \eqref{eq:adaptive-partition-recursion}.
By \Cref{ass:smooth}, every derivative of $B_\theta$ involving at least one state derivative is bounded.
Moreover, since the blocks of $\pi$ are disjoint, the total number of parameter derivatives across the factors $\smash{\mathsf X_{A,t}}$ is at most $\smash{\ell}$.
Thus, by the induction hypothesis and H\"older's inequality, the product of these factors has $L^q$ norm bounded by $\smash{C_q(1+|x|)^\ell}$.
The only remaining term is the pure parameter derivative of $B_\theta$, which occurs when all the arguments are parameter directions.
In this case, $\smash{\ell=n}$ and the same bound follows from linear growth and \eqref{eq:adaptive-state-moment-bounds}.

If $j\ge1$, at least one block $A$ contains an initial-state direction.
For this block, $\smash{e_A=0}$ and the induction hypothesis gives an additional factor of $\smash{(1+t)^{|A|-1}e^{-\kappa t}}$ in the bound on $\smash{\mathsf X_{A,t}}$.
The total power of $1+t$ across all such factors is bounded above by
$
\smash{\sum_{A\in\pi}(|A|-1)}=\smash{n-|\pi|}\le \smash{n-2.}
$
Combining the bounds for $\smash{j=0}$ and $j\ge1$ and summing over the finitely many partitions in \eqref{eq:adaptive-partition-recursion}, we thus obtain
\begin{equation}
\|F_{I,t}\|_{L^q}
\le C_q(1+|x|)^\ell
\begin{cases}
1,&j=0,\\
(1+t)^{n-2}e^{-\kappa t},&j\ge1.
\end{cases}
\label{eq:adaptive-derivative-forcing}
\end{equation}
For $j\ge1$, applying Minkowski's inequality to the variation of constants formula \eqref{eq:adaptive-derivative-variation} and using the bounds in \eqref{eq:adaptive-base-fundamental} and \eqref{eq:adaptive-derivative-forcing}, we obtain
\[
\|\mathsf X_{I,t}\|_{L^q}
\le C_q(1+|x|)^\ell\int_0^te^{-\kappa(t-s)}(1+s)^{n-2}e^{-\kappa s}\,\dd s
\le C_q(1+|x|)^\ell(1+t)^{n-1}e^{-\kappa t}.
\]
For $\smash{j=0}$, the required bound follows similarly, using $\smash{\int_0^te^{-\kappa(t-s)}\,\dd s}\le\smash{1/\kappa}$.
This completes the induction.

It remains to establish continuous differentiability in $L^q$.
For each fixed $t\ge0$, the pathwise derivatives are continuous in $\smash{(\theta,x)}$, and the bounds in \eqref{eq:adaptive-mixed-flow-jets} with moment order $2q$ give continuity in $L^q$ by uniform integrability.
Integrating along line segments in $\smash{(\theta,x)}$, as in \eqref{eq:primitive-parameter-identities} in the proof of \Cref{thm:primitive-state-tangent-poc}, then identifies the pathwise derivatives with the corresponding derivatives in $L^q$.
\end{proof}

We next extend the derivative bounds in \Cref{lem:adaptive-base-jets} to the augmented system.
To do so, we express the sensitivities as parameter derivatives of the original particle system, allowing the initial state to depend on the parameter in order to accommodate nonzero initial sensitivities.

\begin{lemma}
\label{lem:adaptive-jet-representation}
The states and sensitivities comprising $\smash{\Phi_t^{\theta,r}(w)}$ are given by the value and the corresponding derivatives at $\smash{v=0}$ of the map
\begin{equation}
v\longmapsto\Psi_t^{\theta+v}\big(x+Z_0v+\tfrac12U_0[v,v]\big).
\label{eq:adaptive-perturbed-flow}
\end{equation}
Moreover, for every $\smash{0<\lambda<\kappa}$ and $1\le\smash{\ell+j}\le \smash{k-r}$, the mixed derivatives of $\smash{\Phi_t^{\theta,r}(w)}$ with respect to the parameter and initial condition satisfy
\begin{align}
\|\Phi_t^{\theta,r}(w)\|_{L^q}&\le C_q(1+|w|)^{\max(1,r)},\label{eq:adaptive-augmented-moments}\\
\|\partial_\theta^\ell D_w^j\Phi_t^{\theta,r}(w)\|_{L^q}
&\le C_q(1+|w|)^{\ell+r}e^{-\lambda t\mathbf1_{\{j>0\}}}.
\label{eq:adaptive-flow-derivatives}
\end{align}
\end{lemma}

\begin{proof}
We first identify the derivatives of the map in \eqref{eq:adaptive-perturbed-flow}.
At $\smash{v=0}$, its value is $\smash{\mathsf X_t=\Psi_t^\theta(x)}$, while at $\smash{t=0}$ its first and second derivatives at $\smash{v=0}$ are $Z_0$ and $U_0$, respectively.
Differentiating \eqref{eq:adaptive-base-state} once and twice with respect to $v$ at $\smash{v=0}$ gives \eqref{eq:primitive-tangent-system} and \eqref{eq:second-tangent-equation} in each virtual system.
Since the physical system is independent of the candidate parameter, its derivatives vanish.
The representation thus follows by uniqueness in \Cref{prop:adaptive-moments}.

It remains to bound these derivatives.
To do so, let $\smash{v_1,v_2\in\R^p}$ and write $D$ for joint differentiation in $\smash{(\theta,x)}$.
By the chain rule, the first and second sensitivities in the corresponding coordinates are given by
\begin{align*}
Z_tv_1&=D\Psi_t^\theta(x)[(v_1,Z_0v_1)],\\
U_t[v_1,v_2]&=D^2\Psi_t^\theta(x)[(v_1,Z_0v_1),(v_2,Z_0v_2)]+D_x\Psi_t^\theta(x)U_0[v_1,v_2].
\end{align*}
We retain only the sensitivities included in the system.
Applying \eqref{eq:adaptive-mixed-flow-jets} in \Cref{lem:adaptive-base-jets} to the individual terms gives
\[
\|Z_t\|_{L^q}\le C_q(1+|x|+\|Z_0\|),\qquad
\|U_t\|_{L^q}\le C_q\big((1+|x|+\|Z_0\|)^2+\|U_0\|\big).
\]
Combining these bounds on the first and second sensitivities with the moment bound \eqref{eq:adaptive-state-moment-bounds} for the particle states in \Cref{lem:adaptive-state-moments} gives \eqref{eq:adaptive-augmented-moments}.

We now differentiate the expressions for the states and sensitivities a further $\smash{\ell}$ times in $\smash{\theta}$ and $j$ times in $w$.
The highest order of derivative of $\smash{\Psi_t^\theta}$ that occurs is at most $\smash{\ell+j+r}\le k$.
Each factor of $Z_0$ or $U_0$ arises from at least one differentiation in $v$ in \eqref{eq:adaptive-perturbed-flow} and is accompanied by an initial-state derivative of $\smash{\Psi_t^\theta}$.
Thus the total degree in $Z_0,U_0$ plus the number of parameter derivatives of $\smash{\Psi_t^\theta}$ is at most $\smash{\ell+r}$.
By \eqref{eq:adaptive-mixed-flow-jets}, this gives an $L^q$ bound of $\smash{C_q(1+|w|)^{\ell+r}}$.
If $j\ge1$, differentiating in $x$ introduces an initial-state derivative of $\smash{\Psi_t^\theta}$, while differentiating a factor of $Z_0$ or $U_0$ leaves the accompanying initial-state derivative in place.
Thus every nonzero term contains at least one such derivative, and \eqref{eq:adaptive-mixed-flow-jets} gives the additional factor $\smash{(1+t)^{k-1}e^{-\kappa t}}$.
Since $\smash{(1+t)^{k-1}e^{-\kappa t}}\le \smash{C_\lambda e^{-\lambda t}}$ for every $\smash{0<\lambda<\kappa}$, this proves \eqref{eq:adaptive-flow-derivatives}.

\end{proof}

\subsubsection{Stationary expectations and the Poisson equation}

We now use the decay of the initial-state derivatives established above to differentiate stationary expectations and to solve the Poisson equation.
Let $\mathcal P^n$ denote the class of functions of $\smash{(\theta,w)}$ whose mixed derivatives through order $n$, including the functions themselves, are continuous and grow at most polynomially in $w$, uniformly in $\smash{\theta}$.
For a function $a$ in this class, define $\smash{P_t^{\theta,r} a_\theta(w)}=\smash{\E[a_\theta(\Phi_t^{\theta,r}(w))]}$.
In this subsubsection, we fix $\smash{0<\lambda<\kappa}$ and allow the exponent $\smash{b<\infty}$ in polynomial bounds to increase from line to line.
We begin by constructing a stationary solution of the augmented system and establishing its differentiability with respect to $\smash{\theta}$.
This extends \Cref{prop:stationary-derivatives} to higher-order parameter derivatives of the stationary particles and their sensitivities.

\begin{proposition}
\label{prop:adaptive-stationary-jets}
For $s\ge0$ with $\smash{s+r+1}\le k$, the augmented system has a unique invariant law $\smash{\Pi_\theta^{(r)}}$.
On a common probability space, we may construct $\smash{\zeta_\theta^{(r)}\sim\Pi_\theta^{(r)}}$ such that $\smash{\theta\mapsto\zeta_\theta^{(r)}}$ is $s$ times continuously differentiable in $L^q$, with uniformly bounded derivatives.
Moreover, for two solutions driven by the same Brownian motions,
\begin{equation}
\|\Phi_t^{\theta,r}(w)-\Phi_t^{\theta,r}(w')\|_{L^q}
\le C_q e^{-\lambda t}(1+|w|+|w'|)^b|w-w'|.
\label{eq:adaptive-flow-contraction}
\end{equation}
\end{proposition}
\begin{proof}
We first compare two solutions started from $w$ and $\smash{w'}$ and driven by the same Brownian motions.
By the mean-value formula,
\[
\Phi_t^{\theta,r}(w)-\Phi_t^{\theta,r}(w')
=\int_0^1D_w\Phi_t^{\theta,r}(w'+v(w-w'))[w-w']\,\dd v.
\]
Applying Minkowski's inequality and using \eqref{eq:adaptive-flow-derivatives} in \Cref{lem:adaptive-jet-representation} with $\smash{\ell=0}$ and $\smash{j=1}$ gives \eqref{eq:adaptive-flow-contraction}.

To construct the stationary solution and its derivatives, we use two-sided Brownian motions as in the proof of \Cref{prop:primitive-augmented-ergodicity}.
Let $\smash{\Phi_{v_2,v_1}^{\theta,r}(w)}$ denote the solution at time $v_2$ started from $w$ at time $\smash{v_1\le v_2}$.
We compare the solutions started at times $\smash{-t-d}$ and $-t$, for $t\ge0$ and $\smash{d>0}$, using the same Brownian motions on $\smash{[-t,0]}$.
Write $R=\smash{\Phi_{-t,-t-d}^{\theta,r}(w)}$ for the value at time $-t$ of the solution started at $\smash{-t-d}$.
By the flow property and the mean-value formula, we have
\begin{equation}
\Phi_{0,-t-d}^{\theta,r}(w)-\Phi_{0,-t}^{\theta,r}(w)
=\int_0^1D_w\Phi_{0,-t}^{\theta,r}(w+v(R-w))[R-w]\,\dd v.
\label{eq:adaptive-start-comparison}
\end{equation}
By \eqref{eq:adaptive-flow-derivatives}, the derivative with respect to the initial state gives exponential decay over the common time interval $\smash{[-t,0]}$.

We now differentiate \eqref{eq:adaptive-start-comparison} up to $s$ times in $\smash{\theta}$, taking into account the dependence of $R$ on $\smash{\theta}$.
Since the integrand already contains a derivative with respect to the initial state, each term obtained by the chain rule contains a derivative of $\smash{\Phi_{0,-t}^{\theta,r}}$ of total order at most $\smash{s+1}\le \smash{k-r}$, with at least one derivative with respect to the initial state.
The remaining factors are $R-w$ or parameter derivatives of $R$, possibly multiplied by powers of $\smash{v\in[0,1]}$.
Conditionally on the Brownian increments up to time $-t$, these factors are fixed and the increments driving $\smash{\Phi_{0,-t}^{\theta,r}}$ are independent of this past.
We may therefore apply \eqref{eq:adaptive-flow-derivatives} in \Cref{lem:adaptive-jet-representation} conditionally at the initial state $\smash{w+v(R-w)}$.
More precisely, writing $\smash{\E_{-t}}$ for conditional expectation given these past increments, we have, for $\smash{\ell+j}\le \smash{s+1}$ and $j\ge1$,
\[
\Big(\E_{-t}\big\|(\partial_\theta^\ell D_w^j\Phi_{0,-t}^{\theta,r})(w+v(R-w))\big\|^q\Big)^{1/q}
\le C_q e^{-\lambda t}(1+|w|+|R|)^{\ell+r}.
\]
Meanwhile, by stationarity of the Brownian increments, \eqref{eq:adaptive-augmented-moments} and \eqref{eq:adaptive-flow-derivatives} bound the moments of $R$ and its parameter derivatives by polynomials in $\smash{|w|}$, uniformly in $\smash{d}$.
Taking expectations and applying H\"older's inequality to the products involving $R-w$ and the derivatives of $R$ therefore gives an $L^q$ bound of $\smash{C_qe^{-\lambda t}(1+|w|)^b}$ for each term in the differentiated integrand, uniformly in $\smash{v\in[0,1]}$.
Applying Minkowski's inequality to the integral over $v$ in \eqref{eq:adaptive-start-comparison} then gives, for $\smash{0\le\ell\le s}$,
\begin{equation}
\|\partial_\theta^\ell(\Phi_{0,-t-d}^{\theta,r}(w)-\Phi_{0,-t}^{\theta,r}(w))\|_{L^q}
\le C_qe^{-\lambda t}(1+|w|)^b.
\label{eq:adaptive-start-derivatives}
\end{equation}
As in the proof of \Cref{lem:adaptive-base-jets}, the bounds at higher moment orders justify the differentiations in $L^q$.

It follows that $\smash{\Phi_{0,-t}^{\theta,r}(w)}$ and its first $s$ parameter derivatives converge in $L^q$ as $\smash{t\to\infty}$, uniformly in $\smash{\theta}$ and locally uniformly in $w$.
By \eqref{eq:adaptive-flow-contraction}, the limiting random variable, which we denote by $\smash{\zeta_\theta^{(r)}}$, is independent of the choice of $w$.
Passing to the limit in the integral identities along parameter segments, as in \eqref{eq:primitive-parameter-identities} in the proof of \Cref{thm:primitive-state-tangent-poc}, identifies the limits of the derivatives with the derivatives of $\smash{\zeta_\theta^{(r)}}$.
Finally, taking $\smash{w=0}$ in \eqref{eq:adaptive-augmented-moments} and \eqref{eq:adaptive-flow-derivatives} gives uniform $L^q$ bounds on $\smash{\zeta_\theta^{(r)}}$ and its derivatives.

It remains to show that the law of $\smash{\zeta_\theta^{(r)}}$ is invariant and unique.
For any $u\ge0$, the flow property and stationarity of the Brownian increments give
\[
\Phi_{u,0}^{\theta,r}(\Phi_{0,-t}^{\theta,r}(w))
=\Phi_{u,-t}^{\theta,r}(w)
\ \stackrel{\mathrm{law}}{=}\ \Phi_{0,-t-u}^{\theta,r}(w).
\]
Since both $\smash{\Phi_{0,-t}^{\theta,r}(w)}$ and $\smash[b]{\zeta_\theta^{(r)}}$ depend only on Brownian increments up to time zero, we may apply \eqref{eq:adaptive-flow-contraction} conditionally on these increments.
Taking expectations and applying H\"older's inequality, we thus obtain
\begin{align*}
\|\Phi_{u,-t}^{\theta,r}(w)-\Phi_{u,0}^{\theta,r}(\zeta_\theta^{(r)})\|_{L^q}
&\le C_qe^{-\lambda u}\big\|(1+|\Phi_{0,-t}^{\theta,r}(w)|+|\zeta_\theta^{(r)}|)^b\big\|_{L^{2q}}\times\|\Phi_{0,-t}^{\theta,r}(w)-\zeta_\theta^{(r)}\|_{L^{2q}}.
\end{align*}
The first norm on the right-hand side is bounded uniformly in $t$ by \eqref{eq:adaptive-augmented-moments} and the moment bounds on $\smash{\zeta_\theta^{(r)}}$, while the second converges to zero as $\smash{t\to\infty}$.
Meanwhile, $\smash{\Phi_{0,-t-u}^{\theta,r}(w)}$ converges in $L^q$ to $\smash{\zeta_\theta^{(r)}}$.
Passing to the limit in the equality in law above therefore gives $\smash[b]{\Law(\Phi_{u,0}^{\theta,r}(\zeta_\theta^{(r)}))}=\smash[t]{\Law(\zeta_\theta^{(r)})}=\smash{\Pi_\theta^{(r)}}$, which establishes invariance.

Finally, since $\smash[b]{\Phi_t^{\theta,r}(w)}$ has the same law as $\smash[b]{\Phi_{0,-t}^{\theta,r}(w)}$, its law converges to $\smash{\Pi_\theta^{(r)}}$ from every deterministic initial condition $w$.
Thus, if $\nu$ is any invariant law, then for every bounded continuous function $\varphi$, invariance and the bounded convergence theorem give
\[
\int\varphi(w)\,\nu(\dd w)
=\int\E\big[\varphi(\Phi_t^{\theta,r}(w))\big]\,\nu(\dd w)
\longrightarrow\int\varphi(w)\,\Pi_\theta^{(r)}(\dd w).
\]
It follows that $\smash{\nu=\Pi_\theta^{(r)}}$, proving uniqueness.
\end{proof}

We next bound the difference between $\smash{P_t^{\theta,r} a_\theta(w)}$ and its stationary limit, together with the derivatives of this difference.

\begin{lemma}
\label{lem:adaptive-poisson-regularity}
Suppose that $m\ge2$, $\smash{m+r+1}\le k$ and $\smash{a\in\mathcal P^{m+1}}$.
Then $\smash{\bar a(\theta)}=\smash{\Pi_\theta^{(r)} a_\theta}$ is $m$ times continuously differentiable with bounded derivatives, and
\begin{equation}
\|\partial_\theta^\ell D_w^j(P_t^{\theta,r} a_\theta(w)-\bar a(\theta))\|
\le Ce^{-\lambda t}(1+|w|)^b,\qquad \ell+j\le m.
\label{eq:adaptive-centered-semigroup-derivative}
\end{equation}
Consequently, the function
\begin{equation}
v_\theta(w)=-\int_0^\infty (P_t^{\theta,r} a_\theta(w)-\bar a(\theta))\,\dd t
\label{eq:adaptive-general-poisson}
\end{equation}
belongs to $\mathcal P^m$ and, writing $\smash{F_\theta^{(r)}}$ and $\smash{\Sigma_r}$ for the drift and diffusion matrix of the augmented system, satisfies
\begin{equation}
\mathscr L_\theta^{(r)} v_\theta=a_\theta-\bar a(\theta),\qquad
\mathscr L_\theta^{(r)}=F_\theta^{(r)}\cdot D_w+\tfrac12\operatorname{tr}(\Sigma_r\Sigma_r^\top D_w^2).
\label{eq:adaptive-general-poisson-equation}
\end{equation}
\end{lemma}

\begin{proof}
We first bound the parameter derivatives of $\smash{P_t^{\theta,r}a_\theta(w)-\bar a(\theta)}$.
Since $\smash{m+r+1}\le k$, we may apply \Cref{prop:adaptive-stationary-jets} with $\smash{s=m}$.
Letting $\smash{d\to\infty}$ in \eqref{eq:adaptive-start-derivatives} in the proof of that proposition gives, for $\smash{0\le\ell\le m}$,
\begin{equation}
\|\partial_\theta^\ell(\Phi_{0,-t}^{\theta,r}(w)-\zeta_\theta^{(r)})\|_{L^q}
\le C_qe^{-\lambda t}(1+|w|)^b.
\label{eq:adaptive-stationary-derivative-comparison}
\end{equation}
Meanwhile, by stationarity of the Brownian increments and the definition of $\bar a$, we have that
\[
P_t^{\theta,r}a_\theta(w)-\bar a(\theta)
=\E\big[a_\theta(\Phi_{0,-t}^{\theta,r}(w))-a_\theta(\zeta_\theta^{(r)})\big].
\]
Since $\smash{a\in\mathcal P^{m+1}}$, its derivatives through order $m+1$ have at most polynomial growth.
Thus, by the moment bounds on the states, sensitivities and their derivatives in \Cref{lem:adaptive-jet-representation} and \Cref{prop:adaptive-stationary-jets}, we may differentiate both expectations up to $m$ times with respect to $\smash{\theta}$.
In particular, the uniform moment bounds on $\smash{\zeta_\theta^{(r)}}$ and its parameter derivatives imply that $\bar a$ is $m$ times continuously differentiable with bounded derivatives.

To establish exponential decay of the derivatives of the difference, we first apply the mean-value formula to the integrand, giving
\begin{align*}
&a_\theta(\Phi_{0,-t}^{\theta,r}(w))-a_\theta(\zeta_\theta^{(r)})=\int_0^1D_wa_\theta\big(\zeta_\theta^{(r)}+v(\Phi_{0,-t}^{\theta,r}(w)-\zeta_\theta^{(r)})\big)
[\Phi_{0,-t}^{\theta,r}(w)-\zeta_\theta^{(r)}]\,\dd v.
\end{align*}
When we differentiate this expression $\smash{\ell\le m}$ times with respect to $\smash{\theta}$, each term obtained by the product rule contains the difference in square brackets or one of its parameter derivatives.
The remaining factors involve derivatives of $a$ of order at most $\smash{\ell+1}\le \smash{m+1}$, together with parameter derivatives of $\smash{\Phi_{0,-t}^{\theta,r}(w)}$ and $\smash[b]{\zeta_\theta^{(r)}}$ of order at most $\smash{\ell}$.
By \Cref{lem:adaptive-jet-representation} and \Cref{prop:adaptive-stationary-jets}, the moments of these factors are bounded by polynomials in $\smash{|w|}$, uniformly in $t$ and $\smash{v\in[0,1]}$.
Applying H\"older's inequality to each product and using \eqref{eq:adaptive-stationary-derivative-comparison}, we thus obtain
\begin{align*}
\|\partial_\theta^\ell(P_t^{\theta,r}a_\theta(w)-\bar a(\theta))\|
&\le C(1+|w|)^b\sum_{i=0}^\ell
\|\partial_\theta^i(\Phi_{0,-t}^{\theta,r}(w)-\zeta_\theta^{(r)})\|_{L^2}
\le Ce^{-\lambda t}(1+|w|)^b.
\end{align*}
This establishes \eqref{eq:adaptive-centered-semigroup-derivative} for $\smash{j=0}$.

For $j\ge1$, the derivative of $\smash[t]{\bar a(\theta)}$ with respect to $w$ vanishes.
Moreover, since $\smash{a_\theta(\Phi_t^{\theta,r}(w))}$ depends on $w$ only through $\smash[b]{\Phi_t^{\theta,r}(w)}$, each term obtained by differentiating $\smash{\ell}$ times in $\smash{\theta}$ and $j$ times in $w$ contains at least one derivative of $\smash{\Phi_t^{\theta,r}(w)}$ involving differentiation with respect to $w$.
By \eqref{eq:adaptive-flow-derivatives} in \Cref{lem:adaptive-jet-representation}, this factor decays exponentially in $L^q$, while the remaining factors have moments bounded by polynomials in $\smash{|w|}$.
A further application of H\"older's inequality therefore gives \eqref{eq:adaptive-centered-semigroup-derivative} for $j\ge1$.

We now turn to the Poisson equation.
Since the bound in \eqref{eq:adaptive-centered-semigroup-derivative} is integrable in time and locally uniform in $w$, we may differentiate under the integral in \eqref{eq:adaptive-general-poisson} to obtain
\begin{equation}
\|\partial_\theta^\ell D_w^jv_\theta(w)\|
\le C(1+|w|)^b\int_0^\infty e^{-\lambda t}\,\dd t
\le C(1+|w|)^b,\qquad \ell+j\le m.
\label{eq:adaptive-poisson-growth}
\end{equation}
In particular, $\smash{v\in\mathcal P^m}$.
To verify \eqref{eq:adaptive-general-poisson-equation}, we apply $\smash{P_h^{\theta,r}}$ to \eqref{eq:adaptive-general-poisson}, for $\smash{h>0}$.
By \eqref{eq:adaptive-centered-semigroup-derivative} and the moment bound \eqref{eq:adaptive-augmented-moments} in \Cref{lem:adaptive-jet-representation}, we may interchange the expectation and the time integral.
The semigroup property then gives
\begin{align*}
P_h^{\theta,r}v_\theta(w)
&=-\int_0^\infty(P_{t+h}^{\theta,r}a_\theta(w)-\bar a(\theta))\,\dd t\\
&=-\int_h^\infty(P_t^{\theta,r}a_\theta(w)-\bar a(\theta))\,\dd t
=v_\theta(w)+\int_0^h(P_t^{\theta,r}a_\theta(w)-\bar a(\theta))\,\dd t.
\end{align*}

On the other hand, since $m\ge2$, applying It\^o's formula to $\smash{v_\theta(\Phi_t^{\theta,r}(w))}$ and taking expectations gives
\[
P_h^{\theta,r}v_\theta(w)-v_\theta(w)
=\int_0^h\E\big[(\mathscr L_\theta^{(r)}v_\theta)(\Phi_t^{\theta,r}(w))\big]\,\dd t.
\]
Here the stochastic integral has mean zero by the polynomial growth bound \eqref{eq:adaptive-poisson-growth} and the moment bounds in \Cref{prop:adaptive-moments}.
Equating the two expressions for the increment and dividing by $\smash{h}$, we obtain
\[
\frac1h\int_0^h\E\big[(\mathscr L_\theta^{(r)}v_\theta)(\Phi_t^{\theta,r}(w))\big]\,\dd t
=\frac1h\int_0^h(P_t^{\theta,r}a_\theta(w)-\bar a(\theta))\,\dd t.
\]
Since $\smash{\Phi_0^{\theta,r}(w)}=w$ and both $\smash{\mathscr L_\theta^{(r)}v_\theta}$ and $a_\theta$ are continuous with at most polynomial growth, the moment bounds in \Cref{prop:adaptive-moments} allow us to pass to the limit as $\smash{h\downarrow0}$, giving \eqref{eq:adaptive-general-poisson-equation}.
\end{proof}

\subsubsection{Orders needed in the estimation problem}
\label{app:adaptive-poisson-orders}
We now apply the preceding results to the estimation problem and verify that four derivatives of the coefficients suffice for our convergence and asymptotic normality results.
For the estimator, we have $\smash{\mathsf Z_t^{(1)}=\mathsf Z_t}$ and $\smash{\Pi_\theta^{(1)}=\Pi_\theta}$.
Since the predicted drift derivative in \eqref{eq:virtual-drift-sensitivity} involves only first derivatives of the coefficients, it follows from \eqref{eq:adaptive-score-sde} and \eqref{eq:adaptive-score-drift} that $\smash{\mathsf D,\mathsf H\in\mathcal P^3}$ when $\smash{k=4}$.
We may therefore apply \Cref{lem:adaptive-poisson-regularity} with $\smash{r=1}$, $\smash{m=2}$ and $\smash{a=\mathsf H}$, since $\smash{m+r+1}=4$.
In this case, $\smash{\bar a(\theta)=h(\theta)}$ and \eqref{eq:adaptive-general-poisson} coincides with \eqref{eq:adaptive-poisson}, so that
\[
u_\theta(z)=-\int_0^\infty\big(P_t^{\theta,1}\mathsf H_\theta(z)-h(\theta)\big)\,\dd t,
\qquad
\mathscr L_\theta u_\theta=\mathsf H_\theta-h(\theta).
\]
In particular, $\smash{h}$ has bounded continuous derivatives through order two and $\smash{u\in\mathcal P^2}$.

For the asymptotic covariance, since $\smash{\mathsf D\in\mathcal P^3}$ and $\smash{u\in\mathcal P^2}$, the martingale coefficient in \eqref{eq:adaptive-effective-noise} satisfies
\[
V_\theta(z)=\mathsf D_\theta(z)+D_zu_\theta(z)\Sigma,
\qquad V\in\mathcal P^1,\qquad VV^\top\in\mathcal P^1.
\]
By \Cref{prop:adaptive-stationary-jets}, the stationary solution $\smash{\zeta_\theta^{(1)}}$ is continuous in $\smash{\theta}$ in $L^q$, with uniformly bounded moments of every order.
Thus, by continuity, polynomial growth and uniform integrability, the map $\smash{\theta\mapsto\Pi_\theta(V_\theta V_\theta^\top)}$ is continuous.

\subsection{Existence and weighted reflection estimates}
\label{app:adaptive-existence}
We next establish well-posedness of the joint dynamics of the particles and the reflected estimator.

\begin{proposition}
\label{prop:adaptive-existence}
Equations~\eqref{eq:adaptive-fast-system} and \eqref{eq:adaptive-reflected-estimator}, with the stated normal reflection, have a unique global strong solution satisfying \eqref{eq:adaptive-uniform-moments}.
\end{proposition}

\begin{proof}
We first truncate the coefficients of the joint system.
To do so, let $\smash{\chi_n:\R^{d_{\mathrm{aug}}}}\to\smash{[0,1]}$ be a smooth function which is equal to one on $\smash{|z|\le n}$ and zero on $\smash{|z|\ge n+1}$.
Multiplying the drift and diffusion coefficients in \eqref{eq:adaptive-fast-system} and \eqref{eq:adaptive-reflected-estimator} by $\smash{\chi_n(z)}$ gives coefficients which are bounded and globally Lipschitz on $\smash{\Theta\times\R^{d_{\mathrm{aug}}}}$, uniformly in time.

To apply \citet[Theorem~5.1]{saisho1987stochastic}, we include time as an additional coordinate, extending $\gamma_t$ by $\gamma_0$ for $\smash{t<0}$.
The resulting coefficients are bounded and globally Lipschitz, since the learning rate is bounded and Lipschitz.
The domain $\smash{\operatorname{int}\Theta\times\R^{d_{\mathrm{aug}}+1}}$ satisfies condition (A) of that theorem by convexity.
To verify condition (B), choose $\smash{\overline B(a_0,r_0)\subset\operatorname{int}\Theta}$.
For $\smash{\theta,\vartheta\in\partial\Theta}$ with $\smash{|\theta-\vartheta|}<\smash{r_0/2}$, every inward unit normal $\boldsymbol n$ at $\smash{\vartheta}$ satisfies $\smash{\langle a_0-\theta,\boldsymbol n\rangle} \ge \smash{r_0-|\theta-\vartheta|}\ge \smash{r_0/2}$.
Normalising $\smash{a_0-\theta}$ and using compactness of $\smash{\Theta}$ gives the required uniform bound, since all normals to the product domain have zero components outside the parameter coordinates.
The truncated equations therefore have a unique strong solution with the stated normal reflection.

It remains to remove the truncation.
Write $\smash{(\theta_t^{[n]},\mathsf Z_t^{[n]})}$ for the solution at truncation level $n$ and define the stopping time $\smash{\tau_n=\inf\{t\ge0:|\mathsf Z_t^{[n]}|\ge n\}}$.
For any $\smash{m>n}$, the coefficients at truncation levels $m$ and $n$ agree on $\smash{|z|\le n}$.
By pathwise uniqueness, the two solutions therefore agree up to the first exit of either solution from $\smash{|z|<n}$.
By continuity, both solutions exit at the same time $\tau_n$, and hence $\smash{\tau_n\le\tau_m}$.

We now use the stopped parameter process $\smash[b]{\theta_{t\wedge\tau_n}^{[n]}}$ as input to the original particle and sensitivity equations in \eqref{eq:adaptive-fast-system}.
By uniqueness in \Cref{prop:adaptive-moments}, the resulting process $\smash{\mathsf Z_t}$ agrees with $\smash{\mathsf Z_t^{[n]}}$ up to time $\tau_n$.
Since the moment bound \eqref{eq:adaptive-uniform-moments} in \Cref{prop:adaptive-moments} is uniform over the parameter processes, covering $\smash{[0,T]}$ by finitely many unit intervals and applying Markov's inequality gives
\[
\mathbb P(\tau_n\le T)
\le\mathbb P\Big(\sup_{0\le s\le T}|\mathsf Z_s|\ge n\Big)
\le n^{-2}\E\sup_{0\le s\le T}|\mathsf Z_s|^2
\le C_Tn^{-2}.
\]
Since the stopping times $\tau_n$ are nondecreasing and $\smash{T>0}$ is arbitrary, it follows that $\smash{\tau_n\to\infty}$ almost surely.
The truncated solutions therefore define a global strong solution, and the same localisation argument gives pathwise uniqueness.
Finally, applying \Cref{prop:adaptive-moments} to the resulting parameter process gives \eqref{eq:adaptive-uniform-moments}.
\end{proof}

We next establish bounds on the growth of the joint process $\smash{\mathsf Z_t}$ and on the weighted total variation of the reflection process $K$.

\begin{lemma}
\label{lem:adaptive-reflection-moments}
For every $\smash{\nu>0}$, $0<\smash{\varepsilon}<\smash{2\eta-1}$ and finite $m\ge0$, each of
\begin{equation}
\mathcal U_\nu=\sup_{t\ge0}\frac{1+|\mathsf Z_t|}{(1+t)^\nu},
\quad I_\varepsilon=\int_0^\infty\gamma_t(1+t)^\varepsilon\,\dd|K|_t,
\quad \int_0^\infty\gamma_t(1+|\mathsf Z_t|)^m\,\dd|K|_t
\label{eq:adaptive-polynomial-reflection}
\end{equation}
has moments of every finite order.
\end{lemma}

\begin{proof}
We first bound $\mathcal U_\nu$ in \eqref{eq:adaptive-polynomial-reflection} by considering each interval $\smash{[n,n+1]}$ separately.
By the uniform moment bound \eqref{eq:adaptive-uniform-moments} in \Cref{prop:adaptive-moments}, we have
\[
\E \,\mathcal U_\nu^q
\le\sum_{n\ge0}(1+n)^{-q\nu}\E\sup_{n\le t\le n+1}(1+|\mathsf Z_t|)^q
\le C_q\sum_{n\ge0}(1+n)^{-q\nu}.
\]
The series converges whenever $\smash{q\nu>1}$, and finiteness of all lower moments follows from Jensen's inequality.

We next bound the weighted total variation $I_\varepsilon$ in \eqref{eq:adaptive-polynomial-reflection}.
The key observation is that each unit of reflection decreases the squared distance of $\smash{\theta_t}$ from a fixed interior point by at least a strictly positive constant.
To see this, choose $\smash{a_0\in\operatorname{int}\Theta}$ and $\smash{r_0>0}$ such that $\smash{\overline B(a_0,r_0)\subset\operatorname{int}\Theta}$.
Since $\smash{|n_t|=1}$ for $\smash{\dd|K|}$-almost every $t$, we may take $\smash{a_0+r_0n_t}\in\smash{\Theta}$ as the comparison point in the definition of the normal cone in \eqref{eq:normal-cone}.
It follows that
\[
0\ge\langle n_t,a_0+r_0n_t-\theta_t\rangle
=r_0-\langle\theta_t-a_0,n_t\rangle,
\qquad \dd|K|\text{-almost everywhere}.
\]
Thus, the contribution of the reflection term to the squared distance from $a_0$ is bounded above by $\smash{-2r_0\,\dd|K|_t}$.

Now write $\smash{\mathsf H_t}=\smash{\mathsf H_{\theta_t}(\mathsf Z_t)}$ and $\smash{\mathsf D_t}=\smash{\mathsf D_{\theta_t}(\mathsf Z_t)}$.
Further, let $\smash{w_t}=\smash{(t_0+t)^{-\eta+\varepsilon}}$, which is decreasing since $\smash{\varepsilon}<\smash{2\eta-1}\le\smash{\eta}$.
Applying It\^o's formula to $\smash{w_t|\theta_t-a_0|^2}$ using the estimator dynamics in \eqref{eq:adaptive-reflected-estimator} gives
\begin{align*}
\dd(w_t|\theta_t-a_0|^2)
&=\big(\dot w_t|\theta_t-a_0|^2-2w_t\gamma_t\langle\theta_t-a_0,\mathsf H_t\rangle+w_t\gamma_t^2\|\mathsf D_t\|_{\mathrm F}^2\big)\,\dd t\\
&\quad+2w_t\gamma_t(\theta_t-a_0)^\top\mathsf D_t\,\dd\mathsf B_t
-2w_t\langle\theta_t-a_0,n_t\rangle\,\dd|K|_t.
\end{align*}
We now integrate over $\smash{[0,T]}$ and use the preceding lower bound on $\smash{\langle\theta_t-a_0,n_t\rangle}$.
Since $\dot w_t\le0$, $\smash{w_T|\theta_T-a_0|^2}\ge0$ and $\smash{\Theta}$ is compact, rearranging gives
\begin{equation}
2r_0\int_0^T\! w_t\,\dd|K|_t
\le C+C\int_0^T\!w_t\gamma_t\bigl(|\mathsf H_t|+\gamma_t\|\mathsf D_t\|_{\mathrm F}^2\bigr)\,\dd t +2\int_0^T\! w_t\gamma_t(\theta_t-a_0)^\top\mathsf D_t\,\dd\mathsf B_t.
\label{eq:adaptive-reflection-bound}
\end{equation}

It remains to bound the two integrals on the right-hand side of \eqref{eq:adaptive-reflection-bound} uniformly in $T$.
By \Cref{ass:learning-rate}, we have $\smash{w_t\gamma_t}=\smash{c(t_0+t)^{-2\eta+\varepsilon}}$, which is integrable and square integrable on $\smash{[0,\infty)}$ since $\smash{2\eta-\varepsilon>1}$.
Moreover, $\smash{\mathsf H_t}$ and $\smash{\mathsf D_t}$ have uniformly bounded moments of every order by the polynomial growth established in \Cref{app:adaptive-poisson-orders} and the moment bound \eqref{eq:adaptive-uniform-moments} in \Cref{prop:adaptive-moments}.
Thus, applying Minkowski's inequality to the first integral and using the boundedness of $\gamma_t$, we obtain
\begin{align*}
\Big\|\int_0^T w_t\gamma_t\big(|\mathsf H_t|+\gamma_t\|\mathsf D_t\|_{\mathrm F}^2\big)\,\dd t\Big\|_{L^q}
&\le\int_0^T w_t\gamma_t\big(\|\mathsf H_t\|_{L^q}+\gamma_t\|\mathsf D_t\|_{L^{2q}}^2\big)\,\dd t\\
&\le C_q\int_0^\infty w_t\gamma_t\,\dd t<\infty.
\end{align*}

For the stochastic integral, applying the Burkholder--Davis--Gundy inequality and using the boundedness of $\smash{\theta_t-a_0}$, followed by Minkowski's inequality in $\smash{L^{q/2}}$, gives, for $q\ge2$,
\begin{align*}
\Big\|\int_0^T w_t\gamma_t(\theta_t-a_0)^\top\mathsf D_t\,\dd\mathsf B_t\Big\|_{L^q}^2
&\le C_q\Big\|\int_0^T w_t^2\gamma_t^2\|\mathsf D_t\|_{\mathrm F}^2\,\dd t\Big\|_{L^{q/2}}\\
&\le C_q\int_0^T w_t^2\gamma_t^2\|\mathsf D_t\|_{L^q}^2\,\dd t
\le C_q\int_0^\infty w_t^2\gamma_t^2\,\dd t<\infty.
\end{align*}
Substituting these bounds into \eqref{eq:adaptive-reflection-bound} and applying the monotone convergence theorem as $\smash{T\to\infty}$, we obtain
\[
\E\Big(\int_0^\infty w_t\,\dd|K|_t\Big)^q
=\lim_{T\to\infty}\E\Big(\int_0^T w_t\,\dd|K|_t\Big)^q
\le C_q.
\]
Since $\smash{w_t\asymp\gamma_t(1+t)^\varepsilon}$, this establishes the required moment bounds for the weighted total variation $I_\varepsilon$ in \eqref{eq:adaptive-polynomial-reflection}.

Finally, given $m\ge0$, choose $\smash{\nu>0}$ such that $\smash{m\nu\le\varepsilon}$.
By the definition of $\mathcal U_\nu$ in \eqref{eq:adaptive-polynomial-reflection}, we have $\smash{(1+|\mathsf Z_t|)^m}\le\smash{\mathcal U_\nu^m(1+t)^{m\nu}}$ and thus
\[
\int_0^\infty\gamma_t(1+|\mathsf Z_t|)^m\,\dd|K|_t
\le\mathcal U_\nu^m\int_0^\infty\gamma_t(1+t)^\varepsilon\,\dd|K|_t
=\mathcal U_\nu^m I_\varepsilon.
\]
Applying H\"older's inequality and using the moment bounds just established for $\mathcal U_\nu$ and $I_\varepsilon$ gives
\[
\Big\|\int_0^\infty\gamma_t(1+|\mathsf Z_t|)^m\,\dd|K|_t\Big\|_{L^q}
\le\|\mathcal U_\nu^m\|_{L^{2q}}\|I_\varepsilon\|_{L^{2q}}<\infty.
\qedhere
\]
\end{proof}

\subsection{Poisson correction for the reflected estimator}
\label{app:adaptive-averaging}
We now use the Poisson equation to control the fluctuations of $\smash{\mathsf H_{\theta_t}(\mathsf Z_t)}$ about its stationary mean $\smash{h(\theta_t)}$ in the dynamics of the estimator \eqref{eq:adaptive-reflected-estimator}.
As in the proof of \Cref{lem:adaptive-reflection-moments}, we write $\smash{\mathsf H_t}=\smash{\mathsf H_{\theta_t}(\mathsf Z_t)}$ and $\smash{\mathsf D_t}=\smash{\mathsf D_{\theta_t}(\mathsf Z_t)}$.
Recall from \Cref{app:adaptive-poisson-orders} that the function $u_\theta$ defined in \eqref{eq:adaptive-poisson} satisfies $\smash{(\mathscr L_\theta u_\theta)(z)}=\smash{\mathsf H_\theta(z)-h(\theta)}$.
Thus, applying It\^o's formula to $\smash{\gamma_tu_{\theta_t}(\mathsf Z_t)}$ produces a drift term $\smash{\gamma_t(\mathsf H_t-h(\theta_t))}$, which can be used to cancel the fluctuations in the drift of the estimator.
Motivated by this observation, we introduce the corrected process
\begin{equation}
\xi_t=\theta_t+\gamma_t u_t,\qquad u_t=u_{\theta_t}(\mathsf Z_t).
\label{eq:adaptive-correction-definition}
\end{equation}
As we show below, the leading drift term in the dynamics of $\smash{\xi_t}$ is then given by $\smash{-\gamma_t h(\theta_t)}$.
Here and below, we write $D_\theta u_t$, $D_z u_t$, $\smash{\partial_{\theta_i z_j}u_t}$ and $\smash{\partial_{\theta_i\theta_j}u_t}$ for the corresponding derivatives of $u$ evaluated at $\smash{(\theta_t,\mathsf Z_t)}$.

We first derive the dynamics of $u_t$.
Since the particle system \eqref{eq:adaptive-fast-system} and the estimator \eqref{eq:adaptive-reflected-estimator} are driven by the same Brownian motions, and $K$ has finite variation on bounded intervals, their quadratic covariations satisfy
\[
\dd\langle\theta,\mathsf Z\rangle_t=\gamma_t\mathsf D_t\Sigma^\top\,\dd t,\qquad
\dd\langle\theta\rangle_t=\gamma_t^2\mathsf D_t\mathsf D_t^\top\,\dd t,\qquad
\dd\langle\mathsf Z\rangle_t=\Sigma\Sigma^\top\,\dd t.
\]
Since $\smash{u\in\mathcal P^2}$ by \Cref{app:adaptive-poisson-orders}, we may apply It\^o's formula jointly to the parameter and particle dynamics.
Collecting the drift terms involving only derivatives with respect to $z$ in the generator $\smash{\mathscr L_{\theta_t}}$, we obtain
\begin{equation}
\begin{aligned}
\dd u_t
&=D_\theta u_t\,\dd\theta_t+(\mathscr L_{\theta_t}u_{\theta_t})(\mathsf Z_t)\,\dd t+D_z u_t\Sigma\,\dd\mathsf B_t\\
&\quad+\gamma_t\sum_{i,j}(\mathsf D_t\Sigma^\top)_{ij}\partial_{\theta_i z_j}u_t\,\dd t
+\frac{\gamma_t^2}2\sum_{i,j}(\mathsf D_t\mathsf D_t^\top)_{ij}\partial_{\theta_i\theta_j}u_t\,\dd t.
\end{aligned}
\label{eq:adaptive-poisson-ito}
\end{equation}
In particular, the mixed derivatives in the second line arise from the quadratic covariation of $\smash{\theta_t}$ and $\smash{\mathsf Z_t}$.

We now substitute \eqref{eq:adaptive-reflected-estimator} and \eqref{eq:adaptive-poisson-ito} into the dynamics of the corrected process in \eqref{eq:adaptive-correction-definition}, given by $\smash{\dd\xi_t}=\smash{\dd\theta_t+\dot\gamma_t u_t\,\dd t+\gamma_t\,\dd u_t}$.
By \eqref{eq:adaptive-general-poisson-equation} in \Cref{lem:adaptive-poisson-regularity} with $\smash{a=\mathsf H}$ and $\smash{r=1}$, the two drift terms of order $\gamma_t$ combine to give
\[
-\gamma_t\mathsf H_t+\gamma_t(\mathscr L_{\theta_t}u_{\theta_t})(\mathsf Z_t)
=-\gamma_t\mathsf H_t+\gamma_t\big(\mathsf H_t-h(\theta_t)\big)
=-\gamma_t h(\theta_t).
\]
Meanwhile, substituting the estimator dynamics into the first term on the right-hand side of \eqref{eq:adaptive-poisson-ito} and multiplying by $\gamma_t$ gives
\[
\gamma_tD_\theta u_t\,\dd\theta_t
=-\gamma_t^2D_\theta u_t\,\mathsf H_t\,\dd t
+\gamma_t^2D_\theta u_t\,\mathsf D_t\,\dd\mathsf B_t
-\gamma_tD_\theta u_t\,\dd K_t.
\]
Combining these expressions and collecting the drift, martingale and reflection terms, we obtain the following dynamics for the corrected process $\smash{\xi_t}$,
\begin{equation}
\dd\xi_t=-\gamma_th(\theta_t)\,\dd t+\gamma_t^2 b_t\,\dd t+\gamma_t W_t\,\dd\mathsf B_t
-(I+\gamma_tD_\theta u_t)\,\dd K_t,
\label{eq:nonconvex-corrected-process}
\end{equation}
where the drift and martingale coefficients are given by
\begin{align*}
b_t&=\frac{\dot\gamma_t}{\gamma_t^2}u_t-D_\theta u_t\,\mathsf H_t
+\sum_{i,j}(\mathsf D_t\Sigma^\top)_{ij}\partial_{\theta_i z_j}u_t
+\frac{\gamma_t}2\sum_{i,j}(\mathsf D_t\mathsf D_t^\top)_{ij}\partial_{\theta_i\theta_j}u_t,\\
W_t&=V_{\theta_t}(\mathsf Z_t)+\gamma_tD_\theta u_t\,\mathsf D_t,
\end{align*}
and where $\smash{V_\theta(z)}=\smash{\mathsf D_\theta(z)+D_zu_\theta(z)\Sigma}$ denotes the coefficient of the martingale term appearing in \eqref{eq:adaptive-effective-noise}.

We next establish moment bounds on the coefficients in \eqref{eq:nonconvex-corrected-process}.
By \Cref{ass:learning-rate}, both $\gamma_t$ and $\smash{|\dot\gamma_t|/\gamma_t^2}=\smash{(\eta/c)(t_0+t)^{\eta-1}}$ are bounded, since $\eta\le1$.
Combining this with the polynomial growth bounds established in \Cref{app:adaptive-poisson-orders}, we obtain, for some $\smash{C,m<\infty}$, $\smash{|u_t|+\|D_\theta u_t\|+|b_t|+\|W_t\|_{\mathrm F}} \le \smash{C(1+|\mathsf Z_t|)^m}$.
Applying the uniform moment bound \eqref{eq:adaptive-uniform-moments} in \Cref{prop:adaptive-moments} therefore gives, for every $q\ge1$,
\begin{equation}
\sup_{t\ge0}\E\big[|u_t|^q+\|D_\theta u_t\|^q+|b_t|^q+\|W_t\|_{\mathrm F}^q\big]<\infty.
\label{eq:adaptive-correction-moments}
\end{equation}
Moreover, by \eqref{eq:adaptive-polynomial-reflection} in \Cref{lem:adaptive-reflection-moments}, the additional reflection term introduced by the Poisson correction satisfies
\[
\int_0^\infty\gamma_t\|D_\theta u_t\|\,\dd|K|_t
\le C\int_0^\infty\gamma_t(1+|\mathsf Z_t|)^m\,\dd|K|_t<\infty
\qquad\text{almost surely}.
\]
Finally, we show that the difference between the corrected process and the original estimator vanishes almost surely.
Choosing $\smash{\nu>0}$ such that $\smash{m\nu<\eta}$ and recalling the definition of $\mathcal U_\nu$ in \eqref{eq:adaptive-polynomial-reflection}, we obtain
\begin{equation}
|\xi_t-\theta_t|=\gamma_t|u_t|
\le C\gamma_t(1+|\mathsf Z_t|)^m
\le C\mathcal U_\nu^m\gamma_t(1+t)^{m\nu}\longrightarrow0
\qquad\text{almost surely}.
\label{eq:adaptive-correction-limit}
\end{equation}
This follows since $\smash{\mathcal U_\nu<\infty}$ almost surely by \Cref{lem:adaptive-reflection-moments} and $\smash{\gamma_t(1+t)^{m\nu}}=\smash{O(t^{m\nu-\eta})}\to0$ as $\smash{t\to\infty}$ by \Cref{ass:learning-rate} and our choice of $\nu$.

\subsection{Convergence to the constrained stationary set}
\label{app:nonconvex-proof}
We now use the corrected process in \eqref{eq:adaptive-correction-definition} to establish convergence to the set of constrained stationary points.
A difficulty in extending the convergence argument of \cite{sirignano2017stochastic} to our setting is the presence of the reflection term.
Indeed, applying It\^o's formula directly to $\smash{\cJ_{\boldsymbol N,\boldsymbol M}(\theta_t)}$ would introduce the term
$\smash{-\langle h(\theta_t),n_t\rangle\,\dd|K|_t,}$
which may be positive, depending on the direction of the gradient at the boundary of $\smash{\Theta}$.
Moreover, the gradient of the objective need not vanish at a constrained stationary point.

To address these difficulties, we consider the Moreau envelope of the constrained objective \citep{davis2019stochastic}.
As we show below, its gradient vanishes precisely at the constrained stationary points, and the contribution of the reflection term to the change in the envelope at $\smash{\theta_t}$ is nonpositive.
The envelope is also defined on all of $\smash{\R^p}$, allowing us to evaluate it at the corrected process $\smash{\xi_t}$, which may lie outside $\smash{\Theta}$.

\begin{proof}[Proof of \Cref{thm:adaptive-nonconvex}]
First, existence and uniqueness follow directly from \Cref{prop:adaptive-existence}.
It thus remains to prove convergence.
To do so, we first characterise the constrained stationary points of the finite-population objective in terms of its Moreau envelope.
Write $\smash{J=\cJ_{\boldsymbol N,\boldsymbol M}}$ and $L=\smash{\sup_{\theta\in\Theta}\|Dh(\theta)\|}$, which is finite by \Cref{app:adaptive-poisson-orders}.
Moreover, since $\smash{\Theta}$ is convex, $\smash{h}$ is $L$-Lipschitz on $\smash{\Theta}$.
For $\smash{\lambda>0}$ with $\smash{\lambda L<1}$, as in \eqref{eq:adaptive-projected-gradient}, define the Moreau envelope $\smash{\Phi_\lambda}$ of the constrained objective and the associated map $r_\lambda$ by
\begin{equation}
\Phi_\lambda(x)=\min_{y\in\Theta}\Big\{J(y)+\frac{|x-y|^2}{2\lambda}\Big\},
\qquad r_\lambda(x)=\frac{x-q_\lambda(x)}\lambda,\quad x\in\R^p,
\label{eq:nonconvex-envelope}
\end{equation}
where $\smash{q_\lambda(x)}$ denotes the minimiser.
Since $\smash{D^2J}\succeq\smash{-LI}$ on $\smash{\Theta}$, the extension of $J$ by $+\infty$ outside $\smash{\Theta}$ is $L$-weakly convex.
Thus, since $\smash{\lambda L<1}$, the minimiser $\smash{q_\lambda(x)}$ exists and is unique by compactness and strong convexity of the minimisation problem.
Moreover, by \citet[Lemma~2.2]{davis2019stochastic}, the Moreau envelope $\smash{\Phi_\lambda}$ is continuously differentiable, with $\smash{\nabla\Phi_\lambda=r_\lambda}$.
The first-order optimality condition for the minimisation in \eqref{eq:nonconvex-envelope} can then be written as
\[
r_\lambda(x)-h(q_\lambda(x))\in N_\Theta(q_\lambda(x)),
\qquad\text{or equivalently}\qquad
q_\lambda(x)=\operatorname{proj}_\Theta[x-\lambda h(q_\lambda(x))].
\]
By \eqref{eq:adaptive-stationary-set}, $\smash{q_\lambda(\theta)=\theta}$ if and only if $\smash{\theta\in\mathcal S_\Theta}$.
Thus $r_\lambda$ vanishes precisely on $\mathcal S_\Theta$, where $\smash{\Phi_\lambda}$ agrees with $J$.

Our first aim is to show that, for each $\smash{\lambda>0}$ satisfying $\smash{\lambda L<1}$, it holds almost surely that
\[
\Phi_\lambda(\theta_t)\ \text{converges as }t\to\infty,
\qquad
\int_0^\infty\gamma_t|r_\lambda(\theta_t)|^2\,\dd t<\infty.
\]
We will then compare the envelopes for two different values of $\smash{\lambda}$ to deduce that every limit point of $\smash{\theta_t}$ belongs to $\mathcal S_\Theta$.

By nonexpansiveness of the projection and the $L$-Lipschitz continuity of $\smash{h}$, the preceding optimality condition gives $\smash{(1-\lambda L)|q_\lambda(x)-q_\lambda(x')|}\le\smash{|x-x'|}$, so that $q_\lambda$ and hence $r_\lambda$ are Lipschitz continuous.
Moreover, evaluating the minimum defining $\smash{\Phi_\lambda(x')}$ at $\smash{q_\lambda(x)}$ and expanding the square gives
\begin{equation}
\Phi_\lambda(x')-\Phi_\lambda(x)\le\frac{|x'-q_\lambda(x)|^2-|x-q_\lambda(x)|^2}{2\lambda}
=r_\lambda(x)^\top(x'-x)+\frac{|x'-x|^2}{2\lambda}.
\label{eq:adaptive-envelope-increment}
\end{equation}

We next derive two inequalities to control the contributions of the drift and reflection terms in \eqref{eq:nonconvex-corrected-process}.
For $\smash{\theta\in\Theta}$, testing the optimality condition for $\smash{q_\lambda(\theta)}$ against $\smash{\theta-q_\lambda(\theta)}=\smash{\lambda r_\lambda(\theta)}$ gives
\[
0\ge\langle r_\lambda(\theta)-h(q_\lambda(\theta)),\theta-q_\lambda(\theta)\rangle
=\lambda\big(|r_\lambda(\theta)|^2-r_\lambda(\theta)^\top h(q_\lambda(\theta))\big).
\]
Using this bound on $\smash{r_\lambda(\theta)^\top h(q_\lambda(\theta))}$ and the Lipschitz continuity of $\smash{h}$ on $\smash{\Theta}$, we then obtain
\begin{align*}
r_\lambda(\theta)^\top h(\theta)
&=r_\lambda(\theta)^\top h(q_\lambda(\theta))+r_\lambda(\theta)^\top\big(h(\theta)-h(q_\lambda(\theta))\big)\\
&\ge |r_\lambda(\theta)|^2-L|r_\lambda(\theta)||\theta-q_\lambda(\theta)|
=(1-\lambda L)|r_\lambda(\theta)|^2.
\end{align*}

Meanwhile, since $\smash{q_\lambda(\theta)\in\Theta}$, the definition of the normal cone in \eqref{eq:normal-cone} gives $\smash{\langle q_\lambda(\theta)}-\smash{\theta,n\rangle}\le0$ for every $\smash{n\in N_\Theta(\theta)}$.
Recalling that $\smash{r_\lambda(\theta)}=\smash{\lambda^{-1}(\theta-q_\lambda(\theta))}$, we have therefore established
\begin{equation}
r_\lambda(\theta)^\top h(\theta)\ge(1-\lambda L)|r_\lambda(\theta)|^2,
\qquad r_\lambda(\theta)^\top n\ge0\quad(n\in N_\Theta(\theta)).
\label{eq:nonconvex-descent}
\end{equation}

We are now ready to show that $\smash{\Phi_\lambda(\xi_t)}$ converges almost surely.
Although $\smash{\Phi_\lambda}$ need not be twice continuously differentiable, we can bound its increments directly using \eqref{eq:adaptive-envelope-increment}.
Indeed, for a partition $s=\smash{s_0}<\smash{s_1}<\smash{\dots}<\smash{s_m}=t$, applying \eqref{eq:adaptive-envelope-increment} with $\smash{x=\xi_{s_i}}$ and $\smash{x'=\xi_{s_{i+1}}}$ and summing over $i$ gives
\[
\Phi_\lambda(\xi_t)-\Phi_\lambda(\xi_s)
\le\sum_{i=0}^{m-1}r_\lambda(\xi_{s_i})^\top(\xi_{s_{i+1}}-\xi_{s_i})
+\frac1{2\lambda}\sum_{i=0}^{m-1}|\xi_{s_{i+1}}-\xi_{s_i}|^2.
\]
Since $\smash{\xi_t}$ is a continuous semimartingale and $r_\lambda$ is continuous, the first sum converges in probability to the stochastic integral of $\smash{r_\lambda(\xi_v)}$ against $\smash{\dd\xi_v}$ as the mesh of the partition tends to zero.
Meanwhile, the sum of the squared increments converges in probability to the trace of the quadratic variation of $\smash{\xi}$ over $\smash{[s,t]}$.
By \eqref{eq:nonconvex-corrected-process}, only the martingale term contributes to this quadratic variation, so that $\smash{\operatorname{tr}(\langle\xi\rangle_t-\langle\xi\rangle_s)} =\smash[b]{\int_s^t\gamma_v^2\|W_v\|_{\mathrm F}^2\,\dd v}$.
Passing to the limit in the inequality for the sum over the partition, we therefore obtain, almost surely,
\begin{equation}
\Phi_\lambda(\xi_t)-\Phi_\lambda(\xi_s)\le\int_s^t r_\lambda(\xi_v)^\top\dd\xi_v
+\frac1{2\lambda}\int_s^t\gamma_v^2\|W_v\|_{\mathrm F}^2\,\dd v.
\label{eq:adaptive-envelope-integral}
\end{equation}
The inequality holds almost surely for all rational endpoints simultaneously, and hence, by continuity, for all $\smash{0\le s\le t}$.

To apply \eqref{eq:nonconvex-descent}, we first replace $\smash{r_\lambda(\xi_t)}$ by $\smash{r_\lambda(\theta_t)}$ in the leading drift and reflection terms.
By the Lipschitz continuity of $r_\lambda$ and the definition of $\smash{\xi_t}$ in \eqref{eq:adaptive-correction-definition}, we have $\smash{|r_\lambda(\xi_t)-r_\lambda(\theta_t)|}\le \smash{C|\xi_t-\theta_t|}=\smash{C\gamma_t|u_t|}$.
Thus, using the first inequality in \eqref{eq:nonconvex-descent} and also the boundedness of $\smash{h}$ on $\smash{\Theta}$, we obtain
\begin{align*}
-\gamma_t r_\lambda(\xi_t)^\top h(\theta_t)
&=-\gamma_t r_\lambda(\theta_t)^\top h(\theta_t)-\gamma_t\big(r_\lambda(\xi_t)-r_\lambda(\theta_t)\big)^\top h(\theta_t)\\
&\le-(1-\lambda L)\gamma_t|r_\lambda(\theta_t)|^2+C\gamma_t^2|u_t|.
\end{align*}
Similarly, recalling that $\smash{\dd K_t}=\smash{n_t\,\dd|K|_t}$ and using the second inequality in \eqref{eq:nonconvex-descent}, we arrive at
\begin{align*}
-r_\lambda(\xi_t)^\top\dd K_t
&=-r_\lambda(\theta_t)^\top n_t\,\dd|K|_t-\big(r_\lambda(\xi_t)-r_\lambda(\theta_t)\big)^\top n_t\,\dd|K|_t \le C\gamma_t|u_t|\,\dd|K|_t.
\end{align*}
Moreover, since $r_\lambda$ is bounded on $\smash{\Theta}$, we have $\smash{|r_\lambda(\xi_t)|}\le \smash{C(1+\gamma_t|u_t|)}$.
Combining this estimate with the polynomial growth bounds in \Cref{app:adaptive-averaging}, we obtain, for some $\smash{C,m<\infty}$,
\[
|u_t|+|r_\lambda(\xi_t)^\top b_t|+\|W_t\|_{\mathrm F}^2+\|r_\lambda(\xi_t)^\top D_\theta u_t\|
\le C(1+|\mathsf Z_t|)^m.
\]

We can now combine these estimates to bound the increments of the Moreau envelope along the corrected process.
Substituting \eqref{eq:nonconvex-corrected-process} into \eqref{eq:adaptive-envelope-integral}, we obtain, for all $\smash{0\le s\le t}$,
\begin{align*}
\Phi_\lambda(\xi_t)-\Phi_\lambda(\xi_s)
&\le-\int_s^t\gamma_v r_\lambda(\xi_v)^\top h(\theta_v)\,\dd v
+\int_s^t\gamma_v^2\Big(r_\lambda(\xi_v)^\top b_v+\frac1{2\lambda}\|W_v\|_{\mathrm F}^2\Big)\,\dd v\\
&\quad-\int_s^t r_\lambda(\xi_v)^\top(I+\gamma_vD_\theta u_v)\,\dd K_v
+\int_s^t\gamma_v r_\lambda(\xi_v)^\top W_v\,\dd\mathsf B_v.
\end{align*}
Applying the preceding bounds to the drift and reflection terms then gives, for sufficiently large $C$ and $m$,
\begin{align*}
\Phi_\lambda(\xi_t)-\Phi_\lambda(\xi_s)
&\le-(1-\lambda L)\int_s^t\gamma_v|r_\lambda(\theta_v)|^2\,\dd v
+C\int_s^t(1+|\mathsf Z_v|)^m\big(\gamma_v^2\,\dd v+\gamma_v\,\dd|K|_v\big)\\
&\quad+\int_s^t\gamma_v r_\lambda(\xi_v)^\top W_v\,\dd\mathsf B_v.
\end{align*}
Thus, writing
$\smash{\mathcal M_t}=\smash{\int_0^t\gamma_v r_\lambda(\xi_v)^\top W_v\,\dd\mathsf B_v}$
and
$\smash{A_t}=\smash{C\int_0^t(1+|\mathsf Z_v|)^m\big(\gamma_v^2\,\dd v+\gamma_v\,\dd|K|_v\big)}$,
and rearranging the preceding inequality, we see that the process
\begin{equation}
E_t=\Phi_\lambda(\xi_t)+(1-\lambda L)\int_0^t\gamma_v|r_\lambda(\theta_v)|^2\,\dd v-\mathcal M_t-A_t
\label{eq:nonconvex-envelope-energy}
\end{equation}
is almost surely nonincreasing.

We now bound $A_t$ and $\mathcal M_t$ in \eqref{eq:nonconvex-envelope-energy} uniformly in time.
For the two integrals defining $A_t$, we use \eqref{eq:adaptive-uniform-moments} in \Cref{prop:adaptive-moments} and \eqref{eq:adaptive-polynomial-reflection} in \Cref{lem:adaptive-reflection-moments}, respectively, to obtain
\[
\E A_\infty\le C\int_0^\infty\gamma_t^2\,\dd t
+C\,\E\int_0^\infty\gamma_t(1+|\mathsf Z_t|)^m\,\dd|K|_t<\infty.
\]
For the martingale $\mathcal M_t$, we first use H\"older's inequality, the bound on $\smash{r_\lambda(\xi_t)}$ and \eqref{eq:adaptive-correction-moments} to obtain
\[
\E|W_t^\top r_\lambda(\xi_t)|^2
\le\big(\E\|W_t\|_{\mathrm F}^4\big)^{1/2}\big(\E|r_\lambda(\xi_t)|^4\big)^{1/2}\le C.
\]
Thus, by It\^o's isometry and the square integrability of the learning rate in \Cref{ass:learning-rate}, we have
\[
\E|\mathcal M_t|^2
=\int_0^t\gamma_v^2\E|W_v^\top r_\lambda(\xi_v)|^2\,\dd v
\le C\int_0^\infty\gamma_v^2\,\dd v<\infty.
\]
It follows that $A_t$ has a finite limit almost surely, and the same holds for $\mathcal M_t$ by the martingale convergence theorem.

We now use the fact that $\smash{E_t}\le \smash{E_0}=\smash{\Phi_\lambda(\xi_0)}$ almost surely.
By \eqref{eq:nonconvex-envelope} and \eqref{eq:adaptive-correction-moments}, we have $\smash{\Phi_\lambda}\ge\smash{\min_\Theta J}$ and $\smash{\E\Phi_\lambda(\xi_0)}<\smash{\infty}$.
Thus, taking expectations in \eqref{eq:nonconvex-envelope-energy} and using $\smash{\E\mathcal M_t=0}$ and $\smash{A_t\le A_\infty}$, we obtain
\[
(1-\lambda L)\int_0^t\gamma_v\E|r_\lambda(\theta_v)|^2\,\dd v
\le \E\Phi_\lambda(\xi_0)-\min_\Theta J+\E A_\infty.
\]
The right-hand side of this bound is independent of $t$.
Thus, letting $\smash{t\to\infty}$ and recalling that $\smash{\lambda L<1}$, we obtain
\begin{equation}
\int_0^\infty\gamma_t\E|r_\lambda(\theta_t)|^2\,\dd t<\infty.
\label{eq:nonconvex-expected-envelope}
\end{equation}
By Tonelli's theorem, the integral in \eqref{eq:nonconvex-envelope-energy} therefore has a finite limit almost surely.
We now just need to establish the convergence of $\smash{\Phi_\lambda(\xi_t)}$.
Since the integral in \eqref{eq:nonconvex-envelope-energy} is nonnegative, we have $\smash{E_t}\ge\smash{\min_\Theta J-\sup_{s\ge0}|\mathcal M_s|-A_\infty}$, where the right-hand side is finite almost surely by the continuity and almost sure convergence of $\mathcal M_t$ and the almost sure finiteness of $A_\infty$.
Thus, being nonincreasing and bounded below, $E_t$ converges almost surely to a finite limit.
Rearranging \eqref{eq:nonconvex-envelope-energy}, we now have
\[
\Phi_\lambda(\xi_t)=E_t-(1-\lambda L)\int_0^t\gamma_v|r_\lambda(\theta_v)|^2\,\dd v+\mathcal M_t+A_t,
\]
where each term on the right-hand side converges almost surely to a finite limit.
Hence $\smash{\Phi_\lambda(\xi_t)}$ converges almost surely.
Finally, since $\smash{\Theta}$ is compact and $\smash{\xi_t-\theta_t\to0}$ almost surely by \eqref{eq:adaptive-correction-limit}, uniform continuity of $\smash{\Phi_\lambda}$ on a compact neighbourhood of $\smash{\Theta}$ gives the same limit for $\smash{\Phi_\lambda(\theta_t)}$.

We next obtain the quantitative bound.
To do so, we compare the projection formula for $\smash{q_\lambda(\theta)}$ with the definition of $\mathcal G_\lambda$ in \eqref{eq:adaptive-projected-gradient}.
By nonexpansiveness of the projection, $\smash{|\mathcal G_\lambda(\theta)-r_\lambda(\theta)|} \le \smash{|h(\theta)-h(q_\lambda(\theta))|}\le\smash{\lambda L|r_\lambda(\theta)|}$.
Thus $\smash{|\mathcal G_\lambda(\theta)|}\le\smash{(1+\lambda L)|r_\lambda(\theta)|}$.
Substituting this bound into the numerator of \eqref{eq:adaptive-stationarity-bound} and using \eqref{eq:nonconvex-expected-envelope} gives the required estimate.

It remains to show that the distance to $\mathcal S_\Theta$ tends to zero along the entire trajectory.
To do so, compare the two Moreau envelopes corresponding to $\smash{\lambda}$ and $\smash{\mu=\lambda/2}$.
By the preceding argument, both $\smash{\Phi_\lambda(\theta_t)}$ and $\smash{\Phi_\mu(\theta_t)}$ converge almost surely.
Evaluating the minimum defining $\smash{\Phi_\lambda(\theta)}$ in \eqref{eq:nonconvex-envelope} at $\smash{q_\mu(\theta)}$, and that defining $\smash{\Phi_\mu(\theta)}$ at $\smash{q_\lambda(\theta)}$, gives
\begin{align*}
\Phi_\lambda(\theta)
\le\Phi_\mu(\theta)-\tfrac12(\mu^{-1}-\lambda^{-1})|\theta-q_\mu(\theta)|^2,
~~
\Phi_\mu(\theta)\le\Phi_\lambda(\theta)+\tfrac12(\mu^{-1}-\lambda^{-1})|\theta-q_\lambda(\theta)|^2.
\end{align*}
Rearranging these two bounds, and recalling the definitions of $r_\lambda$ and $\smash{r_\mu}$ in \eqref{eq:nonconvex-envelope}, we obtain
\begin{equation}
\frac{\lambda}{8}|r_\mu(\theta)|^2
\le\Phi_\mu(\theta)-\Phi_\lambda(\theta)
\le\frac{\lambda}{2}|r_\lambda(\theta)|^2.
\label{eq:adaptive-envelope-comparison}
\end{equation}
Combining the upper bound in \eqref{eq:adaptive-envelope-comparison} with \eqref{eq:nonconvex-expected-envelope} and applying Tonelli's theorem gives
\[
\int_0^\infty\gamma_t\big(\Phi_\mu(\theta_t)-\Phi_\lambda(\theta_t)\big)\,\dd t
\le\frac{\lambda}{2}\int_0^\infty\gamma_t|r_\lambda(\theta_t)|^2\,\dd t
<\infty
\qquad\text{almost surely}.
\]
The difference $\smash{\Phi_\mu(\theta_t)-\Phi_\lambda(\theta_t)}$ is nonnegative and converges almost surely.
Since $\smash{\int_0^\infty\gamma_t\,\dd t}=\smash{\infty}$ by \Cref{ass:learning-rate}, the preceding integral can be finite only if this difference converges to zero.
Applying the lower bound in \eqref{eq:adaptive-envelope-comparison} at $\smash{\theta_t}$, we therefore obtain
\[
0\le |r_\mu(\theta_t)|^2\le\frac{8}{\lambda}\big(\Phi_\mu(\theta_t)-\Phi_\lambda(\theta_t)\big)\longrightarrow0
\qquad\text{almost surely}.
\]
By continuity of $\smash{r_\mu}$, every limit point of $\smash{\theta_t}$ thus belongs to $\mathcal S_\Theta$.
Compactness of $\smash{\Theta}$ then gives $\smash{\dist(\theta_t,\mathcal S_\Theta)}\to0$, since otherwise a subsequence bounded away from $\mathcal S_\Theta$ would have a limit point outside this set.
Similarly, $\smash{J(\theta_t)-\Phi_\mu(\theta_t)}\to0$ since $\smash{J-\Phi_\mu}$ is continuous and vanishes on $\mathcal S_\Theta$.
This proves convergence of $\smash{J(\theta_t)}$.

Finally, by continuity of the trajectories and compactness of $\smash{\Theta}$, the sets $\smash{\overline{\{\theta_t:t\ge n\}}}$, $\smash{n\in\N}$, are compact, connected and nested.
Their intersection, which is the set of limit points of $\smash{\theta_t}$, is therefore connected.
If the stationary points are isolated, this nonempty connected subset of $\mathcal S_\Theta$ consists of a single point, to which $\smash{\theta_t}$ converges.
If $\smash{h}$ vanishes on $\mathcal S_\Theta$, continuity and compactness give $\smash{|h(\theta_t)|\to0}$ by the same argument as for $\smash{J-\Phi_\mu}$.
This completes the proof.
\end{proof}

We now use the gradient approximation bound to deduce the corresponding result for the mean-field objective.

\begin{proof}[Proof of \Cref{cor:adaptive-meanfield-stationarity}]
Since $h=\smash{\nabla\cJ_{\boldsymbol N,\boldsymbol M}}$, the triangle inequality and \eqref{eq:contrast-C2-rate} in \Cref{cor:second-gradient-hessian} with $\smash{j=1}$ give $\smash{|\nabla\cJ(\theta_t)|}\le \smash{|h(\theta_t)|+C_1\sum_{b\in\mathcal B}(N_b^{-1}+M_b^{-1})}$.
Taking the limit superior as $\smash{t\to\infty}$ and using the assumption that $\smash{|h(\theta_t)|\to0}$ almost surely gives \eqref{eq:adaptive-meanfield-stationarity}.
\end{proof}

\subsection{Asymptotic normality of the average}
\label{app:adaptive-clt}
We next establish a local mean-square bound for the estimator and the corrected process in \eqref{eq:adaptive-correction-definition}.
We use this bound in the proof of \Cref{thm:primitive-adaptive-clt} to control the terms arising from integration by parts and the error in linearising $\smash{h}$ at $\smash{\theta_\circ}$.
Under the hypotheses of \Cref{thm:primitive-adaptive-clt}, write
\begin{equation}
e_t=\theta_t-\theta_\circ,\qquad \zeta_t=\xi_t-\theta_\circ=e_t+\gamma_t u_t.
\label{eq:adaptive-clt-errors}
\end{equation}
By \eqref{eq:adaptive-consistency} and \Cref{thm:adaptive-nonconvex}, $\smash{\theta_\circ\in\mathcal S_\Theta}$.
Since $\smash{\theta_\circ\in\operatorname{int}\Theta}$, \eqref{eq:adaptive-stationary-set} gives $\smash{h(\theta_\circ)=0}$.
Moreover, by \eqref{eq:adaptive-consistency}, $\smash{\theta_t}$ remains in the interior of $\smash{\Theta}$ after an almost surely finite time, so the reflection ceases by the condition following \eqref{eq:adaptive-reflected-estimator}.

\begin{lemma}
\label{lem:adaptive-local-rate}
There exists $\smash{r>0}$ such that the events $\smash{\Omega_n=\{\sup_{t\ge n}|e_t|<r\}}$, $\smash{n\in\N}$, satisfy $\smash{\mathbb P(\Omega_n)\to1}$ as $\smash{n\to\infty}$.
Moreover, for each $\smash{n\in\N}$, there exists $\smash{C_n<\infty}$ such that
\begin{equation}
\E\big[\mathbf1_{\Omega_n}(|e_t|^2+|\zeta_t|^2)\big]\le C_n\gamma_t,\qquad t\ge0.
\label{eq:adaptive-local-L2-rate}
\end{equation}
\end{lemma}

\begin{proof}
Since $\smash{A_\circ}=\smash{Dh(\theta_\circ)}$ is positive definite and $\smash{Dh}$ is continuous, we may choose $\smash{r,c_0>0}$ such that $\smash{\overline B(\theta_\circ,r)\subset\operatorname{int}\Theta}$ and $\smash{Dh(\theta)}\succeq \smash{c_0I}$ throughout this ball.
By \eqref{eq:adaptive-consistency}, almost surely $\smash{|e_t|\le r/2}$ for all sufficiently large $t$, so $\smash{\mathbb P(\Omega_n)\to1}$ as $\smash{n\to\infty}$.

We first use the local curvature of the objective to bound $\smash{\zeta_t^\top h(\theta_t)}$ from below.
For $\smash{|e_t|\le r}$, the mean-value formula and $\smash{h(\theta_\circ)=0}$ give
\[
e_t^\top h(\theta_t)=\int_0^1e_t^\top Dh(\theta_\circ+ve_t)e_t\,\dd v\ge c_0|e_t|^2.
\]
Using $\smash{\zeta_t}=\smash{e_t+\gamma_t u_t}$ from \eqref{eq:adaptive-clt-errors}, $\smash{|h(\theta_t)|}\le \smash{C|e_t|}$, and Young's inequality, we then obtain
$
\smash{
\zeta_t^\top h(\theta_t)\ge c_0|e_t|^2-C\gamma_t|u_t||e_t|
\ge\tfrac{c_0}2|e_t|^2-C\gamma_t^2|u_t|^2
\ge c_1|\zeta_t|^2-C\gamma_t^2|u_t|^2,
}
$
where the final inequality follows from $\smash{|\zeta_t|^2}\le\smash{2|e_t|^2+2\gamma_t^2|u_t|^2}$, with $\smash{c_1=c_0/4}$.

Fix $\smash{n\in\N}$.
Since $\smash{\Omega_n}$ depends on the entire trajectory after time $n$, we first stop the process at $\smash{\tau=\inf\{t\ge n:|e_t|\ge r\}}$.
On $\smash{(n,\tau]}$, the reflection term in \eqref{eq:nonconvex-corrected-process} vanishes.
Since $\smash{\dd\zeta_t=\dd\xi_t}$, applying It\^o's formula on this interval gives
\[
\dd|\zeta_t|^2
=\big(-2\gamma_t\zeta_t^\top h(\theta_t)+2\gamma_t^2\zeta_t^\top b_t+\gamma_t^2\|W_t\|_{\mathrm F}^2\big)\,\dd t
+2\gamma_t\zeta_t^\top W_t\,\dd\mathsf B_t.
\]
Using the preceding lower bound on $\smash{\zeta_t^\top h(\theta_t)}$, together with $\smash{2\gamma_t^2|\zeta_t||b_t|}\le \smash{c_1\gamma_t|\zeta_t|^2+C\gamma_t^3|b_t|^2}$ and boundedness of $\gamma_t$, we see that the drift is bounded above by
\[
-c_1\gamma_t|\zeta_t|^2+C\gamma_t^2\big(|u_t|^2+|b_t|^2+\|W_t\|_{\mathrm F}^2\big).
\]
We now multiply by the integrating factor $\smash{\Lambda_t}=\smash{\exp(c_1\int_n^t\gamma_s\,\dd s)}$, so that the term arising from $\smash{\dot\Lambda_t}$ cancels the first term in this bound.
For $\smash{t\ge n}$, we integrate from $n$ to $t\wedge\tau$, take expectations and use \eqref{eq:adaptive-correction-moments} to obtain
\[
\E\big[\Lambda_{t\wedge\tau}|\zeta_{t\wedge\tau}|^2\big]
\le\E|\zeta_n|^2+C\int_n^t\Lambda_s\gamma_s^2\,\dd s.
\]
Here the stopped stochastic integral has mean zero on bounded intervals by \eqref{eq:adaptive-clt-errors}, compactness of $\smash{\Theta}$ and the same moment bounds.
On $\smash{\Omega_n}$ we have $\smash{\tau=\infty}$, so discarding the nonnegative contribution from $\smash{\Omega_n^c}$ on the left gives
\begin{equation}
\Lambda_t\E[\mathbf1_{\Omega_n}|\zeta_t|^2]\le \E|\zeta_n|^2+C\int_n^t\Lambda_s\gamma_s^2\,\dd s.
\label{eq:adaptive-stopped-bound}
\end{equation}

To bound the integral in \eqref{eq:adaptive-stopped-bound}, recall that $\smash{\eta<1}$ in \Cref{thm:primitive-adaptive-clt}, so $\smash{|\dot\gamma_t|/\gamma_t^2}=\smash{(\eta/c)(t_0+t)^{\eta-1}}\to0$.
Thus, for some $\smash{n_0\in\N}$ and all $\smash{t\ge n\ge n_0}$, $\smash{(\Lambda_t\gamma_t)'}=\smash{\Lambda_t(c_1\gamma_t^2+\dot\gamma_t)}\ge\smash{(c_1/2)\Lambda_t\gamma_t^2}$.
Integrating from $n$ to $t$ and using $\smash{\Lambda_n=1}$, we obtain
\[
\int_n^t\Lambda_s\gamma_s^2\,\dd s\le\frac2{c_1}(\Lambda_t\gamma_t-\gamma_n),
\qquad \Lambda_t\gamma_t\ge\gamma_n.
\]
Substituting these bounds into \eqref{eq:adaptive-stopped-bound} and dividing by $\smash{\Lambda_t}$ gives
\[
\E[\mathbf1_{\Omega_n}|\zeta_t|^2]\le\Big(\frac{\E|\zeta_n|^2}{\gamma_n}+\frac{2C}{c_1}\Big)\gamma_t.
\]
For $\smash{n<n_0}$ and $\smash{t\ge n_0}$, the same estimate with $n_0$ on the right follows from $\smash{\Omega_n\subseteq\Omega_{n_0}}$.
On the remaining bounded time intervals, $\gamma_t$ is bounded away from zero and $\smash{\E|\zeta_t|^2}$ is bounded.
Finally, since $\smash{|e_t|^2}\le\smash{2|\zeta_t|^2+2\gamma_t^2|u_t|^2}$ by \eqref{eq:adaptive-clt-errors}, the moment bounds in \eqref{eq:adaptive-correction-moments} give \eqref{eq:adaptive-local-L2-rate}.
\end{proof}

We use \Cref{lem:adaptive-local-rate} to approximate the error in the time average by a martingale term.
We then identify the limiting quadratic variation of this martingale.

\begin{proof}[Proof of \Cref{thm:primitive-adaptive-clt}]
Since $\smash{\dd\zeta_t=\dd\xi_t}$ by \eqref{eq:adaptive-clt-errors}, dividing \eqref{eq:nonconvex-corrected-process} by $\gamma_t$ and integrating over $\smash{[0,T]}$ gives
\begin{equation}
\int_0^T h(\theta_t)\,\dd t
=\int_0^T W_t\,\dd\mathsf B_t+\int_0^T\gamma_t b_t\,\dd t
-\int_0^T\gamma_t^{-1}\,\dd\zeta_t
-\int_0^T(\gamma_t^{-1}I+D_\theta u_t)\,\dd K_t.
\label{eq:adaptive-integrated-update}
\end{equation}

We first show that only the stochastic integral contributes to the limit after division by $\smash{\sqrt T}$.
The last integral is almost surely finite and eventually constant, since $K$ has locally finite variation and reflection eventually ceases.
By \eqref{eq:adaptive-correction-moments} and \Cref{ass:learning-rate}, $\smash{\E\big|\int_0^T\gamma_t b_t\,\dd t\big|} \le \smash{C\int_0^T\gamma_t\,\dd t}=\smash{O(1+T^{1-\eta})}$.
To replace $W_t$ by $\smash{V_{\theta_t}(\mathsf Z_t)}$, we use the expression for $W_t$ following \eqref{eq:nonconvex-corrected-process}.
By It\^o's isometry, H\"older's inequality and the moment bounds in \Cref{app:adaptive-averaging},
\[
\E\Big|\int_0^T\big(W_t-V_{\theta_t}(\mathsf Z_t)\big)\,\dd\mathsf B_t\Big|^2
=\int_0^T\gamma_t^2\E\|D_\theta u_t\,\mathsf D_t\|_{\mathrm F}^2\,\dd t
\le C\int_0^\infty\gamma_t^2\,\dd t<\infty.
\]

To bound the integral against $\smash{\dd\zeta_t}$ in \eqref{eq:adaptive-integrated-update}, we first apply integration by parts to the product $\smash{\gamma_t^{-1}\zeta_t}$ to obtain
\[
\int_0^T\gamma_t^{-1}\,\dd\zeta_t
=\gamma_T^{-1}\zeta_T-\gamma_0^{-1}\zeta_0-\int_0^T(\gamma_t^{-1})'\zeta_t\,\dd t.
\]
By the Cauchy--Schwarz inequality and \eqref{eq:adaptive-local-L2-rate} in \Cref{lem:adaptive-local-rate}, we have $\smash{\E[\mathbf1_{\Omega_n}|\zeta_t|]}\le \smash{C_n\gamma_t^{1/2}}$.
Thus, using $\smash{(\gamma_t^{-1})'\gamma_t^{1/2}}=\smash[b]{2(\gamma_t^{-1/2})'}$, we obtain
\[
\E\Big[\mathbf1_{\Omega_n}\Big|\int_0^T\gamma_t^{-1}\,\dd\zeta_t\Big|\Big]
\le C_n\Big(\gamma_T^{-1/2}+\int_0^T(\gamma_t^{-1})'\gamma_t^{1/2}\,\dd t\Big)
=O_n(1+T^{\eta/2}).
\]

It remains to replace $\smash{h(\theta_t)}$ on the left-hand side of \eqref{eq:adaptive-integrated-update} by its linear approximation at $\smash{\theta_\circ}$.
Since $\smash{h(\theta_\circ)=0}$, $\smash{Dh(\theta_\circ)}=\smash{A_\circ}$ and $\smash{D^2h}$ is bounded by \Cref{app:adaptive-poisson-orders}, Taylor's formula gives $\smash{|h(\theta_t)-A_\circ e_t|}\le \smash{C|e_t|^2}$.
Applying \eqref{eq:adaptive-local-L2-rate} in \Cref{lem:adaptive-local-rate} to $e_t$ now gives
\[
\E\Big[\mathbf1_{\Omega_n}\int_0^T|h(\theta_t)-A_\circ e_t|\,\dd t\Big]
\le C_n\int_0^T\gamma_t\,\dd t=O_n(1+T^{1-\eta}).
\]
For fixed $n$, both bounds are $\smash{o(\sqrt T)}$ since $\smash{1/2}<\smash{\eta}<1$.
By Markov's inequality, the probability that either error exceeds $\smash{\varepsilon\sqrt T}$ is at most $\smash{\mathbb P(\Omega_n^c)+o(1)}$ for every $\smash{\varepsilon>0}$.
Letting first $\smash{T\to\infty}$ and then $\smash{n\to\infty}$ gives $\smash{o_P(\sqrt T)}$ for both errors.
Substituting these estimates into \eqref{eq:adaptive-integrated-update} and using $\smash{\int_0^Te_t\,\dd t}=\smash{T(\bar\theta_T-\theta_\circ)}$ gives
\begin{equation}
\sqrt T(\bar\theta_T-\theta_\circ)=A_\circ^{-1}T^{-1/2}M_T+o_P(1),
\qquad
M_T=\int_0^TV_{\theta_t}(\mathsf Z_t)\,\dd\mathsf B_t.
\label{eq:adaptive-asymptotic-linearization}
\end{equation}

To identify the limit of $\smash{T^{-1}\langle M\rangle_T}$, we couple $\smash{\mathsf Z_t}$ with the process $\smash{\mathsf Z_t^\circ}$ at the fixed parameter $\smash{\theta_\circ}$, starting from the same initial condition and driven by the same Brownian motions.
Writing $\smash{\mathsf X_t^\circ}$ and $\smash{Z_t^\circ}$ for the states and first sensitivities at $\smash{\theta_\circ}$, let $\smash{\Delta\mathsf X_t}=\smash{\mathsf X_t-\mathsf X_t^\circ}$ and $\smash{\Delta Z_t}=\smash{Z_t-Z_t^\circ}$.
Since the noise cancels in the difference of the state equations, we have, for almost every $t\ge0$,
\[
\frac{\dd}{\dd t}\Delta\mathsf X_t
=B_{\theta_t}(\mathsf X_t)-B_{\theta_t}(\mathsf X_t^\circ)
+B_{\theta_t}(\mathsf X_t^\circ)-B_{\theta_\circ}(\mathsf X_t^\circ).
\]
The first difference is controlled by \eqref{eq:adaptive-common-contraction} in the proof of \Cref{lem:adaptive-state-moments}.
For the second, we write $\smash{p_t}=\smash{1+|\mathsf Z_t|+|\mathsf Z_t^\circ|}$ and use the mean-value formula and linear growth of the parameter derivatives to obtain $\smash{|B_{\theta_t}(\mathsf X_t^\circ)-B_{\theta_\circ}(\mathsf X_t^\circ)|}\le \smash{Cp_t|e_t|}$.
For the first sensitivities, subtracting the two versions of \eqref{eq:primitive-tangent-system} and restricting the derivatives of $B_\theta$ to the first virtual system gives
\begin{align*}
\frac{\dd}{\dd t}\Delta Z_t
&=D_xB_{\theta_t}(\mathsf X_t)\Delta Z_t
+\big[D_xB_{\theta_t}(\mathsf X_t)-D_xB_{\theta_\circ}(\mathsf X_t^\circ)\big]Z_t^\circ +D_\theta B_{\theta_t}(\mathsf X_t)-D_\theta B_{\theta_\circ}(\mathsf X_t^\circ).
\end{align*}
By \Cref{ass:smooth}, the second derivatives of $B_\theta$ involving at least one state derivative are bounded, while the pure second parameter derivatives have at most linear growth.
Thus the terms following the linear term in $\smash{\Delta Z_t}$ are bounded in norm by $\smash{Cp_t^2(|e_t|+|\Delta\mathsf X_t|)}$.

For the states, we apply Gronwall's inequality in the weighted norm, and for the sensitivities we use the variation of constants formula with \eqref{eq:adaptive-base-fundamental} in \Cref{lem:adaptive-state-moments}.
Since both differences start from zero, we obtain
\begin{align*}
|\Delta \mathsf X_t|\le C\int_0^t e^{-\kappa(t-s)}p_s|e_s|\,\dd s,
\qquad
\|\Delta Z_t\|\le C\int_0^t e^{-\kappa(t-s)}p_s^2(|e_s|+|\Delta \mathsf X_s|)\,\dd s.
\end{align*}
By \eqref{eq:adaptive-consistency} and compactness of $\smash{\Theta}$, $e_t\to0$ in every finite $L^q$ by dominated convergence.
Meanwhile, $p_t$ has uniformly bounded moments of every order by \eqref{eq:adaptive-uniform-moments} in \Cref{prop:adaptive-moments}.
Thus, by Minkowski's and H\"older's inequalities and the change of variables $\smash{v=t-s}$,
\[
\|\Delta\mathsf X_t\|_{L^q}
\le C_q\int_0^te^{-\kappa v}\|e_{t-v}\|_{L^{2q}}\,\dd v\longrightarrow0.
\]
Indeed, for each fixed $v$ the integrand tends to zero and is bounded by $\smash{C_qe^{-\kappa v}}$.
Applying the same argument to the second inequality, using the uniform $\smash{L^{4q}}$ bound on $p_t$ and convergence of both $e_t$ and $\smash{\Delta\mathsf X_t}$ in $\smash{L^{2q}}$, gives $\smash{\|\Delta Z_t\|_{L^q}}\to0$.

Writing $\smash{C_\theta=V_\theta V_\theta^\top}$, we know from \Cref{app:adaptive-poisson-orders} that the first derivatives of $C_\theta$ have at most polynomial growth.
Thus, by the mean-value formula and the Cauchy--Schwarz inequality,
\[
\|C_{\theta_t}(\mathsf Z_t)-C_{\theta_\circ}(\mathsf Z_t^\circ)\|_{L^1}
\le C\big(\|e_t\|_{L^2}+\|\Delta\mathsf X_t\|_{L^2}+\|\Delta Z_t\|_{L^2}\big)\longrightarrow0.
\]

For the system at $\smash{\theta_\circ}$, we apply \eqref{eq:calibration-additive-bound} in the proof of \Cref{prop:calibration-rates} below with $\smash{a=C_{\theta_\circ}}$, initialising the additional sensitivities at zero.
Dividing the second bound by $\smash{T^2}$ and integrating over the initial law gives
\[
\E\Big\|\frac1T\int_0^TC_{\theta_\circ}(\mathsf Z_t^\circ)\,\dd t-\Gamma_\circ\Big\|_{\mathrm F}^2\le\frac CT,
\qquad \Gamma_\circ=\Pi_{\theta_\circ}C_{\theta_\circ}.
\]
This estimate uses only the fixed-parameter bounds of \Cref{app:adaptive-poisson}.
Combining the two estimates and applying Ces\`aro averaging to the first, we obtain
\begin{equation}
T^{-1}\langle M\rangle_T=T^{-1}\int_0^TC_{\theta_t}(\mathsf Z_t)\,\dd t\longrightarrow\Gamma_\circ
\quad\text{in }L^1.
\label{eq:adaptive-bracket-limit}
\end{equation}

We now apply the martingale functional central limit theorem.
For each $\smash{v>0}$, it follows from \eqref{eq:adaptive-bracket-limit} that
\[
T^{-1}\langle M\rangle_{Tv}
=v(Tv)^{-1}\langle M\rangle_{Tv}
\longrightarrow v\Gamma_\circ
\qquad\text{in }L^1.
\]
Since $M$ and its quadratic covariation process are continuous, \citet[Theorem~2.1(ii)]{whitt2007proofs} thus gives
\[
\big(T^{-1/2}M_{Tv}\big)_{v\ge0}
\Longrightarrow
\big(\Gamma_\circ^{1/2}B_v\big)_{v\ge0},
\]
where $B$ is a standard Brownian motion in $\smash{\R^p}$ and $\smash{\Gamma_\circ}$ may be singular.
In particular, taking $\smash{v=1}$, we obtain
\begin{equation}
T^{-1/2}M_T\Longrightarrow\mathcal N(0,\Gamma_\circ).
\label{eq:adaptive-martingale-clt}
\end{equation}
Combining this with \eqref{eq:adaptive-asymptotic-linearization} proves \eqref{eq:adaptive-clt}.

For the tail average, take deterministic $s_T$ with $\smash{s_T/T}\to a\in\smash{(0,1)}$.
Since $\smash{(T-s_T)(\bar\theta_{s_T,T}-\theta_\circ)}=\smash{T(\bar\theta_T-\theta_\circ)}-\smash{s_T(\bar\theta_{s_T}-\theta_\circ)}$, applying \eqref{eq:adaptive-asymptotic-linearization} at times $T$ and $s_T$ gives
\[
\sqrt{T-s_T}(\bar\theta_{s_T,T}-\theta_\circ)
=A_\circ^{-1}\frac{M_T-M_{s_T}}{\sqrt{T-s_T}}+o_P(1).
\]
Here the remainder is still $\smash{o_P(1)}$ since $\smash{T/(T-s_T)}$ remains bounded.
By the preceding functional central limit theorem and continuity of the limiting paths, we have
\[
\frac{M_T-M_{s_T}}{\sqrt{T-s_T}}
\Longrightarrow\Gamma_\circ^{1/2}\frac{B_1-B_a}{\sqrt{1-a}}
\sim\mathcal N(0,\Gamma_\circ),
\]
which establishes the result for the tail average.

Finally, suppose that \eqref{eq:adaptive-identification} holds and let $\smash{\vartheta\in\mathcal S_\Theta}$.
Taking $\smash{q=\theta_\circ}$ in \eqref{eq:adaptive-stationary-set} and using $\smash{h(\theta_\circ)=0}$ in \eqref{eq:adaptive-identification} gives $0\ge\smash{(\vartheta-\theta_\circ)^\top h(\vartheta)}\ge \smash{m|\vartheta-\theta_\circ|^2}$.
Thus $\smash{\mathcal S_\Theta=\{\theta_\circ\}}$ and \Cref{thm:adaptive-nonconvex} gives \eqref{eq:adaptive-consistency}.
Taking $\smash{\theta=\theta_\circ+sv}$ and $\smash{\vartheta=\theta_\circ}$ in \eqref{eq:adaptive-identification} for $\smash{v\in\R^p}$, dividing by $\smash{s^2}$ and letting $\smash{s\downarrow0}$ gives $\smash{v^\top A_\circ v}\ge \smash{m|v|^2}$, as required.
\end{proof}

\subsection{Fixed preconditioning}
\label{app:adaptive-preconditioning}

Finally, we show that fixed preconditioning preserves the stationary set and the asymptotic covariance of the average.

\begin{corollary}
\label{cor:adaptive-preconditioning}
Let $P$ be a fixed symmetric positive definite $p\times p$ matrix, and replace $\smash{\mathsf H}$, $\smash{\mathsf D}$, and $K$ in \eqref{eq:adaptive-reflected-estimator} by $\smash{P\mathsf H}$, $\smash{P\mathsf D}$, and $PK$, where $K$ still satisfies the reflection condition stated after \eqref{eq:adaptive-reflected-estimator}.
Then the conclusions of \Cref{thm:adaptive-nonconvex,thm:primitive-adaptive-clt} hold under the same assumptions, with the same stationary set $\mathcal S_\Theta$ and the same asymptotic covariance in \eqref{eq:adaptive-clt}.
The constant in \eqref{eq:adaptive-stationarity-bound} may depend on $P$.
\end{corollary}

\begin{proof}
We reduce the preconditioned update to the original update by a linear change of coordinates.
Let $\smash{R=P^{1/2}}$, $\smash{y=R^{-1}\theta}$, $\smash{\Theta_P}=\smash{R^{-1}\Theta}$ and $\smash{J_P(y)}=\smash{\cJ_{\boldsymbol N,\boldsymbol M}(Ry)}$.
By the chain rule, $\smash{\nabla J_P(y)}=\smash{Rh(Ry)}$.
Moreover, for $n\in \smash{N_\Theta(Ry)}$ and $\smash{y'\in\Theta_P}$, we have $\smash{\langle Rn,y'-y\rangle}=\smash{\langle n,Ry'-Ry\rangle}\le0$.
Applying the same argument to the inverse transformation gives $\smash{N_{\Theta_P}(y)}=\smash{RN_\Theta(Ry)}$.
Thus, setting $\smash{y_t=R^{-1}\theta_t}$ and multiplying the preconditioned update by $\smash{R^{-1}}$, we obtain
\[
\dd y_t=-\gamma_t R\mathsf H_{Ry_t}(\mathsf Z_t)\,\dd t
+\gamma_t R\mathsf D_{Ry_t}(\mathsf Z_t)\,\dd\mathsf B_t-R\,\dd K_t.
\]
Since $\smash{Rn_t/|Rn_t|}$ is a unit normal to $\smash{\Theta_P}$ at $y_t$ for $\smash{\dd|K|}$-almost every $t$, $\smash{R\,\dd K_t}$ gives normal reflection in the new coordinates, with total variation $\smash{|Rn_t|\,\dd|K|_t}$.

By the chain rule, the sensitivity matrices in the new coordinates are obtained by multiplying the original ones, including their initial values, on the right by $R$.
Writing $\smash{z'}$ for the corresponding transformation of $z$, the score coefficients at $\smash{(y,z')}$ are therefore $\smash{R\mathsf H_{Ry}(z)}$ and $\smash{R\mathsf D_{Ry}(z)}$.
The stationary mean of the first coefficient is $\smash{Rh(Ry)}$, so the integral representation in \eqref{eq:adaptive-poisson} gives $\smash{Ru_{Ry}(z)}$ for the Poisson solution in the new coordinates.
All smoothness, contraction and moment assumptions continue to hold on a possibly smaller parameter neighbourhood.
Since the transformed stationary set is $\smash{R^{-1}\mathcal S_\Theta}$, the almost sure convergence conclusions follow by transforming back.

To transfer the quantitative bound, let $\smash{\mu>0}$ satisfy $\smash{\mu\sup_{\Theta_P}\|D^2J_P\|}<1$.
Moreover, suppose we write $\smash{d=\mu^{-1}\big(y-\operatorname{proj}_{\Theta_P}[y-\mu Rh(\theta)]\big)},\allowbreak\; \smash{q=R(y-\mu d)}$.
The projection condition gives $\smash{d-Rh(\theta)}\in \smash{N_{\Theta_P}(y-\mu d)}$, or equivalently $\smash{R^{-1}d-h(\theta)}\in \smash{N_\Theta(q)}$.
Thus, for any $\smash{\lambda}$ as in \eqref{eq:adaptive-projected-gradient}, the projection of $\smash{q+\lambda(R^{-1}d-h(\theta))}$ onto $\smash{\Theta}$ is $q$.
Comparing this projection with that of $\smash{\theta-\lambda h(\theta)}$ and using nonexpansiveness, we obtain
\begin{align*}
\lambda|\mathcal G_\lambda(\theta)|
&\le|\theta-q|+|q-\operatorname{proj}_\Theta[\theta-\lambda h(\theta)]|\\
&\le|\theta-q|+|q-\theta+\lambda R^{-1}d|
\le(2\mu\|R\|+\lambda\|R^{-1}\|)|d|,
\end{align*}
where the final inequality follows from $\smash{\theta-q}=\smash{\mu Rd}$.
Squaring, taking expectations and applying \eqref{eq:adaptive-stationarity-bound} in the new coordinates thus gives the same bound in the original coordinates, with a constant that may depend on $P$.

Finally, differentiating $\smash{\nabla J_P(y)}=\smash{Rh(Ry)}$ gives the Hessian $RA_\circ R$ at $\smash{R^{-1}\theta_\circ}$, which is positive definite whenever $A_\circ$ is.
Since the score is multiplied by $R$, its long-run covariance is $\smash{R\Gamma_\circ R}$ by \eqref{eq:adaptive-effective-noise}.
Applying \Cref{thm:primitive-adaptive-clt} in the new coordinates and multiplying the resulting average by $R$ therefore gives the asymptotic covariance as
$\smash{R(RA_\circ R)^{-1}R\Gamma_\circ R(RA_\circ R)^{-1}R}
=\smash{A_\circ^{-1}\Gamma_\circ A_\circ^{-1}.}$
\end{proof}

%% file: 11d_covariance_proofs.tex
\section{Proofs for covariance estimation}
\label{app:covariance-proofs}
We first provide an explicit expression for the Hessian estimator in \Cref{sec:covariance-estimation}, before bounding the errors of both calibration estimators and establishing the limiting distribution in \eqref{eq:calibration-wald}.

\subsection{The observable Hessian estimator}
\label{app:calibration-construction}
We now fix a calibration parameter $\smash{\vartheta\in\Theta}$ and measure time from the start of calibration.
Recall the expression for the Hessian in \eqref{eq:objective-derivative-products} from the proof of \Cref{cor:second-gradient-hessian}.
We use separate virtual systems to estimate the two factors in each product.
For $\smash{r=1,2}$, define $\smash[b]{\widehat G_{a,t}^{(r)}}$ as in \eqref{eq:virtual-drift-sensitivity} using the first sensitivities of virtual system $r$.
In the first virtual system, write $\widetilde X_t^{b,j},Z_t^{b,j},U_t^{b,j}$ for the states and their first two sensitivities, with $U_t$ satisfying \eqref{eq:second-tangent-equation}.
For fixed $\smash[b]{x\in\R^{d_a}}$ and directions $\smash{u,v\in\R^p}$, we estimate the second derivative of the predicted drift by
\begin{align}
\widehat{\mathcal Q}^{(1)}_{a,t}(x)[u,v]
={}&D_\theta^2f_a(\vartheta,x)[u,v]\notag\\
&+\sum_bM_b^{-1}\sum_j\bigl\{D_{(\theta,y)}^2K_{ab}[(u,Z_t^{b,j}u),(v,Z_t^{b,j}v)]
+D_yK_{ab}\,U_t^{b,j}[u,v]\bigr\},
\label{eq:calibration-second-drift}
\end{align}
where kernel derivatives are evaluated at $\smash{(\vartheta,x,\widetilde X_t^{b,j})}$.
By \Cref{prop:stationary-derivatives} and the finite-population analogue of \eqref{eq:second-beta-identity} in its proof, at stationarity we have
\[
\E\big[\widehat G_{a,t}^{(r)}(x)\big]=D_\vartheta\bar b_{a,\vartheta}^{\boldsymbol M}(x),\qquad
\E\big[\widehat{\mathcal Q}_{a,t}^{(1)}(x)\big]=D_\vartheta^2\bar b_{a,\vartheta}^{\boldsymbol M}(x).
\]
For the residual in \eqref{eq:stationary-residual}, we replace the physical drift times $\smash{\dd t}$ by the observed increment.
Writing $\smash{\dd R_t^{a,i}}=\smash{\dd X_t^{a,i}-\widehat b^{(2)}_{a,t}(X_t^{a,i})\,\dd t}$ and $\smash{\operatorname{Sym}(B)}=\smash{(B+B^\top)/2}$, we then have
\begin{equation}
\widehat A_L=\operatorname{Sym}\bigg\{L^{-1}\sum_{a,i}w_{a,i}
\Big[\int_0^L(\widehat G^{(1)}_{a,t})^\top A_a^{-1}\widehat G^{(2)}_{a,t}\,\dd t
-\int_0^L\widehat{\mathcal Q}^{(1)}_{a,t}[A_a^{-1}\dd R_t^{a,i}]\Big]\bigg\},
\label{eq:calibration-hessian}
\end{equation}
where the estimates are evaluated at $\smash{X_t^{a,i}}$ and the contraction with $\smash{A_a^{-1}\dd R_t^{a,i}}$ is as defined after \eqref{eq:objective-derivative-products}.
The minus sign arises because $\smash{\dd R_t^{a,i}}$ subtracts the predicted increment from the observed increment, reversing the order in \eqref{eq:stationary-residual}.

\subsection{Consistency of the calibration estimators}
\label{app:calibration-consistency-proof}

We now bound the root-mean-square errors of the estimators defined in \eqref{eq:calibration-batch-covariance} and \eqref{eq:calibration-hessian}.
For a random matrix $B$, we write $\smash{\|B\|_{L^2}}=\smash{(\E\|B\|_{\mathrm F}^2)^{1/2}}$.

\begin{proposition}
\label{prop:calibration-rates}
Suppose \Cref{ass:regularity,ass:contraction,ass:smooth} hold with $\smash{k=4}$.
Suppose also that the initial calibration states and sensitivities have moments of every order and that the second sensitivities are initialised as symmetric bilinear maps.
For fixed $\smash{\vartheta\in\Theta}$, write $\smash{\Gamma(\vartheta)}=\smash{\Pi_\vartheta(V_\vartheta V_\vartheta^\top)}$.
Then, for all $\tau\ge1$ and integers $Q\ge1$, with $\smash{L=Q\tau}$, we have
\begin{equation}
\|\widehat\Gamma_{Q,\tau}-\Gamma(\vartheta)\|_{L^2}
\le C\bigl(\tau^{-1}+Q^{-1/2}\bigr),
\qquad
\|\widehat A_L-Dh(\vartheta)\|_{L^2}
\le CL^{-1/2},
\label{eq:calibration-rates}
\end{equation}
where $\smash{C<\infty}$ is independent of $\smash{\vartheta,Q,\tau}$ and depends on the initial law only through finitely many of its moments.

Suppose now that $\smash{\vartheta_T\in\Theta}$ and the initial calibration state are both $\mathcal F_T$-measurable.
If the latter has moments of every order bounded uniformly in $T$, then \eqref{eq:calibration-rates} holds uniformly in $T$ with $\smash{\vartheta=\vartheta_T}$.
If, in addition, $\smash{\vartheta_T\to\theta_\circ}$ in probability and $\smash{Q(T),\tau(T)}\to\smash{\infty}$, then $\smash{\widehat\Gamma_{Q,\tau}}\to\smash{\Gamma(\theta_\circ)}$ and $\smash{\widehat A_L}\to \smash{Dh(\theta_\circ)}$ in probability.
\end{proposition}

\begin{proof}
We first use the fixed-parameter results of \Cref{app:adaptive-poisson} to control time averages during calibration.
Let $\smash{\Xi_t=\mathsf Z_t^{(2)}}$ consist of $\smash{\mathsf Z_t}$ in \eqref{eq:adaptive-fast-system} together with the second sensitivities of the first virtual system and the first sensitivities of the second.
Write $\smash{P_t=P_t^{\vartheta,2}}$ and $\smash{\pi=\Pi_\vartheta^{(2)}}$ for the semigroup and invariant law of $\smash{\Xi_t}$, so that the marginal of $\pi$ on the coordinates of $\smash{\mathsf Z_t}$ is $\smash{\Pi_\vartheta}$.
Let $\smash{\E_w}$ denote expectation given $\smash{\Xi_0=w}$, and write $\smash{W(w)}=\smash{C(1+|w|^m)}$, where $C,m$ may increase from line to line and are independent of $\smash{\vartheta}$.
By \eqref{eq:adaptive-augmented-moments} in \Cref{lem:adaptive-jet-representation}, we have that $\smash{\sup_{t\ge0}\E_w|\Xi_t|^q}\le \smash{W(w)}$ for every $q\ge1$.

Let $a$ be a scalar function of the calibration state such that $a$ and its first derivatives grow at most polynomially, uniformly in $\smash{\vartheta}$.
Writing $\smash{\pi a}=\smash{\int a(w)\,\pi(\dd w)}$, we claim that, for every $\smash{0<\lambda<\kappa}$,
\begin{equation}
|P_ta(w)-\pi a|\le W(w)e^{-\lambda t},
\qquad
\E_w\Big|\int_0^L(a(\Xi_s)-\pi a)\,\dd s\Big|^2\le W(w)L.
\label{eq:calibration-additive-bound}
\end{equation}
For the first bound, we couple $\smash{\Xi_t}$ with a stationary copy driven by the same Brownian motions.
The result follows from the mean-value formula and the Cauchy--Schwarz inequality, using the moment bounds and \eqref{eq:adaptive-flow-contraction} in \Cref{prop:adaptive-stationary-jets}, here with $\smash{r=2}$ and $\smash{s=0}$.

To prove the second bound, write $\smash{\widetilde a=a-\pi a}$.
For $\smash{s\le t}$, the Markov property and the first bound in \eqref{eq:calibration-additive-bound} give
\[
\big|\E_w[\widetilde a(\Xi_s)\widetilde a(\Xi_t)]\big|
=\big|\E_w[\widetilde a(\Xi_s)P_{t-s}\widetilde a(\Xi_s)]\big|
\le W(w)e^{-\lambda(t-s)}.
\]
Expanding the square of the integral, and also using symmetry, we then obtain the bound
\[
\E_w\Big|\int_0^L\widetilde a(\Xi_t)\,\dd t\Big|^2
\le 2W(w)\int_0^L\int_0^te^{-\lambda(t-s)}\,\dd s\,\dd t
\le \frac{2W(w)L}{\lambda}.
\]
By \Cref{app:adaptive-poisson-orders}, both bounds apply componentwise to $u_\vartheta$ and $\smash{V_\vartheta V_\vartheta^\top}$, viewed as functions of $\smash{\Xi_t}$ through $\smash{\mathsf Z_t}$.

We next consider a single block of length $\tau\ge1$.
Writing $\smash{u_t=u_\vartheta(\mathsf Z_t)}$ and subtracting the deterministic drift in \eqref{eq:adaptive-effective-noise} gives
\[
\Delta S^{\mathrm c}=S_\tau+\tau h(\vartheta)=M_\tau^\vartheta-u_\tau+u_0,\qquad
M_t^\vartheta=\int_0^t V_\vartheta(\mathsf Z_s)\,\dd\mathsf B_s.
\]
We now claim that, for every initial state $w$, the second and fourth moments of $\smash{\Delta S^{\mathrm c}}$ satisfy
\begin{equation}
\|\E_w[\Delta S^{\mathrm c}(\Delta S^{\mathrm c})^\top]-\tau\Gamma(\vartheta)\|_{\mathrm F}\le W(w),
\qquad
\E_w|\Delta S^{\mathrm c}|^4\le W(w)\tau^2.
\label{eq:calibration-block-moments}
\end{equation}
The fourth-moment bound follows from the Burkholder--Davis--Gundy inequality and the uniform moment bounds on $\smash{V_\vartheta(\mathsf Z_t)}$ and $u_t$.
For the second moment, It\^o's isometry and \eqref{eq:calibration-additive-bound} with $\smash{a=V_\vartheta V_\vartheta^\top}$ give
\[
\|\E_w[M_\tau^\vartheta(M_\tau^\vartheta)^\top]-\tau\Gamma(\vartheta)\|_{\mathrm F}
\le W(w)\int_0^\tau e^{-\lambda t}\,\dd t\le W(w)/\lambda.
\]

Since $\smash{\E_w|u_\tau-u_0|^2}\le \smash{W(w)}$ and $\smash{\E_w[M_\tau^\vartheta u_0^\top]}=0$, it remains to bound $\smash{\E_w[M_\tau^\vartheta u_\tau^\top]}$ uniformly in $\tau$.
A direct application of the Cauchy--Schwarz inequality gives only a bound of order $\smash{\tau^{1/2}}$.
We therefore divide $\smash{[0,\tau]}$ into unit intervals and a possibly shorter final interval.
On each interval $\smash{[s,t]}$, conditioning at time $t$ and using the Markov property and $\smash{\E_w[M_t^\vartheta-M_s^\vartheta]}=0$ gives
\[
\E_w[(M_t^\vartheta-M_s^\vartheta)u_\tau^\top]
=\E_w[(M_t^\vartheta-M_s^\vartheta)(P_{\tau-t}u_\vartheta(\Xi_t)-\pi u_\vartheta)^\top].
\]
Since $t-s\le1$, It\^o's isometry gives $\smash{\E_w|M_t^\vartheta-M_s^\vartheta|^2}\le \smash{W(w)}$.
Thus the Cauchy--Schwarz inequality and \eqref{eq:calibration-additive-bound} bound the right-hand side in Frobenius norm by $\smash{W(w)e^{-\lambda(\tau-t)}}$.
Summing this geometric bound over the intervals proves \eqref{eq:calibration-block-moments}.

We can now bound the error of the empirically centred estimator in \eqref{eq:calibration-batch-covariance}.
Write
\begin{equation}
\Delta S_k^{\mathrm c}=\Delta S_k+\tau h(\vartheta), \qquad \overline{\Delta S^{\mathrm c}}=Q^{-1}\sum_{k=1}^Q\Delta S_k^{\mathrm c}, \qquad \mathsf C_k=\frac{\Delta S_k^{\mathrm c}(\Delta S_k^{\mathrm c})^\top}{\tau}.
\end{equation}
In addition, write $\smash{\mathsf C_{k\mid k-1}}$ for the conditional expectation of $\smash{\mathsf C_k}$ given the history at the start of block $\smash{k}$.
Since adding the same vector to each increment leaves the empirically centred increments unchanged, we can write
\begin{equation}
\widehat\Gamma_{Q,\tau}-\Gamma(\vartheta)
=\frac1Q\sum_{k=1}^Q\big(\mathsf C_{k\mid k-1}-\Gamma(\vartheta)\big)
+\frac1Q\sum_{k=1}^Q(\mathsf C_k-\mathsf C_{k\mid k-1})
-\frac{\overline{\Delta S^{\mathrm c}}(\overline{\Delta S^{\mathrm c}})^\top}{\tau}.
\label{eq:calibration-covariance-error}
\end{equation}

By the Markov property and \eqref{eq:calibration-block-moments}, $\smash[t]{\|\mathsf C_{k\mid k-1}-\Gamma(\vartheta)\|_{\mathrm F}}\le \smash{W(\Xi_{(k-1)\tau})/\tau}$.
Thus the first term in \eqref{eq:calibration-covariance-error} has $\smash{L^2}$ norm at most $\smash[b]{W(w)/\tau}$ by the triangle inequality and the moment bounds on $\smash{\Xi_t}$.
The martingale differences $\smash{\mathsf C_k-\mathsf C_{k\mid k-1}}$ in the second term are orthogonal in $\smash{L^2}$.
Using the fourth-moment bound in \eqref{eq:calibration-block-moments} conditionally at the start of each block, we obtain
\[
\E_w\Big\|\frac1Q\sum_{k=1}^Q(\mathsf C_k-\mathsf C_{k\mid k-1})\Big\|_{\mathrm F}^2
=\frac1{Q^2}\sum_{k=1}^Q\E_w\|\mathsf C_k-\mathsf C_{k\mid k-1}\|_{\mathrm F}^2
\le\frac1{Q^2\tau^2}\sum_{k=1}^Q\E_w|\Delta S_k^{\mathrm c}|^4
\le\frac{W(w)}Q.
\]

Finally, applying the fourth-moment bound over the full calibration period of length $\smash{L=Q\tau}$ gives
\[
\Big(\E_w\Big\|\frac{\overline{\Delta S^{\mathrm c}}(\overline{\Delta S^{\mathrm c}})^\top}{\tau}\Big\|_{\mathrm F}^2\Big)^{1/2}
=\frac{(\E_w|S_L+Lh(\vartheta)|^4)^{1/2}}{Q^2\tau}
\le\frac{W(w)}{Q}.
\]
Combining these estimates gives the first claimed bound in \eqref{eq:calibration-rates} with $\smash{W(w)}$ now in place of $C$.

We next bound the error of the Hessian estimator in \eqref{eq:calibration-hessian}.
Writing $\smash{c_t^{a,i}}=\smash{b_a(\theta_*,X_t^{a,i},\boldsymbol\mu_t^{\boldsymbol N})}$ for the physical drift of particle $\smash{(a,i)}$, we see from the particle dynamics in \eqref{eq:model} that $\smash{\dd R_t^{a,i}}=\smash{\big[c_t^{a,i}-\widehat b_{a,t}^{(2)}(X_t^{a,i})\big]\,\dd t+\sigma_a\,\dd B_t^{a,i}}$.
Substituting this expression into \eqref{eq:calibration-hessian}, we may therefore decompose the Hessian estimator as
\begin{equation}
\widehat A_L=\frac1L\int_0^L g_\vartheta(\Xi_t)\,\dd t+\frac1L M_L^A,
\label{eq:calibration-hessian-decomposition}
\end{equation}
where, suppressing the argument $\smash{X_t^{a,i}}$ of the virtual estimates in each summand, the two terms are given by
\begin{align*}
g_\vartheta(\Xi_t)
&=\operatorname{Sym}\Big\{\sum_{a,i}w_{a,i}\Big[(\widehat G_{a,t}^{(1)})^\top A_a^{-1}\widehat G_{a,t}^{(2)}
+\widehat{\mathcal Q}_{a,t}^{(1)}\big[A_a^{-1}(\widehat b_{a,t}^{(2)}-c_t^{a,i})\big]\Big]\Big\},\\
M_L^A
&=-\operatorname{Sym}\Big\{\sum_{a,i}w_{a,i}\int_0^L\widehat{\mathcal Q}_{a,t}^{(1)}[A_a^{-1}\sigma_a\,\dd B_t^{a,i}]\Big\}.
\end{align*}

We first show that the stationary mean of $g_\vartheta$ is precisely the Hessian of the finite-population objective at $\smash{\vartheta}$.
To this end, suppose that $\smash{\Xi_t\sim\pi}$ and condition on the physical configuration $\smash[b]{(X_t^{b,j})_{b,j}}$.
For each observed particle $\smash{(a,i)}$, write $x,c,R$ as in \eqref{eq:stationary-residual} with $\smash{\theta=\vartheta}$, so that
\[
R=\bar b_{a,\vartheta}^{\boldsymbol M}(x)-c,\qquad
D_\vartheta R=D_\vartheta\bar b_{a,\vartheta}^{\boldsymbol M}(x),\qquad
D_\vartheta^2R=D_\vartheta^2\bar b_{a,\vartheta}^{\boldsymbol M}(x).
\]
By the construction of the invariant law in the proof of \Cref{prop:primitive-augmented-ergodicity}, the two virtual systems are independent of each other and of the physical system.
We may therefore take conditional expectations of the two factors in each product separately.
Using \eqref{eq:finite-virtual-drift} and the stationary identities in \Cref{app:calibration-construction}, we thus obtain
\begin{align*}
\E\big[(\widehat G_{a,t}^{(1)})^\top A_a^{-1}\widehat G_{a,t}^{(2)}\mid (X_t^{b,j})_{b,j}\big]
&=(D_\vartheta R)^\top A_a^{-1}D_\vartheta R,\\
\E\big[\widehat{\mathcal Q}_{a,t}^{(1)}[A_a^{-1}(\widehat b_{a,t}^{(2)}-c)]\mid (X_t^{b,j})_{b,j}\big]
&=(D_\vartheta^2R)[A_a^{-1}R].
\end{align*}
Taking expectations and summing over the observed particles with weights $\smash{w_{a,i}}$, we see from \eqref{eq:objective-derivative-products} in the proof of \Cref{cor:second-gradient-hessian} that
\begin{equation}
\pi g_\vartheta
=\sum_{a,i}w_{a,i}\E\big[(D_\vartheta R)^\top A_a^{-1}D_\vartheta R+(D_\vartheta^2R)[A_a^{-1}R]\big]
=Dh(\vartheta),
\label{eq:calibration-mean-hessian}
\end{equation}
where we have used the fact that the matrix inside the expectation is already symmetric.

We can now bound the mean-square error of $\smash{\widehat A_L}$ for an arbitrary initial calibration state $w$.
By \eqref{eq:virtual-drift-sensitivity} and \eqref{eq:calibration-second-drift}, $g_\vartheta$ involves at most second derivatives of the coefficients.
Thus, by \Cref{ass:smooth}, both $g_\vartheta$ and its first state derivatives have at most polynomial growth, uniformly in $\smash{\vartheta}$.
Applying the second bound in \eqref{eq:calibration-additive-bound} componentwise with $\smash{a=g_\vartheta}$ and using \eqref{eq:calibration-mean-hessian}, we obtain
\[
\E_w\Big\|\int_0^L\big(g_\vartheta(\Xi_t)-Dh(\vartheta)\big)\,\dd t\Big\|_{\mathrm F}^2
\le W(w)L.
\]
Meanwhile, the integrand in $\smash{M_L^A}$ also has at most polynomial growth by \eqref{eq:calibration-second-drift}.
Thus, by It\^o's isometry and the moment bounds in \eqref{eq:adaptive-augmented-moments} of \Cref{lem:adaptive-jet-representation}, for some $\smash{m<\infty}$, $\smash{\E_w\|M_L^A\|_{\mathrm F}^2} \le \smash{C\int_0^L\E_w(1+|\Xi_t|^m)\,\dd t} \le \smash{W(w)L}$.
Combining these two bounds in \eqref{eq:calibration-hessian-decomposition} gives
\[
\E_w\|\widehat A_L-Dh(\vartheta)\|_{\mathrm F}^2
\le\frac{2}{L^2}\E_w\Big\|\int_0^L\big(g_\vartheta(\Xi_t)-Dh(\vartheta)\big)\,\dd t\Big\|_{\mathrm F}^2
+\frac{2}{L^2}\E_w\|M_L^A\|_{\mathrm F}^2
\le\frac{W(w)}L.
\]
Integrating the mean-square error bounds for both estimators over the initial law and taking square roots gives \eqref{eq:calibration-rates}.

Finally, suppose that the calibration parameter $\smash{\vartheta_T}$ and the initial calibration state $\smash{\Xi_0}$ are $\mathcal F_T$-measurable, adjoining any independent initialisation randomness to $\mathcal F_T$.
Since the Brownian increments driving the calibration dynamics are independent of $\mathcal F_T$, the preceding estimates apply conditionally on $\mathcal F_T$ with $\smash{\vartheta=\vartheta_T}$ and $\smash{w=\Xi_0}$.
In particular, we have
\[
\E\big[\|\widehat\Gamma_{Q,\tau}-\Gamma(\vartheta_T)\|_{\mathrm F}^2\mid\mathcal F_T\big]
\le W(\Xi_0)(\tau^{-2}+Q^{-1}),\enspace
\E\big[\|\widehat A_L-Dh(\vartheta_T)\|_{\mathrm F}^2\mid\mathcal F_T\big]
\le W(\Xi_0)L^{-1}.
\]
Since the moments of $\smash{\Xi_0}$ are bounded uniformly in $T$, taking expectations and using the tower property gives \eqref{eq:calibration-rates} uniformly in $T$.
Thus, as $\smash{Q(T),\tau(T)}\to\smash{\infty}$, we have
\[
\widehat\Gamma_{Q,\tau}-\Gamma(\vartheta_T)\longrightarrow0,\qquad
\widehat A_L-Dh(\vartheta_T)\longrightarrow0
\qquad\text{in }L^2.
\]
The asserted limits in probability now follow from $\smash{\vartheta_T\to\theta_\circ}$ in probability and the continuity of $\smash{\Gamma}$ and $\smash{Dh}$ established in \Cref{app:adaptive-poisson-orders}.
\end{proof}

Finally, we combine \Cref{prop:calibration-rates} with the central limit theorem for the averaged estimator to establish the limiting distribution of the Wald statistic.

\begin{proof}[Proof of \Cref{thm:feasible-covariance}]
By \Cref{prop:calibration-rates}, the following limits hold in probability.
\begin{equation}
\widehat A_L\to Dh(\theta_\circ)=A_\circ, \qquad \widehat\Gamma_{Q,\tau}\to\Gamma(\theta_\circ)=\Gamma_\circ.
\end{equation}
Since $A_\circ$ is positive definite and $\varepsilon_L\to0$, the eigenvalues of $\smash{\widehat A_L}$ exceed $\varepsilon_L$ with probability tending to one.
Moreover, $\smash{\widehat\Gamma_{Q,\tau}}$ is positive semidefinite, so $\smash[t]{\|\widehat\Gamma_{Q,\tau}^+-\widehat\Gamma_{Q,\tau}\|}\le\smash{\varepsilon_L}$.
Continuity of inversion at $A_\circ$ therefore gives $\smash[b]{\widehat\Sigma_T}\to \smash{A_\circ^{-1}\Gamma_\circ A_\circ^{-1}}$ in probability even when $\smash{\Gamma_\circ}$ is singular.
If $\smash{\Gamma_\circ}$ is positive definite, the limiting covariance is invertible, so \eqref{eq:adaptive-clt} in \Cref{thm:primitive-adaptive-clt} and Slutsky's theorem give $\smash{\widehat\Sigma_T^{-1/2}\sqrt T(\bar\theta_T-\theta_\circ)}\Longrightarrow\smash{\mathcal N(0,I_p)}$.
Taking squared Euclidean norms gives \eqref{eq:calibration-wald}.
For the tail average in \Cref{thm:primitive-adaptive-clt}, the same argument gives \eqref{eq:calibration-wald} with $\smash{\bar\theta_{s_T,T}}$ in place of $\smash{\bar\theta_T}$ and $T-s_T$ in place of $T$.
\end{proof}

%% file: 11e_identification_proofs.tex
\section{Proofs for identification and the examples}
\label{app:identification-proofs}
We now prove the identification results for the observed species and apply them to the three examples in \Cref{sec:examples}.

\subsection{Identifiability from the observed species}
\label{app:one-species-general-proof}
We begin by showing that equality of the observed stationary drifts implies equality of the corresponding invariant laws.

\begin{proof}[Proof of \Cref{prop:zeros}]
Since $\smash{w_a>0}$ and $A_a$ is positive definite for every $\smash{a\in\cO}$ by \Cref{sec:observation-model}, the mean-field objective in \eqref{eq:limiting-contrast} vanishes precisely when $\smash{\bar b_{a,\theta}=\bar b_{a,\theta_*}}$ holds $\smash{\rho_{a,\theta_*}}$-almost everywhere for each such $a$.
Suppose now that $\smash{\cJ(\theta)=0}$ and, for $\smash{a\in\cO}$, let $\smash{\bar X_t^a}$ be a stationary mean-field particle at $\smash{\theta_*}$ as in \Cref{sec:mean-field}.
By stationarity and Fubini's theorem, for every $\smash{T>0}$, we have
\[
\E\int_0^T\|\bar b_{a,\theta}(\bar X_t^a)-\bar b_{a,\theta_*}(\bar X_t^a)\|_{A_a^{-1}}^2\,\dd t
=T\int\|\bar b_{a,\theta}(x)-\bar b_{a,\theta_*}(x)\|_{A_a^{-1}}^2\,\rho_{a,\theta_*}(\dd x)=0.
\]
Thus, almost surely, the two drifts evaluated at $\smash{\bar X_t^a}$ agree for almost every $t\ge0$.
It follows that $\smash{\bar X_t^a}$ also satisfies $\smash{\dd\bar X_t^a}=\smash{\bar b_{a,\theta}(\bar X_t^a)\,\dd t+\sigma_a\,\dd\bar B_t^a}$, so that $\smash{\rho_{a,\theta_*}}$ is an invariant law of this diffusion, as is $\smash{\rho_{a,\theta}}$ by definition.
It remains to show that these two invariant laws coincide.
By the expression for the stationary drift in \eqref{eq:stationary-drift} and the bounds in \eqref{eq:primitive-f-dissipativity} and \eqref{eq:primitive-kernel-bounds}, we have
\[
\langle x-x',\bar b_{a,\theta}(x)-\bar b_{a,\theta}(x')\rangle
\le-\Big(\alpha_a-\sum_bL^x_{ab}\Big)|x-x'|^2
\le-\kappa|x-x'|^2,
\]
where the final inequality follows from \eqref{eq:primitive-H-condition} in \Cref{ass:contraction}.
Thus, if we couple $\smash{\bar X_t^a}$ with a stationary particle $\smash{\bar Y_t^a}$ of law $\smash{\rho_{a,\theta}}$ driven by the same Brownian motion, Gronwall's inequality gives $\smash{|\bar X_t^a-\bar Y_t^a|}\le \smash{e^{-\kappa t}|\bar X_0^a-\bar Y_0^a|}$.
Since both particles are stationary, testing against bounded Lipschitz functions and letting $\smash{t\to\infty}$ gives $\smash{\rho_{a,\theta_*}=\rho_{a,\theta}}$.
\end{proof}

We next show how positive definiteness of the information matrix gives us local identifiability.

\begin{proof}[Proof of \Cref{prop:one-species-local-identification}]
Due to \Cref{prop:stationary-derivatives} and the stationary moment bounds in \Cref{prop:primitive-augmented-ergodicity}, we may differentiate the mean-field objective in \eqref{eq:limiting-contrast} twice under the integral, obtaining a continuous Hessian $\smash{D_\theta^2\cJ}$.
Since the drift residual vanishes at $\smash{\theta_*}$, we have
\begin{equation}
\nabla\cJ(\theta_*)=0, \qquad D_\theta^2\cJ(\theta_*)=\mathcal I_{\cO}
\end{equation}
by \eqref{eq:objective-gradient} and \eqref{eq:one-species-information}, respectively.
Thus, with $m=\smash{\lambda_{\min}(\mathcal I_{\cO})/2}>0$, continuity of the Hessian gives a ball $\mathcal N_0\subset\mathcal N$ about $\smash{\theta_*}$ on which $\smash{D_\theta^2\cJ\succeq mI}$.
In particular, by strong convexity, for every $\smash{\theta\in\mathcal N_0}$, we have
\[
\cJ(\theta)
\ge\cJ(\theta_*)+\langle\nabla\cJ(\theta_*),\theta-\theta_*\rangle+\frac m2|\theta-\theta_*|^2
=\frac m2|\theta-\theta_*|^2.
\]
Hence $\smash{\theta_*}$ is the unique zero of $\cJ$ in the neighbourhood $\mathcal N_0$ and is therefore locally identifiable in the sense of \Cref{sec:examples}.

Now fix a compact convex set $\smash{\Theta\subset\mathcal N_0}$ with $\smash{\theta_*\in\operatorname{int}\Theta}$.
Since $\smash{\operatorname{dist}(\theta_*,\partial\Theta)}>0$ and the error bounds $\varepsilon_1,\varepsilon_2$ in \Cref{cor:curvature-transfer} tend to zero as the population sizes grow, for sufficiently large physical and virtual populations we have $\smash{\varepsilon_2<m/2},\allowbreak\; \smash{\varepsilon_1<m\operatorname{dist}(\theta_*,\partial\Theta)}$.
Thus, by \Cref{cor:curvature-transfer}, $\smash{\cJ_{\boldsymbol N,\boldsymbol M}}$ is strongly convex on $\smash{\Theta}$ with curvature at least $\smash{m/2}$, and has a unique minimiser $\smash{\theta_\circ\in\operatorname{int}\Theta}$ satisfying \eqref{eq:interior-bias-bound}.
Since $h=\smash{\nabla\cJ_{\boldsymbol N,\boldsymbol M}}$ by \Cref{prop:surrogate}, this verifies \eqref{eq:adaptive-identification} with constant $\smash{m/2}$.
The conclusion now follows from \Cref{thm:primitive-adaptive-clt} under its remaining assumptions.
\end{proof}

\subsection{How information reaches the observed species}
\label{app:observation-content-proof}
We first identify the species whose dynamics suffice to determine the observed stationary drifts.

\begin{proof}[Proof of \Cref{prop:observation-content}]
Let $\mathcal A$ consist of all species from which there is a directed path to an observed species, including the observed species themselves.
If $\smash{a\in\mathcal A}$ and $\smash{b\notin\mathcal A}$, an edge $\smash{b\to a}$ would give a directed path from $\smash{b}$ to $\cO$, a contradiction.
Thus, by the definition of the influence graph in \Cref{subsec:observation-content}, $\smash{D_yK_{ab}(\theta,x,y)}=0$ and hence $\smash{K_{ab}(\theta,x,y)}=\smash{K_{ab}(\theta,x,0)}$ for such $\smash{a,b}$.
Absorbing these interactions into the confinement drift, we may therefore rewrite \eqref{eq:drift}, for each $\smash{a\in\mathcal A}$, as
\[
b_a(\theta,x,\boldsymbol\rho)
=\widetilde f_a(\theta,x)+\sum_{b\in\mathcal A}\int K_{ab}(\theta,x,y)\,\rho_b(\dd y),
\qquad
\widetilde f_a(\theta,x)=f_a(\theta,x)+\sum_{b\notin\mathcal A}K_{ab}(\theta,x,0).
\]
In particular, the dynamics of the species in $\mathcal A$ depend only on the states of species in $\mathcal A$, both for the virtual system in \eqref{eq:primitive-virtual-system} and for the mean-field system in \eqref{eq:primitive-coupled-mean-field}.

We first show that the coefficients of this restricted system are independent of $\smash{\theta_\ell}$.
By hypothesis, $\smash{\theta_\ell}$ acts on none of the species in $\mathcal A$, so that, for every $\smash{a\in\mathcal A}$ and $b=\smash{1,\ldots,S}$,
\[
D_{\theta_\ell}f_a(\theta,x)=0,\qquad
D_{\theta_\ell}K_{ab}(\theta,x,y)=0,\qquad \theta\in\Theta^\delta.
\]
Now let $\smash{\theta,\theta'\in\Theta^\delta}$ differ only in their $\smash{\ell}$th coordinate.
Since $\smash{\Theta}$ is convex, so too is $\smash{\Theta^\delta}$ (see \Cref{ass:regularity}).
Integrating these derivatives along the segment from $\smash{\theta}$ to $\smash{\theta'}$ shows that
\[
\widetilde f_a(\theta,x)=\widetilde f_a(\theta',x),\qquad
K_{ab}(\theta,x,y)=K_{ab}(\theta',x,y),\qquad a,b\in\mathcal A.
\]

We next verify that the restricted system satisfies \Cref{ass:regularity,ass:contraction}, so that we may apply the stationary results of \Cref{sec:stationary}.
The smoothness, growth and boundedness conditions in \Cref{ass:regularity} are inherited directly from those of $\smash{f_a}$ and $K_{ab}$.
Moreover, by the kernel bounds \eqref{eq:primitive-kernel-bounds} and the dissipativity condition \eqref{eq:primitive-f-dissipativity}, we have
\begin{align*}
\langle x-x',\widetilde f_a(\theta,x)-\widetilde f_a(\theta,x')\rangle
&\le-\Big(\alpha_a-\sum_{b\notin\mathcal A}L^x_{ab}\Big)|x-x'|^2.
\end{align*}
Thus, the modified confinement drift satisfies \eqref{eq:primitive-f-dissipativity} with $\alpha_a$ replaced by $\smash{\alpha_a-\sum_{b\notin\mathcal A}L^x_{ab}}$.
Since the remaining interactions are indexed by $\smash{b\in\mathcal A}$, we have
\begin{equation}
(\alpha_a-\sum_{b\notin\mathcal A}L^x_{ab})-\sum_{b\in\mathcal A}L^x_{ab}
=\alpha_a-\sum_{b=1}^S L^x_{ab}=\beta_a\ge\kappa,
\end{equation}
so that the corresponding value of $\smash{\beta_a}$ is unchanged.
It follows that the comparison matrix of the restricted system is precisely the principal submatrix $\smash{H_{\mathcal A,\mathcal A}}$ of $H$.
Moreover, since $\smash{L^y_{ab}=0}$ for $\smash{a\in\mathcal A}$ and $\smash{b\notin\mathcal A}$, the contraction condition \eqref{eq:primitive-H-condition} in \Cref{ass:contraction} gives $\smash{H_{\mathcal A,\mathcal A}\boldsymbol h_{\mathcal A}} =\smash{(H\boldsymbol h)_{\mathcal A}}\ge\smash{\kappa\boldsymbol h_{\mathcal A}}$, where $\smash{\boldsymbol h_{\mathcal A}}$ denotes the restriction of $\smash{\boldsymbol h}$ to the species in $\mathcal A$.
Thus, the restricted system satisfies \Cref{ass:contraction} with the same contraction rate $\kappa$.

It remains to show that the observed stationary drifts are independent of $\smash{\theta_\ell}$.
Since the dynamics on $\mathcal A$ involve only the species in $\mathcal A$, restricting a stationary solution of the full system to these species gives a stationary solution of the restricted system.
By \Cref{prop:primitive-augmented-ergodicity}, the restricted virtual and mean-field systems have unique stationary state laws among those with moments of every order.
Since their coefficients coincide at $\smash{\theta}$ and $\smash{\theta'}$, so too do their stationary state laws.
In particular, $\smash{\rho_{b,\theta}=\rho_{b,\theta'}}$ for every $\smash{b\in\mathcal A}$, and the marginal laws of the stationary virtual particles belonging to these species coincide for every choice of population sizes $\smash{\boldsymbol M}$.

Finally, since $\cO\subseteq\mathcal A$, it follows from the expressions for the stationary drifts in \eqref{eq:stationary-drift} and \eqref{eq:finite-virtual-drift} that, for every $\smash{a\in\cO}$ and $\smash{x\in\R^{d_a}}$,
\[
\bar b_{a,\theta}(x)=\bar b_{a,\theta'}(x),\qquad
\bar b_{a,\theta}^{\boldsymbol M}(x)=\bar b_{a,\theta'}^{\boldsymbol M}(x).
\]
Since the mean-field and finite-population objectives in \eqref{eq:limiting-contrast} and \eqref{eq:surrogate} depend on the candidate parameter only through these stationary drifts, both objectives are independent of $\smash{\theta_\ell}$.
\end{proof}

We now turn to the information bounds.
For these, we use \Cref{ass:regularity,ass:contraction} on a neighbourhood of $\smash{\theta_*}$, as is the case when $\smash{\theta_*\in\Theta}$.
Write $\smash{\|\cdot\|_a}$ for the $\smash{L^2(\rho_{a,\theta_*})}$ norm and take the range of $T_{ab}$ in $\smash{L^2(\rho_{a,\theta_*};\R^{d_a})}$, with $T_{ab}$ as in \Cref{subsec:observation-content}.
In addition, for $\smash{v\in\R^p}$, write $\smash{G_a=G_{a,\theta_*}}$ (see \eqref{eq:stationary-drift-derivative}) and $\smash{\zeta_t^a=\bar Z_t^av}$, where $\smash{\bar Z_t^a}$ is the first sensitivity of the stationary mean-field particle $\smash[b]{\bar X_t^a}$ at $\smash{\theta_*}$.
The following bound relates the indirect contribution from each source species to the change in its own stationary drift.

\begin{lemma}
\label{lem:sensitivity-drift}
For each species $a$, there exist linear maps $\smash{\omega_{ab}:\R^p}\to\smash{\mathcal W_{ab}}$ such that, for every $\smash{v\in\R^p}$,
\begin{equation}
G_av=g_a(\cdot\,;v)+\sum_b\omega_{ab}(v),\qquad
\beta_a\|\zeta_t^a\|_{L^2}\le\|G_av\|_a,\qquad
\|\omega_{ab}(v)\|_a\le L^y_{ab}\|\zeta_t^b\|_{L^2}.
\label{eq:sensitivity-drift}
\end{equation}
\end{lemma}

\begin{proof}
We first consider the contribution of each source species $\smash{b}$ to the indirect part of the stationary drift derivative in \eqref{eq:direct-indirect}.
Recalling that $\smash{\zeta_t^b=\bar Z_t^bv}$ and conditioning on $\smash{\bar X_t^b}$, we may write this contribution as
\[
\omega_{ab}(v)(x):=\E\big[D_yK_{ab}(\theta_*,x,\bar X_t^b)\zeta_t^b\big]
=T_{ab}\big(\E[\zeta_t^b\mid\bar X_t^b=\cdot]\big)(x).
\]
By conditional Jensen's inequality and the stationary moment bounds in \Cref{prop:primitive-augmented-ergodicity}, the conditional expectation belongs to $\smash{L^2(\rho_{b,\theta_*};\R^{d_b})}$.
Thus $\smash{\omega_{ab}(v)}$ belongs to the range $\mathcal W_{ab}$ of $T_{ab}$ and is linear in $v$, since $\smash{\zeta_t^b=\bar Z_t^bv}$.
Substituting into \eqref{eq:direct-indirect} gives the decomposition in \eqref{eq:sensitivity-drift}.

To establish the first inequality in \eqref{eq:sensitivity-drift}, we use the fact that, by \Cref{prop:primitive-augmented-ergodicity,prop:stationary-derivatives}, the stationary sensitivity $\smash{\zeta_t^a}$ satisfies
\[
\dot\zeta_t^a=D_x\bar b_{a,\theta_*}(\bar X_t^a)\zeta_t^a+G_a(\bar X_t^a)v.
\]
Using \eqref{eq:primitive-f-dissipativity} and \eqref{eq:primitive-kernel-bounds}, we see that the derivative of the stationary drift satisfies the bound
\[
\langle z,D_x\bar b_{a,\theta_*}(x)z\rangle
\le-\Bigl(\alpha_a-\sum_bL^x_{ab}\Bigr)|z|^2
=-\beta_a|z|^2,\qquad x,z\in\R^{d_a}.
\]
Taking the inner product of the sensitivity equation with $\smash{\zeta_t^a}$, integrating over $\smash{[0,1]}$ and taking expectations, we therefore obtain, by joint stationarity of $\smash{\bar X_t^a}$ and $\smash{\zeta_t^a}$,
\[
0=\tfrac12\E\big[|\zeta_1^a|^2-|\zeta_0^a|^2\big]
\le-\beta_a\|\zeta_t^a\|_{L^2}^2+\E\langle\zeta_t^a,G_a(\bar X_t^a)v\rangle
\le-\beta_a\|\zeta_t^a\|_{L^2}^2+\|\zeta_t^a\|_{L^2}\|G_av\|_a,
\]
where the final inequality follows from the Cauchy--Schwarz inequality and the fact that $\smash{\bar X_t^a\sim\rho_{a,\theta_*}}$.
Rearranging gives the first inequality in \eqref{eq:sensitivity-drift}.

Finally, by the definition of $\smash{\omega_{ab}(v)}$ and the bound on $\smash{D_yK_{ab}}$ in \eqref{eq:primitive-kernel-bounds}, we have, for every $\smash{x\in\R^{d_a}}$, $\smash{|\omega_{ab}(v)(x)|}\le \smash{L^y_{ab}\E|\zeta_t^b|}\le \smash{L^y_{ab}\|\zeta_t^b\|_{L^2}}$.
Taking the $\smash{L^2(\rho_{a,\theta_*})}$ norm of both sides of this inequality with respect to $x$ gives the second inequality in \eqref{eq:sensitivity-drift}.
\end{proof}

We next use \Cref{lem:sensitivity-drift} to bound the combined effect of a given set of species on the stationary drift of another species.

\begin{lemma}
\label{lem:identification-incoming}
For $\smash{v\in\R^p}$ and each species $a$, write $\smash{r_a=\beta_ah_a}$ and $\smash{\ell_a}=\smash{\|G_av\|_a/r_a}$, with $\smash{h_a}$ as in \Cref{ass:contraction}.
Then, for every species $a$ and every set $\smash{D\subseteq\{1,\ldots,S\}}$, we have
\begin{equation}
\frac1{r_a}\sum_{b\in D}\|\omega_{ab}(v)\|_a
\le\sum_{b\in D}\frac{L^y_{ab}h_b}{r_a}\ell_b
\le q\max_{b\in D:\,b\to a}\ell_b,
\label{eq:identification-incoming}
\end{equation}
where $q$ is defined in \Cref{subsec:observation-content} and we take the maximum over an empty set to be zero.
\end{lemma}

\begin{proof}
Combining the two inequalities in \eqref{eq:sensitivity-drift} in \Cref{lem:sensitivity-drift}, we obtain
\[
\|\omega_{ab}(v)\|_a
\le L^y_{ab}\|\zeta_t^b\|_{L^2}
\le\frac{L^y_{ab}}{\beta_b}\|G_bv\|_b
=L^y_{ab}h_b\ell_b.
\]
Summing over $\smash{b\in D}$ and dividing by $r_a$ gives the first inequality in \eqref{eq:identification-incoming}.
For the second, recall that $\smash{L^y_{ab}=0}$ whenever $\smash{b}$ does not influence $a$ and that, by the definition of $q$,
\[
\sum_{b\in D}\frac{L^y_{ab}h_b}{r_a}
\le\sum_{b=1}^S\frac{L^y_{ab}h_b}{\beta_ah_a}
\le q.\qedhere
\]
\end{proof}

We now use this result to show that, for parameter directions supported on $\mathcal P_{\mathcal R}$, if the direct effects and the contributions from $\mathcal R$ cancel on $\smash{\partial\mathcal R}$, none of the observed stationary drifts changes to first order.

\begin{proof}[Proof of \Cref{thm:bottleneck}]
We restrict attention to directions $\smash{v\in\R^p}$ supported on $\mathcal P_{\mathcal R}$ as defined in \Cref{subsec:observation-content}, that is, such that $\smash{v_\ell=0}$ for every $\smash{\ell\notin\mathcal P_{\mathcal R}}$.
For each $\smash{a\in\partial\mathcal R}$, the direct contribution in such a direction, defined in \eqref{eq:direct-part}, is given by $\smash{g_a(\cdot\,;v)}=\smash{\sum_{\ell\in\mathcal P_{\mathcal R}}v_\ell g_a(\cdot\,;e_\ell)}$, while, by \Cref{lem:sensitivity-drift}, the indirect contribution from each species $\smash{b\in\mathcal R}$ satisfies $\smash{\omega_{ab}(v)}\in\smash{\mathcal W_{ab}}$.
Thus, by the definition of $\mathcal V_a$ in \Cref{subsec:observation-content}, the linear map
\[
v\longmapsto
\Bigl(g_a(\cdot\,;v)+\sum_{b\in\mathcal R}\omega_{ab}(v)\Bigr)_{a\in\partial\mathcal R}
\]
takes values in the finite-dimensional space $\smash{\prod_{a\in\partial\mathcal R}\mathcal V_a}$.
Suppose now that $v$ belongs to the kernel of this map.
For $\smash{a\notin\mathcal R\cup\partial\mathcal R}$, we have $\smash{g_a(\cdot\,;v)=0}$ since none of the parameters indexed by $\mathcal P_{\mathcal R}$ acts on species $a$.
Moreover, by the definition of $\smash{\partial\mathcal R}$, there is no edge from any $\smash{b\in\mathcal R}$ to such an $a$, so $\smash{\omega_{ab}(v)=0}$ for every $\smash{b\in\mathcal R}$.
For $\smash{a\in\partial\mathcal R}$, the sum of the direct part and the contributions from $\mathcal R$ vanishes by the choice of $v$.
Thus, if we write $\smash{D=\mathcal R^{\mathrm c}}$, the decomposition in \eqref{eq:sensitivity-drift} reduces to
$\smash{G_av}=\smash{\sum_{b\in D}\omega_{ab}(v)}$
for $\smash{a\in D}$.
Applying the triangle inequality and then \eqref{eq:identification-incoming} in \Cref{lem:identification-incoming}, we therefore obtain
\[
\ell_a\le\frac1{r_a}\sum_{b\in D}\|\omega_{ab}(v)\|_a
\le q\max_{b\in D}\ell_b,\qquad a\in D.
\]
Taking the maximum over $\smash{a\in D}$ on both sides and using $\smash{q<1}$ gives $\smash{\ell_a=0}$ for every $\smash{a\in D}$.
In particular, $\smash{G_av=0}$ for every $\smash{a\in\cO}$, since $\mathcal R$ contains only unobserved species.

It follows from \eqref{eq:one-species-information} that the kernel of the linear map at the start of the proof is contained in $\smash{\ker\mathcal I_{\cO}}$.
Since this map has a domain of dimension $\smash{|\mathcal P_{\mathcal R}|}$ and rank at most $\smash{\sum_{a\in\partial\mathcal R}\dim\mathcal V_a}$, the rank--nullity theorem gives \eqref{eq:bottleneck}.
\end{proof}

We next apply \Cref{lem:identification-incoming} successively along directed paths to bound the change in the observed stationary drifts in terms of the distance from the species directly affected by $v$.

\begin{proof}[Proof of \Cref{thm:information-decay}]
Write $\smash{B_a}=\smash{\|g_a(\cdot\,;v)\|_a}$ and $\smash{\ell}=\smash{\max_a\ell_a}$.
Applying the triangle inequality to the decomposition in \eqref{eq:sensitivity-drift} in \Cref{lem:sensitivity-drift} and using \eqref{eq:identification-incoming} in \Cref{lem:identification-incoming} with $D=\smash{\{1,\ldots,S\}}$ gives
\[
\ell_a\le\frac{B_a}{r_a}+q\max_{b:\,b\to a}\ell_b.
\]
Taking the maximum over $a$ and rearranging, we obtain a bound which holds uniformly over all species,
\[
\ell\le\max_a\frac{B_a}{r_a}+q\ell,
\qquad
\ell\le\frac1{1-q}\max_a\frac{B_a}{r_a}.
\]

We now show by induction on $\smash{k\ge0}$ that $\smash{\ell_a\le q^k\ell}$ whenever every directed path from $\smash{\{c:B_c>0\}}$ to $a$ has length at least $\smash{k}$.

For $\smash{k=0}$, this follows directly from the definition of $\smash{\ell}$.
Suppose then that the claim holds for $\smash{k-1}$, and that every such path to $a$ has length at least $\smash{k\ge1}$.
Then $\smash{B_a=0}$, since otherwise there would be a path of length zero from $a$ to itself.
Moreover, for every $\smash{b}$ with $\smash{b\to a}$, we have $\smash{\dist_{\mathcal G}(c,a)}\le\smash{\dist_{\mathcal G}(c,b)+1}$ for every species $c$.
Thus, every directed path from $\smash{\{c:B_c>0\}}$ to $\smash{b}$ has length at least $\smash{k-1}$.
Applying the induction hypothesis to each such $\smash{b}$ and using $\smash{B_a=0}$, we obtain
\[
\ell_a\le q\max_{b:\,b\to a}\ell_b
\le q\,q^{k-1}\ell=q^k\ell.
\]
If no directed path from $\smash{\{c:B_c>0\}}$ leads to $a$, this bound holds for every $\smash{k}$, so $\smash{\ell_a=0}$ since $\smash{q<1}$.

Now, by the definition of $\smash{d_{\cO}(v)}$ in \Cref{subsec:observation-content}, every directed path from $\smash{\{c:B_c>0\}}$ to an observed species has length at least $\smash{d_{\cO}(v)}$.
Combining the preceding estimate with our uniform bound on $\smash{\ell}$, we therefore obtain, for every $\smash{a\in\cO}$,
\[
\|G_av\|_a
=r_a\ell_a
\le r_a q^{d_{\cO}(v)}\ell
\le\frac{q^{d_{\cO}(v)}}{1-q}\frac{\max_c r_c}{\min_c r_c}\sum_c B_c.
\]
Finally, substituting this bound into the expression for the information matrix in \eqref{eq:one-species-information} gives
\begin{align*}
v^\top\mathcal I_{\cO}v
\le\sum_{a\in\cO}w_a\|A_a^{-1}\|\|G_av\|_a^2
\le\frac{q^{2d_{\cO}(v)}}{(1-q)^2}
\Big(\sum_{a\in\cO}w_a\|A_a^{-1}\|\Big)
\Big(\frac{\max_c r_c}{\min_c r_c}\Big)^2
\Big(\sum_c B_c\Big)^2,
\end{align*}
which, upon recalling the definitions of $r_c$ and $B_c$, is precisely the claimed bound in \eqref{eq:information-decay}.
\end{proof}

\subsection{Linear models}
\label{app:linear-growth-examples-proof}
We next compute the stationary drifts, the mean-field objective and the information matrix for the linear model in \eqref{eq:linear-model}.

\begin{proof}[Proof of \Cref{prop:linear-models}]
By the contraction condition \eqref{eq:linear-contraction} and the definition of $L$ in \Cref{subsec:linear-growth-examples}, we have $\smash{s_a\ge\kappa}$ and $\smash{L_{aa}h_a-\sum_{b\ne a}|L_{ab}|h_b}\ge\smash{\kappa h_a}$, where $\smash{s_a}=\smash{\alpha_a+\sum_b\theta_{ab}}$.
Thus $\smash{L\diag(\boldsymbol h)}$ is strictly diagonally dominant, so $L$ is invertible and the solution $\smash{\mu}=\smash{L^{-1}\diag(\alpha)m}$ of \eqref{eq:linear-means} is smooth in $\smash{\theta}$.

Taking stationary expectations in either the virtual or the mean-field system gives \eqref{eq:linear-means}, using exchangeability within each species for the virtual system.
By uniqueness, the stationary means in both systems are therefore given by $\mu$, independently of $\smash{\boldsymbol M}$.
Substituting these means into \eqref{eq:stationary-drift} and \eqref{eq:finite-virtual-drift} and using \eqref{eq:linear-means} once more, we obtain
\[
\bar b_{a,\theta}^{\boldsymbol M}(x)=\bar b_{a,\theta}(x)
=-\alpha_a(x-m_a)+\sum_b\theta_{ab}(\mu_b-x)
=-s_a(x-\mu_a).
\]
This establishes the given expression in \eqref{eq:linear-stationary-drift} and shows that the objective in \eqref{eq:surrogate} is independent of $\smash{\boldsymbol M}$.

At $\smash{\theta_*}$, the stationary mean-field particle of species $a$ is an Ornstein--Uhlenbeck process with invariant law $\smash{\rho_{a,\theta_*}}=\smash{\mathcal N(\mu_a^*,\sigma_a^2/(2s_a^*))}$.
Subtracting the stationary drifts at $\smash{\theta}$ and $\smash{\theta_*}$ and centring the state at $\smash{\mu_a^*}$ gives
\[
\bar b_{a,\theta}(x)-\bar b_{a,\theta_*}(x)
=-(s_a-s_a^*)(x-\mu_a^*)+s_a(\mu_a-\mu_a^*).
\]
Since the first term is centred and the second constant, the two terms are orthogonal in $\smash{L^2(\rho_{a,\theta_*})}$.
Substituting into \eqref{eq:limiting-contrast} and using $\smash{A_a=\sigma_a^2}$ gives \eqref{eq:linear-objective}.
Since both differences vanish at $\smash{\theta_*}$, the second directional derivative of \eqref{eq:linear-objective} there is given by \eqref{eq:linear-information}.
\end{proof}

We next characterise the parameter changes that preserve the observed means and restoring rates, both exactly and to first order.

\begin{proof}[Proof of \Cref{thm:linear-identification}]
Write $\smash{L_*=L(\theta_*)}$, where $\smash{L(\theta)}$ is the coefficient matrix of the linear system \eqref{eq:linear-means} defined in \Cref{subsec:linear-growth-examples}.
Let $\smash{u\in\R^p}$ denote an increment in the unknown rates and couplings, which are distinct, freely varying coordinates.
Recall that $\mathcal P_c$ consists of the unknowns among $\smash{\alpha_c,\theta_{c1},\ldots,\theta_{cS}}$.
For $\smash{z\in\R^S}$, let $\smash{\Delta_e(z)}$ denote $\smash{\Delta_e}$ in \Cref{subsec:linear-growth-examples} with $\smash{\mu^*}$ replaced by $z$, and write
\[
\Lambda_c(u)=\sum_{e\in\mathcal P_c}u_e,
\qquad
\gamma_c(z,u)=\sum_{e\in\mathcal P_c}\Delta_e(z)u_e.
\]
These are the respective changes in $s_c$ and in $\smash{\alpha_c(z_c-m_c)+\sum_b\theta_{cb}(z_c-z_b)}$ when we vary the parameter by $u$ with the means held fixed at $z$.

For $\smash{\theta_*+u\in\mathcal N}$, write $\smash{\nu}=\smash{\mu(\theta_*+u)-\mu^*}$ for the change in the stationary means.
We first derive an equation for $\nu$ by subtracting \eqref{eq:linear-means} at $\smash{\theta_*}$ from the same equations at $\smash{\theta_*+u}$.
In particular, for each species $c$, we obtain
\[
\underbrace{\alpha_{*,c}\nu_c+\sum_b\theta_{*,cb}(\nu_c-\nu_b)}_{(L_*\nu)_c}
+\underbrace{\sum_{e\in\mathcal P_c}\Delta_e(\mu^*+\nu)u_e}_{\gamma_c(\mu^*+\nu,u)}=0.
\]
The first term accounts for the change in the means with the coefficients held fixed at their true values, while the second accounts for the change in the coefficients with the means held fixed at their new values.
Collecting these equations over all species gives $\smash{L_*\nu+\gamma(\mu^*+\nu,u)}=0$.
For each fixed $u$, this is a linear system in $\nu$ with coefficient matrix $\smash{L(\theta_*+u)}$, which is invertible by the argument in the proof of \Cref{prop:linear-models}.
It therefore determines the change in the stationary means uniquely.

By \eqref{eq:linear-objective} in \Cref{prop:linear-models}, $\smash{\cJ(\theta_*+u)}=0$ precisely when the stationary means and restoring rates of the observed species are unchanged.
Since $\smash{s_a(\theta_*+u)-s_a^*}=\smash{\Lambda_a(u)}$, this is equivalent to the existence of $\smash{\nu\in\R^S}$ satisfying
\begin{equation}
\nu_{\cO}=0,\qquad \Lambda_a(u)=0\quad(a\in\cO),\qquad L_*\nu+\gamma(\mu^*+\nu,u)=0.
\label{eq:linear-finite-increment-system}
\end{equation}

For the linearised system, let $\smash{\nu}=\smash{D_\theta\mu(\theta_*)u}$ denote the first-order change in the means.
Differentiating \eqref{eq:linear-means} at $\smash{\theta_*}$ and using \eqref{eq:linear-information} shows that $\smash{u\in\ker\mathcal I_{\cO}}$ precisely when
\begin{equation}
\nu_{\cO}=0,\qquad \Lambda_a(u)=0\quad(a\in\cO),\qquad L_*\nu+\gamma(\mu^*,u)=0.
\label{eq:linear-first-order-system}
\end{equation}
Thus the exact and linearised systems differ only in the first argument of $\gamma$.
We handle this by considering two cases.

We first ask whether a nonzero change in the parameters can leave all the stationary means and the observed restoring rates unchanged.
To this end, consider the case $\smash{\nu=0}$, in which the systems \eqref{eq:linear-finite-increment-system} and \eqref{eq:linear-first-order-system} coincide.
Since the unknown parameters of distinct species are disjoint, we can consider the equations for each species separately.
In particular, for species $c$, the equations for the unknown increments $\smash{u_{\mathcal P_c}}$ are
\begin{equation}
\sum_{e\in\mathcal P_c}\Delta_e u_e=0,
\qquad
\sum_{e\in\mathcal P_c}u_e=0\quad\text{if }c\in\cO.
\label{eq:linear-fixed-means}
\end{equation}
For an unobserved species, we have only the first equation in \eqref{eq:linear-fixed-means}.
Thus, the increments are uniquely determined if and only if there is at most one unknown parameter $e$, with $\smash{\Delta_e\ne0}$ if such a parameter exists.
For an observed species, we have both equations in \eqref{eq:linear-fixed-means}, so there can be at most two unknown parameters for the increments to be uniquely determined.
With a single unknown parameter, the second equation immediately gives $\smash{u_e=0}$.
With two unknown parameters $\smash{e,e'}$, the equations reduce to $\smash{u_{e'}=-u_e}$ and $\smash{(\Delta_e-\Delta_{e'})u_e}=0$, so both increments must vanish if and only if $\smash{\Delta_e\ne\Delta_{e'}}$.
Thus, condition~(a) is precisely the condition under which \eqref{eq:linear-fixed-means} admits only the trivial solution for every species.

Suppose first that (a) fails.
In this case, choose a nonzero solution of \eqref{eq:linear-fixed-means} for the corresponding species and extend it by zero to obtain $\smash{u_0\in\R^p}$.
By linearity, $\smash{u=tu_0}$ and $\smash{\nu=0}$ then solve \eqref{eq:linear-finite-increment-system} for every sufficiently small $\smash{|t|}$.
Moreover, $\smash{u=u_0}$ and $\smash{\nu=0}$ solve \eqref{eq:linear-first-order-system}.
Thus $\smash{\theta_*+tu_0}$ is a curve of zeros of $\cJ$ through $\smash{\theta_*}$ with nonzero tangent $\smash{u_0\in\ker\mathcal I_{\cO}}$, so both (i) and (ii) fail.

Suppose now that (a) holds.
It remains to determine whether the unobserved stationary means can change while the observed means and restoring rates remain fixed.
To this end, recall from \Cref{subsec:linear-growth-examples} that $\mathcal F$ consists of the unobserved species with one unknown parameter and the observed species with two unknown parameters.
Under (a), any species $\smash{c\notin\mathcal F}$ with an unknown parameter is therefore observed and has only one such parameter.
Its increment must vanish since $\smash{\Lambda_c(u)=0}$.
It follows that, for every $\smash{c\notin\mathcal F}$, we have $\smash{u_{\mathcal P_c}=0}$ and hence $\smash{\gamma_c(z,u)=0}$ for every $\smash{z\in\R^S}$.

Thus, the rows corresponding to species outside $\mathcal F$ in both \eqref{eq:linear-finite-increment-system} and \eqref{eq:linear-first-order-system} reduce to $\smash{(L_*\nu)_c=0}$.
Since $\smash{\nu_{\cO}=0}$, we may equivalently write these equations as
\begin{equation}
L_{*,\mathcal F^{\mathrm c},\cO^{\mathrm c}}\nu_{\cO^{\mathrm c}}=0.
\label{eq:linear-unobserved-means}
\end{equation}
Under condition~(b), this submatrix has full column rank, so $\smash{\nu_{\cO^{\mathrm c}}=0}$ and hence $\smash{\nu=0}$.
By the preceding argument, condition~(a) then implies that $\smash{u=0}$.
Thus, both \eqref{eq:linear-finite-increment-system} and \eqref{eq:linear-first-order-system} admit only the trivial solution, proving (i) and (ii).

Finally, suppose that (a) holds but (b) fails.
We will construct a curve of zeros of $\cJ$ by prescribing a change in the unobserved means and then choosing the parameter increments to realise this change.
Since (b) fails, we may choose a nonzero vector in the kernel of the submatrix in \eqref{eq:linear-unobserved-means} and extend it by zero on $\cO$ to obtain $\smash{\nu_0\in\R^S}$.
Setting $\smash{\nu=t\nu_0}$ and $\smash{u_{\mathcal P_c}=0}$ for every $\smash{c\notin\mathcal F}$ then satisfies \eqref{eq:linear-unobserved-means} for every $\smash{t\in\R}$.

It remains to choose the parameter increments for the species in $\mathcal F$ so that the remaining equations in \eqref{eq:linear-finite-increment-system} hold, namely
\begin{equation}
\gamma_c(\mu^*+t\nu_0,u)=-t(L_*\nu_0)_c\quad(c\in\mathcal F),\qquad
\Lambda_c(u)=0\quad(c\in\mathcal F\cap\cO).
\label{eq:linear-remaining-increments}
\end{equation}
For each unobserved species $\smash{c\in\mathcal F}$, there is a single unknown parameter $e$, so the first equation in \eqref{eq:linear-remaining-increments} gives
\[
u_e(t)=-\frac{t(L_*\nu_0)_c}{\Delta_e(\mu^*+t\nu_0)}.
\]
For each observed species $\smash{c\in\mathcal F}$, there are two unknown parameters $\smash{e,e'}$, and the second equation in \eqref{eq:linear-remaining-increments} gives $\smash{u_{e'}=-u_e}$.
Substituting this identity into the first equation gives
\[
u_e(t)=-\frac{t(L_*\nu_0)_c}{\Delta_e(\mu^*+t\nu_0)-\Delta_{e'}(\mu^*+t\nu_0)},
\qquad
u_{e'}(t)=-u_e(t).
\]
By condition~(a), the denominators in both expressions are nonzero at $\smash{t=0}$ and hence remain nonzero for all sufficiently small $\smash{|t|}$.
Since each $\smash{\Delta_e(z)}$ is affine in $z$, these expressions define a smooth function $\smash{u(t)}$ in a neighbourhood of zero, with $\smash{u(0)=0}$.

Since $\mathcal N$ is open, $\smash{\theta_*+u(t)}\in\smash{\mathcal N}$ for all sufficiently small $\smash{|t|}$.
By construction, $\smash{(u(t),t\nu_0)}$ solves \eqref{eq:linear-finite-increment-system}, so that
\[
\cJ(\theta_*+u(t))=0,\qquad
\mu(\theta_*+u(t))=\mu^*+t\nu_0.
\]
Differentiating the second identity at $\smash{t=0}$ gives
$\smash{D_\theta\mu(\theta_*)u'(0)}=\smash{\nu_0\ne0,}$
so the curve has nonzero tangent.
Moreover, since the observed means and restoring rates are constant along this curve, we have $\smash{D_\theta\mu_a(\theta_*)u'(0)}=\smash{D_\theta s_a(\theta_*)u'(0)}=0$ for $\smash{a\in\cO}$.
It follows from \eqref{eq:linear-information} in \Cref{prop:linear-models} that $\smash{u'(0)}\in\smash{\ker\mathcal I_{\cO}}$.
Thus, failure of (b) also gives a smooth curve of zeros through $\smash{\theta_*}$ with nonzero tangent in $\smash{\ker\mathcal I_{\cO}}$, completing the proof.
\end{proof}

Finally, we relate the two conditions of \Cref{thm:linear-identification} to the influence graph.

\begin{proof}[Proof of \Cref{cor:linear-generic}]
We first show that condition~(b) of \Cref{thm:linear-identification} requires that $\mathcal F$ can be linked into $\cO$, and that this linkage is also sufficient for (b) to hold almost everywhere.
We then verify that, for admissible unknown parameters, condition~(a) also holds almost everywhere.

Write $\smash{L=L(\theta_*)}$, the coefficient matrix of \eqref{eq:linear-means} at $\smash{\theta_*}$.
Recall from \Cref{subsec:linear-growth-examples} that a linkage of $\mathcal F$ into $\cO$ consists of vertex-disjoint directed paths, one starting at each species in $\mathcal F$ and ending in $\cO$.
If every species is observed, condition~(b) of \Cref{thm:linear-identification} is automatic and paths of length zero link $\mathcal F$ into $\cO$.
Now suppose that at least one species is unobserved and that (b) holds.
Since $\smash{L_{\mathcal F^{\mathrm c},\cO^{\mathrm c}}}$ has full column rank, some square submatrix using all its columns has nonzero determinant.
At least one term in the expansion of this determinant must therefore be nonzero.
In particular, there exists an injective map $\smash{\pi:\cO^{\mathrm c}}\to\smash{\mathcal F^{\mathrm c}}$ such that $\smash[t]{\prod_{c\in\cO^{\mathrm c}}L_{\pi(c),c}\ne0}$.
Thus each unobserved species $c$ is matched to a distinct species $\smash{\pi(c)\notin\mathcal F}$.
If $\smash[b]{\pi(c)\ne c}$, then $\smash{L_{\pi(c),c}}=\smash{-\theta_{\pi(c),c}\ne0}$ at $\smash{\theta_*}$, so $\smash{c\to\pi(c)}$ in $\mathcal G$.

Starting from each $\smash{c\in\mathcal F\setminus\cO}$, we now follow these matches for as long as the current species is unobserved.
No starting species has an incoming match, since $\pi$ takes values in $\mathcal F^{\mathrm c}$, and every other species has at most one incoming match by injectivity of $\pi$.
Thus two paths cannot meet, and no path can enter a cycle, including a diagonal match, since the first vertex where this occurred would have two incoming matches.
Since there are finitely many species and every unobserved species has an outgoing match, each path must therefore end in $\smash{\cO\setminus\mathcal F}$.
Adding the paths of length zero at the species in $\mathcal F\cap\cO$ gives the required linkage.
Hence, if no linkage exists, (b) fails and \Cref{thm:linear-identification} rules out local identifiability.

Conversely, suppose that $\mathcal F$ can be linked into $\cO$ and stop each path at its first observed species.
To establish (b) almost everywhere, we use the fact that the minors of $\smash{L_{\mathcal F^{\mathrm c},\cO^{\mathrm c}}}$ are polynomials in the confinement rates and allowed couplings.
It therefore suffices to exhibit one choice of these coefficients for which the submatrix has full column rank.
Indeed, some minor using all its columns is then a nonzero polynomial, whose zero set has Lebesgue measure zero \citep{mityagin2020zero}.

To this end, take all confinement rates equal to one, the couplings along these paths equal to $\smash{1/4}$ and all other couplings equal to zero.
These coefficients satisfy \eqref{eq:linear-contraction} with equal weights and $\smash{\kappa=1/2}$.
As in \eqref{eq:linear-unobserved-means} in the proof of \Cref{thm:linear-identification}, to establish full column rank it suffices to show that
\[
\nu_{\cO}=0,\qquad (L\nu)_{\mathcal F^{\mathrm c}}=0
\qquad\Longrightarrow\qquad \nu=0.
\]
Since the paths are vertex-disjoint and each species in $\mathcal F$ starts a path, each step $\smash{b\to a}$ ends at a species $\smash{a\notin\mathcal F}$ with a single nonzero incoming coupling.
Substituting the chosen coefficients into the row of $L\nu$ corresponding to species $a$ gives $0=\smash{(L\nu)_a}=\smash{\tfrac54\nu_a-\tfrac14\nu_b}$, so that $\smash{\nu_b=5\nu_a}$.
Since $\smash{\nu_a=0}$ at each observed endpoint, working backwards along each path gives $\smash{\nu=0}$ on all paths.
Each species $c$ outside these paths lies outside $\mathcal F$ and has no nonzero incoming coupling, so $\smash{(L\nu)_c}=\smash{\nu_c}=0$.
Thus the submatrix has full column rank for this choice of coefficients, establishing (b) almost everywhere.

We now verify (a) for admissible unknown parameters as defined in \Cref{subsec:linear-growth-examples}.
Admissibility already ensures that each unobserved species has at most one unknown parameter and each observed species at most two.
It therefore remains to verify the conditions on the $\smash{\Delta_e}$ in part~(a) of \Cref{thm:linear-identification}.
Fix rates and couplings satisfying \eqref{eq:linear-contraction}, excluding the null set on which some allowed cross-coupling vanishes.
Since $\smash{m\mapsto\mu^*}=\smash{L^{-1}\diag(\alpha)m}$ is a linear bijection by \eqref{eq:linear-means}, it suffices to show that each equality excluded by (a) defines a proper hyperplane in $\smash{\mu^*}$.

For an unobserved species with an unknown coupling, admissibility excludes a self-coupling, so $\smash{\Delta_{\theta_{cb}}}=\smash{\mu_c^*-\mu_b^*}$ with $\smash{b\ne c}$.
For an observed species with two unknown couplings, $\smash{\Delta_{\theta_{cb}}-\Delta_{\theta_{cd}}}=\smash{\mu_d^*-\mu_b^*}$ with $\smash{b\ne d}$.
In both cases, failure of (a) requires two distinct species to have equal means.

For an observed species with an unknown confinement rate and an unknown cross-coupling, \eqref{eq:linear-means} gives
\[
\Delta_{\alpha_c}-\Delta_{\theta_{cb}}
=\mu_b^*-m_c
=\mu_b^*-\frac1{\alpha_c}\sum_d L_{cd}\mu_d^*,\qquad b\ne c.
\]
The coefficient of $\smash{\mu_c^*}$ in this expression is $\smash{-L_{cc}/\alpha_c\ne0}$ by \eqref{eq:linear-contraction}, so again the excluded equality defines a proper hyperplane.

Finally, suppose that an unobserved species has an unknown confinement rate, or that an observed species has both its confinement rate and self-coupling unknown.
Since $\smash{\Delta_{\theta_{cc}}=0}$, in either case (a) requires
\[
\Delta_{\alpha_c}=\mu_c^*-m_c
=\frac1{\alpha_c}\sum_{b\ne c}\theta_{cb}(\mu_b^*-\mu_c^*)\ne0.
\]
By admissibility, at least one of these cross-couplings is allowed and hence nonzero for the coefficients under consideration.
The right-hand side is therefore a nonzero linear functional of $\smash{\mu^*}$.

Thus, for almost every fixed choice of rates and couplings, the set of confinement centres $m$ for which condition~(a) fails is contained in a finite union of proper hyperplanes.
By Fubini's theorem, condition~(a) therefore holds for Lebesgue-almost every joint choice of confinement rates, centres and allowed couplings.
Combining this with the preceding conclusion for (b) and applying \Cref{thm:linear-identification} completes the proof.
\end{proof}

We now turn to the one- and two-species cases of \eqref{eq:linear-model}.
For both examples, it will be useful to express the continuous-time finite-population objective in terms of the stationary means and variances of the physical particles.

\begin{lemma}
\label{lem:linear-finite-objective}
Suppose that the assumptions of \Cref{prop:linear-models} hold.
For each species $a$, let $\smash{X^{a,1}}$ denote the position of a physical particle at stationarity and write
\[
v_a=\Var(X^{a,1}),\qquad D_a=b_a(\theta_*,X^{a,1},\boldsymbol\mu^{\boldsymbol N}).
\]
Then $\smash{\E X^{a,1}=\mu_a^*}$, $\smash{v_a>0}$ and
\begin{equation}
\E D_a=0,\qquad 2\E[(X^{a,1}-\mu_a^*)D_a]+\sigma_a^2=0.
\label{eq:linear-stationary-moments}
\end{equation}
Moreover, writing $\smash{s_a=s_a(\theta)}$ and $\smash{\mu_a=\mu_a(\theta)}$ as in \Cref{subsec:linear-growth-examples}, the finite-population objective is given by
\begin{equation}
\cJ_{\boldsymbol N,\boldsymbol M}(\theta)
=C+\frac12\sum_{a\in\cO}\frac{w_a}{\sigma_a^2}
\Big[v_a\Bigl(s_a-\frac{\sigma_a^2}{2v_a}\Bigr)^2+s_a^2(\mu_a-\mu_a^*)^2\Big],
\label{eq:linear-finite-square}
\end{equation}
where $C$ is independent of the candidate parameter $\smash{\theta}$ and the virtual population sizes $\smash{\boldsymbol M}$.
\end{lemma}

\begin{proof}
Taking expectations in the physical dynamics \eqref{eq:linear-model} at stationarity gives $\smash{\E D_a=0}$.
As in the proof of \Cref{prop:linear-models}, the stationary means therefore satisfy \eqref{eq:linear-means} at $\smash{\theta_*}$, so that $\smash{\E X^{a,1}=\mu_a^*}$.
Applying It\^o's formula to $\smash{(X_t^{a,1}-\mu_a^*)^2}$ and taking expectations at stationarity gives the second identity in \eqref{eq:linear-stationary-moments}.
In particular, $\smash{v_a>0}$, since otherwise $\smash{X^{a,1}=\mu_a^*}$ almost surely, contradicting this identity.

To obtain \eqref{eq:linear-finite-square}, we begin by using \eqref{eq:linear-stationary-drift} in \Cref{prop:linear-models} to write the drift residual in \eqref{eq:surrogate} as
\[
\bar b_{a,\theta}^{\boldsymbol M}(X^{a,1})-D_a
=-s_a(X^{a,1}-\mu_a^*)+s_a(\mu_a-\mu_a^*)-D_a.
\]
Next, expanding the square, taking expectations, and using \eqref{eq:linear-stationary-moments} just proved, we have that
\[
\E\big|\bar b_{a,\theta}^{\boldsymbol M}(X^{a,1})-D_a\big|^2
=s_a^2v_a-s_a\sigma_a^2+s_a^2(\mu_a-\mu_a^*)^2+\E D_a^2.
\]
Completing the square in the first two terms and summing over the observed species with weights $\smash{w_a/(2\sigma_a^2)}$ as in \eqref{eq:surrogate} gives \eqref{eq:linear-finite-square}.
\end{proof}

\subsubsection{One species}
For $\smash{S=1}$, write $\smash{\alpha=\alpha_1}$, $\smash{\theta=\theta_{11}}$, $\smash{\sigma=\sigma_1}$ and $\smash{N=N_1}$.
Since the interaction term in \eqref{eq:linear-means} vanishes, we have $\smash{\mu_1}=\smash{\mu_1^*}=\smash{m_1}$.
Thus, by \eqref{eq:linear-objective} in \Cref{prop:linear-models}, the mean-field objective reduces to
\[
\cJ(\alpha,\theta)=\frac{w_1}{4s_1^*}\bigl(\alpha+\theta-s_1^*\bigr)^2.
\]
Thus, in particular, if both $\alpha$ and $\smash{\theta}$ are unknown, then only their sum $\smash{s_1=\alpha+\theta}$ is identifiable.

Suppose now that $\alpha$ is known and that $\smash{\alpha}>\smash{2\sup_{\theta\in\Theta\cup\{\theta_*\}}|\theta|}$.
To minimise \eqref{eq:linear-finite-square}, we first compute the stationary variance $v_1$ of a physical particle.
Averaging \eqref{eq:linear-model} over the $N$ particles cancels the interaction terms, so the empirical mean satisfies
\[
C_t=\frac1N\sum_{i=1}^N X_t^{1,i},\qquad
\dd C_t=-\alpha(C_t-m_1)\,\dd t+\frac{\sigma}{N}\sum_{i=1}^N\dd B_t^{1,i}.
\]
Since the Brownian motions are independent, $C_t$ is an Ornstein--Uhlenbeck process with rate $\alpha$ and noise amplitude $\smash{\sigma/\sqrt N}$.
By exchangeability, each particle has the same covariance with $C_t$, so at stationarity
\[
\Cov(X_t^{1,1},C_t)=\frac1N\sum_{i=1}^N\Cov(X_t^{1,i},C_t)=\Var(C_t)=\frac{\sigma^2}{2\alpha N}.
\]
Substituting the physical drift $\smash{D_1}=\smash{-(\alpha+\theta_*)(X_t^{1,1}-m_1)+\theta_*(C_t-m_1)}$ into the second identity in \eqref{eq:linear-stationary-moments} of \Cref{lem:linear-finite-objective} gives
\[
(\alpha+\theta_*)v_1=\frac{\sigma^2}{2}+\theta_*\Cov(X_t^{1,1},C_t)
=\frac{\sigma^2}{2}\Bigl(1+\frac{\theta_*}{\alpha N}\Bigr).
\]
Since $\smash{\mu_1}=\smash{\mu_1^*}=\smash{m_1}$, the unconstrained minimiser $\smash{\theta_\circ}$ of the quadratic in \eqref{eq:linear-finite-square} satisfies $\smash{\alpha+\theta_\circ}=\smash{\sigma^2/(2v_1)}$.
Substituting the preceding expression for $v_1$ and rearranging, we obtain
\begin{equation}
\theta_\circ=\frac{\sigma^2}{2v_1}-\alpha
=\theta_*\frac{\alpha(N-1)}{\alpha N+\theta_*},\qquad
\theta_\circ-\theta_*=-\frac{\theta_*(\alpha+\theta_*)}{\alpha N+\theta_*}=O(N^{-1}).
\label{eq:linear-interaction-target}
\end{equation}
If $\smash{\theta_*\in\operatorname{int}\Theta}$, then $\smash{\theta_\circ\in\Theta}$ for all sufficiently large $N$ and is therefore also the unique minimiser over $\smash{\Theta}$.

\subsubsection{Two species}
We now consider \eqref{eq:linear-model} with $\smash{S=2}$ and $\alpha_1$ known, and write the couplings and unknown parameters as
\begin{equation}
(\theta_{11},\theta_{12},\theta_{21},\theta_{22})=(\theta_1,\theta_2,\theta_3,0),
\qquad \theta=(\theta_1,\theta_2,\theta_3,\alpha_2).
\label{eq:linear-two-species}
\end{equation}
In this case, the self-coupling $\smash{\theta_1}$ cancels from the first equation in \eqref{eq:linear-means}, leaving us with
\[
\alpha_1(\mu_1-m_1)=\theta_2(\mu_2-\mu_1),\qquad
\alpha_2(\mu_2-m_2)=\theta_3(\mu_1-\mu_2).
\]
Let $\smash{\omega}=\smash{\omega(\theta)}=\smash{\alpha_2/(\alpha_2+\theta_3)}$, which is positive by \eqref{eq:linear-contraction}.
Solving the second equation for $\mu_2$ and substituting into the first gives
\begin{equation}
\mu_2=\omega m_2+(1-\omega)\mu_1,\qquad
\mu_1=m_2+\frac{\alpha_1(m_1-m_2)}{\alpha_1+\theta_2\omega}.
\label{eq:linear-two-species-means}
\end{equation}
To see that the denominator in the expression for $\mu_1$ is strictly positive, recall that the coefficient matrix of \eqref{eq:linear-means} is given in this case by
\[
L(\theta)=
\begin{pmatrix}
\alpha_1+\theta_2&-\theta_2\\
-\theta_3&\alpha_2+\theta_3
\end{pmatrix},
\qquad
\det L(\theta)=(\alpha_2+\theta_3)(\alpha_1+\theta_2\omega).
\]
As shown in the proof of \Cref{prop:linear-models}, $\smash{L(\theta)\diag(\boldsymbol h)}$ is strictly diagonally dominant with positive diagonal entries.
Thus $\smash{\det L(\theta)}>0$ and hence $\smash{\alpha_1+\theta_2\omega}>0$.

Suppose first that both species are observed.
In this case, condition~(b) of \Cref{thm:linear-identification} holds automatically since there are no unobserved species.
Meanwhile, the sets of unknown parameters associated with the two species are $\smash{\mathcal P_1}=\smash{\{\theta_{11},\theta_{12}\}}$ and $\smash{\mathcal P_2}=\smash{\{\theta_{21},\alpha_2\}}$.
Thus, condition~(a) requires that the corresponding values of $\smash{\Delta_e}$ differ within each species.
By the definition of $\smash{\Delta_e}$ in \Cref{subsec:linear-growth-examples} and the expression for $\mu_2$ in \eqref{eq:linear-two-species-means}, we have
\[
\Delta_{\theta_{12}}-\Delta_{\theta_{11}}
=\mu_1^*-\mu_2^*=\omega_*(\mu_1^*-m_2),\enspace
\Delta_{\alpha_2}-\Delta_{\theta_{21}}
=(\mu_2^*-m_2)-(\mu_2^*-\mu_1^*)=\mu_1^*-m_2,
\]
where $\smash{\omega_*}=\smash{\omega(\theta_*)}>0$.
Both differences are therefore nonzero precisely when $\smash{\mu_1^*\ne m_2}$.
By the expression for $\mu_1$ in \eqref{eq:linear-two-species-means}, this is equivalent to $\smash{m_1\ne m_2}$.
Thus, by \Cref{thm:linear-identification}, the four parameters are locally identifiable if and only if the two confinement centres differ.

Suppose now that only species one is observed and only $\smash{(\theta_3,\alpha_2)}$ are unknown.
Since the unobserved species has two unknown parameters, condition~(a) of \Cref{thm:linear-identification} fails, so $\smash{\theta_*}$ is not locally identifiable.
We now characterise the set of minimisers of both the mean-field and finite-population objectives in this case.

Since $\smash{\alpha_1,\theta_1,\theta_2}$ are known, the restoring rate $\smash{s_1}=\smash{\alpha_1+\theta_1+\theta_2}$ is fixed.
Thus, by \eqref{eq:linear-objective} in \Cref{prop:linear-models} and \eqref{eq:linear-finite-square} in \Cref{lem:linear-finite-objective}, we have
\[
\cJ_{\boldsymbol N,\boldsymbol M}(\theta)-\cJ_{\boldsymbol N,\boldsymbol M}(\theta_*)
=\cJ(\theta)
=\frac{w_1s_1^2}{2\sigma_1^2}(\mu_1-\mu_1^*)^2.
\]
In particular, provided $\smash{\theta_*\in\Theta}$, both objectives are minimised precisely when $\smash{\mu_1=\mu_1^*}$, for every choice of population sizes.
Subtracting the expressions for $\mu_1$ at $\smash{\theta}$ and $\smash{\theta_*}$ in \eqref{eq:linear-two-species-means}, we obtain
\[
\mu_1-\mu_1^*
=\frac{\alpha_1\theta_2(m_1-m_2)(\omega_*-\omega)}
{(\alpha_1+\theta_2\omega)(\alpha_1+\theta_2\omega_*)}.
\]
If $\smash{\theta_2(m_1-m_2)}=0$, then $\mu_1$ is independent of the unknown parameters and both objectives are constant.
Otherwise, recalling that $\smash{\omega}=\smash{(1+\theta_3/\alpha_2)^{-1}}$, we have
\[
\mu_1=\mu_1^*\quad\Longleftrightarrow\quad
\omega=\omega_*\quad\Longleftrightarrow\quad
\frac{\theta_3}{\alpha_2}=\frac{\theta_{*,3}}{\alpha_{*,2}}.
\]
Thus only the ratio $\smash{\theta_3/\alpha_2}$ is identifiable, and the set of minimisers of both objectives is the intersection of $\smash{\Theta}$ with the line $\smash{\theta_3}=\smash{(\theta_{*,3}/\alpha_{*,2})\alpha_2}$.
This set contains a nontrivial line segment if $\smash{\theta_*\in\operatorname{int}\Theta}$.
For the parameter values in \Cref{tab:numerics-parameters}, we have $\smash{\theta_{*,3}/\alpha_{*,2}}=\smash{0.6/4}=\smash{0.15}$, giving the segment $\smash{\theta_3}=\smash{0.15\,\alpha_2}$ in \Cref{fig:numerics-linear}(c).

\subsection{A cycle of Kuramoto-type species}
\label{app:kuramoto-proof}
We now turn our attention to the cycle of Kuramoto-type species in \eqref{eq:kuramoto-cycle}.
In this case, with species indices taken modulo $S$, the stationary drift of each species depends on the stationary law of the preceding species only through its first trigonometric moment.
For a stationary mean-field particle $\smash{\bar X^a}$ of species $a$, write $\smash{\psi_a}=\smash{\psi_a(\theta)}=\smash{\E[e^{\mathrm i\bar X^a}]}$, identifying $\smash{\mathbb C}$ with $\smash{\R^2}$.
Since $\smash{\sin(y-x)}=\smash{\operatorname{Im}(e^{\mathrm i y}e^{-\mathrm i x})}$, the expression for the stationary drift in \eqref{eq:stationary-drift} reduces to
\begin{equation}
\bar b_{a,\theta}(x)=-\alpha_a(x-m_a)+\operatorname{Im}(z_a e^{-\mathrm i x}),
\qquad z_a=\theta_a\psi_{a-1}.
\label{eq:kuramoto-drift}
\end{equation}

For fixed $\smash{z\in\mathbb C}$, consider the diffusion with drift given by \eqref{eq:kuramoto-drift} with $\smash{z_a=z}$.
The invariant law of this diffusion is obtained straightforwardly as
\begin{equation}
p_{a,z}(\dd x)\propto\exp\bigl\{\sigma_a^{-2}\bigl[2\operatorname{Re}(ze^{-\mathrm i x})-\alpha_a(x-m_a)^2\bigr]\bigr\}\,\dd x.
\label{eq:kuramoto-invariant-law}
\end{equation}

Let $\smash{F_a(z)}$ denote the first trigonometric moment of this invariant law, i.e.,
$\smash{F_a(z)}=\smash{\int e^{\mathrm i x}p_{a,z}(\dd x).}$
Since $\smash{\rho_{a,\theta}=p_{a,z_a}}$, we have $\smash{\psi_a}=\smash{F_a(z_a)}$.
Recalling that $\smash{z_a}=\smash{\theta_a\psi_{a-1}}$ by \eqref{eq:kuramoto-drift}, we see that the stationary moments satisfy the cyclic system of equations
\begin{equation}
\psi_a=F_a(\theta_a\psi_{a-1}),\qquad a=1,\ldots,S.
\label{eq:kuramoto-moments}
\end{equation}
In what follows, we use stars to denote evaluation at $\smash{\theta_*}$ and, for $\smash{X\sim p_{a,z_a^*}}$, write
$\smash{C_a}=\smash[t]{\frac{2}{\sigma_a^2}\Cov\bigl((\cos X,\sin X)^\top\bigr).}$
As we show below, $C_a$ is the derivative of $F_a$ at $\smash{z_a^*}$, identifying $\smash{\mathbb C}$ with $\smash{\R^2}$.

We now use the system of equations in \eqref{eq:kuramoto-moments} to characterise when the information matrix $\mathcal I_{\cO}$ is positive definite.

\begin{proposition}
\label{prop:kuramoto-identification}
Suppose $\smash{\alpha_a>2|\theta_a|}$ for every $a$, uniformly on a neighbourhood of $\smash{\theta_*}$.
Then $\mathcal I_{\cO}$ is positive definite if and only if no two neighbouring species are both unobserved and the following two conditions hold.
First, $\smash{\psi_{a-1}^*\ne0}$ whenever $a-1$ and $a$ are both observed.
Second, for each unobserved species $u$, the vectors $\smash{\psi_u^*}$ and $\smash{\theta_{*,u+1}C_u\psi_{u-1}^*}$ are linearly independent over $\smash{\R}$.
In particular, at least $\smash{\lceil S/2\rceil}$ species must be observed for $\mathcal I_{\cO}$ to be positive definite.
If $S$ is even and exactly $\smash{S/2}$ species are observed, the observed and unobserved species must alternate.
\end{proposition}

\begin{proof}
We first derive a system of equations for the directional derivatives of the stationary moments.
For the kernel $\smash{K_{a,a-1}(\theta,x,y)}=\smash{\theta_a\sin(y-x)}$, both state derivatives are bounded by $\smash{|\theta_a|}$.
Thus, on a sufficiently small compact neighbourhood of $\smash{\theta_*}$, \Cref{ass:regularity,ass:contraction} hold with equal species weights, since $\smash{\alpha_a>2|\theta_a|}$ uniformly.
By \Cref{prop:stationary-derivatives}, the moments $\smash{\psi_a(\theta)}$ are therefore differentiable.

To compute the derivative of $F_a$ as a map from $\smash{\R^2}$ to $\smash{\R^2}$, we differentiate both the numerator and the normalising integral in the expression for $\smash{F_a(z)}$ obtained from \eqref{eq:kuramoto-invariant-law}.
The Gaussian tails in \eqref{eq:kuramoto-invariant-law} justify both differentiations locally uniformly in $z$.
For $\smash{X\sim p_{a,z_a^*}}$ and a direction $\smash{w\in\mathbb C}$, this gives
\[
DF_a(z_a^*)w
=\frac{2}{\sigma_a^2}\E\big[(e^{\mathrm i X}-\psi_a^*)\operatorname{Re}(we^{-\mathrm i X})\big]
=C_aw,
\]
where the last equality follows since $\smash{\operatorname{Re}(we^{-\mathrm i X})}$ is the scalar product of $w$ with $\smash{(\cos X,\sin X)^\top}$ in $\smash{\R^2}$.
Writing dots for directional derivatives at $\smash{\theta_*}$ in a direction $\smash{v\in\R^S}$, we thus obtain from \eqref{eq:kuramoto-drift} and \eqref{eq:kuramoto-moments}
\begin{equation}
\dot z_a=v_a\psi_{a-1}^*+\theta_{*,a}\dot\psi_{a-1},
\qquad \dot\psi_a=C_a\dot z_a.
\label{eq:kuramoto-linearized}
\end{equation}

We next show that \eqref{eq:kuramoto-linearized} uniquely determines these derivatives.
By \eqref{eq:kuramoto-drift}, the derivative of the drift with respect to $x$ at $\smash{z_a=z_a^*}$ is bounded above by $\smash{-\alpha_a+|z_a^*|}$.
Meanwhile, replacing $\smash{z_a^*}$ by $\smash{z_a^*+w}$ changes the drift at any fixed position by at most $\smash{|w|}$.
Let $X_t$ and $\smash{X'_t}$ be stationary diffusions with these respective inputs, driven by the same Brownian motion.
The noise cancels in their difference, so the variation of constants formula, as in the proof of \Cref{lem:primitive-comparison}, gives
\[
|X'_t-X_t|\le e^{-(\alpha_a-|z_a^*|)t}|X'_0-X_0|+\frac{|w|}{\alpha_a-|z_a^*|}.
\]
By stationarity and the $1$-Lipschitz property of $\smash{x\mapsto e^{\mathrm i x}}$, we have $\smash{|F_a(z_a^*+w)-F_a(z_a^*)|}\le\smash{\E|X'_t-X_t|}$.
Taking expectations in the coupling bound and letting $\smash{t\to\infty}$ then gives
\[
|F_a(z_a^*+w)-F_a(z_a^*)|\le\frac{|w|}{\alpha_a-|z_a^*|},
\qquad \|C_a\|=\|DF_a(z_a^*)\|\le\frac1{\alpha_a-|z_a^*|}.
\]
Since $\smash{|z_a^*|}\le\smash{|\theta_{*,a}|}<\smash{\alpha_a/2}$, we have $\smash{|\theta_{*,a}|\|C_a\|}<1$.
Substituting the first equation in \eqref{eq:kuramoto-linearized} into the second thus gives a contraction in the maximum norm on $\smash{(\dot\psi_a)_a}$, which establishes uniqueness.

We now characterise the directions $v$ in which none of the observed stationary drifts changes to first order.
Differentiating \eqref{eq:kuramoto-drift}, we have that
\[
G_{a,\theta_*}(x)v=\operatorname{Im}(\dot z_a e^{-\mathrm i x})
=\operatorname{Im}(\dot z_a)\cos x-\operatorname{Re}(\dot z_a)\sin x.
\]
Since $\smash{p_{a,z_a^*}}$ has a strictly positive density and $\sin x$ and $\cos x$ are linearly independent, this expression vanishes almost everywhere precisely when $\smash{\dot z_a=0}$.
Thus, by \eqref{eq:one-species-information},
\begin{equation}
v\in\ker\mathcal I_{\cO}
\quad\Longleftrightarrow\quad
\dot z_a=0\quad\text{for every }a\in\cO.
\label{eq:kuramoto-kernel}
\end{equation}

If no species is observed, the information matrix is zero.
Otherwise, we can divide the cycle into blocks, each consisting of $r\ge0$ consecutive unobserved species and their observed successor $a$.
For the block $a-r,\ldots,a$, set $\smash{\dot\psi_{a-r-1}=0}$ at the preceding observed species and apply \eqref{eq:kuramoto-linearized} successively along the block.
This defines a linear map from $\smash{(v_{a-r},\ldots,v_a)}$ to the resulting value of $\smash{\dot z_a\in\R^2}$.

We now show that $\mathcal I_{\cO}$ is positive definite if and only if the linear map associated with each of these blocks is injective.
Suppose first that all of these maps are injective, and let $\smash{v\in\ker\mathcal I_{\cO}}$.
By \eqref{eq:kuramoto-kernel} and \eqref{eq:kuramoto-linearized}, we have $\smash{\dot z_a=0}$ and $\smash{\dot\psi_a}=\smash{C_a\dot z_a}=0$ for $\smash{a\in\cO}$.
In particular, for each block $a-r,\ldots,a$, we have $\smash{\dot\psi_{a-r-1}=0}$ at the preceding observed species, as required in the definition of the corresponding linear map.
Since $\smash{\dot z_a=0}$ at the end of the block, injectivity gives $\smash{v_{a-r}}=\smash{\cdots}=\smash{v_a}=0$.
Applying this argument to each block gives $\smash{v=0}$, so $\mathcal I_{\cO}$ is positive definite.

We now show the converse.
Suppose that the map associated with some block is not injective.
Choose a nonzero vector in its kernel and extend it by zero on all other blocks to obtain a direction $\smash{v\in\R^S}$.
Starting with $\smash{\dot\psi_{a-r-1}=0}$ at the observed species preceding each block $a-r,\ldots,a$, we solve \eqref{eq:kuramoto-linearized} successively along that block.
By construction, $\smash{\dot z_a=0}$ at the observed species $a$ at the end of each block, either because we chose a vector in the kernel of the corresponding map or because all coordinates of $v$ in that block are zero.
Hence $\smash{\dot\psi_a}=\smash{C_a\dot z_a}=0$, which agrees with the initial value used for the next block.
The solutions on the individual blocks therefore combine to give a solution of the full cyclic system \eqref{eq:kuramoto-linearized}.
By uniqueness, this solution coincides with the directional derivatives of the stationary moments and the $z_a$ in direction $v$.
Thus, by \eqref{eq:kuramoto-kernel}, $v$ is a nonzero element of $\smash{\ker\mathcal I_{\cO}}$.

It remains to determine when the linear map associated with a block of $r$ unobserved species and their observed successor $a$ is injective.
If $r\ge2$, the map has domain $\smash{\R^{r+1}}$ and codomain $\smash{\R^2}$, so it cannot be injective.
Thus, positive definiteness requires that no two neighbouring species are both unobserved.

If $\smash{r=0}$, then both $a-1$ and $a$ are observed.
Since $\smash{\dot\psi_{a-1}=0}$, the first equation in \eqref{eq:kuramoto-linearized} reduces to
$\smash{\dot z_a}=\smash{v_a\psi_{a-1}^*.}$
The map $\smash{v_a\mapsto\dot z_a}$ is therefore injective if and only if $\smash{\psi_{a-1}^*\ne0}$, giving the first condition in the proposition.

Finally, if $\smash{r=1}$, write $\smash{u=a-1}$ for the single unobserved species in the block.
Since the preceding species $u-1$ is observed, we start with $\smash{\dot\psi_{u-1}=0}$ and apply \eqref{eq:kuramoto-linearized} at species $u$ to obtain
$\smash{\dot z_u}=\smash{v_u\psi_{u-1}^*}$
and
$\smash{\dot\psi_u}=\smash{C_u\dot z_u}=\smash{v_uC_u\psi_{u-1}^*.}$
Applying the first equation in \eqref{eq:kuramoto-linearized} at the observed species $u+1$ then leads us to
$
\allowbreak
\smash{
\dot z_{u+1}
=v_{u+1}\psi_u^*+\theta_{*,u+1}\dot\psi_u
=v_{u+1}\psi_u^*+v_u\theta_{*,u+1}C_u\psi_{u-1}^*.
}
$
Thus, the map $\smash{(v_u,v_{u+1})\mapsto\dot z_{u+1}}$ is injective if and only if the vectors $\smash{\psi_u^*}$ and $\smash{\theta_{*,u+1}C_u\psi_{u-1}^*}$ are linearly independent over $\smash{\R}$, giving the second condition in the proposition.

Under these conditions, local identifiability follows from \Cref{prop:one-species-local-identification}.
For the final conclusion, note that since there is one block for each observed species and each block contains at most two species, we have $\smash{S\le2|\cO|}$.
Equality requires every block to contain exactly one unobserved species followed by one observed species, so the two must alternate.
\end{proof}

\subsection{Recovering a parameter in an unobserved species}
\label{app:one-species-example-proof}
Finally, we consider the model in \eqref{eq:one-species-model}.

\begin{proof}[Proof of \Cref{prop:one-species-example} (finite-population target)]
We first show that the finite-population objective in \eqref{eq:surrogate} has a unique minimiser in the interior of $\smash{\Theta}$ and bound its distance from $\smash{\theta_*}$.
To do so, we express the objective as a quadratic in $\smash{(u,q(v))}$, with $q$ as defined in \Cref{subsec:one-species-example}.
We will also use the bounds on the coefficients of this quadratic to establish strong convexity in the original coordinates $\smash{(u,v)}$.

We begin by verifying the coefficient assumptions.
Recall that $\smash{\Theta}=\smash{[-0.3,0.3]^2}$ and $\smash{\theta_*}=\smash{(u_*,v_*)}=\smash{(0.2,-0.15)}$.
In \eqref{eq:one-species-model}, we have $\smash{f_1(\theta,x)}=\smash{-2x+u\sin x}$, $\smash{f_2(\theta,y)}=\smash{-y+v}$ and $\smash{K_{12}(\theta,x,y)}=\smash{\cos x\tanh y}$, with all other interaction kernels identically zero.
Thus, \Cref{ass:regularity,ass:smooth} hold to every order.
On $\smash{\Theta^{0.01}}$, we have $\smash{D_xf_1}\le\smash{-2+|u|}\le\smash{-1.69}$ and $\smash{D_yf_2=-1}$, while both state derivatives of $K_{12}$ are bounded in absolute value by one.
Taking $\smash{\boldsymbol h=(3,1)^\top}$ in \eqref{eq:primitive-H-condition} of \Cref{ass:contraction}, we therefore obtain
\[
H\boldsymbol h=\begin{pmatrix}1.69-1&-1\\0&1\end{pmatrix}\begin{pmatrix}3\\1\end{pmatrix}=\begin{pmatrix}1.07\\1\end{pmatrix}\ge0.35\boldsymbol h.
\]

We next compute the expectation of the drift estimate in \eqref{eq:virtual-drift} when the virtual system is at stationarity for a fixed parameter $\smash{\theta=(u,v)}$.
By \eqref{eq:virtual-banks} and \eqref{eq:one-species-model}, the hidden particles in virtual system $r$ satisfy
\[
\dd\widetilde X_t^{2,j,r}=(-\widetilde X_t^{2,j,r}+v)\,\dd t+\tfrac12\dd\widetilde B_t^{2,j,r},\qquad j=1,\ldots,M_2.
\]
These are independent Ornstein--Uhlenbeck processes at stationarity, each with mean $v$ and variance $\smash{(1/2)^2/2}=\smash{1/8}$.
Thus, for each fixed $x$, the stationary expectation in \eqref{eq:finite-virtual-drift} is
\[
\bar b_{1,\theta}^{\boldsymbol M}(x)=-2x+u\sin x+\frac{\cos x}{M_2}\sum_{j=1}^{M_2}\E\tanh\widetilde X_t^{2,j,r}
=-2x+u\sin x+q(v)\cos x.
\]
In particular, the finite-population objective is independent of the virtual population sizes $\smash{\boldsymbol M}$.

Since the stationary drift depends on $v$ only through $\smash{q(v)}$, we first record some bounds on $q$ and its first two derivatives.
By symmetry of $\smash{\xi\sim\mathcal N(0,1/8)}$, the function $\smash{q(v)}=\smash{\E\tanh(v+\xi)}$ is odd and, like $\smash{\tanh}$, is $1$-Lipschitz.
Differentiating under the expectation and using $\smash{|\tanh x|}\le\smash{|x|}$ gives
\[
0\le 1-q'(v)=\E\tanh^2(v+\xi)\le\E(v+\xi)^2=v^2+\tfrac18.
\]
Moreover, $\smash{q''(0)=0}$ by oddness, so the bound $\smash{|q'''(v)|}\le\smash{\sup_x|\tanh'''(x)|}\le2$ gives $\smash{|q''(v)|}\le\smash{2|v|}$.
Combining these estimates, we obtain, for $\smash{|v|\le0.3}$,
\begin{equation}
|q(v)|\le |v|,\qquad 0.785\le q'(v)\le1,\qquad |q''(v)|\le0.6.
\label{eq:one-species-q-bounds}
\end{equation}

We next express the finite-population objective as a quadratic in $\smash{(u,q(v))}$.
To this end, let $\smash{(X_t,X_t^{2,1},\ldots,X_t^{2,N})}$ be the stationary solution of \eqref{eq:one-species-model} at $\smash{\theta_*}$, constructed as in the proof of \Cref{prop:primitive-augmented-ergodicity}.
Write $\smash{m_t^N}=\smash{N^{-1}\sum_{j=1}^N\tanh X_t^{2,j}}$ and $\smash{q_*=q(v_*)}$.
The difference between the two drifts in \eqref{eq:surrogate} is given by
\[
\begin{aligned}
&(u-u_*)\sin X_0+\big(q(v)-m_0^N\big)\cos X_0\\
&\qquad=(u-u_*)\sin X_0+\big(q(v)-q_*\big)\cos X_0-(m_0^N-q_*)\cos X_0.
\end{aligned}
\]
Thus, setting $\smash{\phi(x)}=\smash{(\sin x,\cos x)^\top}$, $\smash{\lambda(\theta)}=\smash{(u,q(v))^\top}$ and $d=\smash{\lambda(\theta)-\lambda(\theta_*)}$, we have
\begin{equation}
\cJ_{\boldsymbol N,\boldsymbol M}(\theta)
=\tfrac12\E\big[\big(\phi(X_0)^\top d-\cos X_0\,(m_0^N-q_*)\big)^2\big]
=\tfrac12d^\top Q_Nd-d^\top a_N+C,
\label{eq:one-species-quadratic}
\end{equation}
where $C$ is independent of $\smash{\theta}$, and the quadratic and linear coefficients are given respectively by
\begin{equation}
Q_N=\E[\phi(X_0)\phi(X_0)^\top],\qquad a_N=\E[\phi(X_0)\cos X_0\,(m_0^N-q_*)].
\label{eq:one-species-coefficients}
\end{equation}
If $Q_N$ is positive definite, the unconstrained minimiser in $\smash{d}$ is $\smash{Q_N^{-1}a_N}$.
To show that this minimiser corresponds to a parameter close to $\smash{\theta_*}$, we bound $\smash{|a_N|}$ from above and the smallest eigenvalue of $Q_N$ from below.

To obtain these bounds, we compare $X_t$ with two other stationary diffusions, each driven by the same Brownian motion as $X_t$, using the construction in the proof of \Cref{prop:primitive-augmented-ergodicity}.
In particular, to bound $\smash{|a_N|}$, we compare $X_t$ with a particle independent of the hidden particles, for which the corresponding expectation in \eqref{eq:one-species-coefficients} vanishes.
Meanwhile, to bound $Q_N$ from below, we compare $X_t$ with an Ornstein--Uhlenbeck process, for which the corresponding matrix can be computed explicitly.
In each case, it remains to control the error introduced by replacing $X_t$ with the corresponding comparison process.

Since the two processes in each comparison are driven by the same Brownian motion, the noise cancels and their difference $\smash{\Delta_t}$ satisfies $\smash{\dot\Delta_t}=\smash{A_t\Delta_t+F_t}$ with $\smash{A_t}\le-c<0$.
By joint stationarity, $\smash{\|\Delta_t\|_{L^2}}$ and $\smash{\|F_t\|_{L^2}}$ are independent of $t$.
Thus, the scalar case of \eqref{particle:eq-linear-comparison} in \Cref{lem:primitive-comparison} gives, for $\smash{t>0}$,
\begin{equation}
\|\Delta_0\|_{L^2}\le e^{-ct}\|\Delta_0\|_{L^2}+\frac{1-e^{-ct}}{c}\|F_0\|_{L^2},
\qquad\text{so that}\qquad
\|\Delta_0\|_{L^2}\le\frac{\|F_0\|_{L^2}}c.
\label{eq:one-species-scalar-comparison}
\end{equation}
To use \eqref{eq:one-species-scalar-comparison} to bound $Q_N$ and $a_N$, we first establish Lipschitz bounds on the functions appearing in \eqref{eq:one-species-coefficients}.
Differentiating $\smash{x\mapsto\phi(x)\phi(x)^\top}$, we obtain
\[
\frac{\dd}{\dd x}\big(\phi(x)\phi(x)^\top\big)=\phi'(x)\phi(x)^\top+\phi(x)\phi'(x)^\top.
\]
Since this matrix interchanges the orthonormal vectors $\smash{\phi(x)}$ and $\smash{\phi'(x)}$, its operator norm is one.
Thus, $\smash{x\mapsto\phi(x)\phi(x)^\top}$ is $1$-Lipschitz in operator norm, as is its second column $\smash{x\mapsto\phi(x)\cos x}$ in Euclidean norm.

We are now ready to establish an upper bound on $\smash{|a_N|}$.
The physical hidden particles are independent, each with law $\smash{\mathcal N(v_*,1/8)}$ at stationarity.
Since $\smash{\tanh}$ is $1$-Lipschitz, we have
\[
\E m_0^N=q_*,\qquad \Var(m_0^N)=\frac1N\Var(\tanh X_0^{2,1})\le\frac1N\E|\tanh X_0^{2,1}-\tanh v_*|^2\le\frac1{8N}.
\]
The fluctuation $\smash{m_0^N-q_*}$ is therefore of order $\smash{N^{-1/2}}$ in $\smash{L^2}$.
To obtain a bound of order $\smash{N^{-1}}$ on $\smash{|a_N|}$, we use that this fluctuation has mean zero.

Let $\smash{\bar X_t}$ be the stationary solution obtained by replacing $\smash{m_t^N}$ in \eqref{eq:one-species-model} by $q_*$.
Its drift $\smash{\bar b_{1,\theta_*}(x)}=\smash{-2x+u_*\sin x+q_*\cos x}$ has derivative bounded above by $\smash{-2+|u_*|+|q_*|}\le\smash{-1.65}$ by \eqref{eq:one-species-q-bounds}.
Subtracting the two equations gives
\[
\frac{\dd}{\dd t}(X_t-\bar X_t)=\bar b_{1,\theta_*}(X_t)-\bar b_{1,\theta_*}(\bar X_t)+(m_t^N-q_*)\cos X_t.
\]
By the mean-value theorem, we may therefore apply \eqref{eq:one-species-scalar-comparison} with $\smash{c=1.65}$ and $\smash{F_t}=\smash{(m_t^N-q_*)\cos X_t}$, giving
\[
\|X_0-\bar X_0\|_{L^2}\le\frac1{1.65}\|m_0^N-q_*\|_{L^2}.
\]
By construction, $\smash{\bar X_0}$ depends only on the increments of $\smash{B^{1,1}}$ and is therefore independent of the hidden particles.
It follows that $\smash{\E[\phi(\bar X_0)\cos\bar X_0\,(m_0^N-q_*)]}=0$.
Subtracting this expectation from $a_N$ in \eqref{eq:one-species-coefficients} leaves a product of two factors, each of order $\smash{N^{-1/2}}$ in $\smash{L^2}$.
Thus, by the Cauchy--Schwarz inequality and the Lipschitz bound on $\smash{x\mapsto\phi(x)\cos x}$, we obtain
\begin{equation}
\begin{aligned}
|a_N|&=\big|\E\big[(\phi(X_0)\cos X_0-\phi(\bar X_0)\cos\bar X_0)(m_0^N-q_*)\big]\big|\\
&\le\|X_0-\bar X_0\|_{L^2}\|m_0^N-q_*\|_{L^2}\le\frac{\Var(m_0^N)}{1.65}<\frac{0.076}{N}.
\end{aligned}
\label{eq:one-species-linear-bound}
\end{equation}

We next obtain a lower bound on $Q_N$.
In this case, we compare $X_t$ with a process for which we can compute the matrix in \eqref{eq:one-species-coefficients} explicitly.
In particular, suppose we replace $\sin x$ by $x$ and omit the interaction in \eqref{eq:one-species-model}.
This gives the stationary Ornstein--Uhlenbeck process
\[
\dd Y_t=-1.8Y_t\,\dd t+\dd B_t^{1,1},\qquad Y_0\sim\mathcal N(0,1/3.6).
\]
Then, after adding and subtracting $0.2\sin Y_t$ in the difference between the two drifts, we have that
\[
\frac{\dd}{\dd t}(X_t-Y_t)=-2(X_t-Y_t)+0.2(\sin X_t-\sin Y_t)+0.2(\sin Y_t-Y_t)+m_t^N\cos X_t.
\]
By the mean-value theorem, the first two terms give $\smash{A_t\le-1.8}$ in \eqref{eq:one-species-scalar-comparison}.
For the remaining terms, we use $\smash{|\sin y-y|}\le\smash{|y|^3/6}$ and $\smash{\E[(m_0^N)^2]}=\smash{q_*^2+\Var(m_0^N)}$ to obtain
\[
\|F_0\|_{L^2}\le\frac{0.2}{6}\big(\E Y_0^6\big)^{1/2}+\big(q_*^2+\Var(m_0^N)\big)^{1/2}.
\]
Since $\smash{\E Y_0^6}=\smash{15/3.6^3}$ and $\smash{|q_*|\le0.15}$, the Lipschitz bound on $\smash{x\mapsto\phi(x)\phi(x)^\top}$ and \eqref{eq:one-species-scalar-comparison} give, for $N\ge128$,
\begin{equation}
\big\|Q_N-\E[\phi(Y_0)\phi(Y_0)^\top]\big\|
\le\|X_0-Y_0\|_{L^2}
\le\frac1{1.8}\Bigl(\frac{0.2}6\sqrt{\frac{15}{3.6^3}}+\sqrt{0.15^2+\frac1{8N}}\Bigr)<0.1.
\label{eq:one-species-matrix-comparison}
\end{equation}
By symmetry, $\smash{\E[\sin Y_0\cos Y_0]}=0$, while the Gaussian characteristic function gives $\smash{\E\cos(2Y_0)}=\smash{e^{-1/1.8}}$.
Using the double-angle identities for $\smash{\sin^2 Y_0}$ and $\smash{\cos^2 Y_0}$, we therefore obtain
\[
\E[\phi(Y_0)\phi(Y_0)^\top]=\tfrac12\diag(1-e^{-1/1.8},1+e^{-1/1.8}).
\]
By \eqref{eq:one-species-matrix-comparison}, subtracting $0.1I$ from this diagonal matrix gives a lower bound on $Q_N$.
Since the operator norm also bounds each entry in absolute value, we obtain
\begin{equation}
Q_N\succeq\E[\phi(Y_0)\phi(Y_0)^\top]-0.1I\succeq\diag(0.1,0.68),
\qquad |(Q_N)_{12}|<0.1.
\label{eq:one-species-gram-bound}
\end{equation}
We now check that the unconstrained minimiser $\smash{d=Q_N^{-1}a_N}$ of \eqref{eq:one-species-quadratic} corresponds to a point in the interior of $\smash{\Theta}$.
By \eqref{eq:one-species-linear-bound} and \eqref{eq:one-species-gram-bound}, we have $\smash{|Q_N^{-1}a_N|}\le\smash{10|a_N|}<\smash{0.76/N}$.
Since $\smash{q'\ge0.785}$ by \eqref{eq:one-species-q-bounds}, $\smash{\lambda}$ maps $\smash{\Theta}$ bijectively onto the rectangle $\smash{[-0.3,0.3]\times[q(-0.3),q(0.3)]}$.
By the mean-value theorem, the distance from $\smash{\lambda(\theta_*)}$ to either horizontal side of this rectangle is at least $\smash{0.785(0.3-|v_*|)}$.
Thus, for $N\ge128$,
\[
\operatorname{dist}\big(\lambda(\theta_*),\partial\lambda(\Theta)\big)
\ge\min\{0.3-|u_*|,\,0.785(0.3-|v_*|)\}=0.1>\frac{0.76}{N}.
\]
It follows that $\smash{\lambda(\theta_*)+Q_N^{-1}a_N}$ lies in the interior of this rectangle, so the unique minimiser $\smash{\theta_\circ}$ of the finite-population objective lies in $\smash{\operatorname{int}\Theta}$ and satisfies
\begin{equation}
\lambda(\theta_\circ)=\lambda(\theta_*)+Q_N^{-1}a_N.
\label{eq:one-species-finite-target}
\end{equation}
This minimiser is independent of $\smash{\boldsymbol M}$ since $Q_N$ and $a_N$ involve only the physical system.
Finally, the same lower bound on $\smash{q'}$ gives $\smash{|\lambda(\theta_\circ)-\lambda(\theta_*)|}\ge\smash{0.785|\theta_\circ-\theta_*|}$, so that
\[
|\theta_\circ-\theta_*|\le\frac{|Q_N^{-1}a_N|}{0.785}<\frac{0.76}{0.785N}<\frac1N.\qedhere
\]
\end{proof}

\begin{proof}[Proof of \Cref{prop:one-species-example} (strong convexity and asymptotic normality)]
The lower bound on $Q_N$ in \eqref{eq:one-species-gram-bound} gives strong convexity of the objective in the coordinates $\smash{(u,q(v))}$.
To establish strong convexity in $\smash{(u,v)}$, we must also control the term arising from the second derivative of $q$.

Recall that $d=\smash{\lambda(\theta)-\lambda(\theta_*)}$ and write $D=\smash{D_\theta\lambda(\theta)}=\smash{\diag(1,q'(v))}$.
Since the gradient of the quadratic in \eqref{eq:one-species-quadratic} with respect to $\smash{d}$ is $\smash{Q_Nd-a_N}$, the chain rule gives
\[
\nabla\cJ_{\boldsymbol N,\boldsymbol M}(\theta)=D(Q_Nd-a_N),\qquad
\nabla^2\cJ_{\boldsymbol N,\boldsymbol M}(\theta)=DQ_ND+\diag(0,q''(v)R),
\]
where $R=\smash{(Q_Nd-a_N)_2}$.
The term involving $\smash{q''(v)}$ arises when we differentiate the second diagonal entry of $D$.

To bound $\smash{|R|}$, we use $\smash{|(Q_N)_{12}|}<\smash{0.1}$ from \eqref{eq:one-species-gram-bound}, $\smash{(Q_N)_{22}}=\smash{\E\cos^2 X_0}\le1$ and the fact that $q$ is $1$-Lipschitz.
Expanding $R$ then gives, for every $\smash{\theta\in\Theta}$,
\[
|R|\le |(Q_N)_{12}|\,|u-u_*|+(Q_N)_{22}|q(v)-q_*|+|a_N|
\le 0.1\cdot0.5+0.45+\tfrac{0.076}{128}<0.51,
\]
where we used \eqref{eq:one-species-linear-bound} and the bounds $\smash{|u-u_*|}\le\smash{0.5}$ and $\smash{|v-v_*|}\le\smash{0.45}$.
Multiplying the matrix inequality in \eqref{eq:one-species-gram-bound} on both sides by $D$ gives $\smash{DQ_ND}\succeq\smash{\diag(0.1,0.68\,q'(v)^2)}$.
Thus, by \eqref{eq:one-species-q-bounds},
\begin{align*}
\nabla^2\cJ_{\boldsymbol N,\boldsymbol M}(\theta)
&\succeq\diag\big(0.1,0.68\,q'(v)^2-|q''(v)|\,|R|\big) \\
&\succeq\diag(0.1,0.68\cdot0.785^2-0.6\cdot0.51)\succeq0.1I.
\end{align*}
Since $h=\smash{\nabla\cJ_{\boldsymbol N,\boldsymbol M}}$ by \Cref{prop:surrogate}, integrating this bound along the segment between any $\smash{\theta,\vartheta\in\Theta}$ gives $\smash{\langle\theta-\vartheta,h(\theta)-h(\vartheta)\rangle}\ge\smash{0.1|\theta-\vartheta|^2}$.
Moreover, the minimiser $\smash{\theta_\circ}$ in \eqref{eq:one-species-finite-target} lies in the interior of $\smash{\Theta}$, so $\smash{h(\theta_\circ)=0}$.
This verifies \eqref{eq:adaptive-identification}, and \Cref{thm:primitive-adaptive-clt} therefore applies under its additional conditions.
\end{proof}

\begin{proof}[Proof of \Cref{prop:one-species-example} (calibration)]
It remains to show that the long-run covariance $\smash{\Gamma_\circ}$ of the score is positive definite.
Suppose that $r=\smash{(r_1,r_2)^\top}\in\smash{\R^2}$ satisfies $\smash{r^\top\Gamma_\circ r=0}$.
By the definition of $\smash{\Gamma_\circ}$ following \eqref{eq:adaptive-effective-noise},
\[
0=r^\top\Gamma_\circ r=\int |V_{\theta_\circ}(z)^\top r|^2\,\Pi_{\theta_\circ}(\dd z),
\qquad V_{\theta_\circ}=\mathsf D_{\theta_\circ}+D_zu_{\theta_\circ}\Sigma.
\]
Since the integrand is nonnegative, we must have $\smash{r^\top V_{\theta_\circ}(z)}=0$ for $\smash{\Pi_{\theta_\circ}}$-almost every $z$.
We first use this identity to show that $\smash{r_2=0}$ by varying the hidden positions while keeping the observed position fixed.
We then use the Poisson equation at $\smash{x=0}$ to show that $\smash{r_1=0}$.

To vary the positions in this way, we first determine which coordinates of $z$ enter the identity at stationarity.
Recall from \eqref{eq:one-species-model} that the drift of each hidden particle is $\smash{f_2(\theta,y)}=\smash{-y+v}$, so that $\smash{D_yf_2=-1}$ and $\smash{D_\theta f_2}=\smash{(0,1)}$.
Thus, the sensitivity equation \eqref{eq:virtual-tangents} for each hidden particle in the first virtual system reduces to
\[
\dot Z_t^{2,j}=-Z_t^{2,j}+(0,1),\qquad\text{giving}\qquad
Z_t^{2,j}-(0,1)=e^{-t}\big(Z_0^{2,j}-(0,1)\big).
\]
In particular, $\smash{Z_t^{2,j}}\to\smash{(0,1)}$ almost surely as $\smash{t\to\infty}$.
Since the law of $\smash{Z_t^{2,j}}$ is independent of $t$ at stationarity, it follows that $\smash{Z_t^{2,j}}=\smash{(0,1)}$ almost surely for every $t\ge0$.

Moreover, the virtual particles of species one and their sensitivities enter neither the score coefficients in \eqref{eq:adaptive-score-sde} and \eqref{eq:adaptive-score-drift} nor the dynamics of the remaining variables.
Changing their initial values therefore leaves the expectation in \eqref{eq:adaptive-poisson} unchanged, so $\smash{u_{\theta_\circ}(z)}$ and its derivatives are independent of these coordinates.
Thus, by the definition of $V_\theta$ following \eqref{eq:adaptive-effective-noise}, with the hidden sensitivities fixed at $\smash{(0,1)}$, $\smash{V_{\theta_\circ}(z)}$ depends only on the observed position and the physical and virtual hidden positions.

We next show that the observed position and the physical and virtual hidden positions have full joint support at stationarity.
This will allow us to vary the hidden positions independently while keeping the observed position fixed.
To this end, consider the dynamics of these positions from an arbitrary deterministic initial condition.
If we omit the terms $\smash{u_*\sin X_t+m_t^N\cos X_t}$ from the observed drift in \eqref{eq:one-species-model}, the resulting system consists of independent Ornstein--Uhlenbeck processes, each with a strictly positive diffusion coefficient.
Thus, at every positive time, the joint law of their positions is a nondegenerate Gaussian law, which assigns positive probability to every nonempty open set.

Since $\smash{|\tanh y|}\le1$ for every $\smash{y\in\R}$, the difference between the original and modified drifts of the observed particle satisfies
$\smash{|u_*\sin X_t+m_t^N\cos X_t|}\le\smash{|u_*|+1.}$
Moreover, the diffusion coefficient of the observed particle is one.
Thus, Novikov's condition holds on every finite time interval, and Girsanov's formula gives equivalence of the path laws of the original and modified systems on each such interval.
In particular, at every positive time, the original system also assigns positive probability to every nonempty open set of positions, from every deterministic initial condition.
Integrating these transition probabilities against the stationary initial law and using invariance gives the same conclusion for the stationary law itself.

Recall now that $\smash{r^\top V_{\theta_\circ}(z)}=0$ for $\smash{\Pi_{\theta_\circ}}$-almost every $z$.
Since $\smash{V_{\theta_\circ}}$ is continuous by \Cref{app:adaptive-poisson-orders}, if this identity failed at some choice of positions, it would also fail throughout an open neighbourhood of these positions.
By the full support established above, this neighbourhood would have strictly positive stationary probability, a contradiction.
Thus, with the hidden sensitivities fixed at $\smash{(0,1)}$, we must have
\[
0=r^\top V_{\theta_\circ}(z)
=r^\top\mathsf D_{\theta_\circ}(z)+r^\top D_zu_{\theta_\circ}(z)\Sigma
\]
for every observed and hidden position.
We now examine the columns of this identity corresponding to the Brownian motions driving the hidden particles.
Let $\smash{f}$ denote the scalar function $\smash{r^\top u_{\theta_\circ}}$ with the hidden sensitivities fixed at $\smash{(0,1)}$.
Since the sensitivities satisfy ordinary differential equations, the corresponding rows of $\smash{\Sigma}$ vanish, so only derivatives with respect to particle positions enter $\smash{D_zu_{\theta_\circ}(z)\Sigma}$.
Moreover, by the definition of $\smash{\mathsf D_\theta}$ following \eqref{eq:adaptive-score-sde}, the only nonzero column of $\smash{\mathsf D_{\theta_\circ}(z)}$ is the one corresponding to the Brownian motion of the observed particle.
Thus, for each physical or virtual hidden position $y$, the column corresponding to its Brownian motion gives
$0=\smash{0+\tfrac12\partial_y f,}$
where the factor $\smash{1/2}$ is the diffusion coefficient of the hidden particle.
Since this holds for every hidden position and every choice of the remaining positions, $\smash{f}$ depends only on the observed position $x$.

We next use the column corresponding to the Brownian motion of the observed particle to show that $\smash{r_2=0}$.
Since this particle has unit weight and unit diffusion coefficient, the same identity gives
\[
0=r^\top\big(\widehat G_{1,\theta_\circ}^{(1)}(x)\big)^\top+f'(x)
=\widehat G_{1,\theta_\circ}^{(1)}(x)r+f'(x).
\]
Write $\smash{\widetilde y_j^{(1)}}$ for the position of the $j$th hidden particle in the first virtual system.
Since $\smash{K_{12}(\theta,x,y)}=\smash{\cos x\tanh y}$ and $\smash[b]{Z_t^{2,j}}=\smash{(0,1)}$ at stationarity, the drift derivative in \eqref{eq:virtual-drift-sensitivity} is given by
\[
\widehat G_{1,\theta_\circ}^{(1)}(x)
=(\sin x,0)+\frac{\cos x}{M_2}\sum_{j=1}^{M_2}\operatorname{sech}^2(\widetilde y_j^{(1)})(0,1).
\]
Substituting this expression into the preceding identity, we obtain
\begin{equation}
f'(x)=-r_1\sin x-r_2\cos x\,\frac1{M_2}\sum_{j=1}^{M_2}\operatorname{sech}^2(\widetilde y_j^{(1)}).
\label{eq:one-species-observed-column}
\end{equation}
The left-hand side of \eqref{eq:one-species-observed-column} depends only on $x$, so the right-hand side must be independent of the hidden positions.
In particular, setting $\smash{x=0}$ and taking all the hidden positions in the first virtual system equal to zero and then equal to one gives
$\smash{f'(0)}=\smash{-r_2}$
and
$\smash{f'(0)}=\smash{-r_2\operatorname{sech}^2(1),}$
respectively.
Since $\smash{\operatorname{sech}^2(1)}<1$, we conclude that $\smash{r_2=0}$.

It remains to show that $\smash{r_1=0}$.
Since $\smash{r_2=0}$, it follows from \eqref{eq:one-species-observed-column} that
$\smash{f'(x)}=\smash{-r_1\sin x}$
and
$\smash{f''(x)}=\smash{-r_1\cos x.}$
To determine $r_1$, we now use the Poisson equation \eqref{eq:adaptive-general-poisson-equation} in \Cref{lem:adaptive-poisson-regularity} with $\smash{a=\mathsf H}$ and $\smash{\theta=\theta_\circ}$.
Multiplying this by $\smash{r^\top}$ and recalling that $\smash{h(\theta_\circ)=0}$, we obtain
\[
r^\top(\mathscr L_{\theta_\circ}u_{\theta_\circ})(z)
=r^\top\mathsf H_{\theta_\circ}(z)
=r_1\big(\mathsf H_{\theta_\circ}(z)\big)_1.
\]
Since the hidden sensitivities have zero drift at $\smash{(0,1)}$ and $\smash{f}$ depends only on the observed position, the only nonvanishing contributions to the generator on the left-hand side are those from the drift and diffusion of the observed particle.
Thus, by \eqref{eq:one-species-model},
\[
r^\top(\mathscr L_{\theta_\circ}u_{\theta_\circ})(z)
=b_1(\theta_*,x,\boldsymbol\mu^{\boldsymbol N})f'(x)+\tfrac12 f''(x).
\]
On the other hand, since the first component of $\smash{\widehat G_{1,\theta_\circ}^{(1)}(x)}$ is $\sin x$, the definition of $\smash{\mathsf H_{\theta_\circ}}$ in \eqref{eq:adaptive-score-drift} gives
\[
\big(\mathsf H_{\theta_\circ}(z)\big)_1
=\sin x\big[\widehat b_{1,\theta_\circ}^{(2)}(x)-b_1(\theta_*,x,\boldsymbol\mu^{\boldsymbol N})\big].
\]
In particular, at $\smash{x=0}$, both $\smash{f'(0)}$ and the first component of the score drift vanish.
Evaluating the Poisson equation at this point therefore gives
$0=\smash{\tfrac12 f''(0)}=\smash{-\tfrac12 r_1,}$
so that $\smash{r_1=0}$.
We have thus shown that $\smash{r^\top\Gamma_\circ r=0}$ implies $\smash{r=0}$, establishing positive definiteness of $\smash{\Gamma_\circ}$.
In particular, the conclusion \eqref{eq:calibration-wald} of \Cref{thm:feasible-covariance} holds under its calibration conditions.
\end{proof}

%% file: 11f_numerics_details.tex
\section{Details of the numerical experiments}
\label{app:numerics-details}
Finally, in this appendix we provide full details of the numerical experiments reported in \Cref{sec:numerics}.

\subsection{Parameter values and implementation details}
\label{app:numerics-models}
We simulate the physical system and both virtual systems by Euler--Maruyama with the time steps $\smash{\Delta}$ given in \Cref{tab:numerics-parameters}.
At each step, we project the updated estimate in \eqref{eq:main-algorithm} onto $\smash{\Theta}$.
This is also specified in \Cref{tab:numerics-parameters}.

\begin{table}[htbp]
\centering
\small
\setlength{\tabcolsep}{3.5pt}
\caption{Parameter values and simulation settings for the five models in \Cref{sec:numerics}.}
\label{tab:numerics-parameters}
\begin{tabularx}{\linewidth}{@{}l>{\raggedright\arraybackslash}Xllcc@{}}
\toprule
Model & Known coefficients & $\theta_*$ & $\Theta$ & $\Delta$ & Initial s.d. \\
\midrule
\begin{tabular}[t]{@{}l@{}}Linear\\\eqref{eq:linear-two-species}\end{tabular} & $\alpha_1=4$, $\sigma_a=0.5$, $m=(0,2)$ & $(0.8,0.4,0.6,4)$ & $[0,1]^3\times[3,5]$ & $0.04$ & $0.2$ \\
\addlinespace[2pt]
\begin{tabular}[t]{@{}l@{}}Hidden species\\\eqref{eq:one-species-model}\end{tabular} & $\sigma_1=1$, $\sigma_2=0.5$ & $(0.2,-0.15)$ & $[-0.3,0.3]^2$ & $0.02$ & $(1/2,1/\sqrt8)$ \\
\addlinespace[2pt]
\begin{tabular}[t]{@{}l@{}}Cycle\\\eqref{eq:kuramoto-cycle}\end{tabular} & $\alpha_a=1$, $\sigma_a=0.5$, $m=(0,1,-1)$ & $(0.3,-0.25,0.35)$ & $[-0.45,0.45]^3$ & $0.02$ & $1/\sqrt8$ \\
\addlinespace[2pt]
\begin{tabular}[t]{@{}l@{}}Firing rate\\\eqref{eq:numerics-neural}\end{tabular} & $J_{EE}=1$, $J_{II}=0.5$ & $(1.5,1.2,1.2,1.6)$ & $[0,3]^2\times[1,2]^2$ & $0.02$ & $0.5/\sqrt{2\lambda_{*,a}}$ \\
\addlinespace[2pt]
\begin{tabular}[t]{@{}l@{}}Predator--prey\\\eqref{eq:numerics-predprey}\end{tabular} & $\epsilon_{\mathrm r}=0.25$, $\epsilon_{\mathrm f}=0.4$, $\sigma=0.3$, $m_2=(1.5,0)$ & $(0.6,0.2,0.6,0.8)$ & \begin{tabular}[t]{@{}l@{}}$[0,1.2]\times[0,0.5]$\\$\times[0,1.2]\times[0,1.6]$\end{tabular} & $0.04$ & $0.3$ \\
\bottomrule
\end{tabularx}
\end{table}

\textbf{Coefficient assumptions.}
The first four models in \Cref{tab:numerics-parameters} satisfy \Cref{ass:regularity,ass:smooth} to every order.
We can also verify that each satisfies \Cref{ass:contraction} on $\smash{\Theta^{0.01}}$.
For the linear model \eqref{eq:linear-two-species}, we have $\smash{\alpha_1=4}$, $\alpha_2\ge2.99$ and $\smash{|\theta_i|\le1.01}$ for $\smash{i=1,2,3}$, so \eqref{eq:linear-contraction} holds with $\smash{\boldsymbol h}=\smash{(1.5,1)^\top}$ and $\smash{\kappa=0.25}$.
For the hidden-species model \eqref{eq:one-species-model}, we have already verified \eqref{eq:primitive-H-condition} with $\smash{\boldsymbol h=(3,1)^\top}$ and $\smash{\kappa=0.35}$ in the proof of \Cref{prop:one-species-example}.
For the cycle \eqref{eq:kuramoto-cycle}, we have $\smash{\alpha_a=1}$ and $\smash{|\theta_a|\le0.46}$ for each species $a$, so \eqref{eq:primitive-H-condition} holds with equal weights and $\smash{\kappa=0.08}$.
Finally, for the firing-rate model \eqref{eq:numerics-neural}, we have $\smash{\lambda_E,\lambda_I}\ge\smash{0.99}$ and $\smash{|g_{EI}|,|g_{IE}|}\le\smash{3.01}$.
Since $\smash{\Lip(s)}=\smash{1/4}$, we may therefore take
\[
H=\begin{pmatrix}
0.99-1/4 & -3.01/4\\
-3.01/4 & 0.99-0.5/4
\end{pmatrix},
\]
so that \eqref{eq:primitive-H-condition} holds with $\smash{\boldsymbol h}=\smash{(1.08,1)^\top}$ and $\smash{\kappa=0.04}$.
Thus, the first four models do indeed satisfy \Cref{ass:contraction}.

\textbf{Initialisation.}
We start the online runs without burn-in and set all initial sensitivities to zero.
We draw the initial physical and virtual positions independently from Gaussian laws with means given by the confinement centres, or zero in the hidden-species model.
The last column of \Cref{tab:numerics-parameters} gives the standard deviation per coordinate, with the two values for the hidden-species model listed in species order.
We take $\smash{\theta_0}=\smash{(0,0,0,3.5)}$ for the linear model with both species observed, $\smash{\theta_0}=\smash{(-0.2,0.15)}$ for the hidden-species model and $\smash{\theta_0=0}$ for the cycle.
Otherwise, we draw the unknown coordinates uniformly from their parameter box.

\textbf{Miscellanea.}
In \Cref{fig:numerics-linear}(b) and \Cref{fig:numerics-cycle}(d), we vary $N$ and $M$, respectively, over the powers of two from $2$ to $64$.
The full average includes all updated estimates.
For the tail average, we use $\smash{(T\bar\theta_T-s_T\bar\theta_{s_T})/(T-s_T)}$, where $s_T$ is the recorded time closest to $\smash{T/5}$.

For the overall RMSE, we average the squared errors over coordinates and repetitions before taking the square root.
The $\smash{95\%}$ Monte Carlo intervals extend $1.96$ standard errors on either side of the estimate, with standard errors for RMSEs obtained from $2000$ bootstrap resamples of the repetitions.

\subsection{Computing the finite-population targets}
\label{app:numerics-targets}
We now detail how we compute the finite-population targets of the Euler discretisations in \Cref{sec:numerics-explicit,sec:numerics-hidden}.
For the linear model \eqref{eq:linear-two-species}, the Euler scheme preserves the stationary means in \eqref{eq:linear-means}, so the target remains independent of $\smash{\boldsymbol M}$.
Completing the square as in the proof of \Cref{lem:linear-finite-objective} gives the discretised objective in the form \eqref{eq:linear-finite-square}, up to an additive constant, with $v_a$ evaluated under the stationary Euler law and $\smash{\sigma_a^2/(2v_a)}$ replaced by $\smash{-\Cov(X^{a,1},D_a)/v_a}$,
where $D_a$ is the physical drift of \Cref{lem:linear-finite-objective}.
We compute the required variances and covariances by solving the discrete Lyapunov equation for the stationary covariance matrix of the physical system.
With both species observed, we can therefore minimise the objective by solving
\[
s_a(\theta_\circ)=-\frac{\Cov(X^{a,1},D_a)}{\Var(X^{a,1})},\qquad
\mu_a(\theta_\circ)=\mu_a^*,\qquad a=1,2.
\]
This gives the exact targets in \Cref{fig:numerics-linear}(b), with $\smash{\theta_{\circ,1}\approx0.5642}$ at $\smash{N=4}$.

With only species one observed and only $\smash{(\theta_3,\alpha_2)}$ unknown, the restoring rate $s_1$ is fixed, so the minimisers still satisfy $\smash{\mu_1=\mu_1^*}$, or equivalently $\smash{\theta_3}=\smash{0.15\,\alpha_2}$ by \eqref{eq:linear-two-species-means}.

For the hidden-species model in \eqref{eq:one-species-model}, the Euler scheme for each hidden particle has autoregressive coefficient $\smash{1-\Delta}$ and noise variance $\smash{\Delta/4}$ per step, giving the stationary law $\smash{\mathcal N(v,1/(4(2-\Delta)))}$.
Writing $\smash{q_\Delta(v)}$ for the expectation of $\smash{\tanh}$ under this law, we use \eqref{eq:one-species-finite-target} in the proof of \Cref{prop:one-species-example}, replacing $q$ by $q_\Delta$ and evaluating the physical moments in \eqref{eq:one-species-coefficients} under the stationary Euler law.
We evaluate $q_\Delta$ by $80$-point Gauss--Hermite quadrature and estimate the physical moments from $64$ independent runs of length $15625$.
For $\smash{N=128}$, the resulting estimate of $\smash{\theta_\circ}$ is given by $\smash{(0.2007,-0.1499)}$.

\subsection{Calibration}
For the calibration in \Cref{sec:numerics-accuracy}, we retain the final physical and virtual states and the first sensitivities of the first virtual system.
We initialise the additional sensitivities required in \eqref{eq:calibration-hessian}, namely the second sensitivities of the first virtual system and the first sensitivities of the second, at zero.
With the parameter fixed at $\smash{\bar\theta_T}$, we allow a further $20$ time units before recording $\smash{Q=50}$ blocks of length $\smash{\tau=50}$.

To account for empirical centring, we multiply $\smash{\widehat\Gamma_{Q,\tau}}$ in \eqref{eq:calibration-batch-covariance} by $\smash{Q/(Q-1)}$.
All estimated Hessians and score covariance matrices are positive definite, so we apply no eigenvalue floor.
To estimate the covariance of the averaged estimator, we divide the resulting estimate of the asymptotic covariance by $T$ for averaging over $\smash{[0,T]}$ and by $T-s_T$ for averaging over $\smash{[s_T,T]}$.
For marginal confidence intervals and joint confidence regions, we use the $0.975$ quantile of $\smash{t_{Q-1}}$ and the $0.95$ quantile of $\smash[b]{\frac{p(Q-1)}{Q-p}F_{p,Q-p}}$, respectively.
These finite-sample corrections are heuristic since the block increments need not be independent or Gaussian.

\subsection{Preconditioning}
For the predator--prey model, we precondition the update with $P=\smash{(\widetilde{\mathcal I}+\nu I)^{-1}}$ and project in the $\smash{P^{-1}}$ metric as in \Cref{app:adaptive-preconditioning}.
The learning-rate constant and regularisation parameter $\smash{(c,\nu)}$ were $\smash{(0.5,0.005)}$ with both species tagged, $\smash{(1.2,0.05)}$ for prey only, and $\smash{(0.5,0.05)}$ for predators only.

To construct the preconditioner, we estimate the information matrix at the pilot parameter $\smash{(0.4,0.1,0.4,0.4)}$.
We simulate three independent virtual systems, each containing $96$ prey and $32$ predators.

To approximate the integral defining the information matrix in \eqref{eq:one-species-information}, we use the particle positions from the second virtual system and estimate the stationary drift derivative independently using the first and third systems.
More precisely, for each species $\smash{a\in\cO}$ and each particle position $\smash{x=\widetilde X_t^{a,i,2}}$ in the second virtual system, we compute
\[
\frac1{2\sigma^2}\Big[
(\widehat G_{a,t}^{(1)}(x))^\top\widehat G_{a,t}^{(3)}(x)
+(\widehat G_{a,t}^{(3)}(x))^\top\widehat G_{a,t}^{(1)}(x)
\Big],
\]
where $\smash{\widehat G_{a,t}^{(r)}}$ is the drift derivative estimated with virtual system $r$.
For each tagged species, we average over all particles of that species in the second virtual system, every fifth time step in $\smash{[40,1600)}$, and four repetitions.
Summing over the tagged species gives the estimated information matrix.

\enlargethispage{2\baselineskip}